\documentclass[aps,prx,onecolumn,superscriptaddress,nofootinbib,longbibliography,floatfix]{revtex4-2}
\usepackage[english]{babel}
\usepackage[utf8]{inputenc}
\usepackage[T1]{fontenc}
\usepackage{amsmath,amssymb}

\usepackage{color}
\usepackage{comment}
\allowdisplaybreaks
\usepackage[most]{tcolorbox}
\newtcolorbox{mybox}{colback=yellow!30, boxrule=0pt, frame hidden, sharp corners, enhanced}
\newif\ifshowclosure
\showclosurefalse  %
\ifshowclosure

\else
\excludecomment{closure}
\fi

\usepackage{amsfonts}
\usepackage{comment}
\usepackage{graphicx}
\graphicspath{{figures_landscape/}}
\usepackage[colorlinks=true, allcolors=blue]{hyperref}
\usepackage{bm} 
\usepackage{bbm}
\usepackage{dsfont}
\usepackage{cancel}
\usepackage{booktabs}
\usepackage{colortbl}
\definecolor{lightyellow}{rgb}{1,1,0.82}
\definecolor{tabyellow}{rgb}{1,0.95,0.45}
\usepackage[most]{tcolorbox}
\newcommand{\sign}{\mathrm{sign}}
\NewDocumentCommand{\dd}{o m}{\mathop{}\!\mathrm{d}\IfValueT{#1}{^#1\mkern-1mu}#2}

\DeclareMathAlphabet{\mathbbold}{U}{bbold}{m}{n}
\newcommand*{\boldone}{\mathbbold{1}}

\newcommand{\Dz}{\mathcal{D}}
\newcommand{\qh}{\hat{q}}
\newcommand{\avgs}[1]{\left\langle #1 \right\rangle}
\newcommand{\avgd}[1]{\left\langle\!\left\langle #1 \right\rangle\!\right\rangle}

\newcommand{\Tr}{\operatorname{Tr}}
\newcommand{\Bc}{\mathcal B}
\newcommand{\avgK}[1]{\left\langle #1\right\rangle_{\mathcal K}}   %
\DeclareSymbolFont{bbold}{U}{bbold}{m}{n}
\DeclareSymbolFontAlphabet{\mathbbold}{bbold}

\newcommand{\avh}[1]{\left\langle #1 \right\rangle_{h}}

\newcommand{\new}[1]{#1}

\newcommand{\avy}[1]{\left\langle #1 \right\rangle_{\boldsymbol y}}
\newcommand{\avyx}[1]{\left\langle #1 \right\rangle_{\boldsymbol y,x}}
\begin{document}
\title{Marginal all the way down to equilibrium: full replica symmetry breaking among excited metastable states in the landscape of the Sherrington–Kirkpatrick spin glass.}
\author{Tiziana de Chirico}
\email{tiziana.dechirico@uniroma1.it}
\affiliation{Dipartimento di Fisica, Sapienza Universit\`a di Roma, Piazzale Aldo Moro 5, I-00185 Rome, Italy}
\affiliation{Institute of Nanotechnology, CNR-NANOTEC, via Monteroni, Lecce 73100, Italy}
\author{Luca Leuzzi}
\email{luca.leuzzi@cnr.it}
\affiliation{Institute of Nanotechnology, CNR-NANOTEC, Soft and Living Matter Laboratory, Piazzale Aldo Moro 5, I-00185 Rome, Italy}
\affiliation{Dipartimento di Fisica, Sapienza Universit\`a di Roma, Piazzale Aldo Moro 5, I-00185 Rome, Italy}
\affiliation{INFN, Sezione di Roma I, Piazzale Aldo Moro 5, I-00185 Rome, Italy}
\begin{abstract}
Rugged landscapes with exponentially many metastable states govern glasses, hard optimization problems and
learning, and whether these states are separated by barriers or connected by shallow paths decides what local
dynamics and algorithms can reach. In the Sherrington--Kirkpatrick (SK) spin glass the typical metastable states are
\emph{marginal}: each has a soft mode that pairs it with a nearby saddle. Their number grows as $e^{N\Sigma}$, but the
classic annealed count predicts states below the equilibrium free energy, which is impossible. We compute the
quenched complexity $\Sigma$ with full replica symmetry breaking, in the two--group formalism that tracks the soft
mode, and find that the dominant states remain marginal at every depth, each with exactly one flat direction down to the equilibrium free energy, a property 
which can be observed only at the full RSB quenched level. There the states at which
$\Sigma$ vanishes are the states of {Parisi's solution}, therefore marginal states themselves. 
Exponentially many states with a
flat direction at each level can form large connected clusters, a hint that SK might not display overlap gap at any free energy
down to equilibrium. 
At zero temperature the same complexity {turns} out to count the fixed points of spin--flip dynamics. Scaling arguments show that it
vanishes as $(e-e_{\rm GS})^{2/3}$ at the ground state, where, and only where, the pseudogap of the local fields
{of the typical states} opens, tied to marginality by an exact identity.
The energy--resolved count of the fixed points
and the two--group complexity are the same replicated action for every replica Ansatz. In the fixed--point language the
fixed points cluster and condense at the same energy: the Bray--Moore point where the annealed solution becomes
unstable, through a continuous transition. 
At finite temperature the two counts separate into two complementary generalizations: counting the
TAP states, i.e.\ noise in the dynamics, and counting configurations with a fraction of unstable spins, i.e.\ a tolerance
in the count.
\end{abstract}
\maketitle

\tableofcontents
\clearpage

\section{Introduction}
\label{sec:intro}
The complexity is the static observable that tells how many states a landscape has at each free--energy level, it is its
logarithm per degree of freedom, $\Sigma(f)=N^{-1}\ln\mathcal N(f)$ \cite{Bray80,Crisanti92,Monasson95,Cavagna98b,Leuzzi05}.
For a mean--field spin glass the landscape is that of the local magnetizations, the TAP free energy, and its states are
the solutions of the Thouless--Anderson--Palmer (TAP) equations \cite{Thouless77}. In the zero--temperature limit it
reduces to an energy landscape on the spin configurations, the vertices of the $N$--dimensional hypercube, and the
states become the configurations that are stable under every single spin flip, whose number was computed by
Tanaka and Edwards \cite{TanakaEdwards80}. 
High--dimensional random landscapes are of fundamental importance in the statistical physics of disordered systems, as well as in optimization and constraint satisfaction problems, in machine learning 
and neural networks \cite{Ros19,Ros23,Montanari19,ElAlaoui21,Baldassi15,Baldassi16,BaldassiLE16,Baldassi20,Baldassi22, KrauthMezard89,HuangKabashima14,Barbier25}.

Since the SK dynamics at zero temperature is Hamiltonian, the dynamics is expected to display a fixed point wherever the landscape has a stationary state at a given energy level.
The computation of the complexity at any temperature can be tackled in different ways. The
original one, put forward in 1980 by Bray and Moore  \cite{Bray80,BrayMoore80b,BrayMoore81c}  and by De Dominicis
et al.\ \cite{DeDominicis80}, counts the solutions of the TAP equations. It has been
shown to be equivalent \cite{Mueller06} (i) to the breaking of the Becchi--Rouet--Stora--Tyutin (BRST)
 fermionic symmetry \cite{Becchi75,Becchi76,Tyutin75,ZinnJustin02} of
the replicated counting action written with Grassmann variables \cite{Crisanti03c,Parisi04b}, (ii) to a replica symmetry
breaking Ansatz generalized to two groups of replicas, introduced by Bray and Moore \cite{Bray78} and adapted to this
problem by Parisi and Potters \cite{Parisi95c,Mueller06}, and (iii) to a generalized cavity computation of the TAP complexity
\cite{Rizzo05}. At zero temperature a fourth route is available, the direct count of the fixed points of the
spin--flip dynamics, resolved in energy: we show in Sec.~\ref{part:FP} that it gives the same replicated action as the
two--group count, for every replica structure. 

The physical issue, singled out in the early 2000s, is that the Hessian of
the TAP free energy at the dominant states has an isolated eigenvalue \cite{Crisanti03b}, an outlier with respect to the positive bulk
spectrum, which is exactly zero in the SK model \cite{Aspelmeier04,Cavagna2004}, as a
consequence of the BRST breaking \cite{Parisi04b,Mueller06}. Until recently, this was known to occur at relatively high free
energies, where the annealed computation is exact \cite{Bray81,Crisanti03c}. 
The BRST-symmetric (``one-group'') quenched full RSB complexity, i.e., the count of strict minima of the TAP free energy, was computed in Refs.~\cite{CrisantiLeuzziParisiRizzo04,Crisanti04a}: the replicon of that solution turned out to be negative at every free energy, apart from the endpoint where it coincides with the Parisi equilibrium solution.
On the contrary, 
 the recent  two-group quenched one--step computation of the BRST-broken solution~\cite{DeChirico26} suggested that marginality {might occur} at all free--energy levels, down to the equilibrium free energy.   
 Here we carry out the exact full RSB computation of Sec.~\ref{part:2G} confirming this suggestion and determining the low (free) energy properties 
 of the metastable states. 
All the
dominant, exponentially many metastable states of the SK landscape below the spin--glass transition are, thus, marginal: minima of the free energy with a single flat direction out of $O(N)$, which at finite $N$ appears as {a pair formed by a minimum} and a rank--one saddle about to merge.
This is consistent with the fact that the finite instances of the SK model dynamics numerically converge to low energy levels \cite{Horner07,Montanari19,Erba24}
and  provide tools to further investigate 
behaviour next to the ground state,  which no annealed solution is fit to represent.

In models with a one--step replica symmetry broken equilibrium phase, such as the spherical
$p$--spin model \cite{Crisanti92}, the low--lying metastable states are genuine minima of the TAP free energy
\cite{Crisanti95,Crisanti03b}, and their complexity is given by a BRST--symmetric saddle point of the counting
action \cite{Annibale03,Annibale04}. When the states are mutually correlated the counting acquires a nontrivial replica
structure. For example in mixed spherical models, with 1RSB, FRSB and mixed phases \cite{Crisanti04c,Crisanti06,Crisanti07b}, the
complexity of the thermodynamic states was obtained as a Legendre transform of the replicated free energy in the 1RSB and
1--FRSB Ans\"atze \cite{Crisanti06}, and a hierarchical Ansatz has been formulated for the Kac--Rice count of stationary
points \cite{KentDobias23,KentDobias23b}, which is rigorous for spherical models \cite{Auffinger13,AuffingerBenArous13} and can be
resolved by the instability index of the stationary points \cite{BenArousFK21}. 
The landscape also constrains the off--equilibrium dynamics, both in the pure spherical
$p$--spin model, where aging relaxes onto the threshold states of the landscape \cite{Cugliandolo93,BenArous01aging,BenArous06CK} and in mixed spherical models where the long--time dynamics can break ergodicity strongly
\cite{Folena20,Folena23,Citro25} and yields aging regimes with one, two or a continuum of time scales
\cite{Lang25,Lang26,Lang26b,Lang26c}. 

The SK model is radically different: below $T_c$ the
overwhelming majority of its TAP states are marginal at all free energies \cite{Bray81,Aspelmeier04,Mueller06}, and, as
we will show, it is the only model among those analysed so far in which marginality is determinant at all excited energy
levels, down to the equilibrium states of zero complexity computed by Parisi \cite{Parisi79,Parisi80}. This has a direct
impact on the dynamics.

Whether the low--lying states of a random landscape are
separated by barriers or connected by shallow paths decides what local algorithms and dynamics can reach. In the Ising $p$--spin models with $p>2$, in random constraint satisfaction problems such as random $K$--SAT and $K$--colouring, and in independent sets of sparse random graphs, low--energy solutions are organized in well separated clusters, and an overlap gap, an interval of forbidden mutual overlaps between low--lying configurations, obstructs a whole class of algorithms \cite{Krzakala07,AchlioptasCoja08,GamarnikSudan17,GamarnikJagannath21,Gamarnik21,HuangSellke22}. 
In pure spherical $p$--spin glasses, instead, metastable states are genuine minima at all free energies below the threshold, and marginality is confined to the threshold itself \cite{Cavagna98,Auffinger13}: the overlap gap opens just below it, and this is where efficient algorithms stop \cite{HuangSellke22}.

For SK the absence of an
overlap gap is expected from the continuous Parisi order parameter, and it is the assumption under which message--passing
algorithms approach the ground--state energy \cite{Montanari19,ElAlaoui21}. The present
results bear directly on this assumption. As we will see, the dominant states, indeed, turn out to be marginal at \emph{every} level of the landscape: at $T>0$
at every free energy down to the equilibrium (Parisi) free energy, at $T=0$ at every energy down to the ground state. Each
of them has a flat direction, along which it is connected through a saddle to a nearby state, and at each level their
number grows exponentially with $N$. Exponentially many states with flat directions at the same level form large clusters
of mutually connected states: this hints at the absence of an overlap gap at all energies down to the ground state, and,
at $T>0$, at all free energies down to the equilibrium one. In SK, then, what slows down the dynamics is the marginality of
the states themselves, rather than barriers between distant clusters. The two--group full RSB theory developed here is the
tool to count such marginal states at \emph{any} depth of the landscape, and in particular in the region of energies where
the dynamics wanders, well  below the threshold where the annealed count is exact.

In this work we count the marginal states as a function of their free energy at any temperature and, at zero temperature, we compare the count with the direct
count of the fixed points of the  dynamics. The paper is organized as follows.
\begin{enumerate}
\item[Sec.~\ref{part:2G}] \emph{Two--group complexity with full RSB}. We compute the quenched complexity of the
marginal states in the two--group replica scheme, which implements their marginality, with full replica symmetry breaking
among the states, the one--step case of Ref.~\cite{DeChirico26} being its first approximation. The full RSB computation
confirms what the one--step one suggested: the complexity of the marginal states vanishes exactly at the equilibrium free
energy, at all the temperatures we have studied, where the counting of states merges with Parisi's equilibrium solution \cite{BrayMooreYoung84}. It also shows features that the quenched one step approximation cannot see: 
\begin{itemize}
\item 
the
states are organized in a hierarchy that is not Parisi's but tends to it continuously as the free energy decreases towards Parisi $f_{\rm eq}$;
\item  
the flat direction of the
lowest states becomes exactly orthogonal to their magnetization, explaining the occurrence {of} marginality in the global minima of the landscape.
\end{itemize}
Independently of the level of replica symmetry breaking, the isolated eigenvalue of the
TAP Hessian of the typical states vanishes exactly at every stationary point of the replicated two--group action, as
shown in the early 00's at the annealed level \cite{Aspelmeier04,Parisi04b}, i.e.\ at high free energies, and recently proven for the quenched count in a dedicated paper \cite{DeChiricoLeuzziIso26}. With the full RSB solution, which is exact
down to $f_{\rm eq}$, each low--lying state thus has exactly one flat direction at every free energy, the rest of its
spectrum being gapped (Sec.~\ref{sec:2G-isolated}).

\item[Sec.~\ref{sec:2G-Pankov}] \emph{Scaling of the excited marginal states at zero temperature}. 
We
recall Pankov's scaling of the ground state \cite{pankov} and derive from the $T=0$ two--group full RSB solution a second
scaling regime, which describes the excited marginal states as their energy approaches the ground state, with the distance
$e-e_{\rm GS}$ in place of the temperature. The excited marginal states are not equilibrium states at an effective
temperature:
\begin{itemize}
\item
the complexity turns out to vanish only at the ground-state energy, as $(e-e_{\rm {GS}})^{2/3}$, therefore with infinite slope, so that marginal states exist arbitrarily close to the ground state;

\item
 the distribution of the local fields develops the pseudogap
only at the ground state, while all the excited marginal states keep a finite fraction of spins with vanishing field: their density $P(0)$ is, by an exact identity, proportional to the zero--temperature amplitude of the
scalar product between the magnetization and the soft mode of the state. As the pseudogap develops in the distribution of the local field the state soft mode becomes {orthogonal} to the state magnetization.
\end{itemize}
\item[Sec.~\ref{part:FP}] \emph{Counting the fixed points of the dynamics}. We compare the outcome with a direct
count of the fixed points of the zero--temperature dynamics, resolved in energy, through their annealed and quenched
entropy, as is usually done in the statistical mechanics of learning \cite{Engel01}. The annealed count, recently 
rigorously proved by McKenna and Wu \cite{McKennaWu26}, leads in a simple way to the result of Tanaka and Edwards \cite{TanakaEdwards80}. The quenched count, obtained with an exact
reduction of the reaction field, shows that the fixed points cluster and condense at the same energy, the Bray--Moore
point where the annealed solution becomes unstable, with a continuous transition.
The quenched fixed--point count and the two--group complexity at $T=0$ are the same
replicated action, for every replica Ansatz, so that the full RSB solution of Sec.~\ref{part:2G} gives the exact answer.
At $T>0$ the correspondence breaks down: counting TAP solutions (noise in the dynamics) and counting configurations with a
fraction of unstable spins (noise tolerance in the count) are two complementary generalizations, which coincide only at
$T=0$.
\end{enumerate}
Derivations, numerical methods and detailed results are collected in the {Appendices.}

\section{Counting the marginal states with two-group  full replica symmetry breaking}
\label{part:2G}\label{sec:PRX-2G}
\subsection{The model, the complexity, the nature of the metastable states and the two-group formalism}
\label{sec:2G-model}
The SK model is defined by the
Hamiltonian 
$$\mathcal{H} = -\sum_{i<j} J_{ij} s_i s_j$$
 with  $s_i=\pm 1$,
$i\in[1,N]$ and independent Gaussian couplings of zero mean and variance
$\overline{J_{ij}^2}=1/N$.
At the mean-field level the metastable states are the local minima of the Thouless--Anderson--Palmer (TAP) free
energy \cite{Thouless77} of the local magnetizations $\tilde{\bm m}=(\tilde m_1,\dots,\tilde m_N)$, where $\tilde m_i=\langle s_i\rangle$ is {the} single-state-restricted Gibbs thermal average of spin $s_i$,
\begin{equation}
\beta F_{\rm TAP}[\tilde{\bm m}]=-\beta\sum_{i<j}J_{ij}\tilde m_i\tilde m_j-\frac{\beta^2N}{4}(1-q)^2
+\sum_{i=1}^N\Big[\frac{1+\tilde m_i}{2}\ln\frac{1+\tilde m_i}{2}+\frac{1-\tilde m_i}{2}\ln\frac{1-\tilde m_i}{2}\Big],
\label{eq:FTAP}
\end{equation}
where $q=N^{-1}\sum_i\tilde m_i^2$ is the self-overlap and the second term is the Onsager reaction term. Its stationary points are the solutions of the TAP equations
\begin{eqnarray}
\beta\,\frac{\partial F_{\rm TAP}}{\partial \tilde m_i}&=&{\rm artanh}\,\tilde m_i-\beta\tilde h_i=0
\nonumber 
\\
\tilde m_i&=&\tanh\beta\tilde h_i,\qquad \tilde h_i=\sum_{j\neq i}J_{ij}\tilde m_j-\beta(1-q)\,\tilde m_i ,
\label{eq:TAPeq}
\end{eqnarray}
and the Hessian of $F_{\rm TAP}$, the inverse susceptibility matrix, {consists of a bulk, rank-$N$, matrix $\mathsf B$ and a rank-$1$ correction:}
\begin{equation}
\beta\,\frac{\partial^2 F_{\rm TAP}}{\partial \tilde m_i \partial \tilde m_j}=\mathsf B_{ij}-\frac{2\beta^2}{N}\,\tilde m_i\tilde m_j,\qquad
\mathsf B_{ij}\equiv -\beta J_{ij}+\delta_{ij}\Big[\beta^2(1-q)+\frac{1}{1-\tilde m_i^2}\Big].
\label{eq:HessTAP}
\end{equation}

Not every minimum is a physical state: the linear susceptibility of a solution equals the physical form $\beta(1-q)$ only if Plefka's
criterion $x_P=1-\beta^2N^{-1}\sum_i(1-\tilde m_i^2)^2\ge0$ holds \cite{Plefka82,Plefka02,Plefka02b,Crisanti03c}.

The bulk continuous part of the spectrum{, that of the bulk part $\mathsf B/\beta$ of $\partial^2F_{\rm TAP}/\partial\tilde m_i\partial\tilde m_j$, Eq.~\eqref{eq:HessTAP},} has a {non-negative} support with a minimum eigenvalue $\lambda_0 {\simeq x_P^2/(4p)}\geq 0$, $p\equiv \beta^3N^{-1}\sum_i(1-\tilde m_i^2)^3>0$,  which, for $\lambda \simeq \lambda_0$ behaves like $\rho(\lambda) \simeq \pi^{-1}p^{-1/2}\sqrt{\lambda-\lambda_0}$ {(normalized to $1$)}, with $\lambda_0\to 0$ only at the equilibrium \cite{Plefka02,Mueller06}.
The rank one contribution is a single isolated eigenvalue.

Labelling by $\alpha=1,\dots,\mathcal N_{\rm sol}$ the solutions of Eq.~\eqref{eq:TAPeq}, with $\lambda^\alpha_i$ the
eigenvalues of the Hessian \eqref{eq:HessTAP} and $x_P^\alpha$ the Plefka parameter on $\tilde{\bm m}^\alpha$, the number of
metastable states with free-energy density $f$ is
\begin{eqnarray}
\mathcal N_J(f)&=&\sum_{\alpha=1}^{\mathcal N_{\rm sol}}\prod_{i}\theta(\lambda_i^\alpha)\,\theta(x_P^\alpha)\,
\delta\big(F_{\rm TAP}[\tilde{\bm m}^\alpha]-Nf\big)
\label{eq:Nsum}
\\
&=&\int\prod_i d\tilde m_i\; \prod_i \delta\left(\tilde m_i-\tanh\beta\tilde h_i(\tilde{\boldsymbol m})
\right){\,\left|\det\Big(\delta_{ij}-\frac{\partial\tanh\beta\tilde h_i}{\partial\tilde m_j}\Big)\right|}
\prod_{i}\theta(\lambda_i)\,\theta(x_P)\, \delta\big(F_{\rm TAP}[\tilde{\bm m}]-Nf\big)
\label{eq:NKR_inter}
\\
&=&\int\prod_i d\tilde m_i\;\prod_i\delta\left(\beta\frac{\partial F_{\rm TAP}}{\partial \tilde m_i}\right)\,
\left|\det\beta\frac{\partial^2 F_{\rm TAP}}{\partial \tilde m_i \partial \tilde m_j}\right|\;\prod_i\theta(\lambda_i)\,\theta(x_P)\,
\delta\big(F_{\rm TAP}[\tilde{\bm m}]-Nf\big),
\label{eq:NKR}
\end{eqnarray}
the determinant of the Hessian being the Jacobian of the change of variables from the solutions to the TAP equations
(Kac--Rice formula); with the $\theta$-functions the determinant is positive and the absolute value is redundant. The
complexity is
$$\Sigma(f)=\lim_{N\to\infty}N^{-1}\,\overline{\ln\mathcal N_J(f)}.$$ 
For the TAP free energy the $\theta$-functions are not handled analytically, unlike for Gaussian landscapes
whose Hessian is a shifted GOE matrix, where they reduce to a large deviation of the smallest eigenvalue
\cite{Fyodorov04,Auffinger13,AuffingerBenArous13,KentDobias24}. 
In the present TAP computations they have to be dropped together with the absolute value
\cite{Bray80,Crisanti03b,Crisanti03c}:
\begin{eqnarray}
\tilde{\mathcal N}_J(f)&=&\int\prod_i d\tilde m_i\;\prod_i\delta\left(\beta\frac{\partial F_{\rm TAP}}{\partial \tilde m_i}\right)\,
\det\beta\frac{\partial^2 F_{\rm TAP}}{\partial {\tilde m_i} \partial {\tilde m_j}}\;\delta\big(F_{\rm TAP}[\tilde{\bm m}]-Nf\big)
\label{eq:Ntilde}
\end{eqnarray}

What is lost in dropping the absolute value? Equation~\eqref{eq:Ntilde} counts \emph{all} stationary
points of $F_{\rm TAP}$, each weighted by the sign of its determinant, $(-1)^{\rm index}$. Integrated over $f$ (or without imposing the constraint on $f$),
this signed sum is a topological invariant (Morse theorem), equal to one \cite{Kurchan91,Crisanti03c}: it can never be
exponentially large in $N$. {As long as} $x_P\ge0$ the bulk of the spectrum is non-negative at the
extensive level \cite{Plefka02,Crisanti03c} so that the sign of the determinant is set by the isolated eigenvalue. 

Dropping the absolute value is therefore harmless as long as the dominant
contributions at the given $f$ have determinants of the same sign, i.e., as long as one counts minima, as is the case
for the isolated minima of the spherical $p$-spin model \cite{Crisanti03b}, described by a BRST-symmetric saddle
point \cite{Kurchan91,Annibale03,Annibale04}. It is {\em not} harmless for the marginal states of the SK model, where each minimum is paired with a rank-one saddle of
opposite determinant \cite{Aspelmeier04,Parisi04b} (Sec.~\ref{sec:2G-isolated}): their contributions cancel pair by pair in
Eq.~\eqref{eq:Ntilde}. 

At the BRST-broken saddle point{,} $\tilde {\mathcal N}(f) \simeq \alpha\, e^{N\Sigma (f)}${,} and the prefactor $\alpha$ of the exponential vanishes order by order in $1/N$, both integrated over $f$
\cite{Kurchan91,Crisanti03c} or at any given $f$ \cite{Parisi04b}, and the Ward identities of the BRST
symmetry are violated precisely by the order parameters of the two-group Ansatz \cite{Parisi04b,Mueller06}.

Marginal states are very sensitive to perturbations, and we regularize them by slightly lifting their flat direction,
removing the regularization at the end of the calculation.
We build the lift of the marginality on a pair of a minimum
$\tilde{\bm m}^+$ and a saddle of rank $1$, $\tilde{\bm m}^-$ (see the toy model of Ref.~\cite{Mueller06}).
 Then we introduce the difference 
$$\frac{\bm{\delta \tilde m}}{K} \equiv \bm{\tilde{m}}^+-\bm{\tilde{m}}^-$$
where $\bm{\delta \tilde m}$ connects the pair
 in the TAP local magnetization space 
and the regularizer $1/K$ lifts the marginality.
As $K\to \infty$ the pair coalesces  into a single marginal state, 
$\bm{\tilde{m}}^+ =  \bm{\tilde{m}}^-=\bm{\tilde{m}}$, {which still has} a finite $ \bm{\delta \tilde m}$:
 \begin{equation}
\label{eq:deltam}
 \bm{\delta \tilde m} = \lim_{K\to \infty} K\left(\bm{\tilde{m}}^+-\bm{\tilde{m}}^-
\right).
\end{equation}
In this limit  $\bm{\delta \tilde m}$ becomes the soft mode of the (unique) flat direction of the marginal state (see Sec.~\ref{sec:2G-FRSB-results} and Ref.~\cite{DeChiricoLeuzziIso26}).
The limits are taken in the order $N\to\infty$ first, then $K\to\infty$.

In the lifted-marginality space a state $a$ is identified by {the} pair $\left(\bm{\tilde{m}}^+_a,\bm{\tilde{m}}^-_a\right)$.
To suitably describe the state correlations, then, one has to generalize the state-state overlap to four 
overlaps (actually three for symmetry reasons):
$$\mathcal Q^{ss'}_{ab}=\frac1N\,\tilde{\bm m}^{s}_a\cdot\tilde{\bm m}^{s'}_b,\qquad s,s'=\pm .$$

Using the pair-connecting direction we can express the local magnetization configurations of the minimum and rank-$1$ saddle as
\begin{equation}
\label{eq:mdm}
\tilde{\bm m}^{\pm}_a=\bar{\bm m}_a\pm\frac{\bm{\delta\tilde m}_a}{2K},
\end{equation}
where $\bar{\bm m}_a=(\tilde{\bm m}^+_a+\tilde{\bm m}^-_a)/2$ is the midpoint of the pair.
Using Eq.~\eqref{eq:mdm} we can rewrite the generalized overlaps as 
\begin{eqnarray}
\label{eq:mathQel}
 \mathcal{Q}^{+-}_{ab} &\equiv & Q_{ab} = \frac1N\,\bm {\bar m}_a \cdot \bm {\bar m}_b  - \frac{\bm {\delta \tilde m}_a\cdot \bm {\delta \tilde m}_b}{4NK^2} =  \bar Q_{ab} -  \frac{C_{ab}}{4K^2} 
 \\
 \mathcal{Q}^{\pm\pm}_{ab} &=& \frac1N\,\bm {\bar m}_a \cdot \bm {\bar m}_b \pm \frac{\bm {\bar m}_a\cdot \bm {\delta \tilde m}_b}{NK} + \frac{\bm {\delta \tilde m}_a\cdot \bm {\delta \tilde m}_b}{4NK^2} = \bar Q_{ab} \pm \frac{A_{ab}}{K} + \frac{C_{ab}}{4K^2} = Q_{ab} \pm \frac{A_{ab}}{K} + \frac{C_{ab}}{2K^2} 
\end{eqnarray}
where we have defined the matrices 
\begin{equation}
\bar Q_{ab}\equiv\frac1N\,\bar{\bm m}_a\cdot\bar{\bm m}_b,\qquad A_{ab}\equiv\frac1N\,\bar{\bm m}_a\cdot\bm{\delta\tilde m}_b,\qquad
C_{ab}\equiv\frac1N\,\bm{\delta\tilde m}_a\cdot\bm{\delta\tilde m}_b ,
\end{equation}
The difference between $Q_{ab}$ and $\bar Q_{ab}$ is irrelevant: it only moves the term
$C_{ab}/4K^2$ from the mixed blocks $\mathcal Q^{\pm\mp}_{ab}$ to the blocks $\mathcal Q^{\pm\pm}_{ab}$, leaving the matrix $\mathcal Q$, and
hence the replicated action, unchanged, and it vanishes as $K\to\infty$. We use $Q_{ab}$ in the following.
We anticipated the symmetry in exchanging states $a$ and $b$, emerging in the computation, i.e., $A_{ab}=A_{ba}$ \cite{Mueller06}.

$Q_{ab}$ is the usual Parisi overlap between the local magnetizations of states $a$ and
$b$.
 $A_{ab}$ measures the overlap between the magnetization of state $a$ and
the soft-mode direction of state $b$.
$C_{ab}$ is the soft-mode--soft-mode
overlap. 

In practice, the complexity is computed through its Legendre transform, $\sum_\alpha e^{-\beta mF_{\rm TAP}[\tilde{\bm m}^\alpha]}=\int df\,\mathcal N_J(f)\,e^{-\beta mNf}$, i.e., by $m$ real replicas constrained in the same state
\cite{Monasson95}, and the Kac--Rice computation above and the two-group replica computation below lead to the same
replicated action \cite{Crisanti03c,Mueller06}.
Following Refs.~\cite{Parisi95c,Mueller06} we introduce
the two-group replicated free energy
\begin{equation}
 -\beta m \Phi_{\rm 2G}(m) = \lim_{n\to 0}\lim_{N\to\infty}
 \frac{1}{n N} \ln \overline{Z_J^{mn}},
 \label{eq:Phi2G_def}
\end{equation}
where $m$ is the number of Monasson replicas \cite{Monasson95} per group pair, and $n$ the
number of virtual replicas enforcing the quenched average. 

Manipulations in the replica space, detailed in Ref.~\cite{Mueller06} and in the Supplemental Material of Ref.~\cite{DeChirico26}, yield
\begin{eqnarray}
\nonumber
\overline{Z_J^{mn}} &=& \int \mathcal{D}\mathcal{Q}\,
e^{\, n N \mathcal{F}[\mathcal{Q}]}
\\
 \mathcal{F}[\mathcal{Q}] &=& \frac{1}{n}\ln
 {\Tr}_{s}\, e^{\frac{\beta^2}{2}\sum_{ab}^{1,n}\sum_{ij}^{\pm}
 s_a^i \mathcal{Q}^{ij}_{ab} s_b^j}
 + \frac{\beta^2}{4}\Bigl( m - \frac{1}{n}\Tr \mathcal{Q}^2 \Bigr),
 \label{eq:calF}
\end{eqnarray}
where $\mathcal{Q}$ is the  $nm\times nm$ overlap matrix  of elements \eqref{eq:mathQel}.

According to the two-group Ansatz
each $m\times m$ block $\mathcal Q_{ab}$ of $\mathcal Q$ is split into a group of $m+K$ replicas in $\tilde{\bm m}^{+}_a$ and a group of $-K$
replicas in $\tilde{\bm m}^{-}_a$. The two groups have sizes of opposite sign so that the number of replicas of the state stays
$(m+K)-K=m$ at every $K$.

A useful  observable, introduced in Ref.~\cite{Mueller06},
is the angle $\gamma$ between magnetization and soft mode within a state:
\begin{equation}
 \cos\gamma = \frac{\langle \delta \tilde{m}\, \tilde{m}\rangle}
 {\sqrt{\langle \delta\tilde{m}^2\rangle \langle \tilde{m}^2\rangle}}
 = \frac{A_{aa}}{\sqrt{Q_{aa} C_{aa}}}.
 \label{eq:gamma}
\end{equation}
The complexity is, then, the Legendre transform of the two-group replicated free energy functional
\cite{Monasson95,Bray80,Mueller06}:
\begin{eqnarray}
 \Sigma(f) &=& {\min_m} \bigl[\beta m f - \beta m \Phi_{\rm 2G}(m)\bigr],
 \label{eq:LT}
 \\
 f(m) &=& \frac{\partial\, [m \Phi_{\rm 2G}]}{\partial m}, 
 \qquad
 \Sigma(m) = m^2 \frac{\partial\, [\beta \Phi_{\rm 2G}]}{\partial m}.
 \label{eq:fm_sigmam}
\end{eqnarray}
The multiplier is the slope of the complexity: 
\begin{equation}\beta m=\frac{\partial\Sigma}{\partial f}
\label{eq:bm}
\end{equation}
so that a zero of $\Sigma(f)$ reached at finite $m$ is reached with finite slope.

The limit $K\to\infty$ acts as follows on the observables we are going to consider in this study.
The mean magnetization $\bar{\bm m}$ tends to $\tilde{\bm m}$, while $A$ and $C$ (and their combination $\gamma$) stay finite 
because of the rescaling by $K$ in Eq.~\eqref{eq:deltam}; $A\neq0$ is the signature of the breaking of the BRST symmetry
\cite{Parisi04b,Mueller06}. Along the soft mode the curvature of $F_{\rm TAP}$ is positive at the minimum and negative at the saddle
\cite{Aspelmeier04}, and it vanishes as the two merge: in the limit the merged state has a vanishing isolated eigenvalue of the
Hessian, with eigenvector $\bm{\delta\tilde m}$, as we discuss in Sec.~\ref{sec:2G-isolated}.

We stress that before the $K\to\infty$ limit in the replicated sum each pair weighs 
$$e^{-\beta mF_{\rm TAP}[\tilde{\bm m}^+]}\,\,e^{-\beta K(F_{\rm TAP}[\tilde{\bm m}^+]-F_{\rm TAP}[\tilde{\bm m}^-])}.$$
Near the coalescence the free-energy difference is cubic in the separation of the pair,
$|\tilde{\bm m}^{+}_a-\tilde{\bm m}^{-}_a|=\sqrt{NC_{aa}}/K$, hence $O(N/K^3)$,
\footnote{Expand $\beta F_{\rm TAP}$ to third order along
the straight segment $\tilde{\bm m}(s)=\bar{\bm m}+s\,\bm{\delta\tilde m}/2K$, with real $s\in[-1,1]$, joining the saddle ($s=-1$) to the minimum ($s=1$):
$\beta F_{\rm TAP}(s)=F_0+g_1s+\frac12g_2s^2+\frac16g_3s^3$, with
$g_3=\sum_{ijk}\frac{\partial^3\beta F_{\rm TAP}}{\partial\tilde m_i\partial\tilde m_j\partial\tilde m_k}\,
\frac{\delta\tilde m_i\,\delta\tilde m_j\,\delta\tilde m_k}{8K^3}$. The gradient of $F_{\rm TAP}$ vanishes at both ends, which are TAP solutions, and so does its component along the segment,
$\frac{d\beta F_{\rm TAP}}{ds}=g_1+g_2s+\frac12g_3s^2=0$ at $s=\pm1$, so that
$g_2=0$, $g_1=-\frac12g_3$ and $\beta(F_{\rm TAP}[\tilde{\bm m}^+]-F_{\rm TAP}[\tilde{\bm m}^-])=2g_1+\frac13g_3=-\frac23g_3$.
Each third derivative is $O(1)$ on the diagonal and $O(1/N)$ off it, and $\delta\tilde m_i=O(1)$, so that $g_3=O(N/K^3)$.} 
so that as $K\to\infty$ the pair carries the weight $e^{-\beta mNf}$ of a single state, and Eqs.~\eqref{eq:LT}--\eqref{eq:bm}, with $f$, $\Sigma$ and
$y=\beta m$, do not depend on $K$.

To summarize, the two--group count is the count of the pairs. Each of the two sums over TAP solutions, for $\tilde{\bm m}^+$ and for
$\tilde{\bm m}^-$, is a Kac--Rice integral with the determinant of the Hessian. The minimum has positive determinant and the rank--one saddle negative
determinant, so the product of the two determinants is negative for every pair, and the integral over pairs is free of cancellations. Its saddle point gives
the count of the pairs.

\subsection{Short summary of annealed and one-step results}
\label{sec:2G-recap}
Retaining only the diagonal blocks, $Q_{ab}=Q\,\delta_{ab}$, $A_{ab}=A\,\delta_{ab}$, $C_{ab}=C\,\delta_{ab}$, gives the
annealed two--group free energy and the Bray--Moore complexity \cite{Bray80,Crisanti03c,Mueller06}. It is exact only where
the replicon eigenvalue of the two--group Hessian
\begin{equation}
 \Lambda_{R} = 1 - \left[\beta\left(1-Q +A+\frac{mQ}{2}\right)
 + \sqrt{R}\,\right]^2 ,
 \qquad R \equiv Q\,\big[\beta^2(C-2A) + \beta^2(m A + Q\, m^2/4)\big],
 \label{eq:replicon}
\end{equation}
is positive, i.e.\ for free energies $f^*(T)<f<f_{\max}$, $f^*$ being the Bray--Moore marginality point \cite{Bray81,Mueller06} where $\Lambda_R=0$. 
Below $f^*$ the
annealed curve continues down to $f_0^{\rm ann}<f_0^{\rm eq}$, an unphysical result ($e_0^{\rm ann}=-0.79067$ \cite{Bray80,TanakaEdwards80, Crisanti03c} against
$e_{\rm GS}=-0.76317$ at $T=0$ \cite{Parisi79,Crisanti02b,SchmidtOppermann08}{; the large-$y$ limit of our two--group solutions (Sec.~\ref{sec:excited-scaling}) gives $e_{\rm GS}=-0.763166728(5)$, the value used throughout this paper}). 

In
Ref.~\cite{DeChirico26} we computed the quenched complexity with one step of replica symmetry breaking among the marginal
states, with inner--block parameters $(q_1,a_1,c_1)$, block size $m_1$ and $q_0=a_0=c_0=0$ in zero field, at finite and zero
temperature. We computed the angle \eqref{eq:gamma} between magnetization and soft mode and performed  the stability
analysis. The $1$RSB branch leaves the annealed curve at $f^*$ and vanishes at {an} $f_0^{\rm 1RSB}$ much closer to $f_0^{\rm eq}$
than $f_0^{\rm ann}$ but not equal to it ($e_0^{\rm 1RSB}=-0.76520$ at $T=0$). Along {decreasing} (free) energy the angle \eqref{eq:gamma} between soft mode and
magnetization grows towards $\pi/2$, though it does not reach it. 
Here we solve the full RSB problem for the marginal (two-group) excited states of the SK model.

\subsection{Full replica symmetry breaking among the marginal states}
\label{sec:2G-FRSB}

In the FRSB ansatz the matrices $Q_{ab}$, $A_{ab}$, $C_{ab}$ take Parisi's hierarchical form: the diagonal values are $Q$, $A$, $C$, and the off-diagonal elements are described by continuous functions $q(x)$, $a(x)$, $c(x)$, $x\in[0,1]$, vanishing at $x=0$.
The full RSB equations were first derived by Bray{, Moore and Young} in Ref.~\cite{BrayMooreYoung84} and later on rederived in the two-group formulation we adopt here in Ref.~\cite{Mueller06}.
The replicated free energy reads (see Appendix~\ref{app:FRSB})
\begin{align}
-\beta m\Phi_{2G}={}&\beta\phi(0,\boldsymbol 0)+\frac{\beta^2}{4}m(1-Q)^2-\beta^2A(1-Q)\nonumber\\
&-\beta^2\psi(Q,A,C,m)+\beta^2\!\int_0^1\!\psi(q(x),a(x),c(x),m)\,dx ,
\label{eq:Phi2G}
\end{align}
where $\psi(q,a,c,m)\equiv\frac12\big[a^2+qc+2m\,qa+\frac{m^2q^2}{2}\big]$, and $\phi(x,\boldsymbol y)$ is
{the free energy of a site at level $x\in[0,1]$ of the Parisi hierarchy, in the presence of the fields $\boldsymbol y=(y_1,y_2)$ (Appendix~\ref{app:FRSB}).} It solves the two-group Parisi antiparabolic partial differential equation \cite{Mueller06}
\begin{align}
\frac{\partial\phi}{\partial x}={}&
-\frac{\dot q(x)}{2}\left[\frac{\partial^2\phi}{\partial y_1^2}
+\beta x\Big(\frac{\partial\phi}{\partial y_1}\Big)^2\right] \nonumber \\
&-{\dot a(x)}\left[\frac{\partial^2\phi}{\partial y_1\partial y_2}
+\beta x\,\frac{\partial\phi}{\partial y_1}\frac{\partial\phi}{\partial y_2}\right]
\nonumber\\
&-\frac{\dot c(x)}{2}\left[\frac{\partial^2\phi}{\partial y_2^2}
+\beta x\Big(\frac{\partial\phi}{\partial y_2}\Big)^2\right],
\label{eq:Parisi2G_full}
\end{align}
with
$\dot q(x)\equiv dq/dx$, $\dot a(x)\equiv da/dx$, $\dot c(x)\equiv dc/dx$, whose compact form reads
\begin{equation}
\partial_x\phi=-\tfrac12\,\mathrm{Tr}\big(D\,\nabla\nabla\phi\big)
-\tfrac{\beta x}{2}\,\nabla\phi\cdot D\,\nabla\phi ,\qquad
D=\begin{pmatrix}{\dot q(x)}&{\dot a(x)}\\ {\dot a(x)}&{\dot c(x)}\end{pmatrix},
\label{eq:Parisi2G}
\end{equation}
integrated from $x=1$ down to $x=0$ with the boundary condition
\begin{eqnarray}
\beta\phi(1,\boldsymbol y)&=&\ln\mathbb E_{\boldsymbol\xi}\,\left[
g(y_1+\xi_1,\,y_2+\xi_2)\right],\qquad g(h,z)=(2\cosh\beta h)^m\,e^{\beta z\tanh\beta h},
\label{eq:bc2G}
\\
P(\boldsymbol \xi) &=& \mathcal N(\boldsymbol \xi; 0,\mathbbold \Delta),\qquad
\mathbbold \Delta=\left(\begin{matrix}\Delta q&\Delta a\\ \Delta a&\Delta c\end{matrix}\right),
\label{eq:Delta-cov}
\end{eqnarray}
where $g(h,z)$ is the contribution of a
single state to the spin trace in Eq.~(\ref{eq:calF}) for $K\to\infty$: the first
factor is the partition function of its $m$ replicas in the field $h$, the second
comes from the field $z$, which shifts the fields of the two groups in opposite
directions by an amount of order $z/K$ (Appendix~\ref{app:FRSB}).

The two groups feel the fields $h\pm z/2K$, and
$\left[2\cosh\beta(h+\frac z{2K})\right]^{m+K}\left[2\cosh\beta(h-\frac z{2K})\right]^{-K}\to g(h,z)$, Eq.~\eqref{eq:bc2G}, since
$$\beta z\tanh\beta h=\lim_{K\to\infty}K\ln\frac{\cosh\beta(h+z/2K)}{\cosh\beta(h-z/2K)}.$$
 The magnetizations of the two groups, $\tanh\beta(h\pm z/2K)$, give the local soft mode
$\delta\tilde m=\beta(1-\tanh^2\beta h)\,z$.

At $x=1$ the hierarchy of Parisi blocks reaches the diagonal of the overlap matrices $Q_{ab}$, $A_{ab}$, $C_{ab}$, whose
row and column indices label the states: it describes a single state, whose local fields
$(h,z)=\boldsymbol y+\boldsymbol\xi$ are the sum of a component $\boldsymbol y$ shared with the other states of the
hierarchy, generated along the flow for $x<1$, and of a state-specific component {$\boldsymbol\xi=(\xi_1,\xi_2)$: the
last, finite Gaussian increment of the fields, across the jump of the overlaps at $x=1$, whose covariance $\mathbbold\Delta$ has
entries $\Delta q=Q-q(1)$, $\Delta a=A-a(1)$, $\Delta c=C-c(1)$}.
Eq.~(\ref{eq:bc2G}) averages $g$ over $\boldsymbol\xi$ at fixed $\boldsymbol y$.
Stationarity with respect to $q(x)$, $a(x)$, $c(x)$ gives
\begin{equation}
q=\avyx{m_2^2},\quad a=\avyx{m_2(m_1-m\,m_2)},\quad c=\avyx{(m_1-m\,m_2)^2},
\label{eq:stat2G}
\end{equation}
where we have introduced the generalization to two {groups} of the local magnetization of the original {Sommers--Dupont} approach \cite{SommersDupont84}: $$m_i(x,\boldsymbol y) =\frac{\partial\phi(x,\boldsymbol y)}{\partial y_i}{,}$$
and the average 
\begin{equation}
\avyx{\cdot}=\int d\boldsymbol y\,P(x,\boldsymbol y)\,(\cdot)
\label{eq:Pxy}
\end{equation}
is over the distribution of the common field at scale $x${, i.e.\ the part of the local field common to all the states of a block of the hierarchy at level $x$}.

Differentiating the flow~\eqref{eq:Parisi2G} with respect to $y_i$, the $m_i$ obey
\begin{equation}
\partial_x m_i=-\tfrac12\,\mathrm{Tr}\big(D\,\nabla\nabla m_i\big)-\beta x\,(D\boldsymbol m)\cdot\nabla m_i ,
\label{eq:flow-m-main}
\end{equation}
integrated, as $\phi$, from $x=1$ down to $x=0$, while the distribution $P(x,\boldsymbol y)$ of the common fields at
scale $x$, which enters the averages in {Eqs.~\eqref{eq:stat2G} and \eqref{eq:Pxy}}, obeys the forward equation
\begin{equation}
\partial_x P=\tfrac12\,\mathrm{Tr}\big(D\,\nabla\nabla P\big)-\beta x\,\nabla\cdot\big(P\,D\boldsymbol m\big),\qquad
P(0,\boldsymbol y)=\delta(\boldsymbol y),
\label{eq:flow-P-main}
\end{equation}
integrated from $x=0$ to $x=1$: the common fields spread with covariance $D$ and are transported with velocity
$\beta x\,D\boldsymbol m$, the drift coming from the weight of the blocks (Appendix~\ref{app:FRSB}).

At $x=1$, since $\partial_z\ln g(h,z)=\beta\tanh\beta h$,
$$m_2({1},\boldsymbol y)=\avh{\tanh\beta h}$$
 is the local magnetization and 
 $$m_1({1},\boldsymbol y)-m\,m_2({1},\boldsymbol y)=\avh{\delta m}$$
 is the local soft mode,
with $\delta m=\beta(1-\tanh^2\beta h)\,z$. The average $\avh{\cdot}$ is over the state-specific fields $\boldsymbol\xi$ at fixed $\boldsymbol y$, with the
normalized integrand of Eq.~(\ref{eq:bc2G}) as weight
(Appendix~\ref{app:FRSB}) and with $t=\tanh\beta h$:
\begin{equation}
\avh{O}=\frac{\displaystyle\int dh\,\mathcal N(h;y_1,\Delta q)\,(2\cosh\beta h)^m\,e^{\beta t\mu_z+\frac{\beta^2}2s^2t^2}
\int\!D\zeta\,O(h,z_1+s\zeta)}
{\displaystyle\int dh\,\mathcal N(h;y_1,\Delta q)\,(2\cosh\beta h)^m\,e^{\beta t\mu_z+\frac{\beta^2}2s^2t^2}} ,
\label{eq:avh}
\end{equation}
where 
$\mu_z\equiv y_2+(\Delta a/\Delta q)(h-y_1)$ and $s^2\equiv \Delta c-\Delta a^2/\Delta q$ are the mean and variance of $z$ at fixed $h$,
$z_1\equiv \mu_z+\beta t\,s^2$ is its mean shifted by the weight $e^{\beta tz}$, and $D\zeta$ is the unit Gaussian measure.
For instance, $$\avh{\delta m}=\avh{\beta(1-t^2)z_1}.$$ 
The diagonal values $Q$, $A$, $C$ are fixed by local averages at $x=1$,
\begin{equation}
Q=\avy{\avh{t^2}},\qquad A=\avy{\avh{t\,\delta m}},\qquad C=\avy{\avh{\delta m^2}},
\qquad \avy{\cdot}\equiv\langle\cdot\rangle_{\boldsymbol y,x=1},
\label{eq:stat-diag-main}
\end{equation}
with $\avh{t\,\delta m}=\avh{\beta t(1-t^2)z_1}$.
On the solution, Eqs.~(\ref{eq:stat2G}) allow one to eliminate $\phi(0,\boldsymbol 0)$, so that the free energy potential reads, 
\begin{align}
-\beta m\Phi_{2G}={}&\avy{\beta\phi(1,\boldsymbol y)}+\frac{\beta^2}{4}m(1-Q)^2
-\beta^2A(1-Q)\nonumber\\
&-\beta^2\psi(Q,A,C,m)\nonumber\\
&-\beta^2\Big[\psi(q_1,a_1,c_1,m)-2\!\int_0^1\!\psi(q,a,c,m)\,dx\Big].
\label{eq:Phisol2G}
\end{align}

The free energy of the states, $f=\partial(m\Phi_{2G})/\partial m$, is the explicit
derivative of Eq.~(\ref{eq:Phi2G}), which is stationary with respect to all the
order parameters (unlike Eq.~(\ref{eq:Phisol2G})):
\begin{align}
f(m)={}&-\frac{\avy{\avh{\ln2\cosh\beta h}}}{\beta}
-\beta\!\int_0^1\!\Big(q(x)\,a(x)+\frac m2\,q^2(x)\Big)dx\nonumber\\
&-\frac\beta4\big[(1-Q)^2-2mQ^2-4AQ\big],
\label{eq:f2G}
\end{align}
and the complexity is $\Sigma=\beta m\,(f-\Phi_{2G})$, as in Eq.~(\ref{eq:fm_sigmam}).

At low temperature the FRSB order parameters scale as: $Q\to1$,
$A=k_A T$, $C=k_C T$, and $q(x)=l(x)+O(T)$, $a(x)=k(x)\,T$, $c(x)=w(x)\,T^2$.
We anticipate that the amplitude $k_A$ of the overlap between magnetization and soft mode will play a fundamental role. It controls the
angle~\eqref{eq:gamma} between the two, $\cos\gamma=A/\sqrt{QC}=k_A\sqrt{T/k_C}$, and at $T=0$ it is also twice the density of spins with vanishing
local field,
\begin{equation}
k_A=2P(0),
\label{eq:kA-P0-main}
\end{equation}
an exact identity of the $T=0$ two--group solution (Appendix~\ref{app:FRSB_T0}).\footnote{It is the stationarity
condition for $k_A$, rewritten by an integration by parts of the local weight of the field inside a state, whose
discontinuity at $h=0$ produces exactly the density of spins with vanishing field.} Since both $A$ and  $C$ are linear in $T$, with
$k_C=2k_A$ at the saddle point \cite{DeChiricoLeuzziIso26}, the angle obeys
\begin{equation}
\cos\gamma\underset{T \to 0}{\simeq}\sqrt{\frac{T\,k_A}{2}}=\sqrt{T\,P(0)}.
\label{eq:cosgamma-T0}
\end{equation}
The soft mode
becomes orthogonal to the magnetization
at $T=0$ for every marginal state, and the residual non--orthogonality at low temperature, $\cos\gamma/\sqrt T=\sqrt{P(0)}$, is
{the square root of} the density of spins with vanishing field. The vanishing of $k_A=2P(0)$ at the ground state, therefore, marks at once the fastest approach
of the soft mode to orthogonality and the opening of the pseudogap of $P(h)$ (see Sec.~\ref{sec:2G-Pankov}).

In the limit $T\to0$ the Legendre {multiplier}~\eqref{eq:bm} tends to  $y=\lim_{T\to 0}\beta m$
and 
\begin{equation}
\beta m=\frac{\partial\Sigma}{\partial f}\qquad\xrightarrow[\;T\to0]{}\qquad
y=\frac{\partial\Sigma}{\partial e}.
\label{eq:slope}
\end{equation}
At fixed $y$ one has
$\beta^2\psi(q(x),a(x),c(x),m)\to\psi(l(x),k(x),w(x),y)$, and Eq.~(\ref{eq:Parisi2G}) keeps its form
for the finite limit ${\phi_0}=\lim_{T\to0}\beta\phi$, in the variables $(y_1,\beta y_2)$, with
$$D\to\left(\begin{matrix}\dot l(x)&\dot k(x)\\ \dot k(x)&\dot w(x)\end{matrix}\right)$$
and the weight $\beta x$ replaced by $x$: the flow variable still runs over $x\in[0,1]$, the temperature survives only
through $y$, which stays finite, and the boundary condition at $x=1$ reads, with $v_2=\beta y_2$,
\begin{equation}
{\phi_0}(1,y_1,v_2)={\frac{(y\,\Delta q+\Delta k)^2}{2\Delta q}}+\ln\big(Z_+e^{v_2}+Z_-e^{-v_2}\big),\qquad
Z_\pm=\frac12\,e^{\pm y\,y_1}\,{\rm Erfc}\Big(-{\frac{\pm y_1+y\,\Delta q+\Delta k}{\sqrt{2\Delta q}}}\Big),
\label{eq:bc2G-T0}
\end{equation}
where $\Delta q=1-l(1)$ is the {diagonal gap, the distance between the self--overlap $Q=1$ and the largest overlap $q(1)$ between distinct states, and $\Delta k=k_A-k(1)$ the jump of the rescaled magnetization--soft mode overlap $k(x)=a(x)/T$ at $x=1$} (Appendix~\ref{app:FRSB_T0}). The boundary condition~(\ref{eq:bc2G}) becomes this elementary form, since
$m\ln2\cosh\beta h\to y\lvert h\rvert$ and $\tanh\beta h\to\mathrm{sgn}\,h$:  the integral over $h$ splits on the two half-lines into Gaussian cumulative
distribution functions.
The problem then reduces to the functions $l(x)$, $k(x)$, $w(x)$ and to the scalar
$k_A$, and the {zero-temperature} complexity follows parametrically in $y$ as
$$\Sigma(y)=y\,\big[e(y)-\Phi^0_{\rm 2G}(y)\big]$$
 with 
$$e=\lim_{T\to0}f\qquad , \qquad \Phi^0_{\rm 2G}=\lim_{T\to0}\Phi_{\rm 2G}$$
 at fixed $y$ (Appendix~\ref{app:FRSB_T0}).
We solve these equations with the pseudo-spectral method introduced by
Crisanti and coworkers for the Parisi solution~\cite{Crisanti02b,CrisantiLeuzziParisi02,Crisanti02},
 generalized to the two-group flow, with two field variables. 
 To cope efficiently with the large asymmetry in the size of the domains of the $y_1,y_2$ fields 
  an expansion in powers
of $y_2$ is carried out, since $P(x,\boldsymbol y)$ is very narrow in that direction (Appendix~\ref{app:FRSB_num}).

Since the off--diagonal functions $a(x)$ and $c(x)$, which correlate the soft modes of different
states, turn out to be much smaller than the diagonal $A$ and $C$, we also introduce and use a \emph{reduced} Ansatz 
with $a(x)=c(x)=0$ and $Q$, $A$,
$C$ free: then $P(x,\boldsymbol y)=P(x,y_1)\,\delta(y_2)$ and the flow closes on the single field $y_1$
(Appendix~\ref{app:FRSB_red}). The reduced Ansatz is not stationary with respect to $a$ and $c$, but at equal free energy
its complexity differs from the complete one by less than $10^{-5}$ {in absolute value ($8\times10^{-4}$ in relative terms) at $T=0.2$, and by at most $1.3\times10^{-3}$ (relative) down to $T=0.05$}, it is computationally faster, one can use larger grids in $x,y_1$ and make sharper extrapolations and it is a simpler setting for the
zero--temperature scaling analysis of Sec.~\ref{sec:2G-Pankov}.

\subsection{Properties of the system in the quenched 2G-FRSB solution}
\label{sec:2G-FRSB-results}

\begin{figure*}[t!]
 \centering
 \includegraphics[width=0.99\textwidth]{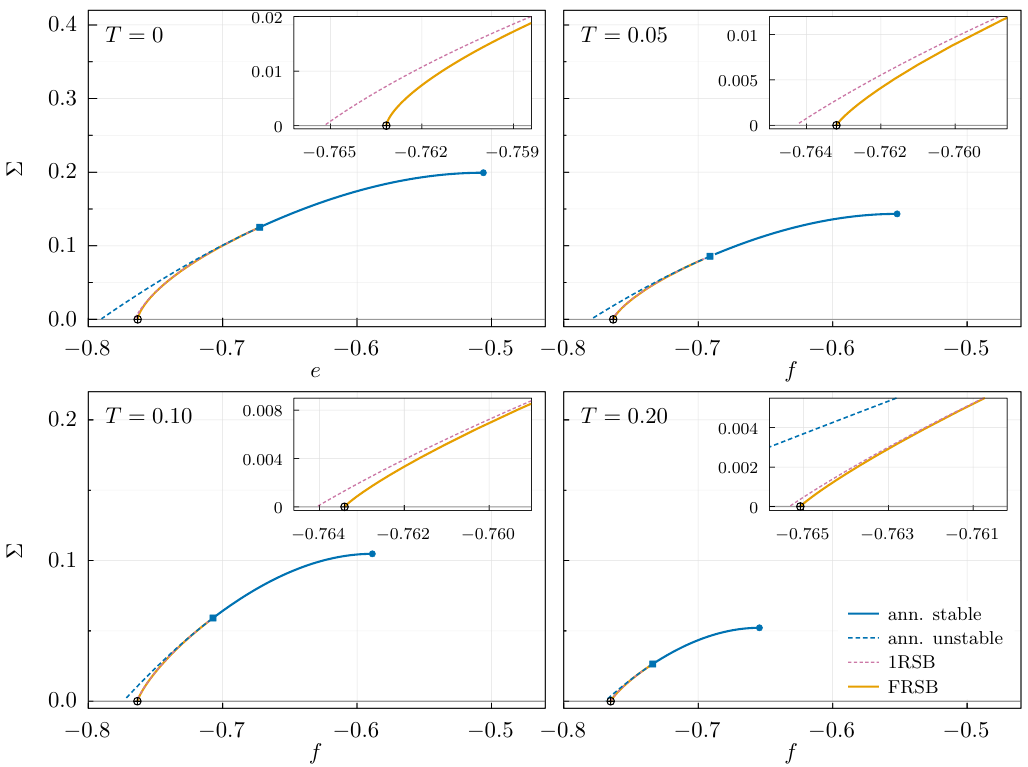}
 \caption{Two-group complexity $\Sigma$ versus free-energy density $f$ in the annealed approximation (blue curve), quenched 1RSB approximation  (pink dashed curve) and quenched FRSB Ansatz (ochre curve), for temperature values $T=0,0.05,0.1,0.2$.
 Full circles mark $f_{\rm max}$ ($m=0$), squares the annealed instability
 point $f^{*}$. Open circles  mark the FRSB equilibrium free-energy   $f_{\rm eq}$.  See  Table~\ref{tab:f0} for the main values.}
 \label{fig:Sigma_f}
\end{figure*}

\subsubsection{Complexity}
Figure~\ref{fig:Sigma_f} shows the quenched complexity curves $\Sigma(f)$ for four temperatures with characteristic points $f_{\rm max}$
($m=0$, maximum of $\Sigma$), $f^{*}$ (annealed  instability, i.e., the Bray--Moore point, Eq.~\eqref{eq:replicon}) and $f_{\rm eq}$ ($\Sigma=0$).
The
quenched complexity coincides with the annealed one at high free energy $f>f^*$, where the annealed solution is stable.
The $1$RSB branch of Ref.~\cite{DeChirico26} branches off at $f^*$ and vanishes at $f_0^{\rm 1RSB}$.
The quenched FRSB complexity branches off at the same point $f^*$,
lies below the 1RSB one, and vanishes at $f_0^{\rm FRSB}$ reached at $m(f_0^{\rm FRSB})=m_0$. 

\begin{table}[b!]
 \small
 \setlength{\tabcolsep}{4pt}
 \begin{center}
 \begin{tabular}{cc>{\columncolor{tabyellow}}c>{\columncolor{tabyellow}}c>{\columncolor{tabyellow}}cccccc}
 $T$ & $f_0^{\rm ann}$ & $f_0^{\rm 1RSB}$ & $f_0^{\rm FRSB}=f_{\rm eq}$ & $m_0(T)$ & $f^{*}$ & $\Sigma^{*}$ & $f_{\rm max}$ & $\Sigma_{\rm max}$ \\
 \hline
 $0.00$ & $-0.79067$ & $-0.76520$ & $-0.76317$ & $0.54690$ & $-0.67213$ & $0.12538$ & $-0.50605$ & $0.19923$ \\
 $0.05$ & $-0.77979$ & $-0.76429$ & $-0.76320$ & ${0.54663}$ & $-0.69125$ & $0.08563$ & $-0.55207$ & $0.14331$ \\
 $0.10$ & $-0.77384$ & $-0.76406$ & $-0.76341$ & ${0.54568}$ & $-0.70717$ & $0.05911$ & $-0.58864$ & $0.10477$ \\
 $0.20$ & $-0.76935$ & $-0.76533$ & $-0.76507$ & $0.54055$ & $-0.73384$ & $0.02643$ & $-0.65449$ & $0.05219$ \\
 \end{tabular}
\end{center}
 \caption{Characteristic points of the complexity curves. Zero-complexity free energy $f_0$ in the annealed, quenched
 1RSB and quenched FRSB two-group computations; the latter coincides with the equilibrium (Parisi) free energy
 $f_{\rm eq}$ and is reached at $m_0(T)=x(q_{\rm EA})$, the breakpoint of the Parisi function $q(x)$.
 At $T>0$,  the $f_{\rm eq}$ values agree with
 Refs.~\cite{Crisanti02b,SchmidtOppermann08}. At $T=0$, $f_{\rm eq}=e_{\rm GS}$ is reached in the limit
 $y=\beta m\to\infty$, and $m_0(0)$ is the $T\to0$ limit of the breakpoint and agrees with {Ref.~\cite{pankov}}.
 The columns in yellow background are RSB results.
 The last four columns are the annealed instability point $(f^*,\Sigma^*)$, where the replicon of the annealed
 solution vanishes, and the maximum of the (annealed) complexity $(f_{\rm max},\Sigma_{\rm max})$, at $m=0$.}
 \label{tab:f0}
\end{table}

\subsubsection{Merging with the Parisi solution}
\label{sec:2G-merging}
 At $m_0$, the  quenched FRSB branch merges continuously with the Parisi solution as the parameters $A$, $C$, $a$, $c$ and $Q-q(1)$ all tend to zero. Indeed, it occurs that $m_0=x(q_{\rm EA})$, the so-called  breakpoint of the Parisi overlap function $q(x)$ or, equivalently, the cumulative probability of having a replica overlap smaller than the Edwards-Anderson self-overlap $q_{\rm EA}$.
 For $m\ge x(q_{\rm EA})$ {the Parisi full RSB solution turns out to solve} the two-group equations~\eqref{eq:Parisi2G_full} with $A=C=a=c=0$, that is, the ``one-group'' solution, the BRST-symmetric one of Refs.~\cite{CrisantiLeuzziParisiRizzo04,Crisanti04a}, whose replicon is non-negative only at this endpoint, and $\Sigma=0$ implies $Q=q(1)$ and $f_0^{\rm FRSB}=f_{\rm eq}$, the Parisi equilibrium solution \cite{Parisi79,Mezard87}. 
The details of the computation are explained in Appendix~\ref{app:FRSB}.

\subsubsection{ Zero temperature scaling laws}
At $T=0$ the zero-complexity point is approached only asymptotically, $y=\beta m\to\infty$, i.e.\ with
infinite slope $d\Sigma(e)/de$, cf. Eq.~\eqref{eq:slope}. The resulting scaling laws, derived in Sec.~\ref{sec:2G-Pankov}, are  $\Sigma\simeq \sigma_0\,y^{-2}$ and $e-e_{\rm GS}\simeq {\epsilon_0}\,y^{-3}$ for large $y$. The slope relation requires $\sigma_0/{\epsilon_0}=3/2$ and, therefore, we find $\Sigma\propto(e-e_{\rm GS})^{2/3}$ near the
ground state (Appendix~{\ref{app:FRSB_scaling}}).

\subsubsection{Clustering of the states}
The lowest marginal states are further characterized by the overlap difference $Q-q(1)$, which decreases markedly along the
quenched 1RSB branch ($q(1)\equiv Q_1$) as $f$ decreases (Fig.~\ref{fig:gamma_allT}): at low free energy the overlap $q(1)$ between the closest
dominant states approaches their self-overlap $Q$, i.e., the states live in increasingly tight clusters, in an
ultrametric organization.
In the FRSB computation $Q-q(1)$ decreases as well, down to zero at the equilibrium point of Sec.~\ref{sec:2G-merging}. 

\subsubsection{Soft mode angle:  how equilibrium states are marginal states}
\label{sec:2G-angle}

\begin{figure}[t!]
 \centering
 \includegraphics[width=0.6\columnwidth]{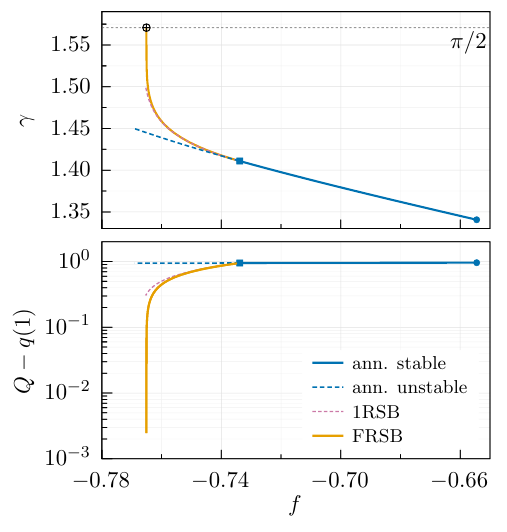}
\caption{\new{Angle $\gamma$ between the magnetization and the soft mode of the marginal states,
Eq.~(\ref{eq:gamma}) (top), and {diagonal gap} $\Delta q=Q-q(1)$ on a logarithmic scale (bottom)
versus the free-energy density $f$ at $T=0.2$, in the annealed approximation (blue: solid where stable,
dashed where unstable), in the quenched 1RSB Ansatz (pink, dashed; there $q(1)\equiv Q_1$) and
in the quenched FRSB Ansatz (ochre). Full circles mark $f_{\rm max}$ ($m=0$), squares the annealed
instability point $f^*$. The 1RSB and FRSB branches leave the annealed curve at $f^*$. Along
the FRSB branch $\Delta q$ drops to zero and $\gamma$ reaches $\pi/2$ (dashed grey line, open
circle) at the zero-complexity point $f_0^{\rm FRSB}=f_{\rm eq}$, where the two-group solution
merges with the Parisi one.}}
 \label{fig:gamma_allT}
\end{figure}

In the quenched 1RSB computation of Ref.~\cite{DeChirico26} the soft mode angle $\gamma$, Eq.~(\ref{eq:gamma}), increases
along the quenched branch as the free energy decreases and, at the 1RSB zero-complexity endpoint, lies closer to
orthogonality than in the annealed theory at every temperature, compatibly with $\gamma\to\pi/2$ as $f\to f_{\rm eq}$
(top panel of Fig.~\ref{fig:gamma_allT}). In the FRSB computation $\gamma$ reaches $\pi/2$ exactly at
$f_0^{\rm FRSB}=f_{\rm eq}$, since $A$ and $C$ vanish there with finite ratio, so that $\cos\gamma=A/\sqrt{QC}\propto\sqrt
C\to0$: in the lowest marginal states the soft mode becomes orthogonal to the magnetization and $\Phi_{\rm 2G}\to
\Phi_{\rm 1G}\equiv \Phi_{\rm Parisi}$.

This is the property expected for the marginal directions of the exact equilibrium FRSB states
\cite{Parisi79,Mueller06}, and it reflects the nature of FRSB marginality: equilibrium states are marginal because the
replicon is massless, but their flat directions are transverse, i.e., the soft modes ${\bm{\delta \tilde{m}}}$ carry
no net component along the magnetization ${\bm {\tilde{m}}}$. A soft mode with a component along $\tilde{\bm m}$
would make the magnitude of the magnetization itself unstable, which is incompatible with $f_{\rm eq}$ being the lowest
level of the free energy landscape. The approach $\gamma\to\pi/2$ is therefore the geometric counterpart, at the level of
the order parameters, of the statement that the lowest-lying marginal states are the equilibrium ones.

At zero temperature the order parameter $A$, through its amplitude
$k_A=\lim_{T\to0}A/T$, also measures the density of spins with vanishing local field, $k_A=2P(0)$. 
At $T=0$ the
soft mode of every marginal state is orthogonal to the magnetization, $\cos\gamma\simeq\sqrt{TP(0)}$,
Eq.~\eqref{eq:cosgamma-T0}, and the rate $\sqrt{P(0)}$ of the approach vanishes at the ground state together with the
opening of the pseudogap of $P(h)$ (Sec.~\ref{sec:2G-Pankov}).

\subsubsection{Local field distribution}
\begin{figure}[t!]
    \centering
    \includegraphics[width=\linewidth]{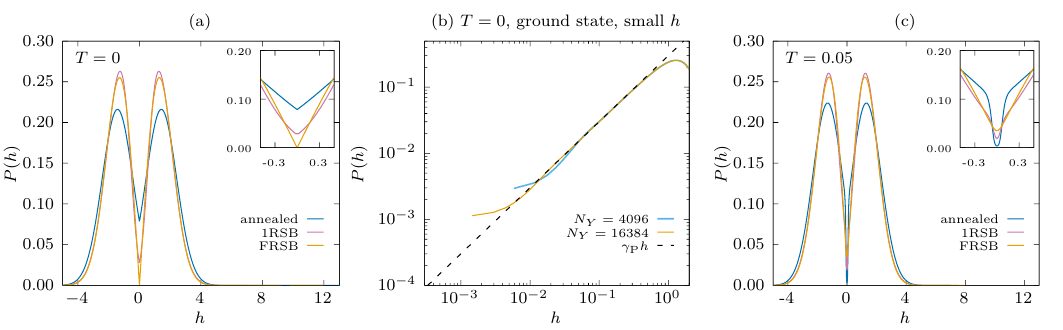}
    \caption{{Distribution of the local fields $P(h)$ of the marginal states at the zero of their complexity, in the annealed
    (blue), quenched 1RSB (pink) and full--RSB (ochre) Ansatz. (a) $T=0$: annealed at
    $y_0=1.268$, 1RSB at $y_0=4.013$, FRSB at $y\to\infty$, i.e.\ the Parisi ground state; inset: small $|h|$, where only the
    FRSB distribution vanishes. (b) Ground state at small $h$ for {two numerical resolutions of the field $y_1$ in Eqs.~\eqref{eq:flow-m-main} and \eqref{eq:flow-P-main},} $n_{y_1}=4096$ and $16384$ points on $|y_1|\le y_1^{\max}=12$, i.e.\ $\delta h=2y_1^{\max}/n_{y_1}=5.9\cdot10^{-3}$ and $1.5\cdot10^{-3}$,
    against the linear pseudogap $\gamma_{\rm P}h$ (dashed): the finer grid follows the linear law down to $h\simeq4\cdot10^{-3}$,
    a decade below the coarser one, and the residual $P(0)$, a resolution effect, drops from $2.7\cdot10^{-3}$ to
    $1.1\cdot10^{-3}$. (c) $T=0.05$: annealed at $m=0.057$, 1RSB at $m=0.142$, FRSB at its merging with the Parisi solution;
    all three keep a finite $P(0)$, which for FRSB equals $0.71\,T$: the pseudogap opens only at $T=0$.}}
    \label{fig:fielddist_t0}
\end{figure}

The local field distribution $P(h)$ of marginal states is shown in Fig. \ref{fig:fielddist_t0} at $T=0$ in the annealed, in the quenched  1RSB and in the FRSB Ans\"atze at the zero-complexity point.
The local field distribution for the 1RSB scheme is obtained from the integrand of the $1$RSB free energy of Ref.~\cite{DeChirico26}, marginalized over its Gaussian fields and normalized. 
The exact distribution at equilibrium is the FRSB one, the only one exhibiting a linear pseudogap at $h=0$ \cite{Anderson1979,Palmer1979,MuellerWyart15}.

In the 2G-FRSB  computation the local fields are described by the joint distribution
$P(x,y_1,y_2)$ of the two Gaussian fields conjugate to the magnetization $y_1$ and to the soft mode
$y_2$, propagated along the ultrametric hierarchy $x\in[0,1]$. At $T=0.2$ and $x=1$ its marginal in $y_1$ is broad,
of order $\sqrt{q(1)}$, and becomes bimodal as in the Parisi solution, while its marginal in $y_2$ is a
very narrow Gaussian of {variance $\avy{y_2^2}\simeq c(1)\sim10^{-6}$--$10^{-8}$}, with $y_2$ anticorrelated
with $y_1$: the soft modes of different marginal states are almost uncorrelated, and the soft-mode
fluctuation is almost entirely internal to each state.
This motivates an expansion in powers of $y_2$, the term of order $j$ being of order $(\beta\sigma_2)^j${, with $\sigma_2\equiv\avy{y_2^2}^{1/2}$}
(Appendix~\ref{app:FRSB_num}, Fig.~\ref{fig:frsb-fields}).
The local field inside a state, $h=y_1+\xi$, carries in addition a component $\xi$ of variance $Q-q(1)$,
and its distribution is $P(h)=\avy{\avh{\delta(h'-h)}}$.

At the equilibrium point (Sec.~\ref{sec:2G-merging}) $P(1,y_1,y_2)\to P(y_1)\,\delta(y_2)$.
At $T=0$, moving $y$ along the
FRSB branch, $P(h)$ has a minimum at $h=0$ resting on a finite $P(0)$, which vanishes as $y\to\infty$, where
the distribution becomes the Parisi one with its linear pseudogap: the local-field statistics thus provides
a further, independent check that the 2G FRSB solution at $f_0^{\rm FRSB}$ is the equilibrium state. Finite-temperature
results are discussed in Sec.~\ref{sec:2G-Ph-T}.

\subsubsection{Each marginal state has exactly one flat direction, at every free energy}
\label{sec:2G-isolated}

The two--group Ansatz implements a soft mode in every counted state based on the assumption that every state has one. Whether the typical states actually have one, and
only one, flat direction is a separate question, though, that we are going to address in this section. 
The $\beta$--scaled Hessian of the TAP free energy is
\begin{eqnarray}
\label{eq:bHessian}
\beta\,\frac{\partial^2 F_{\rm TAP}}{\partial \tilde m_i\partial \tilde m_j} = \mathsf B-\frac{2\beta^2}{N}\,\tilde{\bm m}\,\tilde{\bm m}^{\rm T},
\end{eqnarray}
 where the bulk part 
 \begin{equation}\mathsf B\equiv -\beta J+{\rm diag}[\beta^2(1-q)+(1-\tilde m_i^2)^{-1}]\label{def:B}\end{equation}
  has a
continuous spectral band, positive as long as the Plefka parameter $x_P=1-\beta^2N^{-1}\sum_i(1-\tilde m_i^2)^2$ is positive
\cite{Plefka82}. To leading order in $N$, the eigenvalue density of $\mathsf B/\beta$ starts off at its lower edge
$\lambda_0$ as a semicircle \cite{Plefka02,Mueller06},
\begin{equation}
\rho(\lambda)\simeq\frac{N}{\pi\sqrt{p}}\,\sqrt{\lambda-\lambda_0},\quad \lambda-\lambda_0\ll1,
\qquad
\lambda_0\simeq\frac{x_P^2}{4p},\quad p\simeq\frac{\beta^3}{N}\sum_i\big(1-\tilde m_i^2\big)^3,
\label{eq:band-edge}
\end{equation}
the last two expressions holding for small $x_P$. 

The rank--one term splits at most one eigenvalue off the band, and this isolated outlier vanishes
iff
\begin{equation}
2\beta^2H=1,\qquad H=\frac1N\,\tilde{\bm m}^{\rm T}\mathsf B^{-1}\tilde{\bm m} ,
\label{eq:iso-main}
\end{equation}
i.e.\ iff a minimum and a rank--one saddle coalesce \cite{Aspelmeier04,Parisi04b}. This is the content of the limit $K\to\infty$ of Eq.~\eqref{eq:deltam}: the minimum $\tilde{\bm m}^+$ and the
rank--one saddle $\tilde{\bm m}^-$ of a pair coalesce, and their isolated eigenvalues, of opposite sign, meet at zero, with eigenvector
$\bm{\delta\tilde m}$. On the annealed Bray--Moore solution Aspelmeier, Bray and Moore showed that
Eq.~\eqref{eq:iso-main} holds  \cite{Aspelmeier04} and Parisi and Rizzo proved
it as a consequence of the breaking of the BRST supersymmetry \cite{Parisi04b}; the replicated extension was left
open, and we {recall} that  the annealed count is exact only above the Bray--Moore point $f^*$, Eq.~\eqref{eq:replicon}.

In a companion paper \cite{DeChiricoLeuzziIso26} we show that Eq.~\eqref{eq:iso-main} holds also for the typical
states of the quenched two--group count, at any level of replica symmetry breaking among the states, full RSB included:
the isolated eigenvalue vanishes exactly at every stationary point of the replicated counting action that breaks the BRST
symmetry, i.e., whenever the {magnetization}-soft mode overlap $A\neq0$. 
The spectral band of these states is gapped, $x_P>0$, down to the merging with Parisi's
equilibrium states, where the band edge and the isolated eigenvalue meet and the soft mode becomes orthogonal to the
magnetization, $A=0$ (Sec.~\ref{sec:2G-angle}). This implies that the dominant TAP states of SK have exactly one flat direction at every free energy, down to the equilibrium one.

\section{Pankov's scaling at the ground state and new scalings of the excited marginal states}
\label{sec:2G-Pankov}
Two different scaling regimes meet at the ground state. The first one, found by Pankov~\cite{pankov}, {correctly describes} the  {\em equilibrium state} of the SK model for $T\to0$, i.e.\ the ground state $e=e_{\rm GS}$; we recall it  in the first part of this section. 
The second one, developed and presented here, describes the \emph{excited
marginal states} at $T=0$, at energies $e> e_{\rm GS}$, and their approach to the ground state as $e\to e_{\rm GS}$. It is
obtained from the $T=0$ two--group FRSB solution and has no counterpart in the equilibrium theory: its scaling variable is
the distance $e-e_{\rm GS}$ from the ground state, not the temperature.
In the following two subsections we first recall {Pankov's} scaling theory for the ground state of the SK model and we develop our scaling theory for the low energy excitations. All technical details of the derivation are reported in Appendix \ref{app:pankov}.

\subsection{Pankov's scaling at the ground state -- state of the art.} 
At low temperature the Parisi solution of the SK model takes a scaling form, found by Pankov \cite{pankov}: in the
variables $\lambda=\beta x$ and ${\eta}=\lambda\,y_1$, with $y_1$ the frozen field,\footnote{Pankov denotes the scaling variable $\beta x$ by $a$ and the eigenvalue below by $c$; we use $\lambda$ and $\kappa$ because $a$ and $c$ (as $a(x)$, $c(x)$, $A$, $C$) already denote the two--group order parameters.} the order parameter and the field distribution
become, for $x\to0$, functions of ${\eta}$ alone, with
\begin{equation}
\label{eq:Pscaleinv}
\dot q(x)=\frac{2\kappa}{\beta^2x^3} .
\end{equation}
This form is forced by scale invariance. The local magnetization $\tilde m=\partial_{y_1}\phi$ of the one--group Parisi
equation obeys
$$\partial_x\tilde m=-\frac{\dot q}{2}\big[\partial^2_{y_1}\tilde m+2\beta x\,\tilde m\,\partial_{y_1}\tilde m\big]$$
 the one--group case of
Eq.~\eqref{eq:flow-m-main}. {Writing $\tilde m(x,y_1)=\hat m(x,{\eta})$, so that
$\partial_x|_{y_1}=x^{-1}\big(x\,\partial_x|_{\eta}+{\eta}\,\partial_{\eta}\big)$ and $\partial_{y_1}=\lambda\,\partial_{\eta}$, gives
$$
x\,\partial_x\hat m+{\eta}\,\partial_{\eta}\hat m=-\frac{\dot q(x)\,\lambda^3}{2\beta}\left[\partial_{\eta}^2\hat m+2\hat m\,\partial_{\eta}\hat m\right],
$$
with $x\,\partial_x=\partial/\partial\ln x$ at fixed ${\eta}$.}
Diffusion and nonlinear term carry the same power of $\lambda$, and the only explicit dependence on the scale is the
coefficient $\dot q\,\lambda^3/(2\beta)$. 
The flow is scale invariant, i.e.\ invariant under {$x\to c\,x$ at fixed ${\eta}$,} if and only
if this coefficient is a constant, $\kappa$, which is the expression \eqref{eq:Pscaleinv}. Pankov's scaling solution is the fixed point
{$x\,\partial_x\hat m=0$, i.e.\ $\hat m\to\hat m_0({\eta})$ with $\kappa\,(\hat m_0''+2\hat m_0\hat m_0')+{\eta}\,\hat m_0'=0$.}
Integrating this scaling form of $\dot q$ from $x$ up to the plateau $q_{\rm EA}=q(x_{\max})$ (beyond which $\dot q=0$),
\begin{equation}
1-q(x)=\big(1-q_{\rm EA}\big)+\int_x^{x_{\max}}\dot q(x')\,dx'
\simeq\big(1-q_{\rm EA}\big)+\frac{\kappa}{\beta^2}\left[\frac1{x^2}-\frac1{x_{\max}^2}\right]
=\frac{\kappa}{\lambda^2}+O(T^2),
\label{eq:pankov-1mq}
\end{equation}
since $1-q_{\rm EA}=O(T^2)$, $\kappa/(\beta x_{\max})^2=O(T^2)$, and the region $x=O(1)$, where the scaling form does not
hold, also contributes only $O(T^2)$, while $\kappa/\lambda^2$ is of order one at fixed $\lambda$.

The distribution
of the frozen field at scale $\lambda$ is $P(x,y_1)=\lambda^{-1}{\gamma_{\rm P}\hat p_0({\eta})}$: the (one-group reduction of the) forward equation~\eqref{eq:flow-P-main} becomes
autonomous in {$\ln x$} under the same condition on $\dot q$, and the prefactor is fixed by matching {$\hat p_0({\eta})\simeq|{\eta}|$}
for $|{\eta}|\to\infty$ to the linear pseudogap $P\simeq\gamma_{\rm P}|y_1|$ outside the scaling region. The constant $\kappa$ is the eigenvalue of a nonlinear
boundary--value problem, and the slope of the pseudogap, $P(h)\simeq\gamma_{\rm P}|h|$ for $T\ll|h|\ll1$, follows from
its solution~\cite{pankov}. 

We have solved Pankov's equations  and the results  for the quantities of interest are summarized in Table~\ref{tab:pankov}. 
The breakpoint $x_{\max}$ of the Parisi function at $T\to0$ is obtained
from the stationarity condition in the $q$ parametrization, 
$$x(q)=\frac{\langle \tilde m''^2\rangle_q}{2\beta\langle \tilde m'^3\rangle_q}$$ 
evaluated at
$q=q_{\rm EA}$, where $\tilde m=\tanh\beta {y_1}$ and the field distribution is $P(1,{y_1})$:
\begin{equation}
x_{\max}=\frac{2\int d{y_1}\,P(1,{y_1})\,t^2(1-t^2)^2}{\int d{y_1}\,P(1,{y_1})\,(1-t^2)^3},\qquad t=\tanh\beta {y_1} .
\label{eq:xmax-formula}
\end{equation}
Unlike the point where $\kappa(x)$ drops to zero, which any discretization in $x$ smears, Eq.~\eqref{eq:xmax-formula} only
involves the integrated distribution $P(1,{y_1})$.
\begin{table}[b!]
\centering
\begin{tabular}{lll}
\toprule
 & this work & Ref.~\cite{pankov}\\
\midrule
$\kappa$ & $0.41080209969344669379$ & $0.4108020997$\\
$\gamma_{\rm P}$ (slope of the pseudogap) & $0.30104647150338208141$ & $0.3010464715$\\
$\hat m_0'(0)$ & $1.86225733775037725677$ & --\\
$\beta^2\big(1-q(1)\big)$ & $1.5936$ & $1.592(2)$\\
$\beta^2S$ & $0.7210379$ & $0.7210(2)$\\
$P(1,0)/T$ & $0.7116$ & --\\
$x_{\max}$ & $0.5469(1)$ & $0.56(2)$\\
\bottomrule
\end{tabular}
\caption{Constants of the zero--temperature scaling solution of the SK model{; $S$ is the equilibrium entropy per spin,
which vanishes as $S\simeq(\beta^2S)\,T^2$}. The first three come from the
scaling problem of Appendix~\ref{app:pankov-scaling}, the others from the full
$x$--dependent solution at $T\to0$, Appendix~\ref{app:pankov-full}. The value of $x_{\max}$ is Eq.~\eqref{eq:xmax-formula}
applied to $P(1,{y_1})$ of the Parisi solution: it agrees with the value
$0.548(5)$ of Ref.~\cite{Crisanti02b}. }
\label{tab:pankov}
\end{table}

\subsection{Scaling properties of the excited marginal states.}
\label{sec:excited-scaling} 
\begin{figure}[t!]
    \centering
    \includegraphics[width=\linewidth]{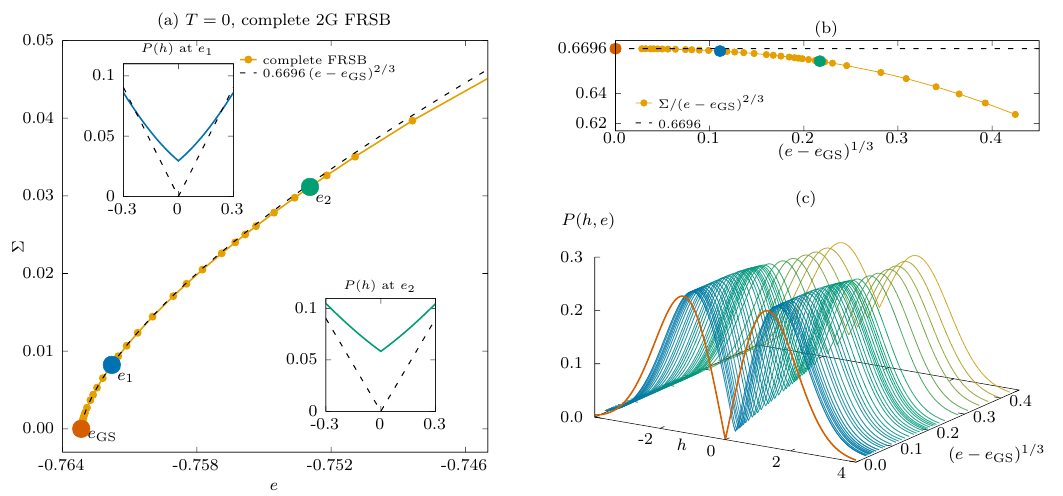}
    \caption{{(a) Complexity of the marginal states at $T=0$ close to the ground state computed in the complete two--group FRSB Ansatz against the scaling law
    $\Sigma\simeq0.6696\,(e-e_{\rm GS})^{2/3}$ (dashed), Eq.~(\ref{eq:sigma0Delta0}). 
    The numerical curve consists of $36$ values of $y$ in $[0.9,16]$; $X=e$ and $X=\Sigma$ are computed solving the equations with $n_x=512$, $1024$, $2048$, $4096$ points in $x$
    and extrapolated with a four-point Richardson formula{, Eq.~(\ref{num:rich4}) of Appendix~\ref{app:num-checks}}, which removes
    the $n_x^{-2}$, $n_x^{-3}$ and $n_x^{-4}$ terms.
    The large points are the ground state $e_{\rm GS}$ (orange) and two excited energies,
    $e_1=-0.76180$ ($y=4$, blue) and $e_2=-0.75294$ ($y=2$, green). Insets: distribution of the local field $P(h)$ inside the marginal
    states at $e_1$ and $e_2$, with $P(0)=k_A/2=0.030$ and $0.058$, against the linear pseudogap $\gamma_{\rm P}|h|$ of the
    ground state (dashed).  $P(h)$ and $k_A$ are those at $n_x=4096$. (b) Deviation from the scaling law:
    $\Sigma/(e-e_{\rm GS})^{2/3}$ against $(e-e_{\rm GS})^{1/3}\propto1/y$, with $e_{\rm GS}=-0.763166728$; it increases
    monotonically from $0.626$ at $y=0.9$ to $0.66955$ at $y=16$, approaching from below the asymptotic value $0.6696$
    (dashed). (c) $T=0$ $P(h,e)$ ($n_x=4096$, at the extrapolated $e$), plotted
    against $(e-e_{\rm GS})^{1/3}\propto1/y$, the ground state in orange: $P(0)$ decreases continuously and
    vanishes only at $e_{\rm GS}$.}}
    \label{fig:Sigma-e-GS}
\end{figure}

\begin{figure}[t!]
\centering
\includegraphics[width=\linewidth]{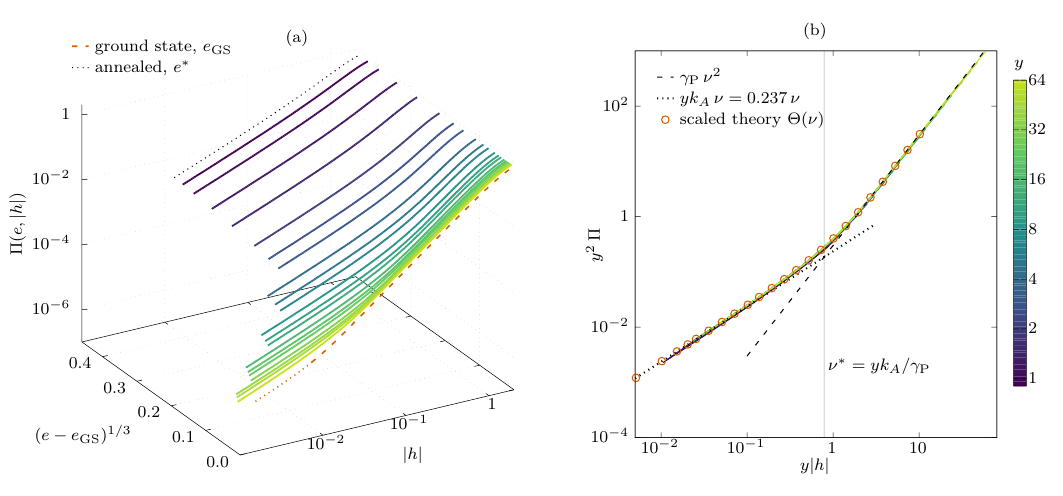}
\caption{{Cumulative distribution $\Pi(e,|h|)=\int_{-|h|}^{|h|}P(h')\,dh'$ of the local field inside a state along the
$T=0$ two--group FRSB branch (reduced Ansatz, $0.9\le y\le64$; color-code for $y$ on the right panel).
\\
(a) $\Pi$ against $|h|$ and $(e-e_{\rm GS})^{1/3}\propto1/y$, from the annealed solution at the Bray--Moore point $e^*$
(black dotted) to the Parisi ground state (red dashed; dotted below $|h|\simeq0.007$, where it is limited by the field
resolution). As $e\to e_{\rm GS}$, $\Pi$ at fixed small $|h|$ decreases to the ground--state curve (red dashed), $\Pi\simeq\gamma_{\rm P}h^2$,
which it reaches for $y\gtrsim0.79/|h|$.
\\
(b) Scaling collapse Eq.~\eqref{eq:C-scaling}, $y^2\Pi$ against $y|h|$. The slope in log--log scale changes from $1$ to $2$ at
$y|h|=yk_A/\gamma_{\rm P}=0.79$ (vertical line): inside this boundary layer $\Pi\simeq k_A|h|$ (dotted), a finite density of
marginally stable spins; outside it, the ground--state pseudogap $\Pi\simeq\gamma_{\rm P}h^2$ (dashed). {The orange circles
are the scaling function $\Theta({\nu})$ obtained from the $y$--independent scaled problem of Appendix~\ref{app:FRSB_scaling}, to which
$y^2\Pi$ tends for $y\to\infty$; the crossover is shown in detail in Fig.~\ref{fig:theta-scaled}(a).}}}
\label{fig:Ch-T0}
\end{figure}

The two--group solution at $T=0$
approaches Pankov's regime as $e\to e_{\rm GS}$. In the reduced Ansatz, in which the off-diagonal $a(x)$ and $c(x)$ are set to zero (Appendix~\ref{app:FRSB_red}), the flow
of $u=\partial_{y_1}{\phi_0}/y$ in the variable $\lambda=y\,x$ is the Parisi equation at inverse temperature $y$, with
breaking parameter $\lambda\in[0,y]$: since $y=\beta m$ and $x_{\rm r}=m\,x$ is the Parisi
variable of the real replicas, $\lambda=\beta x_{\rm r}$ is exactly Pankov's scaling variable, and $1/y$ plays the role of the
temperature. The two--group problem is not, however, the Parisi one at an effective temperature: its boundary condition
contains the reaction $k_A$ and the {diagonal gap} $\Delta q=1-l(1)$, which collect the part of the hierarchy with
$\lambda>y$ {(Fig.~\ref{fig:Ch-summary}{(b)})}. We have solved the $T=0$ reduced equations from $y=0.9$, just {above the Bray--Moore point $y^*=0.832$, i.e.\ just below $e^*$, inside the quenched region}, up to large
$y$, with the field $y_1$-grid refined in proportion to $y$ and extrapolation in the variable $x$ grid. We have computed the
distribution $P(h)$ of the local field inside a state and its cumulative
 \begin{equation}
\Pi(e,|h|)=\int_{-|h|}^{|h|}P(h')\,dh' ,
\label{eq:Ch}
\end{equation}
the fraction of spins whose stability against a flip is smaller than $|h|$. As $y\to\infty$, i.e.\ $e\to e_{\rm GS}$ we summarize the following results.
\begin{itemize}
\item The energy and the complexity approach the ground state as
\begin{equation}
e-e_{\rm GS}\simeq {\epsilon_0}\,y^{-3},\qquad \Sigma\simeq \sigma_0\,y^{-2},
\label{eq:AB-scaling}
\end{equation}
with
\begin{equation}
{\sigma_0=0.13343(5),\qquad {\epsilon_0}=0.08894(6),}
\label{eq:sigma0Delta0}
\end{equation}
{obtained by fitting $\Sigma(y)$ and $e(y)$ of the complete FRSB solutions for $6\le y\le16$, extrapolated in $n_x$ from $n_x=512, 1024$, $2048$, $4096$ (see Appendix~\ref{app:num-T0} for numerical details). The same data, through the Legendre relation $d\Sigma/de=y$ or a free fit of $e(y)$, give $e_{\rm GS}=-0.763166728(5)$}. Eliminating $y$ we have, see  Fig.~\ref{fig:Sigma-e-GS},
\begin{equation}
\Sigma\simeq \frac{\sigma_0}{{\epsilon_0}^{2/3}}\,(e-e_{\rm GS})^{2/3}\simeq {0.6696(1)}\,(e-e_{\rm GS})^{2/3}.
\end{equation}
 Since $d\Sigma/de=(2\sigma_0/3{\epsilon_0})\,y$, the Legendre relation{, Eq.~\eqref{eq:slope}}, $d\Sigma/de=y$, requires $\sigma_0/{\epsilon_0}=3/2$. Numerically we find
{$\sigma_0/{\epsilon_0}=1.500(1)$, i.e.\ $2\sigma_0/3=0.08895(3)$ agrees with the fitted ${\epsilon_0}$, Eq.~\eqref{eq:sigma0Delta0}}
In the reduced FRSB Ansatz, the solution of the scaled problem at $y=\infty$ gives directly
$\sigma_0=0.13283$ (Appendix~{\ref{app:FRSB_scaling_num}}){,  {$6\cdot10^{-4}$ (i.e.\ $0.45\%$)} below the complete value}. 
\item The density of spins with vanishing field equals $P(0)=k_A/2$ exactly{, Eq.~\eqref{eq:kA-P0-main}}, and $y\,P(0)\to{0.11869(1)}${, from a polynomial fit in $1/y$ of the complete data for $y\ge6$ (Fig.~\ref{fig:Ch-summary}(a); the
reduced scaled problem gives $0.11837$, Appendix~\ref{app:FRSB_scaling_num})}: hence
$$P(0)\simeq 0.266\,(e-e_{\rm GS})^{1/3}$$
which vanishes only at the ground state.
\item The {diagonal gap} scales as $\Delta q\simeq1.14/y^2\simeq5.7\,(e-e_{\rm GS})^{2/3}$ {in the reduced FRSB Ansatz and 
$$\Delta q\simeq {1.0915(2)}\, y^{-2} \simeq{5.48}\,(e-e_{\rm GS})^{2/3}$$
 in the complete one (Sec.~\ref{sec:complete-T0})}, not as the distance $1-q\simeq\kappa/\lambda^2$ of
the Parisi function from its maximum value, Eq.~\eqref{eq:pankov-1mq}, evaluated at $\lambda=y$, i.e.\ $\kappa/y^2$ with $\kappa=0.4108$: the two--group solution is not the Parisi one truncated at $\lambda=y$;
\item The cumulative distribution~\eqref{eq:Ch} takes the scaling form
\begin{equation}
\Pi(e,|h|)=y^{-2}\,\Theta(y|h|)=(e-e_{\rm GS})^{2/3}\,\Upsilon\left(\frac{|h|}{(e-e_{\rm GS})^{1/3}}\right),
\qquad \Upsilon(u)={\epsilon_0}^{-2/3}\,\Theta({\epsilon_0}^{1/3}u),
\label{eq:C-scaling}
\end{equation}
and the curves for $0.9\le y\le{64}$ collapse on a single function (Fig.~\ref{fig:Ch-T0}).
\end{itemize}

These results are obtained in two independent ways. Numerically, from the finite--$y$ solutions of the $T=0$ two--group
equations (Appendix~\ref{app:FRSB_num}), in the complete  Ansatz up to $y=16$ and in
the reduced one up to $y=64$. 
Analytically, in the limit
$y\to\infty$ the equations reduce to a closed scaled problem (Appendix~\ref{app:FRSB_scaling}), which fixes the exponents of
Eq.~(\ref{eq:AB-scaling}) and the relation $\epsilon_0=2\sigma_0/3$; its numerical solution
(Appendix~\ref{app:FRSB_scaling_num}) provides the amplitudes $y^2\Delta q$,
$y\,k_A$, $\sigma_0$ and the scaling function $\Theta$ in Eq.~(\ref{eq:C-scaling}).

The identity $P(0)=k_A/2$, Eq.~{\eqref{eq:kA-P0-main}}, is proven in Appendix~\ref{app:FRSB_T0}. 

In the rest of this
section we derive the structure behind the above mentioned results: the scaling functions and the boundary layer (Sec.~\ref{sec:scaling-fn}),
the role of the complete Ansatz (Sec.~\ref{sec:complete-T0}), and the link between pseudogap and marginality
(Sec.~\ref{sec:pg-marg}).

\subsubsection{The scaling functions in $e-e_{\rm GS}$.}
\label{sec:scaling-fn} If the local field distribution has the form 
$$P(h)=y^{-1}\vartheta(y\,h)$$
 then
$$\Theta({\nu})=2\int_0^{\nu}\vartheta({\nu}')\,d{\nu}'  \qquad , \qquad {\nu}\equiv y \, |h|$$
is the scaled cumulative distribution{, $\Pi(h_0)=y^{-2}\,\Theta(y\,h_0)$. Neither is normalized: $\vartheta$ and $\Theta$ are
$y^2$ times the density and the cumulative distribution of ${\nu}$}, and $\Upsilon$, cf. Eq.~\eqref{eq:C-scaling}, is the same function written in the
variable $$u=|h|/(e-e_{\rm GS})^{1/3}={\epsilon_0}^{-1/3}y|h|.$$ 
Both are determined by the $T=0$ two--group solution in its scaling
regime, where, measuring fields in units of $1/y$, all the ingredients of the local field distribution have finite
limits. 

The scaling functions $\vartheta$ and $\Theta$ are the solution of a closed problem that
does not contain $y$ (Appendix~\ref{app:FRSB_scaling}). This is Pankov's zero--temperature equation, but with the two--group boundary
condition at $x=1$ in place of $\hat m(1,{\eta})=\tanh {\eta}$, and two constants, $\bar D=y^2\Delta q$ and $\bar K=y\,k_A$, fixed self--consistently.
Its solution yields $\bar D$, $\bar K$, the amplitudes $\sigma_0$, ${\epsilon_0}$ of $\Sigma$ and $e-e_{\rm GS}$, and $\Theta({\nu})$. The two limits are
\begin{equation}
\Theta({\nu})\simeq y\,k_A\,{\nu}=0.2367\,{\nu}\quad({\nu}\ll1),\qquad \Theta({\nu})\to\gamma_{\rm P}\,{\nu}^2\quad({\nu}\gg1),
\end{equation}
corresponding to  the finite density of marginally stable spins
\begin{equation}
    \Pi(|h|)\simeq2P(0)|h|\quad , \quad |h|\ll1/y
    \label{eq:hsmall}
\end{equation}
and to   the ground--state pseudogap
 \begin{eqnarray}
     \Pi(|h|)\simeq\gamma_{\rm P}h^2\quad , \quad  1/y\ll|h|\ll1.
     \label{eq:hbig}
 \end{eqnarray}
 At $y=32$, $\Pi/h^2=0.300$, $0.2988$, $0.2987$ at, respectively,  $y|h|=3$, $5$, $8$, against
Pankov's ``one-group'' $\gamma_{\rm P}=0.30105$, the slope of the ground--state pseudogap obtained from the scaling problem \cite{pankov}
(Table~\ref{tab:pankov}). 

The two regimes \eqref{eq:hsmall},\eqref{eq:hbig} cross at $|h|^*(y(e)) \simeq2P(0)/\gamma_{\rm P}\simeq0.79/y\propto(e-e_{\rm GS})^{1/3}$.
{At fixed $|h|$, $\Pi(e,|h|)$ decreases as $e\to e_{\rm GS}$ as long as $|h|<|h|^*(e)$, and once $|h|^*(e)$ has become smaller than $|h|$ it saturates at the
ground--state behavior, Eq.~\eqref{eq:hbig}}, as displayed in Fig.~\ref{fig:Ch-T0}. 

The excited marginal states thus differ from the ground
state only in a boundary layer of fields $|h|\lesssim1/y\propto(e-e_{\rm GS})^{1/3}$, inside which a finite density of spins,
$P(0)\propto(e-e_{\rm GS})^{1/3}$, is unstable against a flip, and outside which they already display the
ground--state pseudogap: this is how the pseudogap opens only at the ground state (Sec.~\ref{sec:2G-Ph-T}). 

The large--${\nu}=y\, |h|$
behaviour of $\Theta$ is Pankov's, but inside the boundary layer the amplitudes are those of the two--group solution, not
those of the Parisi solution at an effective temperature, so that $\vartheta$ and $\Theta$ are not Pankov's scaling
functions.
Indeed, the
excited marginal states are not equilibrium states at an effective temperature $1/y$: their {diagonal gap} is
$\Delta q=1-l(1) \simeq{{1.09}/y^2}$ in the complete FRSB Ansatz (Sec.~\ref{sec:complete-T0}), or $\simeq{{1.14}/y^2}$ in the reduced one, {in both cases} smaller than the diagonal gap $1-q(1)\simeq1.594/y^2$ of an equilibrium state at temperature $1/y$
(Table~\ref{tab:pankov}), and larger than the distance $\kappa/y^2$ from $1$ of the ground--state Parisi function at
$\lambda=y$, Eq.~\eqref{eq:pankov-1mq}, with Pankov's $\kappa=0.4108$. 

\subsubsection{What the 2G-FRSB reduced Ansatz does not tell: the complete Ansatz {matters}.}
\label{sec:complete-T0} 
The complete Ansatz (Sec.~{\ref{app:num-complete}})
gives the same exponents and, at equal $y$, almost the same $y\,P(0)$, $\Sigma$ and $e-e_{\rm GS}$ within $O(10^{-3})$ relative error, so that $\Sigma(e)$ and the pseudogap scenario are very well approximated by those of the reduced Ansatz~(Sec.~\ref{app:FRSB_red}).

 What the complete resolution in both local fields adds is the
correlation between the soft modes in different states, set to zero in the reduced Ansatz.
 Indeed, the overlap between the
magnetization of a state and the soft mode of a neighbouring one ($a(1)$) comes out to be a negative fraction of the one inside a
state ($A$). In $T=0$ rescaled overlap: $k(1)/k_A\to {-0.1282(1)}$, so that $k(1)$ vanishes with $k_A$ as $(e-e_{\rm GS})^{1/3}$. 
 These correlations take part of the overlap structure
that the reduced Ansatz (erroneously) assigns to the diagonal {gap}: the {diagonal gap} $\Delta q = Q-q(1)=1-l(1)$ is, indeed, about $0.05$ smaller, e.g.,  $y^2\Delta q\simeq{1.09}$, rather than $1.14413$ in the reduced one.
The inner-block order parameters values are therefore the only quantities whose amplitude depends on the Ansatz, and the complete
resolution is needed to fix it and to observe whether the soft modes of the lowest states remain correlated.

\begin{figure}[t!]
\centering
\includegraphics[width=0.85\linewidth]{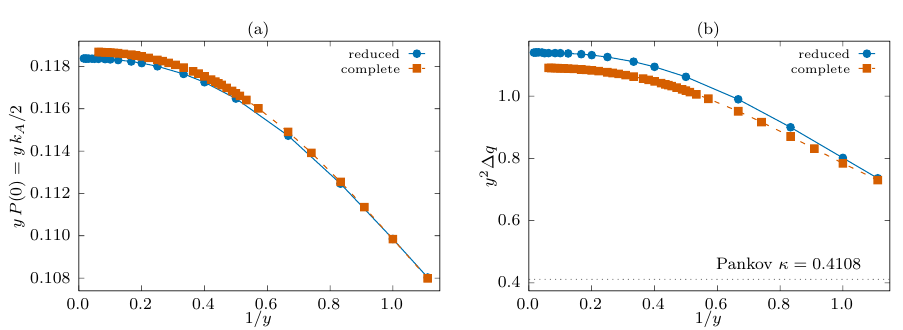}
\caption{Approach to the ground state along the $T=0$ two--group FRSB branch, reduced and complete Ans{\"a}tze, versus $1/y$: {(a)} $y\,P(0)=y\,k_A/2$, the density of marginally stable spins, and {(b)} $y^2\Delta q$ (dotted: Pankov's $\kappa$).  The results obtained with the reduced Ansatz, see Sec.~\ref{app:FRSB_red}, {are} plotted in blue circles, with a range {$0.9\le y\le64$,} extrapolated {from the two finest grids in $n_x$ (steps of integration along $x$) available at each $y$, Table~\ref{tab:gridsT0}}. 
The results of the complete Ansatz are in red squares, {$0.9\le y\le16$, with $n_x=512$--$4096$, extrapolated as in Fig.~\ref{fig:Sigma-e-GS}.
The comparison with the Parisi solution at the
effective temperature $1/y$ is discussed in Sec.~\ref{sec:excited-scaling}.
 The convergence of $(e-e_{\rm GS})\,y^3$ to $\epsilon_0$ is in Fig.~\ref{fig:theta-scaled}(b)}.
 }
\label{fig:Ch-summary}
\end{figure}

\subsubsection{Pseudogap and ground state marginality: two sides of the same coin.}
\label{sec:pg-marg} The occurrence of the pseudogap in the field distribution at the ground state and the existence of the flat direction down to the ground state (included) are linked by the zero temperature amplitude of the soft mode-magnetization overlap, $k_A$. On the one hand, by
Eq.~\eqref{eq:kA-P0-main}, $k_A=2P(0)$ is the density of spins that are marginally stable against a single flip: $P(0)>0$ at every
$e>e_{\rm GS}$, and the pseudogap $P(0)=0$ requires $k_A=0$. On the other hand, $k_A$ is the amplitude of the overlap $A$
between the magnetization and the soft mode of the states, $A\simeq k_AT$. At low temperature it fixes their
angle as $\cos\gamma\simeq\sqrt{Tk_A/2}=\sqrt{TP(0)}$, Eq.~\eqref{eq:cosgamma-T0}: the soft mode becomes orthogonal to the
magnetization at $T=0$ for every marginal state, and the residual non--orthogonality $\cos\gamma/\sqrt T$ is $\sqrt{P(0)}$
itself. It vanishes, as for the transverse (replicon) marginality of the equilibrium states, only when $k_A=0$, at the
ground state, where $k_A\simeq {\bar K}/y=0.237/y\to0$ ({Appendix~\ref{app:FRSB_scaling_num}}; Fig.~\ref{fig:Ch-summary}{(a)}). 

The pseudogap of the local fields and the marginality of the equilibrium
states are thus two faces of the same condition: 
not only $A\to0$, which happens at $T=0$ in every marginal state, but the vanishing of its amplitude $k_A=\lim_{T\to0}A/T=2P(0)\propto(e-e_{\rm GS})^{1/3}$, which happens only at the ground state.

The mechanism behind this double role of $k_A$ is that the soft mode lives on the spins of small field. Inside a state, spin $i$ has magnetization $\tilde m_i=\tanh\beta h_i$, and it responds to a perturbation only
through its local susceptibility $\beta(1-\tilde m_i^2)$. The soft mode has components $\delta\tilde m_i=\beta(1-\tilde m_i^2)\,z_i$, so that
for $T\to0$ it is non--negligible only on the spins of the thermal layer $|h_i|\lesssim T$: for $|h_i|\gg T$ one has
$1-\tilde m_i^2\simeq4e^{-2|h_i|/T}$, the spin is saturated at $\tilde m_i=\pm1$ and cannot take part in the deformation. Since $P(h)$ is
essentially constant over a window of width $T$, the relevant fraction of spins is
\begin{equation}
{\varrho_T}\simeq\int_{|h|\lesssim T}P(h)\,dh\simeq2T\,P(0) .
\label{eq:layer-fraction}
\end{equation}
A vector $\delta \tilde{\bm m}$ with components of order one on a fraction {$\varrho_T$} of the sites has an overlap of order {$\varrho_T$}  with a vector $\tilde {\bm m}$ with components of order one on
all the sites. The norm will be of order {$\sqrt{\varrho_T}$}, hence an angle with {$\cos\gamma\sim\sqrt{\varrho_T}$}. The
order parameters realize this exactly: $A=k_AT=2T\,P(0)={\varrho_T}$, by Eq.~\eqref{eq:kA-P0-main}, i.e.\ $A$ counts the spins that
can move, while $C=k_CT=2k_AT={2\varrho_T}$ measures how much they move, so that, with $Q\to1$,
\begin{equation}
\cos\gamma=\frac{A}{\sqrt{QC}}={\frac{\varrho_T}{\sqrt{2\varrho_T}}}=\sqrt{T\,P(0)} ,
\end{equation}
which is Eq.~\eqref{eq:cosgamma-T0}. A soft mode confined to a vanishing fraction of the spins becomes orthogonal to the
magnetization, which involves all of them. At $T=0$ the role of the thermal window is taken by the spins with exactly
vanishing field, marginally stable against a flip, whose density $P(0)=k_A/2$ is finite for $e>e_{\rm GS}$ and vanishes,
together with the residual non--orthogonality $\cos\gamma/\sqrt T=\sqrt{P(0)}$, only at the ground state, where the
pseudogap opens.

\section{Fixed points of the dynamics}
\label{part:FP}
Sections~\ref{part:2G} and~\ref{sec:2G-Pankov} counted the marginal TAP states, the stationary points of the TAP free
energy, by a replica computation in the two--group formalism. At zero temperature the TAP magnetizations become
$\tilde m_i=\sign \, h_i$, and the TAP states reduce to spin configurations that are stable against any single spin flip,
i.e.\ to the fixed points of the zero--temperature single--spin--flip dynamics. In this section we count these fixed
points directly, without any reference to the TAP free energy, as one counts the solutions of a set of $N$ stability
constraints in the statistical mechanics of learning \cite{Engel01}, and we resolve the count in energy,
 which is possible here because the couplings are symmetric, unlike the synaptic interactions of neural networks. 
We first set up
the energy--resolved count (Sec.~\ref{sec:E-model}) and solve it in the annealed approximation (Sec.~\ref{sec:E-annealed}),
which reproduces the total number of fixed points of Tanaka and Edwards \cite{TanakaEdwards80} and
the Bray--Moore complexity at $T=0$. In a field it was computed by Dean \cite{Dean94}. On random regular graphs of connectivity $c$ the same annealed count was computed by Dean for $\pm J$ couplings, recovering Tanaka and Edwards as $c\to\infty$ \cite{Dean00}, and, resolved in energy, by Lef\`evre and Dean for the ferromagnet \cite{LefevreDean01}.

We then show that, at $T=0$, the quenched fixed--point count and the two--group complexity are the same
replicated action for every replica structure (Sec.~\ref{sec:2G-general}): the full RSB solution of Sec.~\ref{part:2G}, and
the scalings of the excited marginal states of Sec.~\ref{sec:2G-Pankov}, therefore also describe the fixed points of the
dynamics, down to the ground state, where the stability constraint no longer selects anything. The fixed--point language
also makes visible how the fixed points organize in clusters (Sec.~\ref{sec:FP-results}): they start clustering and condense at the
same energy, the Bray--Moore point where the annealed solution becomes unstable, through a continuous transition.

 In this language the quantities of
Sec.~\ref{sec:2G-Pankov} acquire a direct dynamical meaning: the zero field probability $P(0)=k_A/2$ is the density of spins that are marginally
stable against a flip, and the cumulative probability of the local field $\Pi(e,|h|)$ is the fraction of spins whose stability is smaller than $|h|$. 

At $T>0$ the
correspondence breaks down: counting TAP solutions and counting configurations with a fraction of unstable spins
become two complementary generalizations of the noise-less fixed--point count (Sec.~\ref{sec:T-vs-TAP}). 

\subsection{Fixed points and their energy--resolved count}
\label{sec:E-model}
Ising spins $s_i=\pm 1$, $i=1,\ldots,N$, interact through symmetric Gaussian couplings $J_{ij}=J_{ji}$ of zero mean
and variance $1/N$, and evolve by the zero--temperature dynamics
\begin{equation}
s_i\;\leftarrow\;\sign \, h_i ,\qquad h_i=\sum_{j\neq i}J_{ij}s_j .
\label{eq:dyn}
\end{equation}
Since $J_{ij}=J_{ji}$, the attractors of \eqref{eq:dyn} are the minima of the energy
\begin{equation}
H[\bm s] = -\frac{1}{2} \sum_{i\neq j}^{1,N} s _i J_{ij} s_j .
\end{equation}
A configuration is a fixed point of \eqref{eq:dyn} if and only if all the stability fields
\begin{align}
u_i\equiv s_i h_i
\label{eq:stab1}
\end{align}
(of zero average) are positive. The indicator of a fixed point \cite{Engel01}, the number of fixed points and their
entropy for a given realization of $J$ are
\begin{align}
\chi_J[\bm s]\equiv \prod_{i=1}^N \theta\left(u_{i}\right),
\qquad
{\cal N}_\mathrm{fp}[J]= \sum_{\bm s} \chi_J[\bm s],
\qquad
S_{\rm fp}[J]=\lim_{N\to\infty}\frac{1}{N}\ln {\cal N}_\mathrm{fp}[J] .
\label{def:Sfp}
\end{align}
We compute the annealed and the quenched averages
\begin{align}
S_{\rm fp}^{a}=\lim_{N\to\infty}\frac{1}{N}\ln \mathbb E_{J}\left[{\cal N}_\mathrm{fp}[J]\right],
\qquad
S_{\rm fp}^{q}=\lim_{N\to\infty}\frac{1}{N} \mathbb E_{J}\left[\ln {\cal N}_\mathrm{fp}[J]\right] .
\end{align}
The two coincide when $\mathcal N_{\rm fp}$ is self--averaging; they differ when its distribution over $J$ has long tails,
which, as we shall see, happens at low energy.

Summing the stability fields $u_i=s_ih_i$,
\begin{equation}
\sum_i u_i=\sum_i s_i\sum_{j\neq i}J_{ij}s_j=-2H[\bm s]
\qquad\Longrightarrow\qquad
e=-\frac{1}{2N}\sum_{i=1}^N u_i
\label{eq:e-u}
\end{equation}
Fixing the energy density
of a fixed point is the same as fixing the mean of its stability fields. For symmetric couplings
the energy is linear in the stability fields. 

The number of fixed points at energy density
$e$ and the corresponding entropies are
\begin{eqnarray}
\mathcal N_{\rm fp}(e)[J]&=&\sum_{\bm s}\chi_J[\bm s]\;\delta\big(Ne-H[\bm s]\big)
=\sum_{\bm s}\chi_J[\bm s]\;\delta\Big(Ne+\frac12\sum_iu_i\Big),
\label{eq:Ne}
\\
S^a_{\rm fp}(e)&=&\lim_{N\to\infty}\frac1N\ln\mathbb E_J\big[\mathcal N_{\rm fp}(e)\big],
\qquad
S^q_{\rm fp}(e)=\lim_{N\to\infty}\frac1N\mathbb E_J\big[\ln\mathcal N_{\rm fp}(e)\big],
\end{eqnarray}
normalized per spin. We use the Fourier representation of
the delta, with the integration contour rotated onto the real axis where the
saddle point lies,
\begin{equation}
\delta\Big(Ne+\frac12\sum_iu_i\Big)=\frac{1}{2\pi i}\int_{-i\infty}^{+i\infty}\dd y\;
\exp\Big\{y\Big(Ne+\frac12\sum_iu_i\Big)\Big\}.
\label{eq:delta-rep}
\end{equation}
At the saddle point $y$ is real and
\begin{equation}
\frac{\partial S_{\rm fp}(e)}{\partial e}=y ,
\end{equation}
so that $y$ is the inverse temperature conjugate to the energy of the fixed
points: $y=0$ selects the maximum of $S_{\rm fp}(e)$, i.e.\ the total (energy--blind)
entropy; $y>0$ ($y<0$) selects the fixed points below (above)
the typical energy. In practice it is convenient to work at fixed $y$ and obtain
$e(y)$ and $S_{\rm fp}(y)$ parametrically, the two being related by the
Legendre transform
\begin{equation}
S_{\rm fp}(e)=y e+\Phi(y),\qquad e=-\frac{\partial\Phi}{\partial y}.
\label{eq:Legendre}
\end{equation}
\subsection{Annealed count}
\label{sec:E-annealed}
For each configuration $\bm s$ the count \eqref{eq:Ne} depends on $J$ only through the $N$ stability fields
$u_i=s_ih_i$, which are exactly jointly Gaussian. Their covariance does not depend on $\bm s$, so that the sum over
configurations gives $2^N$, and it has a small off--diagonal part, $\mathbb E_J[u_iu_j]=1/N$ for $i\neq j$, due to the
symmetry $J_{ij}=J_{ji}$: the coupling $J_{ij}$ enters both $u_i$ and $u_j$. Although small, it acts on $N^2$ pairs and
contributes to the entropy. Decoupled by a Hubbard--Stratonovich transformation (Appendix~\ref{app:E-annealed}), it gives
\begin{equation}
u_i=r+\eta_i,\qquad r\sim\mathcal N\Big(0,\frac1N\Big)\ \text{common to all sites},\qquad \eta_i\sim\mathcal N(0,1)\ \text{independent}.
\label{eq:common-mode-main}
\end{equation}
Here we have introduced the \emph{reaction field} $r$, that is the common mode of the stability fields induced by the symmetry of the couplings,
with prior weight $e^{-Nr^2/2}$. At fixed $(r,y)$ the sites factorize, and each stability variable is a Gaussian
truncated at $u=0$ and tilted by $e^{y u/2}$. Defining
\begin{equation}
H(x)\equiv\int_x^\infty\frac{\dd t}{\sqrt{2\pi}}\,e^{-t^2/2},\qquad G(x)\equiv\frac{e^{-x^2/2}}{\sqrt{2\pi}}=-H'(x),
\label{Herf}
\end{equation}
the saddle point over $r$ and $y$ gives
\begin{equation}
S^a_{\rm fp}(e)=\mathop{\rm ext}_{r,y}\Big\{y e+\Phi_a(r,y)\Big\},
\qquad
\Phi_a(r,y)=\ln2-\frac{r^2}{2}+\frac{y r}{2}+\frac{y^2}{8}
+\ln H\Big(-r-\frac{y}{2}\Big).
\label{eq:Sann-e}
\end{equation}

With $w\equiv r+y/2$ and the ratio
$G(w)/H(-w)$, the saddle point equations are
\begin{equation}
\frac{\partial}{\partial r}:\quad r=\frac{y}{2}+\frac{G(w)}{H(-w)} ,
\qquad\qquad
\frac{\partial}{\partial y}:\quad e=-\frac12\Big[w+\frac{G(w)}{H(-w)}\Big]
=-\frac12\,\mathbb E\big[u\,\big|\,u>0\big]_{\rm tilted}.
\label{eq:ann-saddle}
\end{equation}
The energy equation states that $e$ is minus one half of the mean of the
truncated, tilted Gaussian of the stabilities, i.e.\ \eqref{eq:e-u} on average.
Subtracting the two equations eliminates the ratio and gives the
reaction field at fixed energy in closed form{,}
\begin{equation}
r=-e,
\label{eq:x-e}
\end{equation}
and substituting it, we obtain
\begin{equation}
S^a_{\rm fp}(e)=\ln2-\frac{e^2}{2}+\frac{y e}{2}+\frac{y^2}{8}
+\ln H\Big(e-\frac{y}{2}\Big),
\qquad
e+\frac{y}{2}+\frac{G\big(e-\frac{y}{2}\big)}{H\big(e-\frac{y}{2}\big)}=0 ,
\label{eq:Sann-closed}
\end{equation}
{the second being} a single scalar equation for $y(e)$. Conversely, at given $y$ one solves
$w-y=G(w)/H(-w)$ for $w$ and reads $e=\frac{y}{2}-w$, $r=-e$.

\begin{figure}[t!]
\centering
\includegraphics[width=0.49\linewidth]{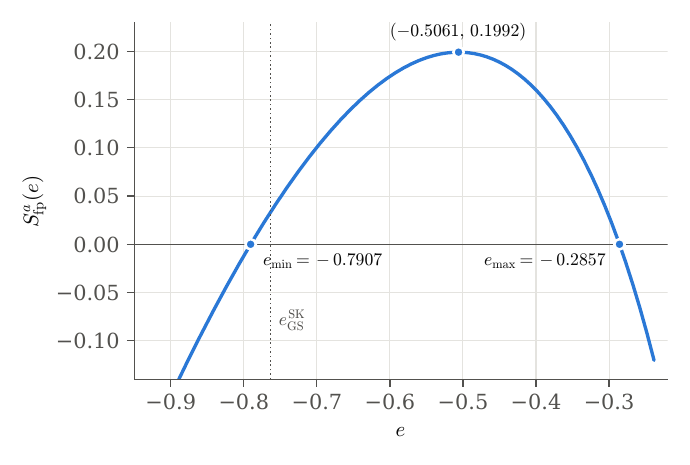}\hfill
\includegraphics[width=0.49\linewidth]{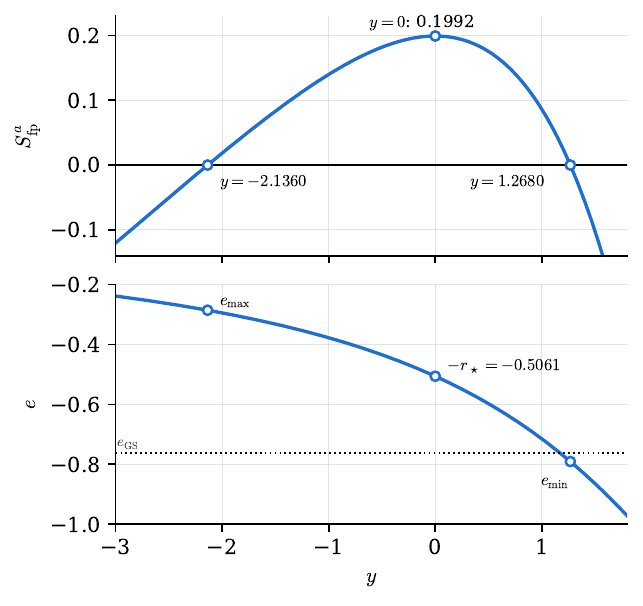}
\caption{Annealed entropy of the fixed points of the SK model. Left: as a function of the energy density $e$,
Eq.~\eqref{eq:Sann-closed}; the maximum $(e,S^a_{\rm fp})=(-0.5061,0.1992)$ is the energy--blind Bray--Moore value
($y=0$), and the entropy is positive between $e_{\min}=-0.7907$ and $e_{\max}=-0.2857$. The vertical dotted line is the SK
ground--state energy $e_{\rm GS}=-0.7632$: the annealed count is positive below it, where no configuration exists.
Right:  $S^a_{\rm fp}$ and energy vs the conjugate variable $y=\partial S^a_{\rm fp}/\partial e$; top:
$S^a_{\rm fp}(y)$, vanishing at $y=-2.1360$ ($e_{\max}$) and $y=1.2680$ ($e_{\min}$); bottom: the energy
$e(y)=-r(y)$, Eq.~\eqref{eq:x-e}.}
\label{fig:Sann-e}\label{fig:Sann-gamma}
\end{figure}

At $y=0$ this is the total annealed entropy, $\ln2-r^2/2+\ln H(-r)$, at $r=G(r)/H(-r)=r_\star=0.5060544690$:
$S^a_{\rm fp}=0.199228491$, $e=-r_\star$, {as} in Refs. \cite{TanakaEdwards80,Bray80}, the logarithm of the number of marginal states at zero temperature \cite{Mueller06}.
The entropy $S^a_{\rm fp}(e)$ is positive on the band $e_{\min}<e<e_{\max}$ with
\begin{equation}
e_{\min}=-0.79067\ \ (y=1.26795),\qquad
e_{\max}=-0.28570\ \ (y=-2.13595).
\end{equation}
$e_{\min}$ coincides with the zero of the annealed two--group complexity at $T=0$, $f_0^{\rm ann}$ of Table~\ref{tab:f0}, and lies below the
ground--state energy $e_{\rm GS}=-0.76317$ (Table~\ref{tab:f0}).
The whole annealed entropy curve is shown in Fig.~\ref{fig:Sann-e}.
It  coincides identically with the $T\to0$ limit of the annealed two--group complexity with $y=\beta m$ (the dictionary is given in Appendix~\ref{sec:E-twogroup-ann}): the maximum
$0.1992285$ at $y=0$ and the zero at $y=1.2679549$, $e=-0.7906684$, are the same.

The annealed count of this section, including its resolution in energy, has recently been derived rigorously by McKenna
and Wu \cite{McKennaWu26}, after the rigorous count of the total number by Addario-Berry \emph{et al.} \cite{AddarioBerry19}, in the line of the rigorous Kac--Rice counts based on random--determinant asymptotics
\cite{Auffinger13,AuffingerBenArous13,BenArous22det,BenArous24elastic}. They condition the stability fields on their common mode, which is the reaction field $r$ of
Eq.~\eqref{eq:common-mode-main}, and evaluate the remaining integral by Varadhan's lemma, the large--deviation theory counterpart
of the saddle point \eqref{eq:Sann-e}. Their threshold $E_\infty(2,0)\simeq0.506$ for sublevel sets is $r_\star=-e$ at
$y=0$, i.e.\ the maximum of $S^a_{\rm fp}(e)$. Our derivation, obtained independently, places the annealed count in
the replicated framework in which the quenched computation of the following sections is carried out.

\subsection{The fixed--point count is the two--group count}
\label{sec:2G-general}

The annealed count of Sec.~\ref{sec:E-annealed} coincides with the $T\to0$ limit of the annealed two--group (2G)
complexity of Sec.~\ref{part:2G} (Appendix~\ref{sec:E-twogroup-ann}). This is not a coincidence of the annealed
approximation: here we show that the identity holds for the quenched count, at the level of the replicated action and
for any structure of the replica matrices, full RSB (FRSB) included.

The annealed entropy of Sec.~\ref{sec:E-annealed} counts fixed points also in the rare samples of the couplings that
have exponentially many of them, and at low energy it is dominated by such samples: it predicts fixed points below the
ground state, down to $e_{\min}<e_{\rm GS}$. The typical number of fixed points is, instead, given by the quenched entropy
$$S^q_{\rm fp}(e)=N^{-1}\mathbb E_J[\ln\mathcal N_{\rm fp}(e)],$$
 which we compute with the replica method. One considers $n$
copies (replicas) of the count, all at the same energy, 
namely $\left[\mathcal N_{\rm fp}(e)\right]^n$,
averages over the couplings and lets $n\to0$:
$$\lim_{n\to 0}\frac{\mathbb E_J \left[\mathcal N_{\rm fp}(e)\right]^n-1}{Nn} = \lim_{n\to 0}\frac{\mathbb E_J \left[e^{n \ln \mathcal N_{\rm fp}(e)}\right]-1}{Nn}  = \lim_{n\to 0}\frac{1+n\mathbb E_J\left[ \ln \mathcal N_{\rm fp}(e)\right] -1}{Nn}  = 
S^q_{\rm fp}(e).$$
 After the
average, two fixed points $\bm s_a$, $\bm s_b$ of the same sample are coupled through their overlap
$q_{ab}=N^{-1}\sum_is_{i,a}s_{i,b}$, and the common mode of the stability fields, the reaction $r$ of
Eq.~\eqref{eq:common-mode-main}, becomes a matrix $r_{ab}$. The details of the computation are reported in Appendix~{\ref{app:D-replica}}. If all the overlaps vanish, the replicas are independent and
the annealed result is recovered exactly.

The key step, proved in Appendix~\ref{sec:2G-CM}, is that for generic matrices $q_{ab}$, $\qh_{ab}$, $r_{ab}$ the replicated
kernel of the fixed--point count, $\mathcal K_e$, is the Gaussian average of a product of identical single--configuration
weights, one per replica,
\begin{equation}
\mathcal K_e\propto\mathbb E_{(\bm h,\bm\zeta)}\left[\prod_{a=1}^ng_{\rm fp}(h_a,\zeta_a)\right],
\qquad
g_{\rm fp}(h,\zeta)=\sum_{s=\pm1}e^{s\zeta}\,\theta(sh)\,e^{\frac y2sh}=e^{\zeta\,\sign \, h+\frac y2|h|} ,
\label{eq:gfp-main}
\end{equation}
where $(\bm h,\bm\zeta)$ is a centred Gaussian vector of covariances
 $$\mathbb E[h_ah_b]=q_{ab}\quad, \quad \mathbb E[h_a\zeta_b]=r_{ab}\quad, \quad
\mathbb E[\zeta_a\zeta_b]=\qh_{ab}.$$ 
Here $h_a$ is the local field of the spin in replica $a$ and $\zeta_a$ an auxiliary field
conjugate to the spin, which carries the reaction and the conjugate overlap. In $g_{\rm fp}$ the sum runs over the two
orientations of the spin: the indicator $\theta(sh)$, which is the fixed--point condition, selects $s=\sign \, h$, the field $\zeta$
couples to the selected spin, and $e^{\frac y2|h|}$ is the energy tilt, $|h|$ being the stability of the aligned spin.

\subsubsection{Translation at $T=0$ for any Ansatz}
\label{sec:2G-T0}
The trace term of the 2G replicated free energy, Eq.~\eqref{eq:calF}, is (Appendix~\ref{app:FRSB})
\begin{equation}
e^{n\beta\phi_m}=\mathbb E_{(\bm h,\bm z)}\left[\prod_ag(h_a,z_a)\right],
\qquad
g(h,z)=(2\cosh\beta h)^m\,e^{\beta z\tanh\beta h},
\label{eq:2G-g}
\end{equation}
with $(h_a,z_a)$ Gaussian of covariances $Q_{ab}$, $A_{ab}$, $C_{ab}$. In the limit $T\to0$ at fixed $y=\beta m$, with
$Q\to1$ and, off the diagonal, $Q_{ab}=l_{ab}+O(T)$, $A_{ab}=T\,k_{ab}$, $C_{ab}=T^2w_{ab}$ (the $T=0$ scalings of
Sec.~\ref{sec:2G-FRSB}, $q(x)\to l(x)$, $a(x)=T\,k(x)$, $c(x)=T^2w(x)$), and $v\equiv\beta z$,
\begin{equation}
g\;\longrightarrow\;g_0(h,v)=e^{y|h|+v\,\sign \, h},
\qquad
\mathbb E[h_ah_b]=l_{ab},\quad\mathbb E[h_av_b]=k_{ab},\quad\mathbb E[v_av_b]=w_{ab} .
\label{eq:2G-g0}
\end{equation}
The two single--configuration weights, $g_{\rm fp}$ of Eq.~\eqref{eq:gfp-main} and $g_0$ of Eq.~\eqref{eq:2G-g0}, are related by the linear change of the second field
\begin{equation}
\zeta=v+\frac y2\,h,\qquad (y=\beta m):
\qquad
g_{\rm fp}(h,\zeta)=e^{\zeta\,\sign \, h+\frac y2|h|}=e^{v\,\sign \, h+y|h|}=g_0(h,v) .
\label{eq:2G-linear}
\end{equation}
Since $(h,v)\mapsto(h,\zeta)$ is linear, the Gaussian vectors are mapped into each other. With
$$\mathbb M=\begin{pmatrix} q & r\\ r & \qh\end{pmatrix},\qquad
\mathbb M_{\rm 2G}=\begin{pmatrix} l & k\\ k & w\end{pmatrix}$$
the covariance matrices of $(\bm h,\bm\zeta)$ in Eq.~\eqref{eq:gfp-main} and of $(\bm h,\bm v)$ in Eq.~\eqref{eq:2G-g0},
written in blocks of $n\times n$ replica matrices,
\begin{equation}
\mathbb M=L\,\mathbb M_{\rm 2G}L^T\quad , \quad 
L=\left(\begin{matrix}1&0\\ y/2&1\end{matrix}\right)
\label{eq:2G-L}
\end{equation}
acting on each replica, i.e.\ entry by entry,
\begin{equation}
l_{ab}=q_{ab},\qquad
k_{ab}=r_{ab}-\frac y2\,q_{ab},\qquad
w_{ab}=\qh_{ab}-y\,r_{ab}+\frac{y^2}{4}\,q_{ab},
\label{eq:2G-dict}
\end{equation}
and on the diagonal $k_A=r_d-y/2$ (with $q_{aa}=Q=1$).\footnote{$\hat Q_d$ and the $T=0$ remnant of $C$ ($k_C$, which does not enter ${\phi_0}$, Eq.~\eqref{eq:bc2G-T0}) are both
irrelevant for the count; $k_C$ matters only for the thermal layer $|h|\lesssim T$ \cite{DeChiricoLeuzziIso26}.}
{The equivalence is proven in Appendix~\ref{sec:2G-CM}, and its
$1$RSB form is given in Appendix~\ref{sec:E-1RSB}.} 

The quadratic costs match entry by entry as well. With $\psi(l,k,w,y)=\frac12\big[k^2+lw+2y\,lk+\frac{y^2l^2}{2}\big]$
of Sec.~\ref{sec:2G-FRSB}, substituting \eqref{eq:2G-dict},
\begin{equation}
\psi(l_{ab},k_{ab},w_{ab},y)=\frac12\big(q_{ab}\qh_{ab}+r_{ab}^2\big),
\label{eq:2G-psi}
\end{equation}
so that the off--diagonal cost $\beta^2\!\int\psi\,\dd x$ of the 2G functional is mapped into the cost
$\frac12\int(q\qh+r^2)\,\dd x$ of the fixed--point action (see App.~\ref{sec:2G-FRSB-T0}). 
Hence, for every replica structure, the fixed--point replicated action (see App.~\ref{sec:E-quenched}) is the image of the $T=0$ 2G
replicated action under {Eq.~\eqref{eq:2G-dict}}, and the two give the same function of the energy,
\begin{equation}
S^q_{\rm fp}(e)=\Sigma_{\rm 2G}(e)\big|_{T=0},
\qquad
y=\frac{\partial S^q_{\rm fp}}{\partial e} .
\end{equation}
The Legendre parameter of Monasson's construction, $y=\beta m$, is the Lagrange multiplier of the energy
of the fixed points. The block parameters of the Parisi hierarchy among the states ($m_1$ in $1$RSB, $x\in[0,1]$
in FRSB) are the block sizes of the replicas of the fixed--point count.

The fixed points of the zero--temperature dynamics are therefore described by the full RSB
solution of Secs.~\ref{part:2G} and~\ref{sec:2G-Pankov} at $T=0$. Their quenched entropy coincides with the annealed one,
Eq.~\eqref{eq:Sann-closed}, above the Bray--Moore point $e^*=-0.67213$ ($y^*=0.83207$), where the replicon of the annealed
solution, Eq.~\eqref{eq:replicon}, vanishes{. Below} $e^*$ (above $y^*$), it departs continuously from the annealed curve and vanishes only at
the ground state (Sec.~\ref{sec:excited-scaling})
$$S^q_{\rm fp}(e)\simeq{0.6696}\,(e-e_{\rm GS})^{2/3}$$ which is reached for
$y\to\infty$. 

\subsubsection{What happens to the Jacobian at $T=0$?}
 At $T>0$ the count of the TAP solutions, Eq.~\eqref{eq:NKR}, carries the modulus of
the determinant of the Hessian, and the two--group (BRST--broken) structure, $A\neq0$, is the trace left by that
determinant on the soft mode. At $T=0$ the fixed--point count $\sum_{\bm s}\prod_i\theta(u_i)$ has no Jacobian. Writing the
TAP equations as $\tilde m_i=\tanh\beta h_i$, the Jacobian is $\det[\delta_{ij}-\beta(1-\tilde m_i^2)\,\partial h_i/\partial\tilde m_j]$,
and $\beta(1-\tilde m_i^2)\simeq4\beta\,e^{-2\beta|h_i|}\to0$ for every spin outside the thermal layer $|h_i|\lesssim T$, whose
fraction $2T\,P(0)$, Eq.~\eqref{eq:layer-fraction}, vanishes for $T\to0$: the Jacobian reduces to one on all the frozen
spins, and
$\delta(\tilde m_i-\tanh\beta h_i)$ to the choice $s_i=\sign \, h_i$, i.e.,  to the indicator $\theta(s_ih_i)$. 

The isolated zero
eigenvalue, whose eigenvector lives on the thermal layer, does not disappear with the Hessian: it is carried by the spins at
the edge of the stability domain. In the fixed--point action the soft--mode field is replaced by the field $\zeta$
conjugate to the spin, Eq.~\eqref{eq:2G-linear}, and the diagonal overlap $k_A=\lim_{T\to0}A/T$ is, by
Eq.~\eqref{eq:2G-dict}, the diagonal reaction $r_d$ minus the shift $y/2$, which is the average of the stability--edge insertion
$\delta(u)/\theta(u)$.  The energy tilt contributes the shift $y/2$ (Appendix~\ref{app:D-replica}). Thus
$k_A$ counts the spins of vanishing stability, as the exact identity $P(0)=k_A/2$, Eq.~\eqref{eq:kA-P0-main}, states. 

The
zero mode of the Hessian at $T>0$ becomes, at $T=0$, the set of spins that can be flipped at no energy cost, $\Delta
H=2u_i\to0$: the flat direction of a finite $T$ marginal state is now a direction of single, or $O(1)$, spin flips, each leading to another
configuration stable against a single flip, along which the zero--temperature dynamics stops, whereas at $T>0$ the thermal
fluctuations can follow it. 
It disappears, together with $P(0)$, only at the ground state.

At that end point the quenched two--group solution merges with the Parisi one, $k=w=k_A=0$,
which by Eq.~\eqref{eq:2G-dict} reads $r(x)=\frac y2\,q(x)$, $\qh(x)=\frac{y^2}{4}\,q(x)$ and $r_d=\frac y2$. The Gaussian vector
$(h,\zeta)$ is then degenerate, $\zeta=\frac y2\,h$, and the weight~\eqref{eq:gfp-main} becomes $e^{y|h|}$, the $T=0$
single--configuration weight of the Parisi solution at the same $y$: the field conjugate to the spin is slaved to the
local field, the stability constraint no longer selects anything, and the lowest fixed points, whose entropy vanishes,  are the equilibrium ground
states (Appendix~\ref{sec:2G-FRSB-T0}).

\subsection{What the fixed points add: clusters at the Bray--Moore point}
\label{sec:FP-results}
By Sec.~\ref{sec:2G-general}, the quenched entropy of the fixed points is the full RSB two--group complexity
at $T=0$. The fixed--point language, however, {helps} visualize
 what the two--group description leaves implicit: how the
fixed points organize in clusters as the energy is lowered, and where the count condenses on them.

Fixed points that differ by few spin flips have a large mutual overlap, and at low energy they
are expected to gather in \emph{clusters}. This can be  described already by one step of replica symmetry breaking (1RSB): the
replicas are grouped in blocks of size ${m_1}$, two replicas in the same block belong to the same cluster and have overlap
$q_1$, while different clusters are uncorrelated (in zero external field),
\begin{equation}
q_{ab}=\begin{cases}1&a=b\\ q_1&\text{same block}\\ 0&\text{different blocks}\end{cases},
\label{eq:qab-1rsb-main}
\end{equation}
with the analogous structure for the reaction overlap matrix,
\begin{equation}
r_{ab}=\begin{cases}r_d&a=b\\ r_1&\text{same block}\\ 0&\text{different blocks}\end{cases},
\nonumber 
\end{equation}
and for the conjugate field $\qh_{ab}$, equal to $\qh_1$ in the same block and zero otherwise, diagonal included. The intra--block reaction can be removed exactly,
and the quenched entropy at block size ${m_1}$ takes the form
\begin{equation}
S^q_{\rm fp}(e,{m_1})=y\,e+\Phi_{\rm 1RSB}(y,{m_1}),
\label{eq:Sq-1rsb-main}
\end{equation}
where $y$ is again the conjugate of the energy and (the derivation is in Appendix~\ref{sec:E-1RSB})
\begin{eqnarray}
\Phi_{\rm 1RSB}(y,{m_1})&=&S_0+\frac1{{m_1}}\ln\int Dz\,Dt\;\zeta(z,t)^{{m_1}},
\nonumber\\
S_0&=&-\frac12\Big[\qh_1\big(1-(1-{m_1})q_1\big)+r_d^2+({m_1}-1)r_1^2\Big],
\nonumber\\
\zeta(z,t)&=&\sum_{s=\pm1}e^{\mathcal L_s},
\qquad
\mathcal L_s=s\Big[\sqrt{{{\hat\Delta}}}\,t+\frac{r_1}{\sqrt{q_1}}\,z\Big]
+\frac{y}{2}\big(r_d-r_1+s\sqrt{q_1}\,z\big)+\frac{y^2}{8}(1-q_1)+\ln H(\rho_s),
\nonumber\\
\rho_s&=&-\frac{r_d-r_1+\frac{y}{2}(1-q_1)+s\sqrt{q_1}\,z}{\sqrt{1-q_1}} ,
\qquad
{{\hat\Delta}}\equiv\qh_1-\frac{r_1^2}{q_1},
\label{eq:zeta-exact}
\end{eqnarray}
evaluated at its saddle point over $q_1$, $\qh_1$, $r_d$, $r_1$. Here $Dz$, $Dt$ are standard Gaussian measures and $H$ is
the Gaussian tail of Eq.~\eqref{Herf}. The structure is that of a single site seen by one cluster of fixed points. The
local field of the site in the fixed point $a$ of the cluster is
\begin{equation}
h_a=\sqrt{q_1}\,z+\sqrt{1-q_1}\,\eta_a ,
\qquad z,\ \eta_a\sim\mathcal N(0,1),
\label{eq:h-split-main}
\end{equation}
the sum of a part $\sqrt{q_1}\,z$ frozen inside the cluster, common to all its fixed points, and of a part
$\sqrt{1-q_1}\,\eta_a$ that differs from one fixed point to another; two fixed points of the same cluster thus have
field overlap $q_1$. With spin $s_a=s$, and the reaction shift of the threshold included, the stability of the site is
$$u_a=s\sqrt{q_1}\,z+r_d-r_1+\sqrt{1-q_1}\,s\,\eta_a.$$ 
Integrating $\eta_a$ over the fixed--point condition $u_a>0$, with the
energy tilt $e^{\frac y2u_a}$,
\begin{equation}
\int D\eta\;\theta(u)\,e^{\frac y2u}
=e^{\frac y2(r_d-r_1+s\sqrt{q_1}z)+\frac{y^2}{8}(1-q_1)}\,H(\rho_s) ,
\label{eq:eta-int-main}
\end{equation}
which produces the terms in $y$, $y^2$ and $\ln H(\rho_s)$ of $\mathcal L_s$ in Eq.~\eqref{eq:zeta-exact}. 

At $y=0$, $H(\rho_s)$ is the probability that
the fluctuating part leaves the stability positive, i.e.\ that the configuration is a fixed point at that site, and the
tilt shifts the threshold by $\frac y2(1-q_1)$; $\zeta$ sums over the two orientations, and
$\zeta^{{m_1}}$ makes the ${m_1}$ replicas of the block share the same frozen field. 

The reaction acts in two ways: $r_d-r_1$
shifts the stability threshold, and $r_1/\sqrt{q_1}$ couples the spin to the frozen field.

 The second Gaussian field $t$
comes from the conjugate overlap: once the reaction has been absorbed into the frozen field, $\qh_1$ survives only in the
combination ${{\hat\Delta}}\ge0$, which acts as a random field of variance ${{\hat\Delta}}= \qh_1-r_1^2/q_1$ on the spin, common to the block.
 
 With, respectively,
$$\avgs{\cdot}=\frac{\sum_s(\cdot)e^{\mathcal L_s}}{\zeta} \quad ,\quad \avgd{\cdot}=\frac{\int DzDt\,\zeta^{{m_1}}(\cdot)}{\int
DzDt\,\zeta^{{m_1}}} $$ 
the average inside the cluster and the {average} over clusters, the saddle point gives the overlap of two fixed points of the same cluster as
$$q_1=\avgd{\avgs{s}^2}$$
 (the other equations are in Appendix~\ref{sec:E-1RSB-SP}), and, since $\zeta$ does not depend on ${m_1}$,
\begin{equation}
\frac{\partial\Phi_{\rm 1RSB}}{\partial {m_1}}
=-\frac12\big(\qh_1q_1+r_1^2\big)-\frac{1}{{m_1}^2}\ln\int Dz\,Dt\;\zeta^{{m_1}}+\frac{\avgd{\ln\zeta}}{{m_1}} ,
\label{eq:dPhidm-exact}
\end{equation}
which enters the cluster complexity below. 

For $q_1=\qh_1=r_1=0$ the frozen field disappears and $\Phi_{\rm 1RSB}$ reduces
to the annealed $\Phi_a$ of Eq.~\eqref{eq:Sann-e}.

The block size ${m_1}$ has the meaning of Monasson's construction \cite{Monasson95},
which we recall in three steps.
\\
 (i) Let $\mathcal N_\alpha(e)=e^{Ns_\alpha}$ be the number of fixed points at energy $e$ in
cluster $\alpha$, $s_\alpha$ being the \emph{internal} entropy of the cluster, and let $e^{N\Sigma_{\rm c}(s)}$ be the number of
clusters with internal entropy $s$. The replicated count with blocks of size ${m_1}$ weighs each cluster with
$\mathcal N_\alpha^{{m_1}}$, so that, for large $N$,
\begin{equation}
{m_1}\,\big[y\,e+\Phi_{\rm 1RSB}(y,{m_1})\big]=\frac1N\ln\sum_\alpha\mathcal N_\alpha(e)^{{m_1}}=\max_s\big[\Sigma_{\rm c}(s)+{m_1}\,s\big] .
\label{eq:monasson-main}
\end{equation}
(ii) The maximum is reached at the internal entropy $s^*({m_1})$ where $d\Sigma_{\rm c}/ds=-{m_1}$: Eq.~\eqref{eq:monasson-main} is a
Legendre transform, so that $s^*=\partial_{{m_1}}\{{m_1}[y\,e+\Phi_{\rm 1RSB}]\}$, and the clusters that dominate at block size ${m_1}$
are $e^{Ns_{\rm cluster}}$ in number, with
\begin{equation}
s_{\rm cluster}(e,{m_1})\equiv\Sigma_{\rm c}(s^*)={m_1}\big[y\,e+\Phi_{\rm 1RSB}\big]-{m_1}\,s^*=-{m_1}^2\,\frac{\partial\Phi_{\rm 1RSB}}{\partial {m_1}} .
\label{eq:scluster-main}
\end{equation}
(iii) A negative $\Sigma_{\rm c}$ means that clusters of that internal entropy are exponentially rare: they do not occur in a
typical sample, and only clusters with $\Sigma_{\rm c}\ge0$ can contribute to the typical count.

Counting fixed points weighs each of them equally, i.e.\ each cluster with its size $\mathcal N_\alpha$, so the natural
block size is ${m_1}=1$, at which Eq.~\eqref{eq:monasson-main} gives the total number of fixed points,
$\sum_\alpha\mathcal N_\alpha=e^{N[\Sigma_{\rm c}(s^*)+s^*]}$. Then:
\\
(a) if the only solution at ${m_1}=1$ is $q_1=0$, there are no clusters and the annealed entropy is exact;
\\
(b) if a solution with $q_1>0$ exists at ${m_1}=1$ and $s_{\rm cluster}(e,1)\ge0$, the count is carried by exponentially many
clusters, and it still coincides with the annealed one, because at ${m_1}=1$ the $1$RSB functional equals the annealed one
for any value of the order parameters (Appendix~\ref{sec:E-1RSB-SP-app}): the fixed points are \emph{clustered}, but the annealed
entropy is exact;
\\
(c) if $s_{\rm cluster}(e,1)<0$, the clusters that would dominate at ${m_1}=1$ are exponentially rare, by step (iii); the typical
count is then carried by the largest clusters that do exist, those at the edge $\Sigma_{\rm c}=0$. The measure
\emph{condenses} on a sub--exponential number of clusters, and the block size is fixed by $s_{\rm cluster}(e,{m_1}^*)=0$,
i.e.\ by Eq.~\eqref{eq:scluster-main}, $\partial_{{m_1}}\Phi_{\rm 1RSB}|_{{m_1}^*}=0$ with ${m_1}^*<1$.

In this regime
$$S^q_{\rm fp}(e)=y\,e+\Phi_{\rm 1RSB}(y,{m_1}^*)$$
 lies below the annealed entropy (Appendix~\ref{sec:E-prescription}).
In the language of random constraint satisfaction problems \cite{Krzakala07,Mezard09}, borrowed from the dynamical
and Kauzmann transitions of mean--field (1RSB) glasses, lowering the energy the fixed points first organize in clusters at
the \emph{clustering energy} $e_{\rm dyn}$, and the count condenses at the \emph{condensation energy} $e_K\le e_{\rm dyn}$. In the random
first--order scenario $e_K<e_{\rm dyn}$. In the continuous  framework of the SK model the two coincide, as we will see.

 Following the energy downwards, we ask four questions: (i) where the annealed entropy stops
being exact; (ii) where clusters appear; (iii) whether they condense at once or only at a lower energy, which decides the nature of
the transition; and (iv) where, below it, the quenched entropy vanishes, i.e.\ the $1$RSB estimate of the lowest energy of the
fixed points. The answers, here illustrated by solving the $1$RSB saddle--point equations 
(Appendix~{\ref{sec:E-1RSB}}), are compared at the end with the $1$RSB two--group complexity: they coincide with it, as they must by
Sec.~\ref{sec:2G-general}, which provides a stringent numerical check of the equivalence, while the exact answer is the
full RSB one.

\subsubsection{Where the annealed count fails: the Bray--Moore point}
The annealed solution is stable as long as the replicon eigenvalue of the Hessian of the annealed two--group
functional, Eq.~\eqref{eq:replicon} of Sec.~\ref{sec:2G-recap}, is positive. At $T=0$ the stability fields $u_i=s_ih_i\ge0$ are distributed as a unit Gaussian centred at $w=r+\frac y2$ and
truncated at $u=0$ (Eqs.~\eqref{eq:Sann-e}--\eqref{eq:ann-saddle}), and the condition $\Lambda_R=0$ reads
\begin{equation}
1=\frac{\langle u\rangle}{2}+\sqrt{{\rm Var}(u)+\frac{\langle u\rangle^2}{4}-1},
\qquad
\langle u\rangle=w+M(w),\quad{\rm Var}(u)=1-w\,M(w)-M(w)^2,
\end{equation}
with $M(w)=G(w)/H(-w)$. On the annealed saddle point $w=y+M(w)$ the radicand reduces to $\frac{y^2}{4}-k_A^2$, with
$k_A=M(w)=r-\frac y2$, and the
condition becomes a closed equation for $y$,
\begin{equation}
1=w-\frac y2+\sqrt{\frac{y^2}{4}-k_A^2},\qquad w=y+M(w),\qquad k_A=M(w),\qquad e^*=\frac{y^*}{2}-w^* .
\label{eq:BM}
\end{equation}
The square root is real only for $k_A\le y/2$, i.e.\ for $y\ge0.6239128085$; at higher energy the two replicon
eigenvalues are a complex pair and no instability can occur. The root coincides with the $T=0$ annealed stability point recalled in {Sec.~\ref{sec:2G-recap} and reported in Table~\ref{tab:f0}:}
\begin{eqnarray}
&&y^*=0.832067,\qquad 
    w^*=1.088166,\qquad 
k_A^*={0.256100}, \qquad
e^*=-0.672133,\qquad S^a_{\rm fp}(e^*)=0.125375.
\label{eq:BM-values}
\end{eqnarray}
The same point is found by linearising the $1$RSB saddle--point equations around the annealed solution (Appendix~\ref{sec:E-1RSB-SP-app}).
 The zero mode of the Hessian of the replicated action in the sector mixing $q_{ab}$,
$\qh_{ab}$ and $\frac12(r_{ab}+r_{ba})$ is the replicon of the two--group theory. Above $e^*$ the annealed solution is
locally stable. However, local stability alone might not exclude a clustered phase, in which a $q_1>0$ solution at $m_1=1$
coexists with it. This is the next issue.

\subsubsection{When the fixed points form clusters}
In random constraint satisfaction problems \cite{Monasson99,Mezard02,MezardZecchina02,Krzakala07,ZdeborovaKrzakala07,MontanariRTSemerjian08,Mezard09} and in mean--field structural glasses, the spherical $p$--spin model being the prototype \cite{Gardner85,Kirkpatrick87c,Kirkpatrick87b,Kirkpatrick87a,Crisanti92,Crisanti95}, clusters appear discontinuously, with a $q_1>0$ solution disconnected from $q_1=0$, at an energy $e_{\rm dyn}$ above both the condensation energy $e_K$ and the local instability, so that the replicon alone cannot detect them. The $1$RSB equations are the minimal global test of this random first--order (RFOT) scenario \cite{Kirkpatrick89,Lubchenko07,Cavagna09,BerthierBiroli11,PUZ}. If it is unstable, the fixed points of the SK model fall in a different class, with a continuous transition; the exact solution below the transition is then the full RSB one. In this case the $1$RSB values in the quenched regime are an approximation, but the onset and the order of the annealed/quenched transition are exact.
At $m_1=1$ the $1$RSB entropy expression equals the annealed one for every value of $(q_1,\qh_1,r_1)$ (Appendix~\ref{sec:E-1RSB-SP-app}), so a
$q_1>0$ solution at $m_1=1$ does not change the value of the entropy: it only signals that the fixed points are
organised in clusters. We search for it at every $y$ from a wide range of initial conditions, $q_1=0.05$--$0.9$.

In the annealed regime, $y<y^*$ ($e>e^*$), the only solution is $q_1=0$, the annealed one: no seed converges to anything
else, so there are no clusters, not even on a disconnected branch.
In the quenched regime, $y>y^*$ ($e<e^*$), there is exactly one $q_1>0$ solution; the $q_1=0$ solution still exists, but
its replicon is negative, so it is unstable. At $y=y^*$ the $q_1>0$ branch bifurcates continuously from $q_1=0$, with
$q_1\propto y-y^*$ (App.~\ref{sec:E-prescription}{, Table~\ref{tab:SI-onset}}): this is a continuous bifurcation, not the jump of the random first--order scenario.
On this branch $r_d=-e$, as on the annealed solution, again by the $m_1=1$ identity. 

Extrapolating $q_1\to0$,
$e_{\rm dyn}=e^*$ at $y=y^* $: the clustering energy coincides with the Bray--Moore point. This is not accidental: the linearisation of
the saddle--point equations around $q_1=0$ does not depend on $m_1$ at leading order ({Ref.~\cite{DeChiricoLeuzziCavity26}}), so the $q_1>0$
branch bifurcates from the annealed solution at the replicon zero for any block size, $m_1=1$ included.

\subsubsection{Clusters condense as soon as they appear: a continuous transition}
Whether the clusters are a harmless reorganisation ($e_K<e<e_{\rm dyn}$, annealed entropy still exact) or dominate the measure
($e<e_K$) is decided by the sign of $\partial_{m_1}\Phi_{\rm 1RSB}|_{m_1=1}=-s_{\rm cluster}(e,1)$, cf. Eq.~\eqref{eq:scluster-main}. It is positive along the whole branch (App.~\ref{sec:E-prescription}{, Table~\ref{tab:SI-onset}}), and near the onset
\begin{equation}
\partial_{m_1}\Phi_{\rm 1RSB}\big|_{m_1=1}\simeq0.0236\,q_1^3>0 .
\end{equation}
The number of clusters at $m_1=1$ would therefore be sub--exponential ($s_{\rm cluster}(e,1)<0$) as soon as the clusters
appear: there is no clustered window, and
$e_K=e_{\rm dyn}=e^*=-0.6721330$.

This is the second--order scenario, not the random--first--order one familiar from $p$--spin models and constraint
satisfaction problems, where a clustered window $e_K<e<e_{\rm dyn}$ separates the two energies. Accordingly, the block size
of the condensed branch, $m_1^*(y)$ from $\partial_{m_1}\Phi_{\rm 1RSB}=0$, vanishes at $y^*$,
  and the quenched
entropy leaves the annealed one continuously at $e^*$. The same happens to the quenched two--group complexity of the
marginal TAP states, which leaves the annealed one at the Bray--Moore point (Fig.~\ref{fig:Sigma_f}). A continuous onset with a
vanishing breakpoint is the signature of continuous replica symmetry breaking. As shown in previous sections,
 below $e^*$ the $1$RSB solution is the
first step of a Parisi function, which is why the full RSB solution of Secs.~\ref{part:2G}--\ref{sec:2G-Pankov} (Sec.~\ref{sec:2G-general}) is needed to obtain
$S^q_{\rm fp}(e)$ exactly.

\subsubsection{Down to the lowest fixed points: the two--group numbers}\label{sec:FP-zero}
Below $e^*$ the count follows the condensed branch $m_1=m_1^*(y)$. Since $\partial_{m_1}\Phi_{\rm 1RSB}=0$ there, the
Legendre structure survives, $\dd S^q_{\rm fp}/\dd e=y$; the block size grows from zero at $e^*$, reaches
$m_1^*\simeq0.23$ around $y\simeq1.5$--$2$ and then decreases, while $q_1$ grows towards $1$ (data in
App.~\ref{sec:E-prescription}). The quenched entropy lies below the annealed one at every $e<e^*$ and, within $1$RSB, vanishes at
$e_0=-0.765203$, $y_0=4.013301$, $m^*_{1,0}=0.156288$, $1-q_1=0.124723$.
None of this is new information: by Sec.~\ref{sec:2G-general} the replicated fixed--point entropy \emph{is} the replicated
two--group complexity at $T=0$, Ansatz by Ansatz, and at $1$RSB the two functionals are the same function under the map
$(l_{Q_1},k_A,k_{A_1},w_{C_1})\to(q_1,r_d,r_1,\qh_1)$, with the same block size $m_1$. Accordingly, the numbers reproduce the zero of the quenched $1$RSB two--group complexity at $T=0$ in the complete Ansatz
($f_0^{\rm 1RSB}$ of Table~\ref{tab:f0}) and the agreement extends to the whole curve \cite{DeChirico26}.

The exact answer is, therefore, already available: it is the full RSB two--group solution of
Secs.~\ref{part:2G}--\ref{sec:2G-Pankov}, Fig. \ref{fig:Sigma_f}, for which $S^q_{\rm fp}$ vanishes at the Parisi ground--state energy
$e_{\rm GS}=-0.76317$ (Table~\ref{tab:f0}). This is also the exact lowest energy of the fixed points, since the ground state
is stable under every single spin flip and is itself a fixed point. 

McKenna and Wu observe that the quenched complexity is bounded by the annealed one and may differ from it, leaving its
computation open \cite{McKennaWu26}. This section provides it at the physical level of rigor. The two coincide down to the
Bray--Moore point $e^*=-0.6721$, where the annealed solution becomes unstable because its replicon
vanishes. 
Below it the quenched entropy departs continuously from the annealed one and vanishes at
$e_0=-0.7652$ within $1$RSB, and at $e_{\rm GS}$ with full RSB. The lower edge $e_{\min}=-0.7907<e_{\rm GS}$, which the
rigorous annealed sublevel--set count shares, is therefore an artefact of the annealed average.

\subsection{At $T>0$: two different counts}
\label{sec:T-vs-TAP}
As we have just seen{,} at $T=0$ the fixed points of the spin--flip dynamics \eqref{eq:dyn} and the marginal states of the two--group count are
the same objects. At $T>0$ the count of the fixed points has two natural continuations, which answer different questions
and must not be confused (Table~\ref{tab:T-vs-TAP} for a summary; details in Appendix~\ref{sec:FP-T}).

\begin{figure}[t!]
\centering
\includegraphics[width=\textwidth]{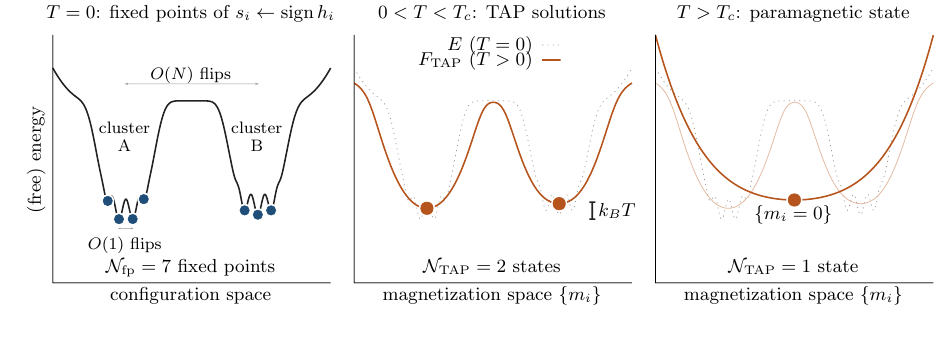}
\caption{Schematic picture of the reduction of the number of states with temperature. Left: at $T=0$ the energy
landscape has two clusters of shallow minima (dots), the fixed points of \eqref{eq:dyn}; minima in the same cluster
differ by one or a few spin flips, the clusters by $O(N)$ flips. Centre: at $0<T<T_c$ the barriers inside each cluster
are smaller than $k_BT$, the shallow minima merge with the saddles between them, and the TAP free energy (solid) has a
single minimum per cluster, so that $\mathcal N_{\rm TAP}<\mathcal N_{\rm fp}$. Right: {at $T_c$ also the clusters
merge, and for $T>T_c$ only the paramagnetic solution $m_i=0$ is left, with $\Sigma=0$}; the faint curve is the free energy of the
centre panel. In all panels the dotted line is the $T=0$ landscape. The curves are illustrative and not computed from
the SK model.}
\label{fig:TAP-merging}
\end{figure}
\begin{itemize}
\item \emph{Noise in the dynamics.} The spins are flipped stochastically and the objects that survive are the fixed
points of the deterministic map obeyed by the local magnetizations, the TAP equations {\eqref{eq:TAPeq}}. Each solution
is counted once, with the modulus of the Jacobian. The result is the complexity $\Sigma(T)$ of Sec.~\ref{part:2G}, which
\emph{decreases} with temperature, from $S_{\rm fp}$ at $T=0$ to zero at $T_c=1$.
\item \emph{Noise tolerance in the count.} The dynamics remains Eq. \eqref{eq:dyn}, the noiseless sign dynamics, and $T$ only fixes the
fraction $\epsilon$ of unstable spins that a configuration may have, with weight $e^{-\beta\epsilon N}$, as in Gibbs
learning {in machine learning, at training error $\epsilon$} \cite{Engel01}. 
The result is an entropy, the logarithm of a volume of spin
configurations, which \emph{increases} with temperature, from $S_{\rm fp}$ to $\ln2$, with no critical temperature.
\end{itemize}
The opposite trends have a simple origin (Fig.~\ref{fig:TAP-merging}). Thermal noise merges the shallow minima of a
cluster of fixed points, and the saddles between them, into a single TAP state, so that fewer states survive; noise
tolerance instead adds the configurations around and between the fixed points. 
The two measures coincide only at $T=0$. In particular, a count of configurations with a tolerance on
the number of unstable spins is \emph{not} a finite--temperature complexity: at $T>0$ only the two--group count of
Sec.~\ref{part:2G} counts states.
{We stress this point because it may be a source of confusion} \cite{Yamamura24}.

\begin{table}[t!]
\centering
\renewcommand{\arraystretch}{1.25}
\begin{tabular}{l|l|l}
\hline
\hline
 & TAP count, Eq.~\eqref{eq:TAPeq} & noisy configurations, App.~\ref{sec:T} \\
\hline
what is counted & solutions of the TAP equations (states) & spin configurations with unstable spins \\
role of $T$ & noise in the dynamics & noise tolerance (training error $\epsilon$) \\
variables & soft: $m_i\in [-1,1]$ & hard: $s_i=\pm1$ \\
stability condition & exact: $\delta(m_i-\tanh\beta\tilde h_i)$ & soft: $f_\beta(u_i)$ \\
Jacobian & $|\det|$, needed & none \\
quantity & complexity $\Sigma(T)$, $\Sigma(f)$ & entropy $\Phi(\beta)$, $s(\epsilon)$ \\
resolution / conjugate & $f$ / $\beta m$ & $\epsilon$ / $\beta$ \\
increasing $T$ & decreases, $\Sigma(T_c=1)=0$ & increases, $\Phi(\infty)=\ln2$ \\
replica structure & two groups (BRST breaking) & one group, $\theta\to f_\beta$ \\
$T=0$ & \multicolumn{2}{c}{$S_{\mathrm{fp}}$ (annealed exact $0.199228491$)} \\
\hline
\hline
\end{tabular}
\caption{The two finite-temperature counts. They coincide only at $T=0$. In the right column, $f_\beta(v)=e^{-\beta}+(1-e^{-\beta})\theta(v)$ is the weight of a spin of stability $v$: $1$ if it is stable, $e^{-\beta}$ if it is unstable.}
\label{tab:T-vs-TAP}
\end{table}

\section{Discussion and outlook}
\label{sec:PRX-disc}\label{sec:outlook}
{Marginal stability is one of the unifying themes of the physics of glasses and of high--dimensional
landscapes. It shapes the soft excitations, the avalanches and the pseudogaps of structural, spin and electron glasses
\cite{MuellerWyart15}, and in the SK model it shows up as the pseudogap of the local fields at the ground state \cite{pankov}
and as the scale--free avalanches of its zero--temperature dynamics \cite{Pazmandi99,LeDoussal10,Yan15}. It controls the
descent dynamics in the rough landscapes of inference and learning \cite{Ros19,Ros23,KentDobias24} and the equilibria of
large ecological communities \cite{Biroli18}, whose number has been computed with the same tools used for spin glasses
\cite{FyodorovKhoruzhenko16,RosGLV23}. In models with continuous variables the stationary points can be counted by the
Kac--Rice formula, rigorously for spherical spin glasses \cite{Auffinger13,AuffingerBenArous13}, also with a hierarchical
structure among the points \cite{KentDobias23} and conditioned on their marginality \cite{KentDobias24}; the long--time
dynamics has been related to the landscape through the threshold states in the pure spherical $p$--spin model
{\cite{Cugliandolo93,BenArous01aging,Sellke24,Crisanti03b}}. {In mixed spherical models, whose long--time dynamics is much richer
\cite{Folena20,Folena23,Citro25,Lang25,Lang26,Lang26b,Lang26c}, the only TAP complexity computed so far is the BRST--symmetric
one \cite{Crisanti04c,Crisanti06}; a two--group, BRST--broken count of the marginal states has only been set up
\cite{TesiAlessandra,TesiTiziana}, and carrying it out, to relate it to these off--equilibrium results, is a goal for future work.}

 In
the SK model the TAP states have been counted within the annealed approximation since 1980 \cite{Bray80,TanakaEdwards80}. Even zero--temperature quenches, however, stop well below the Bray--Moore point \cite{Erba24} where the annealed count fails. 
The part of the landscape in which the dynamics lives has therefore remained uncharted up to now. 
This is the focus of the present work: the
quenched count of the marginal states of SK at every free energy in its stable replica symmetry breaking Ansatz (the one with infinite breakings), its relation with equilibrium and its scaling {near} the ground state, so that a well-founded relationship can be set and analysed between
 the count of the configurations in energy and the excited configurations above the ground-state where the zero--temperature dynamics {stops} \cite{DeChiricoLeuzziCavity26}.

In this work we aimed at closing some open issues to provide a complete correct scenario for the SK model and, in general, for any full-marginal complex system. 
The annealed count of Bray and Moore predicts TAP states below the equilibrium free energy
\cite{Bray80,Crisanti03c}; 
the BRST--symmetric quenched count of strict minima has a negative replicon at every free energy but its end point \cite{CrisantiLeuzziParisiRizzo04,Crisanti04a}; 
the BRST--broken, two--group count of marginal states
\cite{Parisi95c,Aspelmeier04,Parisi04b,Mueller06} had been solved only at the annealed level and with one step of replica
symmetry breaking among the states \cite{DeChirico26} but the merging to the Parisi equilibrium and the low energy scaling behavior {were} not yet  determined. 

{In a nutshell, we basically addressed four questions.} 
The first question was whether a consistent count exists down to
equilibrium, i.e., whether the complexity vanishes exactly at the Parisi free energy. 
The second was whether the low--lying
states are marginal all the way down, and with how many flat directions. 
The third was how the count approaches the ground
state at $T=0${, where the flat direction of a marginal state is no longer a continuous deformation that thermal
fluctuations can follow, but a direction of single, or $O(1)$, spin flips of vanishing cost, along which the zero--temperature
dynamics stops}. Our fourth question was whether the count of TAP states, a static object, is the count of the configurations at which
a dynamics can stop.

The quenched full RSB  resolution of the two--group equations presented here was the tool which allowed us to  answer these questions.
 
{(i)} The zero $f_0$ of the complexity moves {up}
as the order of replica symmetry breaking among the states is increased,}
\begin{equation}
 f_0^{\rm ann} \;<\; f_0^{\rm 1RSB} \;<\; f_0^{r{\rm RSB}} \;
 \xrightarrow[r\to\infty]{}\; f_0^{\rm FRSB} = f_{\rm eq},
 \label{eq:interpolation}
\end{equation}
and in the full RSB limit it reaches the equilibrium free energy exactly, at all {temperatures} (Table~\ref{tab:f0}{; Sec.~\ref{part:2G}}). 
There the two--group solution merges continuously with Parisi's: the parameters $A$, $C$,
$a$, $c$ and the diagonal gap  $Q-q(1)$ vanish at $m_0=x(q_{\rm EA})$, the breakpoint of the equilibrium Parisi function. There is thus no interval of free
energies above $f_{\rm eq}$ devoid of states, and the long--standing inconsistency of the annealed over-count is resolved.

{(ii)} Since the isolated eigenvalue of the TAP Hessian vanishes at every stationary point of the two--group action, 
the dominant states have exactly one flat direction at every
free energy {(Sec.~\ref{part:2G})}. The equilibrium states are the end point of this family, reached as the soft mode becomes orthogonal to the
magnetization, $\gamma\to\pi/2$, cf. Eq.~\eqref{eq:gamma}, Fig.~\ref{fig:gamma_allT}: this is how a state can be at the same time marginal and an
equilibrium global minimum of the landscape. 

We notice that a different notion of marginality, i.e., a gapless bulk of the Hessian, characterizes the ground states of spherical
spin glasses, where it is equivalent to full RSB near overlap one \cite{Sellke25}. The states counted here in an Ising system have an isolated
zero mode below a gapped bulk, and the two notions meet only at the equilibrium end point, where the band edge of the  spectrum of the bulk free energy Hessian $\mathsf B$, cf. Eq. \eqref{eq:HessTAP}, of the Parisi
states touches zero \cite{Plefka82,Plefka02}.

{(iii)} At zero temperature the complexity vanishes exactly at the Parisi FRSB ground--state energy. We derived the scaling law $\Sigma\simeq0.67\,(e-e_{\rm GS})^{2/3}$ for $e\gtrsim e_{\rm GS}$ 
(Eq.~\eqref{eq:AB-scaling}), with  slope $y=d\Sigma/d e=0.446\, (e-e_{\rm GS})^{-1/3}$, {diverging} at the ground state, so that marginal states exist arbitrarily close to the ground state. Their
approach to it is a scaling regime of its own {(Sec.~\ref{sec:2G-Pankov})}. {It is} distinct from and complementary to Pankov's description of the ground state \cite{pankov}. 

We also determined that the excited marginal states  keep a finite density $P(0)=k_A/2\propto(e-e_{\rm GS})^{1/3}$ of spins with vanishing
field, fixed by the exact identity {$k_A=2P(0)$}.
 {At $T=0$ the count has no Jacobian: the factor $|\det\partial\partial F_{\rm TAP}|$
reduces to one on all the frozen spins, and the isolated zero eigenvalue survives only through the spins of vanishing
stability, whose density $P(0)=k_A/2$ is the amplitude $k_A=\lim_{T\to0}A/T$ of the soft mode and enters the count through
the edge of the stability constraints (Sec.~\ref{sec:2G-general}).} 
The pseudogap of the local fields {of the typical states} opens only at the ground state.
In the light of this finding, it {would be} interesting to 
further investigate what are the pseudogapped fixed points reached by the dynamics at higher energies reported in Refs. \cite{Pazmandi99,Yan15}.  

{(iv)} The answer to the fourth question is that at $T=0$ the energy--resolved count of the fixed points of the single--spin--flip
dynamics and the two--group complexity are the same replicated action, for every replica Ansatz {(Sec.~\ref{part:FP})}, so that the full RSB
solution gives the exact number of fixed points at every energy. The annealed level is the count of Tanaka and Edwards
\cite{TanakaEdwards80}, recently proven rigorously in this framework within large deviations theory \cite{McKennaWu26}. The fixed--point language adds a picture of how the dynamical 
fixed points are organized: they cluster {\em and} condense at the same energy, the Bray--Moore point where the annealed solution
becomes unstable, through a continuous transition. This differs from the random first--order scenario of the $p$--spin
models and of random constraint satisfaction problems, where clustering precedes condensation \cite{Krzakala07}. 
At $T>0$
the correspondence breaks down {(Sec.~\ref{sec:T-vs-TAP})}: counting the TAP states, i.e.,  noise in the dynamics, and counting configurations with a
fraction of unstable spins, i.e., tolerating an error in the count, become two complementary generalizations; only the former
counts states.

Marginality at every level has consequences for algorithms and dynamics. Exponentially many states with a flat direction at
each level suggest that the SK landscape has no overlap gap at any energy down to the ground state, which sets SK apart from
the $p$--spin models with $p>2$ and from random constraint satisfaction problems, where an overlap gap obstructs a whole
class of algorithms \cite{AchlioptasCoja08,GamarnikJagannath21,Gamarnik21,HuangSellke22}.

 For SK the absence of an overlap
gap is the assumption under which incremental approximate message passing reaches $e_{\rm GS}+\delta e$ for any $\delta e>0$
in polynomial time \cite{Montanari19,ElAlaoui21}, and we believe that  the present results provide its landscape counterpart: within $\delta e$
of the ground state there are $e^{N\Sigma}$ marginal states, with $\Sigma\simeq0.67\,(\delta e)^{2/3}$, each connected to nearby
ones along its flat direction. 

This is a consistency condition that can be tested. 
{Whether the configurations reached by message passing near the ground state are typical marginal states
might be checked, for instance by comparing their density of small local fields with $P(0)\simeq0.118/y$.}

In the same landscape the obstacles met by the dynamics are not barriers between
distant clusters but the marginality of the states themselves, which may be the landscape origin of the absence of a
threshold attractor in SK quenches \cite{Erba24} and of the strong ergodicity breaking of its aging \cite{Bernaschi20}.
The quenched complexity, through its dependence on the Monasson $m$ parameter, conjugated to the (free) energy level, also provides the weights of the states that dominate at any level. This is a necessary input for the dynamics of this kind of landscape.
 Its single--instance, finite--$N$ counterpart and its
direct comparison with dynamical quenches on the same coupling realization are the subject of the current investigation \cite{DeChiricoLeuzziCavity26}.

Several problems remain open in SK itself. Whether the marginal states are actually connected, and by which barriers, calls
for the count of the saddles that join them and of pairs of states at given overlap, along the lines of the constrained
complexities of spherical models \cite{Ros19,KentDobias24}; this would turn the absence of an overlap gap from a reasonable conjecture  into a
landscape statement. The fluctuation spectrum around the quenched two--group saddle point would identify the marginal
manifold of the counting theory itself. The extension to a magnetic field, across the de Almeida--Thouless line, and the
comparison with the quenched superspace Kac--Rice formulation announced in Ref.~\cite{KentDobias26}, which provides an
independent route to the BRST--broken count, are natural next steps. On the mathematical side, the annealed fixed--point
count is now rigorous \cite{McKennaWu26}, while the quenched count, the equality of its zero with the Parisi ground
state and the scaling law {at} low energies are open to rigorous demonstration.

We would like to stress that the tools developed here apply beyond SK. The two--group Ansatz with full RSB among the states, together with the
pseudo--spectral solution of the coupled Parisi equations, can be used for the Ising $p$--spin model, whose low--lying states
are Gardner--like \cite{Gardner85} at low and zero temperature, and where a BRST--symmetric and a BRST--broken complexity coexist between the dynamic and
the static transition \cite{Crisanti05}. A quenched two-group full RSB analysis should decide where, along the free--energy axis, the marginal states give way to
stable {ones}, since, in this model, it is not known whether marginality  persists down to equilibrium. 
Our methods apply, as well, to the models
with mixed one--step and full RSB phases \cite{Crisanti04c,Crisanti06,Crisanti07b,TesiAlessandra,TesiTiziana}.

 The
energy--resolved count of the fixed points, with the exact reduction of the reaction field, applies to any threshold dynamics
with symmetric couplings: associative memories{, spin systems in random fields \cite{Pazmandi99}, local optima of
pairwise combinatorial problems such as max--cut with random weights \cite{AngelBubeckPeresWei17}, and} diluted graphs. For
nonsymmetric couplings the energy resolution is lost but the count of the fixed points remains, as for random neural
networks \cite{Sompolinsky88,Wainrib13} and ecological equilibria \cite{FyodorovKhoruzhenko16,RosGLV23}, where the reaction
field would scale with the degree of symmetry of the couplings. The scaling analysis of the excited states near the ground
state can be carried over to other full RSB problems, such as the spherical models whose ground states are reached by
algorithms following the Parisi construction \cite{Subag21}. Finally, the distinction between counting states and counting
configurations with a tolerance is relevant wherever a temperature is used to count solutions, as in Gibbs learning
\cite{Engel01}.

\begin{acknowledgments}
We are grateful for stimulating discussions with Y. V. Fyodorov, T. Rizzo and F. Zamponi. This study was conducted using the DARIAH HPC cluster at CNR-NANOTEC (Lecce, Italy), funded by the ``MUR PON Ricerca e Innovazione 2014-2020'' project, code PIR01\_00022 and H2IOSC Project - Humanities and cultural Heritage Italian Open Science Cloud funded by the European Union - NextGenerationEU - NRRP M4C2 - Project code IR0000029. TdC acknowledges funding from the European Innovation Council (EIC) Pathfinder Programme in the frame of the European Union's Horizon Europe initiative, through project ``Quantum Optical Networks based on Exciton-polaritons'' (Q-ONE).
\end{acknowledgments}

\clearpage
\appendix
\begin{center}\Large\bf 
Appendices
\end{center}

\section{Two--group full RSB complexity}
\label{app:2G-group}
In this appendix we derive the two--group FRSB equations of Sec.~\ref{sec:2G-FRSB} and their zero--temperature limit (Sec.~\ref{app:FRSB}), we define a reduced Ansatz (Sec.~\ref{app:FRSB_red}) for faster computation, and we describe the numerical methods employed in the resolution of the system of Parisi's partial differential equations (Sec.~\ref{app:FRSB_num}). As an illustration we analyze the solution at $T=0.2$ (Sec.~\ref{app:SI-FRSB-details}).

\subsection{The quenched two-group FRSB solution}
\label{app:FRSB}
\subsubsection{Free energy functional and Parisi equation}
We derive here Eqs.~(\ref{eq:Phi2G})--(\ref{eq:f2G}). {The derivation of the two--group replicated free energy~(\ref{eq:calF}) from $\overline{Z_J^{mn}}$, of the Ansatz~({\ref{eq:mathQel}}) and of the representation of the single-site term in terms of the local field is given in detail in the Supplemental Material of Ref.~\cite{DeChirico26} (see also Ref.~\cite{Mueller06}); here we extend it to a full RSB structure among the states.} 
{We recall the replicated free energy, Eq.~(\ref{eq:Phi2G}),
\begin{align*}
-\beta m\Phi_{2G}={}&\beta\phi(0,\boldsymbol 0)+\frac{\beta^2}{4}m(1-Q)^2-\beta^2A(1-Q)\\
&-\beta^2\psi(Q,A,C,m)+\beta^2\!\int_0^1\!\psi(q(x),a(x),c(x),m)\,dx ,
\end{align*}
with} the abbreviation 
$$\psi(q,a,c,m)\equiv\frac12\left[a^2+qc+2m\,qa+\frac{m^2q^2}{2}\right].$$

The function $\phi(x,\boldsymbol y)$ is the free energy of a single site at level $x$ of the Parisi hierarchy: $x\in[0,1]$ is the continuous index that, for $n\to0$, replaces the block sizes of the hierarchical matrices. The fields $\boldsymbol y=(y_1,y_2)$  act  on the site at  level $x$: $y_1$ shifts the local field $h$ and $y_2$ the field $z$ coupled to the soft mode, the fluctuations of the fields at the levels $x'>x$ having been integrated out.

 At $x=1$, $\phi$ is the free energy of one group, i.e.\ of the $m$ real replicas constrained in the same state. The parameter  $m$ itself is a real positive number, fixed by $y=\beta m=d\Sigma/df$. 
 
 The trace term  of the 2G replicated free energy, Eq.~\eqref{eq:calF},
{\begin{equation*}
 \mathcal{F}[\mathcal{Q}] = \frac{1}{n}\ln
 {\Tr}_{s}\, e^{\frac{\beta^2}{2}\sum_{ab}^{1,n}\sum_{ij}^{\pm}
 s_a^i \mathcal{Q}^{ij}_{ab} s_b^j}
 + \frac{\beta^2}{4}\Bigl( m - \frac{1}{n}\Tr \mathcal{Q}^2 \Bigr),
\end{equation*}
}is
\begin{equation}
e^{n\beta\phi_m}=\mathbb E_{\{h_a,z_a\}}\prod_a g(h_a,z_a),\qquad
g(h,z)=(2\cosh\beta h)^m e^{\beta z\tanh\beta h},
\end{equation}
where the distribution of the fields $(h_a,z_a)$ is a multivariate Gaussian with zero mean and covariance composed by
$$\mathbb E\,[h_ah_b]=Q_{ab}\quad , \quad \mathbb E\,[h_az_b]=A_{ab}\quad , \quad \mathbb E\,[z_az_b]=C_{ab}$$
and $\beta\phi_m\to\beta\phi(0,\boldsymbol 0)$ for $n\to0$.
Each group of replicas represents a state, and in Parisi's Ansatz the local field in a state
splits into two independent components: a component $\boldsymbol y=(y_1,y_2)$, shared with
the neighbouring states, i.e., common to all the groups of the same $x$, and a
state-specific component $\boldsymbol\xi=(\xi_1,\xi_2)$,
\begin{equation}
h=y_1+\xi_1,\qquad z=y_2+\xi_2 .
\end{equation}
Since the groups for $x\to 1$ have covariance $(q(1),a(1),c(1))$, while the
self-covariance is $(Q,A,C)$, the state-specific component has {the covariance $\mathbbold\Delta$ of the jumps, Eq.~(\ref{eq:Delta-cov}).}
At $x=1$  only $\boldsymbol\xi$ is left to be integrated,
which gives the boundary condition in (\ref{eq:bc2G}){,
\begin{equation*}
\beta\phi(1,\boldsymbol y)=\ln\mathbb E_{\boldsymbol\xi}\,\left[
g(y_1+\xi_1,\,y_2+\xi_2)\right],\qquad
P(\boldsymbol \xi) = \mathcal N(\boldsymbol \xi; 0,\mathbbold \Delta).
\end{equation*}
}
Moving up the hierarchy, that is decreasing $x$, infinitesimally, the field common to
the larger $x$ splits in turn into the field common to the smaller $x$ and a Gaussian
increment $d\boldsymbol\xi\sim\mathcal N(0,dM)$, with
$$dM=\begin{pmatrix}dq&da\\ da&dc\end{pmatrix}$$
and 
\begin{equation}
e^{\beta x\,\phi(x-dx,\boldsymbol y)}=\mathbb E_{d\boldsymbol\xi}\;
e^{\beta x\,\phi(x,\boldsymbol y+d\boldsymbol\xi)} .
\label{recursion}
\end{equation}
The weight is $\beta x$. Starting from $\boldsymbol y=0$ at $x=0$, where $q(0)=a(0)=c(0)=0$, the
recursion yields $\phi(0,\boldsymbol 0)$.

Expanding the recursion~(\ref{recursion}) to first order in $dx$, with
$\dot q(x)\equiv dq/dx$, $\dot a(x)\equiv da/dx$, $\dot c(x)\equiv dc/dx$, one finds the
two-group Parisi equation~(\ref{eq:Parisi2G_full}), i.e. its compact
form~(\ref{eq:Parisi2G}), to be integrated from $x=1$, with the boundary
condition~(\ref{eq:bc2G}), down to $x=0$.

For $\dot a(x)=\dot c(x)=0$ and a single field the 2G partial differential equation reduces to Parisi's equation,
$$\dot\phi=-\frac{\dot q(x)}{2}\big[\phi''+\beta x\,\phi'^2\big].$$
The weight $\beta x$, without a factor $m$, can be checked in the limit
$a=c=A=C=0${, where $g(h,z)=(2\cosh\beta h)^m$ and $\psi=m^2q^2/4$}: the {two--group} functional{, Eq.~(\ref{eq:Phi2G}) with $\phi(0,\boldsymbol 0)$ given by Eqs.~(\ref{eq:Parisi2G}) and~(\ref{eq:bc2G}),} then reduces to the one-group Parisi functional {of the SK model for the $nm$ replicas \cite{Parisi79,Parisi80},
\begin{equation*}
-\beta m\Phi_{2G}=m\Big\{\frac{\beta^2}{4}\Big[1-2q_{1G}(1)+\int_0^1\!q_{1G}^2(x')\,dx'\Big]+\beta\phi_{1G}(0,0)\Big\},
\end{equation*}
\begin{equation*}
\frac{\partial\phi_{1G}}{\partial x'}=-\frac{\dot q_{1G}(x')}{2}\Big[\phi_{1G}''+\beta x'\,\phi_{1G}'^2\Big],\qquad
\beta\phi_{1G}(1,y)=\ln 2\cosh\beta y,
\end{equation*}
}with
$q_{1G}(x')=q(x'/m)$ for $x'<m$ and $q_{1G}=Q$ for $x'>m$ {(the $m$ replicas of a group form the innermost Parisi blocks, of size $m$ and overlap $Q$). Indeed, $\frac{\beta^2}{4}m\big[1-2Q+(1-m)Q^2+m\int_0^1q^2dx\big]$ coincides with the non-$\phi$ terms of Eq.~(\ref{eq:Phi2G}), the jump of $q_{1G}$ from $q(1)$ to $Q$ at $x'=m$ gives $m\,\phi_{1G}(m^-,y)=\phi(1,y)$ of Eq.~(\ref{eq:bc2G}),} and with
$\phi=m\,\phi_{1G}$, $x'=mx$, Parisi's equation for $\phi_{1G}$ becomes
Eq.~(\ref{eq:Parisi2G}).

The boundary condition~{(\ref{eq:bc2G})} is a two-dimensional Gaussian average, but since
$g(h,z)$ in Eq.~(\ref{eq:bc2G}) depends on $z$ only
through an exponential, the integral over $z$ can be done analytically. {The state-specific fields
$\boldsymbol\xi=(\xi_1,\xi_2)$ have the covariance matrix of Eq.~(\ref{eq:Delta-cov}),
\begin{equation*}
\mathbbold \Delta=\left(\begin{matrix}\Delta q&\Delta a\\ \Delta a&\Delta c\end{matrix}\right),
\qquad \Delta q=Q-q(1),\quad \Delta a=A-a(1),\quad \Delta c=C-c(1).
\end{equation*}}
Given $\xi_1$, the
component $\xi_2$ is Gaussian with mean $(\Delta a/\Delta q)\,\xi_1$ and variance
\begin{equation}
s^2=\Delta c-\frac{\Delta a^2}{\Delta q}=\frac{\det{\mathbbold\Delta}}{\Delta q},
\end{equation}
so that at fixed $h=y_1+\xi_1$ the field $z=y_2+\xi_2$ has mean
$$\mu_z=y_2+\frac{\Delta a}{\Delta q}(h-y_1).$$ 
The Gaussian integral over $z$ then gives
\begin{align}
\beta\phi(1,\boldsymbol y)=\ln\int dh\;&\mathcal N(h;y_1,\Delta q)\,(2\cosh\beta h)^m \, \times \nonumber \\
&\times \exp\Big\{\beta \tanh\beta h\,\mu_z+\frac{\beta^2}{2}\,s^2\tanh^2\beta h\Big\},
\label{boundary_h}
\end{align}
where $\mathcal N(h;y_1,\Delta q)$ is the Gaussian density of mean $y_1$ and variance
$\Delta q${, and $\tanh\beta h$ is the coefficient of $\beta z$ in the exponent of $g(h,z)=(2\cosh\beta h)^m\,e^{\beta z\tanh\beta h}$, Eq.~(\ref{eq:bc2G})}. Since $|\tanh\beta h|\le1$, Eq.~(\ref{boundary_h}) is finite and analytic in $s^2$ for
either sign, and we use it as the definition also for $s^2<0$.

{ The same integration gives the local average of Eq.~(\ref{eq:avh}). The local average of
a function $O(h,z)$ is taken with the normalized integrand of Eq.~(\ref{eq:bc2G}) as weight,
\begin{equation*}
\avh{O}=\frac{\int dh\,dz\;\mathcal N\big((h,z);\boldsymbol y,\mathbbold\Delta\big)\,g(h,z)\,O(h,z)}
{\int dh\,dz\;\mathcal N\big((h,z);\boldsymbol y,\mathbbold\Delta\big)\,g(h,z)},\qquad g(h,z)=(2\cosh\beta h)^m\,e^{\beta z\tanh\beta h}.
\end{equation*}
The bivariate Gaussian factorizes into the marginal of $h$ and the conditional Gaussian of $z$ at fixed $h$,
$\mathcal N\big((h,z);\boldsymbol y,\mathbbold\Delta\big)=\mathcal N(h;y_1,\Delta q)\,\mathcal N(z;\mu_z,s^2)$. Completing the square, shortening $t=\tanh\beta h$,
\begin{equation*}
\mathcal N(z;\mu_z,s^2)\,e^{\beta tz}=e^{\beta t\mu_z+\frac{\beta^2}{2}s^2t^2}\;\mathcal N(z;z_1,s^2),\qquad z_1=\mu_z+\beta t\,s^2:
\end{equation*}
the tilt $e^{\beta tz}$ gives a factor that depends only on $h$ and shifts the mean of $z$ by $\beta ts^2$. With $z=z_1+s\zeta$,
$\zeta$ a unit Gaussian of measure $D\zeta$, the integral over $z$ at fixed $h$ is
\begin{equation*}
\int dz\,\mathcal N(z;\mu_z,s^2)\,e^{\beta tz}\,O(h,z)=e^{\beta t\mu_z+\frac{\beta^2}{2}s^2t^2}\int D\zeta\;O(h,z_1+s\zeta),
\end{equation*}
and, since $\int D\zeta=1$ in the denominator, Eq.~(\ref{eq:avh}) follows,
\begin{equation}
\avh{O}=\frac{\int dh\,\mathcal N(h;y_1,\Delta q)\,(2\cosh\beta h)^m\,e^{\beta t\mu_z+\frac{\beta^2}2s^2t^2}
\int D\zeta\,O(h,z_1+s\zeta)}
{\int dh\,\mathcal N(h;y_1,\Delta q)\,(2\cosh\beta h)^m\,e^{\beta t\mu_z+\frac{\beta^2}2s^2t^2}} ,
\label{app:avh}
\end{equation}
whose denominator is $e^{\beta\phi(1,\boldsymbol y)}$, Eq.~(\ref{boundary_h}). For the soft mode $\delta m=\beta(1-t^2)z$, linear in
$z$, $\int D\zeta\,\zeta=0$ and $\int D\zeta\,(z_1+s\zeta)^2=z_1^2+s^2$ give
\begin{equation}
\avh{\delta m}=\avh{\beta(1-t^2)\,z_1},\qquad \avh{\delta m^2}=\avh{\beta^2(1-t^2)^2\,(z_1^2+s^2)} .
{\label{app:dm-moments}}
\end{equation}
All the steps are Gaussian identities analytic in $s^2$, so that these expressions hold also for $s^2<0$.}

\subsubsection{Saddle point equations}
{Before the integration over $z$, the integrand of Eq.~(\ref{eq:bc2G}) defines the normalized distribution of
the fields $(h,z)$ of a state at fixed $\boldsymbol y$,
\begin{equation*}
\mathcal P (h,z|\boldsymbol y)=e^{-\beta\phi(1,\boldsymbol y)}\,\mathcal N(h;y_1,\Delta q)\,\mathcal N(z;\mu_z,s^2)\,(2\cosh\beta h)^m\,e^{\beta tz},
\end{equation*}
where $\mathcal N(h;y_1,\Delta q)\,\mathcal N(z;\mu_z,s^2)$ is the Gaussian density of $(h,z)$, of covariance $\mathbbold\Delta$, written as
the marginal of $h$ times the conditional density of $z$. {By the completion of the square above,}
the distribution factorizes as $\mathcal P(h,z|\boldsymbol y)=P(h|\boldsymbol y)\,\mathcal N(z;z_1,s^2)$, with the marginal
\begin{equation*}
P(h|\boldsymbol y)=e^{-\beta\phi(1,\boldsymbol y)}\,\mathcal N(h;y_1,\Delta q)\,(2\cosh\beta h)^m\,
\exp\Big\{\beta t\,\mu_z+\frac{\beta^2}{2}\,s^2t^2\Big\},
\end{equation*}
the normalized integrand in $h$ of Eq.~(\ref{boundary_h}), whose normalization is Eq.~(\ref{boundary_h}) itself. As in
Eq.~\eqref{eq:avh}, we denote by $\avh{\cdot}$ the average over $P(h|\boldsymbol y)$, at fixed $\boldsymbol y$.
At fixed $h$,} the weight
$e^{\beta tz}$ shifts the Gaussian distribution of $z$ without changing its variance, so
that $z$ has mean $z_1$ and variance $s^2${, and the moments of the soft mode $\delta m\equiv\beta(1-t^2)z$ are those of Eq.~\eqref{app:dm-moments}}.
Finally, since in Eq.~(\ref{eq:bc2G}) $\boldsymbol y$ only enters as the argument of $g$, the
gradients $m_i\equiv\partial\phi/\partial y_i$ at the boundary are
$\beta m_i=\avh{\partial_i\ln g}$, i.e.
\begin{equation}
m_1(1,\boldsymbol y)=m\,\avh{t}+\avh{\delta m},
\qquad
m_2(1,\boldsymbol y)=\avh{t};
\label{gradients_boundary}
\end{equation}
$m_2$ is the local magnetization and $m_1-m\,m_2$ the local soft mode, averaged over the
state-specific component $\boldsymbol\xi$.

{The gradients $m_i(x,\boldsymbol y)$, obtained by differentiating Eq.~\eqref{eq:Parisi2G} with respect to $y_i$,
obey Eq.~\eqref{eq:flow-m-main},
\begin{equation*}
\partial_x m_i=-\tfrac12\,\mathrm{Tr}\big(D\,\nabla\nabla m_i\big)-\beta x\,(D\boldsymbol m)\cdot\nabla m_i ,
\end{equation*}
integrated from $x=1$, with the boundary values~(\ref{gradients_boundary}), down to $x=0$, while the distribution
$P(x,\boldsymbol y)$ of the common field at scale $x$ obeys the forward equation~\eqref{eq:flow-P-main},
\begin{equation*}
\partial_x P=\tfrac12\,\mathrm{Tr}\big(D\,\nabla\nabla P\big)-\beta x\,\nabla\cdot\big(P\,D\boldsymbol m\big),\qquad
P(0,\boldsymbol y)=\delta(\boldsymbol y),
\end{equation*}
with $D=dM/dx$ the matrix of Eq.~\eqref{eq:Parisi2G} and $M(x)=\big(\begin{smallmatrix}q(x)&a(x)\\a(x)&c(x)\end{smallmatrix}\big)$.

The first term, $\tfrac12\mathrm{Tr}(D\,\nabla\nabla P)$, describes the spreading of $P$ by the Gaussian increments
$d\boldsymbol\xi$, of covariance $D\,dx$; alone, it would give $P(x)=\mathcal N(0,M(x))$. 

The second term,
$-\beta x\,\nabla\cdot(P\,D\boldsymbol m)$, comes from the weight $e^{\beta x\phi}$ of the blocks, which tilts each increment
and shifts its mean by $\beta x\,D\boldsymbol m\,dx$: the common field is thus also transported with velocity
$\beta x\,D\boldsymbol m$. Since $\boldsymbol m$ is a nonlinear function of $\boldsymbol y$,
this drift makes $P$ non-Gaussian; as $m_1$ is odd and increasing in $y_1$, it pushes the
field away from $y_1=0$, which is the origin of the pseudo-gap.}

We denote by $\avyx{\cdot}=\int d\boldsymbol y\,P(x,\boldsymbol y)\,(\cdot)$ the average
over the common field at scale $x$, and by $\avy{\cdot}\equiv\langle\cdot\rangle_{\boldsymbol y,1}$
the one at $x=1$, so that $\avy{\avh{\cdot}}$ is the full average over the states; {for step functions $\avy{\cdot}$ reduces to the average over the frozen field of the $1$RSB theory~\cite{DeChirico26}. Stationarity with respect to $q(x)$, $a(x)$, $c(x)$ and to the diagonal values gives Eqs.~\eqref{eq:stat2G} and~\eqref{eq:stat-diag-main}, derived in Sec.~\ref{app:FRSB_stat}.}
In particular, the jumps are $\Delta q=\avy{\avh{t^2}-\avh{t}^2}$, the variance of the
magnetization inside a state.

{The flow equations~(\ref{eq:Parisi2G}) for $\phi$ and~(\ref{eq:flow-P-main}) for $P$ give, integrating by parts
in $\boldsymbol y$ the two terms of $\partial_xP$ and using $\nabla\phi=\boldsymbol m$,
\begin{equation*}
\frac{d}{dx}\avyx{\phi}=\Big\langle\partial_x\phi+\tfrac12\,\mathrm{Tr}\big(D\,\nabla\nabla\phi\big)+\beta x\,(D\boldsymbol m)\cdot\nabla\phi\Big\rangle_{\boldsymbol y,x}
=\Big\langle-\frac{\beta x}{2}\,\boldsymbol m\cdot D\,\boldsymbol m+\beta x\,\boldsymbol m\cdot D\,\boldsymbol m\Big\rangle_{\boldsymbol y,x}
=\frac{\beta x}{2}\avyx{\boldsymbol m\cdot D\,\boldsymbol m}.
\end{equation*}
We integrate from $x=0$ to $x=1$. At $x=0$, $P(0,\boldsymbol y)=\delta(\boldsymbol y)$: the common field $\boldsymbol y(x)$ is the sum of
the increments $d\boldsymbol\xi$ accumulated between $0$ and $x$, of covariance $M(x)-M(0)$, and in zero external field
$M(0)=0$, so that at the root of the hierarchy, common to all states, there is no field and $\langle\phi(0,\boldsymbol y)\rangle_{\boldsymbol y,0}=\phi(0,\boldsymbol 0)$.
Hence}
\begin{equation}
\beta\phi(0,\boldsymbol 0)=\avy{\beta\phi(1,\boldsymbol y)}
-\frac{\beta^2}{2}\int_0^1x\,\avyx{\boldsymbol m\cdot D\,\boldsymbol m}\,dx ,
\end{equation}
and Eqs.~(\ref{eq:stat2G}) give
$\avyx{\boldsymbol m\cdot D\,\boldsymbol m}=2\,d\psi(q(x),a(x),c(x),m)/dx$. Integrating by parts,
\begin{equation}
\beta\phi(0,\boldsymbol 0)=\avy{\beta\phi(1,\boldsymbol y)}
-\beta^2\Big[\psi(q_1,a_1,c_1,m)-\int_0^1\psi(q(x),a(x),c(x),m)\,dx\Big],
\end{equation}
{which generalizes the corresponding relation of the $1$RSB theory~\cite{DeChirico26}.}
Inserted in Eq.~(\ref{eq:Phi2G}), it gives Eq.~(\ref{eq:Phisol2G}) for the total two-group free energy.
The free energy of the states, $f=\partial(m\Phi_{2G})/\partial m$, is the explicit
derivative with respect to $m$ of the functional~(\ref{eq:Phi2G}), which is stationary with
respect to all the order parameters. The parameter $m$ does not enter the flow
equation~{(\ref{eq:Parisi2G})}, but only the boundary condition, through $(2\cosh\beta h)^m$,
and the function $\psi$. Since the variation of $\phi(1,\boldsymbol y)$ propagates to
$\phi(0,\boldsymbol 0)$ with weight $P(1,\boldsymbol y)$,
\begin{equation}
\frac{\partial\,\beta\phi(0,\boldsymbol 0)}{\partial m}
=\avy{\frac{\partial\,\beta\phi(1,\boldsymbol y)}{\partial m}}
=\avy{\avh{\ln2\cosh\beta h}},
\end{equation}
and, with $\partial_m\psi(q,a,c,m)=q\,a+m\,q^2/2$, one obtains Eq.~(\ref{eq:f2G}) for the state free energy $f$. 
The
expression~(\ref{eq:Phisol2G}) coincides with Eq.~(\ref{eq:Phi2G}) on the solution, but it is
not stationary with respect to $q(x)$, $a(x)$, $c(x)$, so that its explicit derivative in $m$
does not give $f$. The complexity is then $\Sigma=\beta m\,(f-\Phi_{2G})$.

For step functions, $q,a,c$ equal to $Q_1,A_1,C_1$ for {$x$ above a breakpoint $x_1$ and zero elsewhere, $\int_0^1\psi\,dx=(1-x_1)\,\psi(Q_1,A_1,C_1,m)$, and Eqs.~(\ref{eq:Phisol2G})--(\ref{eq:f2G}) reduce to the two--group $1$RSB expressions of Ref.~\cite{DeChirico26}, with block size $m_1=x_1$.}

\subsubsection{Derivation of the stationarity equations}
\label{app:FRSB_stat}
Let us define the differential operator 
\begin{equation}
\Omega=\partial_x+\tfrac12\,\mathrm{Tr}\big(D\,\nabla\nabla\big)+\beta x\,(D\boldsymbol m)\cdot\nabla .
\label{stat:Omega}
\end{equation}
For any function $F(x,\boldsymbol y)$, Eq.~(\ref{eq:flow-P-main}) and integrations by parts in
$\boldsymbol y$ give 
\begin{equation}
\frac{d}{dx}\avyx{F}=\avyx{\Omega F}.
\end{equation}
The gradient equations~(\ref{eq:flow-m-main}) read $\Omega m_i=0$. The gradient field is irrotational,
$\partial_{y_2}m_1=\partial_{y_1}m_2$, and its derivatives obey 
$$\Omega\,\partial_{y_j}m_i=-\beta x\,(D\,\partial_{y_j}\boldsymbol m)\cdot\nabla m_i.$$
Hence
\begin{equation}
\frac{d}{dx}\avyx{m_km_l}=\avyx{\nabla m_k\cdot D\,\nabla m_l},\qquad
\frac{d}{dx}\avyx{\partial_{y_k}m_l}=-\beta x\,\avyx{\nabla m_k\cdot D\,\nabla m_l}{.}
\label{stat:dx}
\end{equation}

 Following Sommers and Dupont~\cite{SommersDupont84}, the
{trace in Eq.~(\ref{eq:calF})} is written as a functional stationary with respect to $\phi$ and to $P$,
\begin{equation}
\beta\phi(0,\boldsymbol 0)=\avy{\beta\phi(1,\boldsymbol y)}
-\int_0^1\!dx\!\int\!d\boldsymbol y\;P\,\beta\Big[\partial_x\phi+\tfrac12\,\mathrm{Tr}\big(D\,\nabla\nabla\phi\big)
+\tfrac{\beta x}{2}\,\nabla\phi\cdot D\,\nabla\phi\Big],
\label{stat:SD}
\end{equation}
whose variations with respect to $P$ and $\phi$ give back Eqs.~(\ref{eq:Parisi2G}) and~(\ref{eq:flow-P-main}). The order
parameters enter only through the matrices
$$M(x)=\left(\begin{matrix}q(x)&a(x)\\a(x)&c(x)\end{matrix}\right)\quad , \quad D=\frac{dM}{dx}=\left(\begin{matrix}\dot q(x)&\dot a(x)\\ \dot a(x)&\dot c(x)\end{matrix}\right) \quad , \quad 
\Delta=M_d-M(1)= \left(  \begin{matrix} Q-q(1)&A-a(1)\\ A-a(1)&C-c(1)  \end{matrix} \right)$$
 in $\phi(1,\boldsymbol y)$. Varying $M(x)$ at fixed $\phi$ and $P$, integrating by parts in $x$ and using
Eqs.~(\ref{stat:dx}), the boundary terms at $x=1$ cancel against the variation of $\phi(1,\boldsymbol y)$ through the jumps $\Delta$
and
\begin{equation}
\frac{\delta\,\beta\phi(0,\boldsymbol 0)}{\delta M_{kl}(x)}=-\frac{\beta^2}{2}\,\avyx{m_km_l} \qquad k,l=1,2 .
\label{stat:dM}
\end{equation}
With $\partial_q\psi=\frac12(c+2ma+m^2q)$, $\partial_a\psi=a+mq$, $\partial_c\psi=\frac q2$, stationarity of
Eq.~(\ref{eq:Phi2G}) with respect to $q(x)$, $a(x)$ and $c(x)$ gives the saddle point equations
\begin{equation}
\avyx{m_1^2}=c(x)+2ma(x)+m^2q(x),\qquad \avyx{m_1m_2}=a(x)+mq(x),\qquad \avyx{m_2^2}=q(x),
\label{stat:three}
\end{equation}
i.e.\ Eqs.~(\ref{eq:stat2G}). 

Then we derive the saddle point equations for the diagonal parameters. With $G\equiv\ln g=m\ln2\cosh\beta h+\beta z\,t$,
\begin{equation}
\begin{gathered}
\partial_hG=\beta\,(mt+\delta m),\qquad \partial_zG=\beta t,\\
\partial_{hh}G=\beta^2(1-t^2)(m-2\beta zt),\qquad \partial_{hz}G=\beta^2(1-t^2),\qquad \partial_{zz}G=0,
\end{gathered}
\end{equation}
 the derivatives of the boundary condition~(\ref{eq:bc2G}) with respect to the jumps are written as
\begin{equation}
\frac{\partial\,\beta\phi(1)}{\partial\Delta q}=\tfrac12\avh{\partial_{hh}G+(\partial_hG)^2},\quad
\frac{\partial\,\beta\phi(1)}{\partial\Delta a}=\avh{\partial_{hz}G+\partial_hG\,\partial_zG},\quad
\frac{\partial\,\beta\phi(1)}{\partial\Delta c}=\tfrac12\avh{(\partial_zG)^2}.
\end{equation}
Since a variation of $\phi(1,\boldsymbol y)$ propagates to $\phi(0,\boldsymbol 0)$ with weight $P(1,\boldsymbol y)$, stationarity
of Eq.~(\ref{eq:Phi2G}) with respect to $C$, $A$ and $Q$, imposed in this order and simplified with the previous
conditions, gives the saddle point Eqs.~(\ref{eq:stat-diag-main}): the derivative in $C$ gives 
$$Q=\avy{\avh{t^2}}$$ 
the one in $A$, using
$\avy{\avh{1-t^2}}=1-Q$, gives 
$$A=\avy{\avh{t\,\delta m}}$$
 and the one in $Q$, using
$\avy{\avh{\beta zt(1-t^2)}}=A$, gives 
$$C=\avy{\avh{\delta m^2}}.$$

\subsubsection{Two-group FRSB differential equations in the reduced Ansatz}
\label{app:FRSB_red}
{The reduced Ansatz of Sec.~\ref{sec:2G-FRSB} sets} $a(x)=c(x)=0$ on the whole interval $[0,1]$, while $Q$,
$A$, $C$ remain free. The magnetizations of different states are still correlated through
$q(x)$, while their soft modes are uncorrelated at all levels of the hierarchy.
With $D={\rm diag}(\dot q(x),0)$ there is neither diffusion nor drift in the $y_2$ direction, so that
$P(x,\boldsymbol y)=P(x,y_1)\,\delta(y_2)$ at all $x$, and the flow closes exactly on the line
$y_2=0$:
\begin{align}
\frac{\partial m_1}{\partial x}&=-\frac{\dot q(x)}{2}\,m_1''-\frac{\beta x}{2}\,\dot q(x)\,(m_1^2)',\nonumber\\
\frac{\partial m_2}{\partial x}&=-\frac{\dot q(x)}{2}\,m_2''-\beta x\,\dot q(x)\,m_1\,m_2',\nonumber\\
\frac{\partial P}{\partial x}&=\frac{\dot q(x)}{2}\,P''-\beta x\,\dot q(x)\,(P\,m_1)',
\label{red:flow}
\end{align}
with $'\equiv\partial_{y_1}$ and the boundary values~(\ref{gradients_boundary}) at $y_2=0$. The
equation for $m_1$ is the ordinary Parisi equation, and $m_2$ is transported linearly. Since only
$q(x)$ is varied, {only the first of Eqs.~(\ref{stat:three}) survives, with $a=c=0$,} that is
\begin{equation}
q(x)=\frac{\avyx{m_1^2}}{m^2},
\label{red:q}
\end{equation}
in place of the three Eqs.~(\ref{stat:three}), while {the diagonal Eqs.~(\ref{eq:stat-diag-main}), derived above, are}
unchanged. The reduced functional is stationary with respect to all its free parameters, so
that $f$ is still its explicit derivative in $m$ and the Legendre relation
$d\Sigma/df=\beta m$ holds exactly.

\subsubsection{Symmetries and limiting cases}
\label{app:FRSB_limits}
In zero external field $\phi(x,-\boldsymbol y)=\phi(x,\boldsymbol y)$, so that $m_1$, $m_2$ are odd, $P$ is even, and
$q(0)=a(0)=c(0)=0$. The 2G-FRSB equations contain the following limiting cases, which we {exploited} as checks of the formalism and of the codes.
\begin{itemize}
\item \emph{Annealed}: for $q(x)=a(x)=c(x)\equiv0$ the flow is trivial, $P(1,\boldsymbol y)=\delta(\boldsymbol y)$, and the self-consistency 
Eqs.~(\ref{eq:stat-diag-main}) become 
$$Q=\langle t^2\rangle \quad , \quad A=\langle t\,\delta m\rangle \quad , \quad C=\langle\delta m^2\rangle$$
 the average being
over the normalized measure $\propto\mathcal N\big(0,M_d\big)\,g(h,z)$, with 
$$M_d\equiv\left(\begin{matrix}Q&A\\A&C\end{matrix}\right).$$
{After integration by parts,} these are the saddle-point equations of the annealed two-group (Bray--Moore)
complexity~\cite{DeChirico26}.
\item \emph{BRST-symmetric}: for $a=c=A=C=0$ the solution is the one-group one with breakpoint at
$m$~\cite{Crisanti03c,Crisanti04a}.
\item \emph{Parisi}: at $m=1$ with $a=c=A=C=0$, on the line $y_2=0$ one has $\Delta a=s^2=0$, so that
$\delta m=0$ and $m_1(1,y_1)=m_2(1,y_1)=\tanh\beta y_1$, while
$\beta\phi(1,y_1,0)=\ln2\cosh\beta y_1+\beta^2\Delta q/2$, whose $Q$-dependence cancels against the diagonal terms of
Eq.~(\ref{eq:Phi2G}). {With $a=c=0$ the flow~(\ref{eq:flow-m-main}) on the line $y_2=0$ gives
$$\partial_xm_1=-\frac12\dot q\, \left[m_1''+\beta x\,(m_1^2)'\right]$$ 
and 
$$\partial_xm_2=-\frac12\dot q\, \left[m_2''+2 \beta x\,m_1m_2'\right]$$
($'\equiv\partial_{y_1}$), so that $m_2=m_1$ at all $x$,} $q(x)=\avyx{m_1^2}=q_{\rm P}(x)$ and
$\Phi_{2G}(m=1)=f_{\rm eq}$. Numerically, the solution at $m=1$ converges to $Q\to q(1)$ and $\Sigma=0$.
\item \emph{$1$RSB}: for step functions one recovers the $1$RSB functional of Ref.~\cite{DeChirico26} with
$Q_0=A_0=C_0=0$.
\end{itemize}
{The BRST-symmetric and Parisi cases have $a=c=0$:} for $A=C=0$ one has $m_1=m\,m_2$ on $y_2=0$, and
Eq.~(\ref{red:q}) reduces to $q=\avyx{m_2^2}$, {so that both} are exact solutions of the reduced Ansatz.

\subsubsection{$T\to0$ limit of the quenched FRSB theory}
\label{app:FRSB_T0}

As in the 1RSB case{~\cite{DeChirico26}}, the limit $T\to0$ is taken at fixed $y=\beta m$. At low temperature
\begin{equation}
Q\to1,\qquad A=k_A T,\qquad C=k_C T,\qquad q(x)\to l(x),\qquad a(x)=T\,k(x),\qquad c(x)=T^2\,w(x),
\label{T0:scaling}
\end{equation}
 so that
$\beta^2\psi(q,a,c,m)\to\psi(l,k,w,y)$. The function
${\phi_0}\equiv\lim_{T\to0}\beta\phi$, in the variables $y_1$ and $v_2\equiv\beta y_2$, is finite
and, from Eq.~(\ref{eq:Parisi2G}), obeys
\begin{equation}
\partial_x{\phi_0}=-\tfrac12\,\mathrm{Tr}\big(D_0\,\nabla\nabla{\phi_0}\big)
-\tfrac{x}{2}\,\nabla{\phi_0}\cdot D_0\,\nabla{\phi_0},\qquad
\nabla=(\partial_{y_1},\partial_{v_2}),\qquad
D_0=\begin{pmatrix}\dot l(x)&\dot k(x)\\ \dot k(x)&\dot w(x)\end{pmatrix};
\label{T0:flow}
\end{equation}
the same substitutions apply to the distribution $P(x,y_1,v_2)$, Eq.~(\ref{eq:flow-P-main}). With
$l_1\equiv l(1)$, $k_1\equiv k(1)$, $w_1\equiv w(1)$, $\Delta q\equiv1-l_1$ {and $\Delta k\equiv k_A-k_1$}, the $T=0$
replicated free energy turns out to be
\begin{align}
-y\,{\Phi^{0}_{\rm 2G}}(y)=\;&-\frac{k_A^2}{2}-y\,k_A-\frac{y^2}{4}
-\frac{{\Delta k}^2}{2\,\Delta q}-\frac{w_1}{2}
-\psi(l_1,k_1,w_1,y)+2\int_0^1\psi(l,k,w,y)\,dx\nonumber\\
&+\avy{{\phi_0}(1,y_1,v_2)},
\label{T0:Phi}
\end{align}
where the boundary condition, Eq.~(\ref{boundary_h}) at $T=0$, is elementary, since
$m\ln2\cosh\beta h\to y|h|$ and $\tanh\beta h\to\sign \, h$, and the integral over $h$ splits on the
two half-lines:
\begin{eqnarray}
\label{T0:bc}
{\phi_0}(1,y_1,v_2)&=&{\frac{(y\,\Delta q+\Delta k)^2}{2\Delta q}}+\ln\big(Z_+e^{v_2}+Z_-e^{-v_2}\big),
\\
\nonumber
Z_\pm&=&\frac12\,e^{\pm y\,y_1}\,{\rm Erfc}\Big(-\frac{u_\pm}{\sqrt2}\Big),
\\
\nonumber
u_\pm&=&{\frac{\pm y_1+y\,\Delta q+\Delta k}{\sqrt{\Delta q}}}.
\end{eqnarray}
The local averages $\avh{\sign \, h}=\partial_{v_2}{\phi_0}$ and $\avh{|h|}$ are
elementary functions of $u_\pm$.

Stationarity with respect to
$l(x)$, $k(x)$, $w(x)$ and $k_A$ gives
\begin{align}
l&=\avyx{(\partial_{v_2}{\phi_0})^2},\nonumber\\
k&=\avyx{\partial_{v_2}{\phi_0}\,(\partial_{y_1}{\phi_0}-y\,\partial_{v_2}{\phi_0})},\nonumber\\
w&=\avyx{(\partial_{y_1}{\phi_0}-y\,\partial_{v_2}{\phi_0})^2},\nonumber\\
k_A&=\frac{1}{1+\Delta q}\Big[\avy{\avh{|h|}-y_1\avh{\sign \, h}}+k_1-y\,\Delta q\Big],
\label{T0:stat}
\end{align}

We stress that {$\partial_{v_2}\phi_0=\avh{\sign \, h}$ is the local magnetization at $T=0$. 
The spin in a state is $s=\sign \, h$.  The rescaled local soft mode is $\partial_{y_1}\phi_0-y\,\partial_{v_2}\phi_0=\lim_{T\to0}\beta\avh{\delta m}$,
since $\beta(1-\tanh^2\beta h)\to2\delta(h)$. It is carried by the spins with vanishing local field.

The
energy and the complexity as functions of $y$ turn out to be
\begin{align}
e(y)=\;&k_A-\avy{\avh{|h|}}+\frac y2-\int_0^1\Big(l(x)\,k(x)+\frac y2\,l^2(x)\Big)dx,
\label{T0:ey}\\
\Sigma(y)=\;&-\frac{k_A^2}{2}-\frac{{\Delta k}^2}{2\,\Delta q}-\frac{w_1}{2}
-y\,\avy{\avh{|h|}}+\frac{y^2}{4}-\psi(l_1,k_1,w_1,y) \nonumber
\\
&+\int_0^1\big(k^2(x)+l(x)\,w(x)+y\,l\,k(x)\big)\,dx+\avy{{\phi_0}(1,y_1,v_2)}.
\label{T0:Sigmay}
\end{align}
For step functions, $l,k,w$ equal to $l_{Q_1},k_{A_1},w_{C_1}$ for $x>m_1$ and zero elsewhere,
$y_1\to\sqrt{l_{Q_1}}\,z_1$, $v_2\to\tilde v_1$, and
Eqs.~(\ref{T0:Phi})--(\ref{T0:Sigmay}) reduce to
the $T=0$ $1$RSB expressions of Ref.~\cite{DeChirico26}; for $l\equiv0$ they reduce to the annealed
$T=0$ theory of Ref.~\cite{DeChirico26}, and for $k_A=0$ to the one-group Parisi solution at $T=0$.

{We now derive the identity relating the probability of a vanishing local field to the overlap between magnetization and soft mode: $k_A=2P(0)$.}

 The last of Eqs.~\eqref{T0:stat} is equivalent to a simple statement on the local
field. {The local weight of the field $h$ inside a state, at fixed common fields $(y_1,v_2)$, is the $T\to0$ limit of the
weight of $h$ in Eq.~(\ref{app:avh}): with $m\ln2\cosh\beta h\to y|h|$, $\tanh\beta h\to\sign h$, $\beta y_2=v_2$ and
$\beta\Delta a/\Delta q\to\Delta k/\Delta q$, and up to a factor independent of $h$,}
\begin{equation}
W(h)=\mathcal N(h;y_1,\Delta q)\,\exp\left\{y|h|+\left[\frac{\Delta k}{\Delta q}\,(h-y_1)+v_2\right] \sign \, h\right\},
\label{T0:W}
\end{equation}
{and its integral over $h$, done separately on $h>0$ and $h<0$, gives $Z_+e^{v_2}+Z_-e^{-v_2}$ times $e^{(y\,\Delta q+\Delta k)^2/2\Delta q}$, so that Eq.~\eqref{T0:bc} is 
$$\phi_0(1,y_1,v_2)=\ln\int dh\,W(h).$$}
The local average is 
$$\avh{F}=\frac{\int dh\,W(h) F}{\int dh\,W(h)}.$$ 
{In particular, the local density of the field is
$$p_{\boldsymbol y}(h)=\avh{\delta(h'-h)}=\frac{W(h)}{\int dh'\,W(h')},$$
and its average over the common fields $\boldsymbol y=(y_1,v_2)$, with distribution $P(1,y_1,v_2)$, 
\begin{equation}
\label{def:Ph}
P(h)=\avy{p_{\boldsymbol y}(h)},
\end{equation}
 is the distribution of the local field inside a state of Sec.~\ref{sec:2G-FRSB}.}

The weight is discontinuous at $h=0$, where the factor
$e^{(v_2-{y_1\Delta k/\Delta q})\sign \, h}$ jumps. Therefore,
 the local density of the field there is defined as the mean of the two one--sided
limits: 
$$p_{\boldsymbol y}(0)=\frac{W(0^+)+W(0^-)}{2\int dh\,W(h)}.$$ 
Since
$(h-y_1)\,\mathcal N(h;y_1,\Delta q)=-\Delta q\,\partial_h\mathcal N(h;y_1,\Delta q)$, an integration by parts gives
\begin{equation}
\avh{|h|}-y_1\avh{\sign \, h}=\avh{(h-y_1)\sign \, h}
=\Delta q\,\frac{\int dh\,\mathcal N(h;y_1,\Delta q)\,
\partial_h\left\{\sign \, h\,\exp\left[ y|h|+
\left( \Delta k/\Delta q (h-y_1)+v_2 \right)\sign \, h \right]\right\}}
{\int dh\,W(h)} .
\end{equation}
For $h\neq0$ the derivative is $(y+{\Delta k/\Delta q})\,W(h)/\mathcal N({h};y_1,\Delta q)$. 
At $h=0$
the jump of $\sign \, h$ times the exponential, from {$-W(0^-)/\mathcal N(0;y_1,\Delta q)$ to $+W(0^+)/\mathcal N(0;y_1,\Delta q)$}, gives the contribution
$\delta(h)\,[W(0^+)+W(0^-)]/\mathcal N(0;y_1,\Delta q)$. Hence, at every $\boldsymbol y$,
\begin{equation}
\avh{|h|}-y_1\avh{\sign \, h}={y\,\Delta q+\Delta k+2\,\Delta q\,p_{\boldsymbol y}(0)}.
\end{equation}
Averaging over the common fields {$(y_1,v_2)$}, with $P(h)=\avy{p_{\boldsymbol y}(h)}$, and inserting the result in the last of Eqs.~\eqref{T0:stat},
\begin{equation}
(1+\Delta q)\,k_A=\Delta q\,y+{\Delta k}+2\,\Delta q\,P(0)+k_1-y\,\Delta q=k_A+2\,\Delta q\,P(0),
\end{equation}
that is
\begin{equation}
k_A=2P(0).
\label{T0:kA-P0}
\end{equation}
The derivation uses only the Gaussian form of the state--specific field and the $\sign \, h$ structure of the $T=0$
weight, so it holds for any Parisi function $l(x)$, $k(x)$, $w(x)$,  both in the reduced ($k_1=0$) and in the complete Ansatz. The zero--temperature amplitude $k_A$ of the overlap
$A$ between the magnetization and the soft mode is twice the density of spins with vanishing local field, those that are
marginally stable against a single flip. 

{In the reduced Ansatz,} $k=w=0$, {so that $k_1=0$ and $\Delta k=k_A$;} the unknowns are $l(x)$ and $k_A$, and only the boundary
condition~(\ref{T0:bc}) at $v_2=0$ is needed. With $u=\partial_{y_1}\phi_0/y$ and $\lambda=y\,x$
the flow for $u$ is the Parisi equation at inverse temperature $y$, with breaking parameter
$\lambda\in[0,y]$. At fixed $y$ the complete and reduced complexities differ by a small amount, less than $1\%$,
but also the related $e$ values differ for a similar amount, so that in the $(e,\Sigma)$ plane the two curves overlap, as shown in Fig.~\ref{fig:frsb-cmp}.

We can also make a link to the zero temperature scaling behavior derived in Sec. \ref{sec:excited-scaling} and detailed in the relative App. \ref{app:FRSB_scaling}.
Let us start from the distribution of the local field inside a state, cf. Eq.~\eqref{def:Ph}, $P(h)=\avy{p_{\boldsymbol y}(h)}$, the average over the common fields {$(y_1,v_2)$} of the normalized weight~\eqref{T0:W}. 
In the {scaled variables ${\nu}=y\,h$ and ${\eta}=y\,y_1$, all the terms entering the rescaled form of the distribution have finite limits for $y\to\infty$. Numerical values are reported in table \ref{tab:T0_pz}.

\begin{table}[b!]
\centering
\renewcommand{\arraystretch}{1.25}
\begin{tabular}{|l|c|c|}
\hline
 & reduced & complete \\
\hline
\hline
$y^2\Delta q$ & $1.14413$ & $1.0915(2)$ \\
$y\,k_A=2y\,P(0)$ & $0.236738$ & $0.23738(2)$ \\
$y\,k(1)$ & $0$ & $-0.03043(2)$ \\
$\Delta k/(y\,\Delta q)$ & $0.20692$ & $0.2454(1)$ \\
$w(1)$ & $0$ & $5.51(1)\cdot10^{-4}$ \\
\hline
\end{tabular}
\caption{Limits for $y\to\infty$ at $T=0$ of the parameters that enter the scaled weight $p_{\eta}({\nu})$ of the local field.
Reduced Ansatz: solution of the $y$--independent scaled problem (Appendix~\ref{app:FRSB_scaling_num}), where $y^2\Delta q=\bar D$ and
$y\,k_A=\bar K$; it agrees with the extrapolation of the finite--$y$ solutions, $0.9\le y\le64$. Complete Ansatz: finite--$y$
solutions for $4\le y\le16$, each extrapolated in $n_x$ (Appendix~\ref{app:num-T0}).}
\label{tab:T0_pz}
\end{table}

The {marginal} distribution $P(1,y_1)$ of {$y_1$} takes Pankov's form in the variable
$\lambda=y\,x$. 

{In the reduced Ansatz, where $v_2=0$, the distribution of the common field at $x=1$ ($\lambda=y$) is
$$P(1,y_1)\,dy_1=y^{-2}\,\hat p(1,{\eta})\,d{\eta}$$
with ${\eta}=y\,y_1$ and $\hat p(1,{\eta})\equiv y\,P(1,{\eta}/y)$, and the normalized weight is $p_{\boldsymbol y}(h)=y\,p_{\eta}({\nu})$, with
$$p_{\eta}({\nu})\propto\mathcal N({\nu};{\eta},y^2\Delta q)\,\exp\Big\{|{\nu}|+\frac{k_A}{y\,\Delta q}\,({\nu}-{\eta})\,\sign {\nu}\Big\},$$
which depends on $y$ only through the two finite limits of Tab. \ref{tab:T0_pz}. Eq.~\eqref{def:Ph} then gives
$$P(h)=y^{-1}\int d{\eta}\,\hat p(1,{\eta})\,p_{\eta}(y\,h)\equiv y^{-1}\vartheta(y\,h),$$
and the cumulative probability
 $$\Pi(|h|)=2\int_0^{|h|}P(h')\,dh'=y^{-2}\,\Theta(y|h|),$$
  where $\Theta$ is the scaling form~\eqref{eq:C-scaling}. 
  
  In the complete Ansatz the flow of $\phi_0$ couples $y_1$ and $v_2$ and is no longer Parisi's, and we have not reduced it to a closed $y$--independent problem: the scaling rests there on the finite--$y$ solutions ($0.9\le y\le16${; the limits are extrapolated from $4\le y\le16$}), which have the same exponents and the finite limits quoted in Tab.~\ref{tab:T0_pz}.}

\subsection{Numerical methods}
\label{app:FRSB_num}
\subsubsection{General scheme}
\label{app:num-scheme}
We solve the 2G-FRSB partial differential equations (Section~\ref{sec:2G-FRSB} and Appendix~\ref{app:FRSB}) implementing a pseudo--spectral method introduced by Crisanti and Rizzo for
the Parisi solution of the SK model~\cite{Crisanti02b}, also used for the large--clause limit of $K$--SAT
\cite{CrisantiLeuzziParisi02} and for the spin--glass Blume--Emery--Griffiths model \cite{Crisanti02}, generalized to the
two--group Ansatz. As there, the gradients and the distribution of the fields are treated as independent functions, in
the variational form of Sommers and Dupont~\cite{SommersDupont84}. 

The main work flow is that at fixed $(T,m)$, given the order parameters, one
\begin{enumerate}
\item computes the boundary condition $\phi(1,\boldsymbol y)$, cf. {Eq.~(\ref{boundary_h})}; 
\item integrates the gradients $m_i$, $\partial_x m_i=-\tfrac12\,\mathrm{Tr}\big(D\,\nabla\nabla m_i\big)-\beta x\,(D\boldsymbol m)\cdot\nabla m_i$, cf.
 Eq.~(\ref{eq:flow-m-main}),
from $x=1$ down to $x=0$; 
\item  integrates the distribution $P$, $\partial_x P=\tfrac12\,\mathrm{Tr}\big(D\,\nabla\nabla P\big)-\beta x\,\nabla\cdot\big(P\,D\boldsymbol m\big)$, Eq.~(\ref{eq:flow-P-main}), from $P(0,\boldsymbol y)=\delta(\boldsymbol y)$
up to $x=1$, with the gradients just computed;
\item  updates the order parameters with the stationarity
conditions~(\ref{eq:stat2G}), 
$$q=\avyx{m_2^2},\quad a=\avyx{m_2(m_1-m\,m_2)},\quad c=\avyx{(m_1-m\,m_2)^2}$$ and~(\ref{eq:stat-diag-main}) 
$$Q=\avy{\avh{t^2}},\qquad A=\avy{\avh{t\,\delta m}},\qquad C=\avy{\avh{\delta m^2}}.$$ 
\end{enumerate}
The cycle is repeated until convergence. The branch is
followed in $m$ from the annealed BM instability $m^*(T)$ upward, each solution starting from the linear extrapolation of
the two previous ones. 

Some specific numerical observations are in order. We simply list them here with references to appendix sections for the interested readers. 

Close to the merging point the BRST--symmetric solution $A=C=0$ coexists with the two--group one
and can attract the iteration: {when the linear extrapolation from the two previous values of $m$ would more than
halve $A$ or $C$, the iteration is started from the previous solution instead}. 

Steps in the Monasson parameter $m$ are usually $\le0.01$. In particular we take $0.0025$ or smaller near the  merging point
(App.~\ref{app:num-checks}).

The flow is integrated either {on} a grid in $x$ or {on one} in $q$, depending on the observable we want to compute.
The $x$-grid is chosen uniform at $T>0$ and mapped at
$T=0$ (see App.~\ref{app:num-T0}), and at every node $q(x)$, $a(x)$, $c(x)$ are updated with the stationarity
conditions~(\ref{eq:stat2G}): this implementation gives the complexity curves at $T>0$ (Sec.~\ref{sec:2G-FRSB-results}) and all the results at $T=0$. 
A second implementation, with $q$ as
independent variable (Sec.~\ref{app:num-q}), resolves the breakpoint of $q(x)$ and was used where the region close to the
merging point matters: the isolated eigenvalue and the Plefka parameter $x_P$ of Sec.~\ref{sec:2G-isolated}, the scans in $m$
close to $m_0${, the analysis of the solution at $T=0.2$, with the comparison of the two 2G-FRSB Ans\"atze, reduced and complete
(Appendix~\ref{app:SI-FRSB-details}, Figs.~\ref{fig:frsb-fields}--\ref{fig:frsb-cmp})} and the Parisi solution at finite $T$, e.g. $T=0.05$ of Fig.~\ref{fig:fielddist_t0}(c).

With respect to the one--group problem, the complete 2G-FRSB
Ansatz is three dimensional in $x,y_1, y_2$ and needs a treatment of the second field $y_2$ (Sec.~\ref{app:num-complete}).  The flow equations themselves are
integrated by the pseudo--spectral method of Sec.~\ref{app:num-ps}, in the same way for both Ans\"atze (reduced and complete) and
both variables $x$ or $q$.

\subsubsection{Parametrization in $q$}
\label{app:num-q}
The function $q(x)$ has a breakpoint $x_b<1$,
beyond which $q$, $a$ and $c$ are constant.
On a grid of $n_x$ steps in $x$ this corner {falls between two nodes, where the centered $\dot q$ of
the drift is wrong by $O(1)$; it} produces an error of order $n_x^{-1}$
on $q_1$ and $\Delta q$, which spoils the extrapolation close to the merging point with Parisi's equilibrium,
where $\Delta q \equiv Q-q(1)\to0$. {The free energy (the energy at $T=0$) and $\Sigma$ are stationary in $q(x)$, so that this error enters them only at
second order and they converge as $n_x^{-2}$. The quantities fixed by the breakpoint corner, instead, $q_1$, $\Delta q$, $a(1)$, $c(1)$, converge as
$n_x^{-1}$ at every temperature, $T=0$ included (Sec.~\ref{app:num-T0}). 

\begin{figure}[b!]
\centering
\includegraphics[width=0.85\linewidth]{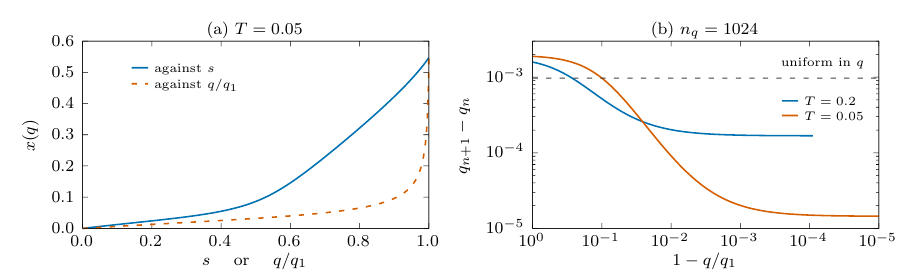}
\caption{{The integration grid in $q$. (a) $x(q)$ of the Parisi solution at $T=0.05$ ({$n_q=4096$}) against the grid variable
$s$ (solid) and against $q/q_1$ (dashed, uniform in $q$): the steep rise of $x(q)\propto T/\sqrt{1-q}$
close to $q_1$ is spread over a finite interval of $s$. (b) Step {$q_{n+1}-q_n$} of the grid with {$n_q=1024$} at $T=0.2$ and $0.05$
against $1-q/q_1$; dashed: the step {$q_1/n_q$} of a grid uniform in $q$.}}
\label{fig:qgrid}
\end{figure}
To avoid such a large {error} for some computations (listed in Sec.~\ref{app:num-scheme}}) we, therefore, take $q\in[0,q_1]$ as
independent variable, with unknowns
$x(q)$, $a(q)$, $c(q)$, $q_1$, $Q$, $A$ and $C$. With $d/dx=\dot q(x)\,d/dq$ the factor $\dot q(x)$ cancels in
all the flow equations, which keep their form with
$$D\to\hat D=\left(\begin{matrix}1&{a'}\\ {a'}&{c'}\end{matrix}\right) \quad , \quad 
a'=\frac{da}{dq} \quad , \quad c'=\frac{dc}{dq}$$
 the plateau $[x_b,1]$ drops out, and integrals over $x$ become
\begin{equation}
\int_0^1F(q,a,c)\,dx=F(q_1,a_1,c_1)-\int_0^{q_1}x(q)\,\frac{dF}{dq}\,dq ,
\label{num:intq}
\end{equation}
on a grid adapted to the low-temperature behavior $1-q\sim T^2/x^2$ close to $q_1$. {Specifically, the grid has {$n_q$} steps, uniform in $s\in[0,1]$, with the $s\leftrightarrow q$ mapping
\begin{equation}
s(q)=\frac12\,\frac q{q_1}+\frac12\,\frac{(1-q)^{-1/2}-1}{(1-q_1)^{-1/2}-1}.
\label{eq:s_q_homo}
\end{equation}
The first term keeps the step below {$2q_1/n_q$} at small $q$, where $P$ starts from $\delta(\boldsymbol y)$, and the second one
makes $x(q)\propto T/\sqrt{1-q}$ nearly linear in $s$ close to $q_1$. For the Parisi solution at $T=0.05$ ($q_1=0.99602$) and
{$n_q=1024$}, the step in $q$ decreases from $1.9\times10^{-3}$ at $q=0$ to $1.5\times10^{-5}$ at $q_1$, and $260$ nodes lie
within $1\%$ of $q_1$, against $10$ on a grid uniform in $q$ with the same {$n_q$}, see Fig.~\ref{fig:qgrid}.}

In the variable $q$ the stationarity condition for $q$ changes role. In $x$, it
gives the new $q(x)$ as an average along the flow; in $q$, where $q$ labels the
grid, it becomes a constraint, $\langle m_2^2\rangle_{\boldsymbol y,q}=q$ at every
$q$, with $\langle\cdot\rangle_{\boldsymbol y,q}$ the average at the level of the
hierarchy where the overlap is $q$. The unknown that replaces $q(x)$ is $x(q)$,
which enters the flow only through the weight $\beta x$ of the drift. The other
conditions still give the unknowns directly: 
\begin{equation}
\label{eq:SP-qgrid}
a(q)=\langle m_2\,\rho\rangle_{\boldsymbol y,q} \qquad , \qquad c(q)=\langle\rho^2\rangle_{\boldsymbol y,q}
\end{equation}
 with $\rho=m_1-m\,m_2$ the local
soft mode, and $q_1=\langle m_2^2\rangle_{\boldsymbol y,q_1}$ at the end point.

The equation for $x(q)$ follows from the derivatives of the constraint. For {any} two
fields $u$, $v$ {that obey the same equation as the gradients,} Eq.~(\ref{eq:flow-m-main}), {i.e.\ $m_1$, $m_2$ or a
linear combination of them such as the local soft mode $\rho$,}
\begin{equation}
\frac{d}{dq}\langle u\,v\rangle_{\boldsymbol y,q}
=\langle\nabla u\cdot\hat D\,\nabla v\rangle_{\boldsymbol y,q},
\label{num:dq}
\end{equation}
since the drift terms of Eqs.~(\ref{eq:flow-m-main}) and~(\ref{eq:flow-P-main}) cancel. 
The first
derivative of the constraint {$\langle m_2^2\rangle_{\boldsymbol y,q}=q$, by Eq.~(\ref{num:dq}) with $u=v=m_2$, is
$\langle\nabla m_2\cdot\hat D\,\nabla m_2\rangle_{\boldsymbol y,q}=1$ (the marginality condition), which} does not contain $x$. 
The weight $\beta x$
enters at the second derivative, because the gradients {$\partial_{y_j}m_i$} obey
Eq.~(\ref{eq:flow-m-main}) with an additional source
$-\beta x\,(\hat D\,\partial_{y_j}\boldsymbol m)\cdot\nabla m_i$. 

Differentiating twice
the three conditions for $q$, $a$ and $c$ gives, at each $q$, a linear $3\times3$
system for $x$, {$a_{qq}=d^2a/dq^2$ and $c_{qq}=d^2c/dq^2$: the second derivatives of $a$ and $c$ are unknowns of the
system, solved for together with $x$, and never computed as finite differences of $a(q)$ and $c(q)$}.
{Explicitly, with $\langle\cdot\rangle\equiv\langle\cdot\rangle_{\boldsymbol y,q}$, $\boldsymbol w=\nabla m_2$, $\boldsymbol r=\nabla\rho$,
$H_{jk}=\partial_{y_j}m_k$ (symmetric, $\boldsymbol m$ being a gradient itself, $\nabla_{\boldsymbol y} \phi(x,\boldsymbol y)$), the first derivatives of
the three conditions are 
$$\langle\boldsymbol w\cdot\hat D\boldsymbol w\rangle=1\quad ,  \quad \langle\boldsymbol w\cdot\hat D\boldsymbol r\rangle=a' \quad , \quad
\langle\boldsymbol r\cdot\hat D\boldsymbol r\rangle=c'$$ 
and, for $\boldsymbol u,\boldsymbol v\in\{\boldsymbol w,\boldsymbol r\}$,
$$\frac{d}{dq}\langle\boldsymbol u\cdot\hat D\boldsymbol v\rangle=a_{qq}\langle u_1v_2+u_2v_1\rangle+c_{qq}\langle u_2v_2\rangle
+T_{uv}-2\beta x\,B_{uv},\qquad T_{uv}=\hat D_{kl}\langle\nabla u_k\cdot\hat D\,\nabla v_l\rangle,\quad
B_{uv}=\langle\boldsymbol u\cdot\hat D H\hat D\boldsymbol v\rangle,$$
where $T_{uv}$ comes from the diffusion and $B_{uv}$ from the source. Equating these derivatives to $0$, $a_{qq}$ and $c_{qq}$,
the derivatives of the right--hand sides $1$, $a'$, $c'$, gives
\begin{align*}
T_{ww}&=2\beta B_{ww}\,x-2\langle w_1w_2\rangle\,a_{qq}-\langle w_2^2\rangle\,c_{qq},\\
T_{wr}&=2\beta B_{wr}\,x+\big(1-\langle w_1r_2+w_2r_1\rangle\big)\,a_{qq}-\langle w_2r_2\rangle\,c_{qq},\\
T_{rr}&=2\beta B_{rr}\,x-2\langle r_1r_2\rangle\,a_{qq}+\big(1-\langle r_2^2\rangle\big)\,c_{qq},
\end{align*}
solved by Cramer's rule at every node $q_n=q(s_n)$, $s_n=n/{n_q}$, $n=1,\dots,{n_q}$, of the grid (at $q_0=0$, $x=0$); only derivatives in $\boldsymbol y$ of the fields enter, and $a$, $c$ themselves
are updated pointwise from $\langle m_2\rho\rangle$ and $\langle\rho^2\rangle$, cf. saddle point Eqs.~\eqref{eq:SP-qgrid}. 

In the reduced Ansatz only the first equation
remains, with $\langle m_1^2\rangle=m^2q$ in place of the constraint, and it gives $x(q)$ explicitly
(Sec.~\ref{app:num-reduced}).}

\subsubsection{The pseudo--spectral method}
\label{app:num-ps}
We illustrate the method on the one--group flow, to which basically both the reduced and the complete Ans\"atze reduce, field by field
(Secs.~\ref{app:num-reduced}, \ref{app:num-complete}). In the variable $q$,
Eqs.~(\ref{eq:flow-m-main}) and~(\ref{eq:flow-P-main}) read
\begin{equation}
\partial_q m_1=-\tfrac12\,\partial_{y_1}^2m_1-\beta x\,m_1\,\partial_{y_1}m_1,\qquad
\partial_q P=\tfrac12\,\partial_{y_1}^2P-\beta x\,\partial_{y_1}(P\,m_1).
\label{num:SD1}
\end{equation}

The first  term, with unit coefficient, is the Gaussian increment of the common field $y_1$ between two levels of the
hierarchy. The second, quadratic, term is the reweighting of the blocks with $e^{\beta x\phi}$, which transports $m_1$ and $P$ with
the velocity $\beta x\,m_1$.

 In the backward variable $\tau=q_1-q$ the first equation is a viscous Burgers equation,
$\partial_\tau m_1=\frac12m_1''+\beta x\,m_1m_1'$, integrated from the boundary value at $\tau=0$ and the second one is its adjoint,
integrated forward in $q$ from $P(0,y_1)=\delta(y_1)$. {In their respective integration variables, $\tau$ for $m_1$ and $q$ for $P$,} both have the structure
\begin{equation}
\partial_\tau F=\tfrac12\,\partial_{y_1}^2F+\mathcal T[F],
\label{num:split}
\end{equation}
a linear diffusion plus a transport term $\mathcal T$ 
that is a product of fields and their first derivatives. 
For $m_1$, it is $\mathcal T=\beta x\,m_1m_1'$, while  for $P$, $\mathcal T=-\beta x\,(Pm_1)'$.
The diffusion is diagonal in Fourier space and the transport is
local in real space, and the pseudo--spectral method{~\cite{Crisanti02b,Orszag71a}} performs each operation where it is elementary.

Here we have written the equations in the variable $q$, where the diffusion has unit coefficient but on the grid in
$x$ the same scheme applies with $d/dq\to\dot q(x)^{-1}d/dx$: the step $\Delta\tau_n$ of the diffusion is the increment
$q(x_{n+1})-q(x_n)$ of $q$ over the step, and the transport is simply multiplied by $\dot q(x)$, with $\dot q$ from centered
differences.

\paragraph*{Grid.} The functions of $y_1$ are represented on a periodic grid of $n_{y_1}$ points in $y_1\in[-Y_1,Y_1)$, with $Y_1=12$ and spacing $dy_1=2Y_1/n_{y_1}$, proportional to {$T$, so that the thermal scale $T$} is resolved by the same number of points at all temperatures: $n_{y_1}=2048$ for $ T=0.2$, $n_{y_1}=4096$ for $T=0.1$ and $n_{y_1}=8192$ for $T=0.05$ (for the one group at equilibrium, $f_{\rm eq}$, twice as many, see Sec.~\ref{app:num-checks}). 
The functions are evolved through their discrete Fourier transform. The discrete wavenumbers are
$k_n=\pi n/Y_1$, up to $k_{\max}=\pi/dy_1=\pi n_{y_1}/(2Y_1)$, i.e., $|n|\le n_{y_1}/2$.

Parities ($m_1$, $m_2$ odd, $P$ even in $y_1$) are imposed after
every transform. At the ends of the box $m_1\to\pm m$ ($m$ being the Monasson parameter, since $m_1(1,y_1)=m\avh{t}+\avh{\delta m}$
with $t\to\pm1$) and $m_2\to\pm1$, so that both jump on the periodic grid: this does not affect the flow, $P$ being negligible there, but it spoils spectral derivatives of high order. Therefore, the
derivatives up to third order required by the $q$ parametrization (see Sec.~\ref{app:num-q}) are computed by sixth--order
finite differences in real space.

\paragraph*{Diffusion term.} 
Over a step $\Delta\tau_n$ the Fourier mode $\hat F(k)$ of the
diffusion is multiplied by the exact factor
\begin{equation}
E_n(k)=e^{-\frac12\Delta\tau_n k^2} ,
\label{num:En}
\end{equation}
both for $m_1$, integrated downward from $q_1$, and for $P$, integrated upward from $q=0$. No stability condition comes
from the diffusion: the short--wavelength modes, up to $k_{\max}$, which would make an explicit scheme unstable, are
simply damped.

\paragraph*{Transport term.} The derivatives $\partial_{y_1}F$ are computed in
Fourier space, $\widehat{\partial F}=ik\hat F$, then transformed back. The products of $\mathcal T$ are formed in real space and transformed back to Fourier space.
Notice that a product can contain modes above $k_{\max}$ (up to $2 k_{\max}$ at worst), 
which on the grid are indistinguishable from lower ones and would be erroneously added to
them (aliasing). To avoid this we keep only the modes of $\hat{\mathcal T}$ with $|k|\le k_{\max}/2$. Actually Orszag~\cite{Orszag71b} stated that $|k|\le 2~k_{\max}/3$ is enough for de-aliasing, but we prefer to be prudent. 

For the transport iteration  we implemented two integration methods. 
One, as in Ref.~\cite{Crisanti02b}, is
a third--order Adams--Bashforth scheme in the integrating--factor form, each past term being propagated with the
factors $E_n$, Eq.~\eqref{num:En}, accumulated since its evaluation. For equal steps $\Delta \tau$, it is
\begin{equation}
\hat F_{n+1}=E_n\hat F_n+\Delta\tau\Big[\tfrac{23}{12}E_n\hat{\mathcal T}_n-\tfrac{16}{12}E_nE_{n-1}\hat{\mathcal T}_{n-1}
+\tfrac5{12}E_nE_{n-1}E_{n-2}\hat{\mathcal T}_{n-2}\Big].
\label{num:AB3}
\end{equation}
{An Adams--Bashforth scheme needs a single evaluation of the transport, i.e.\ a single set of fast Fourier
transforms, per step, as originally noted in Ref.~\cite{Crisanti02b}, and the third order is needed because the transport
has purely imaginary eigenvalues, on which explicit schemes of lower order are unstable.} 
Each step costs $O(n_{y_1}\ln n_{y_1})$ operations.

The second method is a fourth--order exponential time--differencing Runge--Kutta scheme
(ETDRK4)~\cite{CoxMatthews02,KassamTrefethen05}, which integrates the diffusion exactly and the transport at fourth order,
in the variable $q$, where the diffusion operator is constant. 

We compared their performances in the reduced Ansatz at $T=0.2$ (varying $m$) and at
$T=0$ (varying $y$), with $n_{x}=256$--$4096$. The error of the AB3 time integration comes out to be about $40$--$60\%$ of the total
discretization error and, like it, decreases as $n_x^{-2}$. With ETDRK4 this time--integration error becomes negligible, and
what remains is the error of the representation of $q(x)$ on the grid (centered rates, quadratures), so that the total error
at fixed $n_x$ decreases by a factor $2$--$2.5$.
Unfortunately,  each ETDRK4 step costs $7$--$9$ times more. One increase comes about because with fourth-order Runge-Kutta the transport is evaluated four times per step instead of once: at the start of the step, twice at its midpoint and at
its end. {By contrast,} AB3 obtains its order from the values of the transport at the two previous steps, already computed and stored,
while ETDRK4 needs none of them but pays four new evaluations. Another contribution to the step cost increase is that the coefficients, functions of $k^2\Delta q$, must be
recomputed at every step, since the step in $q$ varies along the grid.

At equal precision AB3 is therefore more convenient (AB3 with $2n_x$ steps is more accurate and faster than ETDRK4 with
$n_x$), and the extrapolated values of the two schemes coincide, within $2\times10^{-10}$ in $f$ and $e$ and $10^{-10}$ in
$\Sigma$. Neither scheme changes the $n_x^{-1}$ convergence of the quantities set by the corner of $q(x)$ on the grid in $x$,
which is a property of the grid (Sec.~\ref{app:num-q}).

\paragraph*{Convergence in $y_1$.} At finite temperature the fields are smooth on the scale $T$ and $P$ decays as a
Gaussian, so that the representation in $y_1$ converges fast: at $T=0.2$, doubling $n_{y_1}$ changes $f$ by at most
$5\times10^{-9}$ and $\Sigma$ by $10^{-8}$ ($f_{\rm eq}$ even less), below the error of the grid in $x$
(or $q$). At $T=0$ the boundary condition contains the kink of $|h|$ and the jump of $\sign\,h$, smoothed only on the scale
$\sqrt{\Delta q}\propto1/y$; with $n_{y_1}\propto y$ (Sec.~\ref{app:num-T0}) this scale is resolved by about $45$ grid points 
($dy_1\simeq\sqrt{\Delta q}/45$) at every $y$, and doubling $n_{y_1}$ changes $e$ by at most $2\times10^{-10}$, $\Sigma$ by
$3\times10^{-9}$ and $k_A$, the most sensitive quantity, by $2\times10^{-7}$ ($y=4$, $8$, $16$).

\subsubsection{Implementation of the reduced Ansatz}
\label{app:num-reduced}
The reduced Ansatz is built {by} setting $a(x)=c(x)=0$ while keeping $A$ and $C$ free parameters (Sec.~\ref{app:FRSB_red}).
In this Ansatz there is neither diffusion nor drift in the $y_2$ direction,
$P(x,\boldsymbol y)=P(x,y_1)\,\delta(y_2)$, and the problem is exactly one--dimensional: the three fields of
Eq.~(\ref{red:flow}), $m_1$, $m_2$ and $P$ on the line $y_2=0$, are integrated as in Sec.~\ref{app:num-ps}{: $m_1$
obeys the Burgers equation~(\ref{num:SD1}) with velocity $\beta x\,m_1$, $m_2$ is transported linearly
by the same velocity, and $P$ obeys the adjoint equation}. The boundary values are those of
Eq.~(\ref{gradients_boundary}) at $y_2=0$, $m_1(1,y_1)=m\avh{t}+\avh{\delta m}$ and $m_2(1,y_1)=\avh{t}$.

On the grid in $x$ the unknowns are $q(x)$, $Q$, $A$ and $C$, and $q(x)$ is updated at every node with
Eq.~(\ref{red:q}) evaluated along the forward sweep of $P$. 
In the variable $q$ the unknowns are
$x(q)$, $q_1$, $Q$, $A$ and $C$, {and} the stationarity condition~(\ref{red:q}) becomes the constraint
$\langle m_1^2\rangle_{\boldsymbol y,q}=m^2q$ at every $q$. Its first derivative is the marginality condition
$\langle(\partial_{y_1}m_1)^2\rangle_{\boldsymbol y,q}=m^2$, and the second one gives $x(q)$ explicitly,
\begin{equation}
x(q)=\frac{\langle(\partial_{y_1}^2m_1)^2\rangle_{\boldsymbol y,q}}
{2\beta\,\langle(\partial_{y_1}m_1)^3\rangle_{\boldsymbol y,q}},
\label{num:xq}
\end{equation}
the analogue of the one--group formula. {In both variables} $Q$, $A$, $C$ are updated with Eqs.~(\ref{eq:stat-diag-main}). The solver developed to solve the reduced Ansatz equation is independent
of the one for the complete Ansatz. We have used {it} as a faster proxy of the complete Ansatz at $a=c=0$ (Sec.~\ref{app:num-checks}) and
to scale up to $y=64$ at $T=0$, in order to approach $h=0$ and compute the pseudo-gap (or lack of it) in $P(h)$ more precisely (Sec.~\ref{app:num-T0}).

\subsubsection{Implementation of the complete Ansatz: expansion in $y_2$}
\label{app:num-complete}
Solving the complete Ansatz on the two-dimensional grid in
$(y_1,y_2)$  one finds that $P(x,\boldsymbol y)$ is extremely
narrow in $y_2$. This hinders the convergence close to the merging point, that is the whole point of the present work: verify whether marginality is there down to equiblirium or not. 
How do we solve this problem?

Starting from $P(0,\boldsymbol y)=\delta(\boldsymbol y)$, the field $\boldsymbol y$ at $x$ is the sum of the Gaussian increments $d \boldsymbol \xi$ up to $x$, whose covariance is set by the inter-state overlaps $q(x), a(x)$ and $c(x)$.
The drift term shifts the mean of each increment
by $\beta x\,D\boldsymbol m\,dx$: it makes $P$ non-Gaussian and adds to its second moments a
contribution proportional to $\beta x$, but it involves only $\dot q(x)$, $\dot a(x)$ and $\dot c(x)$. The
state-specific field $\boldsymbol\xi$ {of Eq.~(\ref{eq:bc2G})}, whose covariance {$\mathbbold\Delta$, Eq.~(\ref{eq:Delta-cov}),} is given by $Q-q_1$, $A-a_1$ and $C-c_1$, never enters $P$.
Multiplying Eq.~(\ref{eq:flow-P-main}) by $y_1^2$,
$y_1y_2$, $y_2^2$ and integrating by parts gives the exact second moments
\begin{align}
\avy{y_1^2}&=q_1+2\beta\int_0^1dx\,x\,\avyx{y_1(\dot q(x)m_1+\dot a(x)m_2)},\nonumber\\
\avy{y_1y_2}&=a_1+\beta\int_0^1dx\,x\,\avyx{y_1(\dot a(x)m_1+\dot c(x)m_2)+y_2(\dot q(x)m_1+\dot a(x)m_2)},\nonumber\\
\avy{y_2^2}&=c_1+2\beta\int_0^1dx\,x\,\avyx{y_2(\dot a(x)m_1+\dot c(x)m_2)}.
\label{num:moments2}
\end{align}
In the $y_1$ direction the drift, proportional to $\dot q(x)${,} is large and $\avy{y_1^2}$ is bigger than $q_1$. In the $y_2$ direction, it is a small correction, so that $\avy{y_2^2}\simeq c_1$, and $y_2$ is
anticorrelated with $y_1$, since $\avy{y_1y_2}\simeq a_1<0$.

If the drift were neglected altogether, in both directions, $P(1,\boldsymbol y)$ would be the Gaussian of covariance
$\big(\begin{smallmatrix}q_1&a_1\\a_1&c_1\end{smallmatrix}\big)$, with
$\mathbb E[y_2|y_1]{=}(a_1/q_1)\,y_1$ and ${\rm var}(y_2|y_1){=}c_1-a_1^2/q_1$. 
The distribution computed at $T=0.2$ is shown in  Fig.~\ref{fig:frsb-fields}, with the $y_2$-dependence at fixed $y_1$ reconstructed from its first three moments in $y_2$ as a Gaussian (the third moment confirms that the skewness vanishes). It compares with these
estimates as in Tab.~\ref{tab:smally2}.
\begin{table}[t!]
\begin{center}\small
\setlength{\tabcolsep}{4pt}
\resizebox{\linewidth}{!}{\begin{tabular}{ccccccccc}\toprule
 & \multicolumn{2}{c}{variance of $y_2$} & \multicolumn{2}{c}{regression slope} &
\multicolumn{2}{c}{conditional variance} & \multicolumn{2}{c}{orders of magnitude}\\
\cmidrule(lr){2-3}\cmidrule(lr){4-5}\cmidrule(lr){6-7}\cmidrule(lr){8-9}
$m$ & {$\avy{y_2^2}$} & $c_1$ & {${\rm cov}(y_1,y_2)/{\rm var}(y_1)$} & $a_1/q_1$ &
$\overline{{\rm var}(y_2|y_1)}$ & $c_1-a_1^2/q_1$ & {$\avy{y_2^2}/c_1$} & $\avy{y_1^2}/q_1$\\\midrule
{$0.15$} & {$8.31\times10^{-6}$} & {$8.08\times10^{-6}$} & {$-6.21\times10^{-3}$} & {$-6.21\times10^{-3}$} & {$5.02\times10^{-7}$} & {$5.02\times10^{-7}$} & {$1.03$} & {$1.03$}\\
{$0.25$} & {$2.13\times10^{-6}$} & {$1.74\times10^{-6}$} & {$-1.16\times10^{-3}$} & {$-1.12\times10^{-3}$} & {$9.22\times10^{-7}$} & {$9.32\times10^{-7}$} & {$1.22$} & {$1.38$}\\
{$0.35$} & {$2.63\times10^{-7}$} & {$2.14\times10^{-7}$} & {$-2.52\times10^{-4}$} & {$-2.13\times10^{-4}$} & {$1.73\times10^{-7}$} & {$1.76\times10^{-7}$} & {$1.23$} & {$1.72$}\\
{$0.45$} & {$6.91\times10^{-9}$} & {$6.00\times10^{-9}$} & {$-2.69\times10^{-5}$} & {$-1.84\times10^{-5}$} & {$5.61\times10^{-9}$} & {$5.69\times10^{-9}$} & {$1.15$} & {$1.97$}\\\bottomrule
\end{tabular}}
\end{center}
\caption{\label{tab:smally2} {Statistics of the common field $\boldsymbol y=(y_1,y_2)$ at $x=1$ in the complete
two--group FRSB Ansatz at $T=0.2$ ($q$ grid, {$n_q=4096$}), against the estimates without drift. In the first three pairs of
columns the first is computed from $P(1,\boldsymbol y)$ and the second is the estimate obtained by dropping the drift integrals in
Eqs.~\eqref{num:moments2}: $\avy{y_2^2}\simeq c_1$, ${\rm cov}(y_1,y_2)/{\rm var}(y_1)\simeq a_1/q_1$ and
$\overline{{\rm var}(y_2|y_1)}\simeq c_1-a_1^2/q_1$, the bar denoting the average over $y_1$. The last pair gives the ratios
$\avy{y_2^2}/c_1$ and $\avy{y_1^2}/q_1$, i.e.\ $1$ plus the relative size of the drift terms of Eqs.~\eqref{num:moments2} in the two
directions: a small correction in $y_2$, a large one in $y_1$.}}
\end{table}
From the table values we observe that $\avy{y_1^2}$ reaches twice $q_1$, as in the Parisi solution, where
the Boltzmann weight pushes the fields away from zero and makes $P(1,y_1)$ bimodal. In the $y_2$ direction $\avy{y_2^2}$ does not grow that much  and the conditional variance agrees with $c_1-a_1^2/q_1$ within $2\times10^{-2}$ (relative). The jumps $\Delta a$,
$\Delta c$ enter only the local measure inside a state and do not broaden $P$, while $a(x)$ -- the overlap between the
magnetization of a state and the soft mode of another one -- and $c(x)$ -- the overlap between the soft modes of different
states -- are tiny: at $m=0.15$, $C\simeq6.5\times10^{-2}$ but $c_1\simeq8\times10^{-6}$.
\begin{figure}[t!]
\centering
\includegraphics[width=0.85\linewidth]{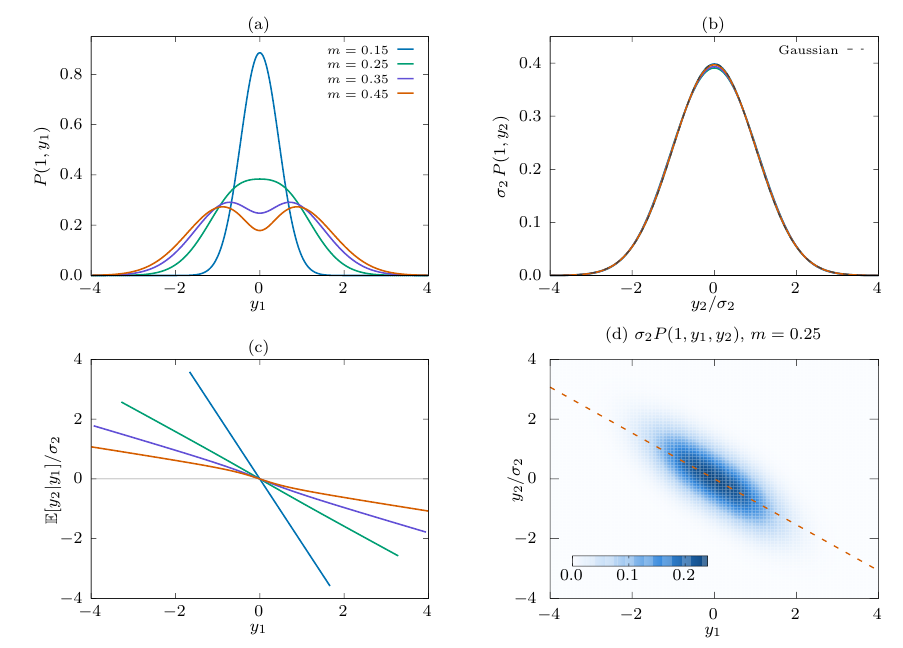}
\caption{Distribution of the common fields at $x=1$ in the complete FRSB solution at $T=0.2$ (${\ell_{\max}}=3$, {$q$ grid, {$n_q=4096$}}).
(a) Marginal in $y_1$ from $m=0.15$ to $m=0.45$ (below $m_{0}$ of the one group Parisi solution).
(b) Marginal in $y_2$ in units of $\sigma_2{\equiv\avy{y_2^2}^{1/2}}$, on top of the standard Gaussian (dashed). 
(c) Conditional mean
$\mathbb E[y_2|y_1]$ in units of $\sigma_2$, decreasing with $y_1$, the two fields are anticorrelated. 
(d) Joint distribution{, $\sigma_2P(1,y_1,y_2)$ (colour scale) as a function of $y_1$ and $y_2/\sigma_2$,} at $m=0.25$, compared with the line $y_2=(a_1/q_1)\,y_1$.}
\label{fig:frsb-fields}
\end{figure}

Since $a(x)$ and $c(x)$ are tiny along the whole branch, while $A$ and $C$ are not, the soft modes
of different states are slightly correlated, as already observed in the 1RSB solution
\cite{DeChirico26}, and $P$ is confined to a strip of width {$\avy{y_2^2}^{1/2}\simeq\sqrt{c_1}$}
around $y_2=0$, which closes at the merging point, where $P(1,\boldsymbol y)\to P(1,y_1)\,\delta(y_2)$.

We therefore can expand in powers of $y_2$ around $y_2=0$ at order ${\ell_{\max}}$ with the variables
\begin{equation}
m_{1,0}=\partial_{y_1}\phi,\qquad g_k=\partial_{y_2}^k\phi\quad(k=1,\dots,{\ell_{\max}}),\qquad
M_n=\int dy_2\,y_2^n\,P\quad(n=0,\dots,{\ell_{\max}}),
\label{num:vars}
\end{equation}
functions of $x$ and $y_1$ only: {$m_{1,0}$} and $g_1$ are $m_1$ and $m_2$ on the line
$y_2=0$, and any average of a function $F=\sum_jF_j(y_1)\,y_2^j$ becomes the finite
sum $\avyx{F}=\sum_j\int dy_1\,F_j\,M_j$. Since $\phi$ itself is expanded, rather
than $m_1$ and $m_2$ separately, the two remain derivatives of the same function at
every order of the truncation: on the line $y_2=0$ and its neighbourhood,
\begin{equation}
m_1=m_{1,0}+\sum_{j\ge1}\frac{y_2^j}{j!}\,g_j',\qquad m_2=\sum_{j\ge0}\frac{y_2^j}{j!}\,g_{j+1},
\label{num:mexp}
\end{equation}
with $'\equiv\partial_{y_1}$. 
Differentiating the 2G antiparabolic equation Eq.~(\ref{eq:Parisi2G_full}) $k$ times with respect to $y_2$ at $y_2=0$, {with
the nonlinear term written as $\dot q(x)m_1^2+2\dot a(x)m_1m_2+\dot c(x)m_2^2$,} gives the hierarchy
\begin{align}
\partial_xm_{1,0}={}&-\tfrac12\dot q(x)m_{1,0}''-\dot a(x)g_1''-\tfrac12\dot c(x)g_2'
-\tfrac{\beta x}{2}\,\partial_{y_1}\big[\dot q(x)m_{1,0}^2+2\dot a(x)m_{1,0}g_1+\dot c(x)g_1^2\big],\nonumber\\
\partial_xg_k={}&-\tfrac12\dot q(x)g_k''-\dot a(x)g_{k+1}'-\tfrac12\dot c(x)g_{k+2}-\tfrac{\beta x}{2}\,S_k,
\label{num:ghier}\\
S_k={}&\sum_{j=0}^k\binom kj\big[\dot q(x)D_jD_{k-j}+2\dot a(x)D_jg_{k-j+1}+\dot c(x)g_{j+1}g_{k-j+1}\big],\nonumber
\end{align}
with $D_0=m_{1,0}$ and $D_j=g_j'$ for $j\ge1$. The order $k$ is fed by the orders $k+1$, through $\dot a(x)$, and $k+2$, through
$\dot c(x)$, and the hierarchy is closed by $g_{{\ell_{\max}}+1}=g_{{\ell_{\max}}+2}=0$. The boundary condition needs no expansion: in
Eq.~(\ref{boundary_h}) $y_2$ enters only through the factor $e^{\beta t\,y_2}$ of $e^{\beta t\mu_z}$, so that
\begin{equation}
\beta\phi(1,y_1,y_2)=\beta\phi(1,y_1,0)+\ln\avh{e^{\beta t\,y_2}}\big|_{y_2=0},\qquad
g_k(1,y_1)=\beta^{k-1}\kappa_k[t],
\label{num:gbc}
\end{equation}
where $\kappa_k[t]$ is the $k$-th cumulant of $t=\tanh\beta h$ under the local measure at $y_2=0$
($g_1=\avh{t}$, $g_2=\beta(\avh{t^2}-\avh{t}^2)$, \dots), while $m_{1,0}(1,y_1)=m\avh{t}+\avh{\delta m}$. 

Likewise, the local
averages entering $Q$, $A$, $C$, $\Phi_{2G}$ and $f$ are power series in $y_2$ of the ratios
$\avh{O\,e^{\beta ty_2}}/\avh{e^{\beta ty_2}}$, whose coefficients are the moments $\avh{O\,t^j}$ at $y_2=0$ (the
explicit dependence of $\delta m=\beta(1-t^2)z$ on $y_2$, through $z_1$, is included in the series). 
At $x=1$ there is
therefore no approximation beyond the truncation at order ${\ell_{\max}}$. 

{The distribution $P$ enters only through its moments $M_n$ in $y_2$, Eq.~(\ref{num:vars}). Multiplying
Eq.~(\ref{eq:flow-P-main}) by $y_2^n$ and integrating over $y_2$,}
\begin{equation}
\partial_xM_n=\tfrac12\dot q(x)\,\partial_{y_1}^2M_n-n\,\dot a(x)\,\partial_{y_1}M_{n-1}
+\tfrac12n(n-1)\,\dot c(x)M_{n-2}-\beta x\,\partial_{y_1}J_n+n\,\beta x\,I_{n-1},
\label{num:moments}
\end{equation}
{where $J_n$ and $I_{n-1}$ are the $y_2$--moments of $(\dot q(x)m_1+\dot a(x)m_2)P$ and $(\dot a(x)m_1+\dot c(x)m_2)P$.
With the expansions~(\ref{num:mexp}), $m_1=\sum_j\frac{y_2^j}{j!}D_j$ and $m_2=\sum_j\frac{y_2^j}{j!}g_{j+1}$, they read
\begin{equation*}
J_n=\sum_{j=0}^{{\ell_{\max}}-n}\frac1{j!}\big[\dot q(x)\,D_j+\dot a(x)\,g_{j+1}\big]M_{n+j},\qquad
I_{n-1}=\sum_{j=0}^{{\ell_{\max}}-n+1}\frac1{j!}\big[\dot a(x)\,D_j+\dot c(x)\,g_{j+1}\big]M_{n-1+j},
\end{equation*}
with $g_{{\ell_{\max}}+1}=0$, the sums being cut where the moments are closed, $M_{n>{\ell_{\max}}}=0$.

The initial condition is $M_0(0,y_1)=\delta(y_1)$,
$M_{n\ge1}(0,y_1)=0$. 
The moments with $n\ge1$ are generated only by $\dot a$ and $\dot c$, so that for $a=c=0$ they vanish,
$m_{1,0}$ and $g_1$ decouple from the higher $g_k$, and the reduced flow~(\ref{red:flow}) is recovered.

\paragraph*{Truncation test.} 
Since the fields depend on $y_2$ through $\beta y_2$, the term of order $n$ is of order
$(\beta\sigma_2)^n$, with $\sigma_2\equiv\avy{y_2^2}^{1/2}$. {At $T=0.2$, $\beta\sigma_2\le0.015$; for $m=0.35$ ($n_x=256$) we obtain} the following values of the complexity truncating at the ${\ell_{\max}}^{\rm th}$ moment ${\ell_{\max}}=1$, $2$, $3$, $4$:
$\Sigma\times10^4=2.155$, $2.168167$, $2.168164$, $2.168164$, respectively. 

 ${\ell_{\max}}=1$, which misses the susceptibility
$g_2$, is off at the third digit, while ${\ell_{\max}}=3$ and $4$ agree within {$10^{-7}$--$10^{-8}$} in $f$ and $\Sigma$ along the whole branch.

At $T=0$ ($1\le y\le16$, $n_x=1024$ and $4096$), ${\ell_{\max}}=4$ changes $e$ by at most $10^{-10}$ and $\Sigma$ by at most $2\times10^{-9}$ for $y\ge2$, and leaves $\sigma_0$, $\epsilon_0$ (Eq.~\eqref{eq:sigma0Delta0}) and $e_{\rm GS}$ (Sec.~\ref{sec:excited-scaling}) unchanged, while ${\ell_{\max}}=2$ shifts $e$ by
$4\times10^{-8}$ ($y=4$) to $10^{-9}$ ($y=16$) and $\sigma_0$ by $3\times10^{-6}$, far below their errors.
 We used ${\ell_{\max}}=3$ for all presented data in this paper.

\paragraph*{Integration.} The ${\ell_{\max}}+1$ fields $m_{1,0},g_1,\dots,g_{\ell_{\max}}$ and the ${\ell_{\max}}+1$ moments $M_0,\dots,M_{\ell_{\max}}$ are functions
of $y_1$ only, each of the type solved in Ref.~\cite{Crisanti02b}, and all have the same diffusion, $\tfrac12\dot q(x)\,\partial_{y_1}^2$
on the grid in $x$ (or unity, $\tfrac12\partial_{y_1}^2$ in the variable $q$){, and they are integrated as in Sec.~\ref{app:num-ps}, with
common factors~(\ref{num:En}). Only this diffusion, common to all orders, is integrated exactly; the couplings between different
orders, through $\dot a$ and $\dot c$, are added to the transport $\mathcal T$ of Eq.~(\ref{num:split}) and stepped explicitly
with AB3, Eq.~(\ref{num:AB3})}. 

The order parameters are updated as in the reduced Ansatz. On the grid in $x$, the functions $q(x)$, $a(x)$, $c(x)$ are updated from
Eqs.~(\ref{eq:stat2G}), the averages being finite sums over the moments.{ }In the variable $q$, $x(q)$, $a(q)$, $c(q)$ from the
$3\times3$ system of Sec.~\ref{app:num-q}.

\paragraph*{Truncation ${\ell_{\max}}=2$.} 
To illustrate the procedure we write explicitly the equations truncated at {second order in the $y_2$ moments}.
The variables are $m_{1,0}$, $g_1$, $g_2$ and $M_0$, $M_1$, $M_2$, so that
$$m_1=m_{1,0}+y_2\,g_1'+\tfrac12y_2^2\,g_2' \qquad , \qquad m_2=g_1+y_2\,g_2.$$ 
The hierarchy~(\ref{num:ghier}) reads
\begin{align*}
\partial_xm_{1,0}={}&-\tfrac12\dot q\,m_{1,0}''-\dot a\,g_1''-\tfrac12\dot c\,g_2'
-\tfrac{\beta x}{2}\,\big[\dot q\,m_{1,0}^2+2\dot a\,m_{1,0}g_1+\dot c\,g_1^2\big]',\\
\partial_xg_1={}&-\tfrac12\dot q\,g_1''-\dot a\,g_2'
-\beta x\big[\dot q\,m_{1,0}g_1'+\dot a\,(m_{1,0}g_2+g_1g_1')+\dot c\,g_1g_2\big],\\
\partial_xg_2={}&-\tfrac12\dot q\,g_2''
-\beta x\big[\dot q\,(m_{1,0}g_2'+g_1'^2)+\dot a\,(2g_1'g_2+g_1g_2')+\dot c\,g_2^2\big],
\end{align*}
and Eqs.~(\ref{num:moments}), with $J_n$ and $I_{n-1}$ truncated at $M_2$,
\begin{align*}
\partial_xM_0={}&\tfrac12\dot q\,M_0''-\beta x\big[\dot q\,(m_{1,0}M_0+g_1'M_1+\tfrac12g_2'M_2)+\dot a\,(g_1M_0+g_2M_1)\big]',\\
\partial_xM_1={}&\tfrac12\dot q\,M_1''-\dot a\,M_0'-\beta x\big[\dot q\,(m_{1,0}M_1+g_1'M_2)+\dot a\,(g_1M_1+g_2M_2)\big]'\\
&+\beta x\big[\dot a\,(m_{1,0}M_0+g_1'M_1+\tfrac12g_2'M_2)+\dot c\,(g_1M_0+g_2M_1)\big],\\
\partial_xM_2={}&\tfrac12\dot q\,M_2''-2\dot a\,M_1'+\dot c\,M_0-\beta x\big[(\dot q\,m_{1,0}+\dot a\,g_1)M_2\big]'
+2\beta x\big[\dot a\,(m_{1,0}M_1+g_1'M_2)+\dot c\,(g_1M_1+g_2M_2)\big],
\end{align*}
with $'\equiv\partial_{y_1}$. The averages in Eqs.~(\ref{eq:stat2G}) are then, e.g., 
$$\avyx{m_2^2}=\int dy_1\,
(g_1^2M_0+2g_1g_2M_1+g_2^2M_2).$$ 

\subsubsection{Boundary condition, extrapolation and checks}
\label{app:num-checks}
In the boundary condition~(\ref{boundary_h}) the integral over $z$ is Gaussian and is done analytically. The one over $h$ is done on a discretized interval whose spacing divides the interval in $y_1$ and is small compared with both $T$ and $\sqrt{\Delta q}$, so that the same nodes serve all the points of the grid in $y_1$. Close to the merging point, where $\Delta q\to0$, this lattice would become too fine, and it is replaced by a {24--node Gauss--Hermite quadrature of the Gaussian $\mathcal N(h;y_1,\Delta q)$, centred on each node $y_1$ of the grid,} on the scale $\sqrt{\Delta q}$.

The only discretization parameter is thus the
number {$n_x$ or $n_q$} of steps of the flow{ on the $x$ or $q$ grid}. On a grid in $x$ the breakpoint of $q(x)$ makes
$q_1$ and $\Delta q$ converge only as $n_x^{-1}$, and $\Sigma$ close to the merging point not much
faster. In the $q\to s(q)$ parametrization Eq.~\eqref{eq:s_q_homo} all the quantities converge at least as {$n_q^{-2}$}, {which is why
that implementation is used for the computations close to the merging point listed in Sec.~\ref{app:num-scheme}. 

A comparison of the two grids at $T=0.2$, for $0.25\le m\le0.53$ and {$n_x,n_q=512$--$4096$}, shows that the $q$ grid is more accurate
and faster along the whole branch: $f$ agrees with the extrapolated $x$--grid value within $10^{-8}$, while on the $x$ grid
$\Delta q$ and $q_1$ keep an error of $3$--$5\times10^{-4}$ at $n_x=4096$, which the $q$ grid reduces by two to four orders of
magnitude at equal {$n_q=n_x$}, in $50$--$200$ iterations against several hundreds to thousands on the $x$ grid. 

Very close to the merging point ($m\ge0.52$, $\Delta q\lesssim5\times10^{-3}$) the complete Ansatz on the $q$ grid requires steps
$\delta m=0.0025$ or smaller, with which $\Delta q$ converges as {$n_q^{-2}$} up to $m=0.53$. Beyond, $\Sigma<10^{-9}$ is below the
numerical accuracy, but this does not affect the zero--complexity point: $f_0$ agrees with $f_{\rm eq}$ within $6\times10^{-9}$ on
the $q$ grid (Table~\ref{tab:zeroT02}) and within $10^{-8}$ on the $x$ grid. On the $x$ grid $f$ and $\Sigma$ remain accurate, with
errors $\propto n_x^{-2}$, except very close to the merging point.} {Where} the
structure of the solution lies at small $x\sim1/y=T/m$ and $f(m)$ is almost
flat, the next correction, of order $n_x^{-3}$, is not negligible, and we extrapolate $f$, $\Sigma$
and $\Phi_{2G}$ from {three grids $n_x$, $2n_x$, $4n_x$} as
\begin{equation}
X_\infty=\frac{32\,X_{4n_x}-12\,X_{2n_x}+X_{n_x}}{21},
\label{num:rich}
\end{equation}
which removes both terms. {With four grids, $n_x=512$, $1024$, $2048$, $4096$, as in the complete Ansatz at $T=0$
(Sec.~\ref{app:num-T0}), the four--point formula
\begin{equation}
X_\infty=\frac{512\,X_{4096}-224\,X_{2048}+28\,X_{1024}-X_{512}}{315}
\label{num:rich4}
\end{equation}
removes the $n_x^{-2}$, $n_x^{-3}$ and $n_x^{-4}$ terms.}

 The grids used at $T=0.2$ and at $T=0$ are given in Appendix~\ref{app:SI-FRSB-details} and Sec.~\ref{app:num-T0}}. Two properties are not imposed and measure the quality of the
stationary point. (i) The replicated free energy is computed both along the flow,
Eq.~(\ref{eq:Phi2G}), which holds for any $q$, $a$, $c$, and from Eq.~(\ref{eq:Phisol2G}), which
holds only at stationarity: the two differ at second order in the residuals of the stationarity conditions. (ii) The free energy $f$ is computed with Eq.~(\ref{eq:f2G}), i.e.\ as the explicit derivative $\partial(m\Phi_{2G})/\partial m$
at fixed order parameters, which equals the total derivative along the branch only at stationarity; the Legendre relation
$d\Sigma/df=\beta m$ therefore holds only on the solution. It is verified by comparing the secant $\Delta\Sigma/\Delta f$ between
neighbouring values of $m$ with $\beta m$, within the accuracy of the secant, down
to the region close to the merging point where $f$ changes by less than its numerical error
between neighbouring values of $m$. 

For $m\to m^*$ the branch attaches to the annealed
solution at the replicon instability, as the 1RSB one. 

At $m=1$, $A=C=0$ the 2G-FRSB code solves the Parisi (1G)
equations: on the $q$ grid, extrapolated from {$n_q=1024$, $2048$, $4096$, with $n_{y_1}=4096$, $8192$, $16384$ at the three temperatures,} it gives, respectively{,} $f_{\rm eq}=-0.7650733227(1)$, $-0.7634066887(8)$, $-0.763196762(4)$ at $T=0.2$, $0.1$,
$0.05$, with breakpoint $x(q_{\rm EA})=0.540548158(2)$, $0.5456798(5)$, $0.546627(1)$ and Edwards-Anderson parameter $q_{\rm EA}=0.936926849(1)$,
$0.9840921043(5)$, $0.996016403(1)$.

\subsubsection{Zero temperature}
\label{app:num-T0}
{The equations of Appendix~\ref{app:FRSB_T0} are solved with the same scheme, in the variables $(y_1,v_2)$. The grid in
$x$ is uniform in a variable that concentrates the points at $\lambda=y\,x=O(1)$ and tends, for $y\to\infty$, to a grid adapted
to the Parisi solution at $T=0$. The exponentials $e^{\pm y y_1}$ in Eq.~(\ref{T0:bc}) are combined in log-sum-exp form. The
boundary values of the fields at $x=1$, given by Eq.~(\ref{T0:bc}), vary on the scale $\sqrt{\Delta q}$, which decreases as $1/y$,
and oscillations are avoided by taking $n_{y_1}\propto y$. The grids are listed in Table~\ref{tab:gridsT0}.

\paragraph*{Complete Ansatz.} The successive differences in $n_x$ decrease by a factor $3.98$--$4.015$ in $e$ ($3.89$ at $y=0.9$),
confirming errors $\propto n_x^{-2}$, and $e$, $\Sigma$ are extrapolated with the four--point formula~(\ref{num:rich4}).
The quantities fixed by the corner of $q(x)$, $q_1$, $\Delta q$, $k(1)$, $w(1)$, converge instead as
$n_x^{-1}$ (ratios $2.01$--$2.12$) and are extrapolated as $X_\infty+a/n_x+b/n_x^2$ from $n_x=1024$, $2048$, $4096$: $y^2\Delta q\to1.0915(2)$
for $y\to\infty$.
 ${\ell_{\max}}=3$ is enough for the last-digit precision of the displayed results (Sec.~\ref{app:num-complete}).
 
The sweeps were ported to GPU (cuFFT), which reproduce the CPU solutions within $10^{-11}$ in $e$ and made the largest grids
($n_x=4096$, $n_{y_1}=16384$) affordable.

\paragraph*{Reduced Ansatz.} The energy $e$ and the complexity  $\Sigma$ are extrapolated from the two finest grids as $X_\infty=X_{n_x}+(X_{n_x}-X_{n_x/2})/3$.

In both Ans\"atze the Legendre relation $d\Sigma/de=y$ holds within the accuracy of the secant, and for $y\to\infty$ the energy
tends to the Parisi ground--state energy $e_{\rm GS}$~\cite{SchmidtOppermann08}. The behavior of $\Sigma$ and $e$ at large $y$ is
discussed in Appendices~\ref{app:FRSB_scaling} and \ref{app:FRSB_scaling_num}.}

\begin{table}[h!]
\centering
\setlength{\tabcolsep}{10pt}
\begin{tabular}{llll}
\toprule
Ansatz & $y$ & $n_x$ & $n_{y_1}$\\\midrule
complete (${\ell_{\max}}=3$) & $0.9\le y<4$ & $512$, $1024$, $2048$, $4096$ & $2048$\\
 & $4\le y\le6$ & $512$, $1024$, $2048$, $4096$ & $4096$\\
 & $7\le y\le14$ & $512$, $1024$, $2048$, $4096$ & $8192$\\
 & $16$ & $512$, $1024$, $2048$, $4096$ & $16384$\\\midrule
reduced & {$0.9\le y\le14$} & $512$, $1024$ & as above \\
& {$16$, $20$} & $512$, $1024$ &{$16384$}\\
 & {$24$, $32$} & $1024$, $2048$ & $16384$\\
 & $40$, $48$, $64$ & $1024$, $2048$ & $32768$\\
\bottomrule
\end{tabular}
\caption{Grids of the $T=0$ computations: $36$ values of $y$ in the complete Ansatz, up to $y=64$ in the reduced one.}
\label{tab:gridsT0}
\end{table}

\subsection{\texorpdfstring{{The solution at $T=0.2$ and the local fields}}{The solution at T=0.2 and the local fields}}
\label{app:SI-FRSB-details}
\label{sec:2G-FRSB-T02}
{As an illustration we display the solution at $T=0.2$, where the branch runs from the annealed instability $m^*$ to the merging
point $m_0=x(q_{\rm EA})$. The two--group FRSB data are computed on the $q$ grid (Sec.~\ref{app:num-q}) up to {$n_q=4096$}, $f$ and
$\Sigma$ extrapolated with Eq.~(\ref{num:rich}). The zero--complexity points of the
different approximations are compared in Table~\ref{tab:zeroT02}.}
\begin{table}[t!]
\centering
\begin{tabular}{lcccc}
\toprule
 & $m_0$ & $f_0$ & $\Delta q_0$ & $\gamma_0$\\
\midrule
annealed & $0.172473$ & $-0.769347$ & $0.94664$ ($q=0$) & $1.45017$\\
2G $1$RSB, complete \cite{DeChirico26} & $0.289012$ & $-0.765331010$ & $0.304954$ & $1.499902$\\
2G $1$RSB, reduced ($A_1=C_1=0$) \cite{DeChirico26} & $0.288907$ & $-0.765330839$ & $0.306517$ & $1.500004$\\
2G FRSB, reduced ($a=c=0$, Sec.~\ref{app:FRSB_red}) & ${0.54052}$ & ${-0.7650733167}$ & $0$ & $\pi/2$\\
2G FRSB, complete & ${0.54055}$ & ${-0.7650733167}$ & $0$ & $\pi/2$\\
Parisi & $x(q_{\rm EA})={0.540548}$ & ${-0.7650733227}$ & -- & --\\
\bottomrule
\end{tabular}
\caption{Zero--complexity points at $T=0.2$. $\Delta q_0$ is the diagonal {gap} at $\Sigma=0$, $Q-Q_1$ in the $1$RSB
and $Q-q(1)$ in the FRSB Ansatz. $\gamma_0$ is the angle between magnetization and soft mode of a state at $f_0$. {In both the reduced and the complete Ansatz $\cos\gamma=A/\sqrt{QC}$, Eq.~\eqref{eq:gamma}, with $A\neq0$ along the branch (the reduced Ansatz  sets the inter-state correlations $a,c$ to zero). In the FRSB Ansatz $\gamma$ tends to $\pi/2$ as $f\downarrow f_0$, where $A$ and $C$ vanish.}}
\label{tab:zeroT02}
\end{table}

{\paragraph*{The function order parameter $q(x)$.} In the state variable $x$, $q(x)$ grows from zero to an inner plateau before $x=1$, separated
from the diagonal $Q$ by the jump $\Delta q$ (Fig.~\ref{fig:frsb-qx}a and Table~\ref{tab:deltaq}). As $m$ grows the plateau shortens,
$q(1)$ rises towards $Q$ and the jump closes. In the replica variable $x_{\rm r}=m\,x$ the two--group solution has the form of a
one--group solution with breakpoint at $m$: a continuous part, a plateau, the jump at $x_{\rm r}=m$ and $Q$ beyond
(Fig.~\ref{fig:frsb-qx}b). Its continuous part follows Parisi's $q(x)$ at the same temperature, the more closely the larger $m$,
and at the merging point the jump vanishes and the two--group $q(x)$ becomes Parisi's: this is the mechanism behind
$m_0=x(q_{\rm EA})$ and $f_0^{\rm FRSB}=f_{\rm eq}$ (Table~\ref{tab:zeroT02}).}

\begin{figure}[t!]
\centering
\includegraphics[width=0.9\linewidth]{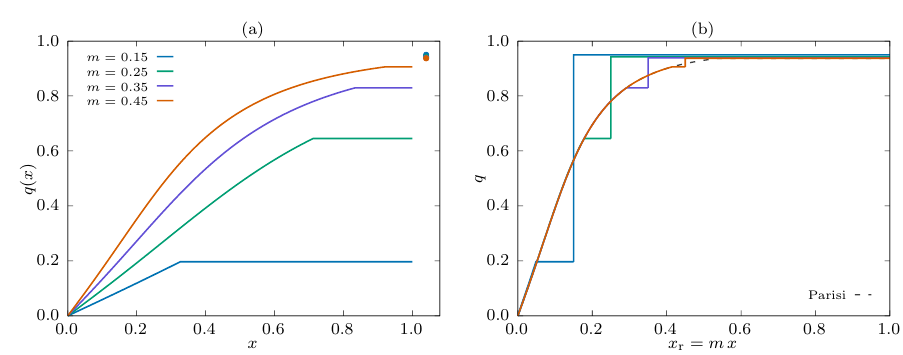}
\caption{The function $q(x)$ of the complete FRSB solution at $T=0.2$ (${\ell_{\max}}=3$, {$q$ grid, $n_{q}=4096$}) for four values of $m$.
(a) In the state variable $x$; the dots at $x=1$ are the diagonal  $Q$. 
 (b) In the replica variable $x_{\rm r}=m\,x$, with $Q$ for $m<x_{\rm r}\le1$, compared with the Parisi
solution at the same temperature (dashed{{, same grid}}).}
\label{fig:frsb-qx}
\end{figure}
\begin{table}[t!]
\begin{center}\small
\begin{tabular}{ccccc}\toprule
$m$ & $q(1)$ & $Q$ & $\Delta q$ & {start of the plateau, $x_b$}\\\midrule
{$0.15$} & {$0.1966$} & {$0.9497$} & {$0.753$} & {$0.326$}\\
{$0.25$} & {$0.6451$} & {$0.9425$} & {$0.297$} & {$0.712$}\\
{$0.35$} & {$0.8292$} & {$0.9388$} & {$0.110$} & {$0.833$}\\
{$0.45$} & {$0.9061$} & {$0.9372$} & {$0.031$} & {$0.922$}\\\bottomrule
\end{tabular}
\end{center}
\caption{{Plateau and jump of $q(x)$ at $T=0.2$, complete Ansatz.}\label{tab:deltaq}}
\end{table}

{\paragraph*{The continuous parts $a(x)$ and $c(x)$.} They  are orders of magnitude smaller than
$A$ and $C$ in the complete Ansatz (Fig.~\ref{fig:frsb-ac}b) (and they are set to zero in the reduced Ansatz).
 Close to $m^*$ they are almost step functions
(Fig.~\ref{fig:frsb-ac}c,d). The complete complexity exceeds the reduced one by less than $10^{-3}$ in relative terms, the
difference vanishing at both ends of the branch (Fig.~\ref{fig:frsb-ac}a; similarly at $T=0.1$ and $0.05$), and the merging
point and $f_0$ are the same in the two Ans\"atze (Table~\ref{tab:zeroT02}): the conclusions drawn with the reduced Ansatz are
unchanged.}

\begin{figure}[t!]
\centering
\includegraphics[width=0.9\linewidth]{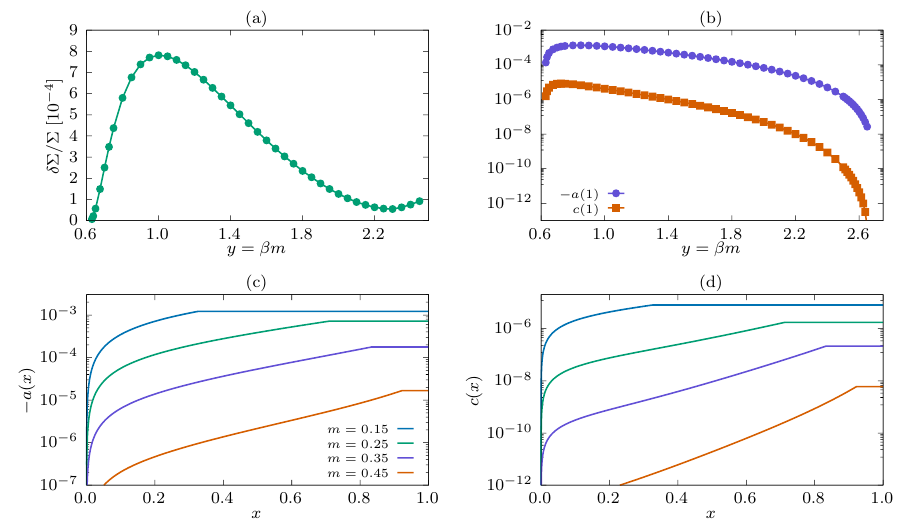}
\caption{Complete FRSB solution at $T=0.2$ (${\ell_{\max}}=3${, $q$ grid}). (a) Relative difference {$\delta\Sigma/\Sigma=(\Sigma^{\rm compl}-\Sigma^{\rm red})/\Sigma^{\rm compl}$} between the complete and the reduced
complexity at equal $f$ for $y\le2.45${;} beyond $y=2.45$ it drops below the numerical accuracy.
(b) Boundary values $-a(1)$ and $c(1)$ vs $y=\beta m$. 
(c), (d) Profiles $-a(x)$ and $c(x)$ at {$n_q=4096$}{, on a logarithmic scale}.}
\label{fig:frsb-ac}
\end{figure}

{\paragraph*{One step versus full RSB.} Both quenched branches leave the annealed curve at $m^*$, where the complete FRSB and
$1$RSB solutions coincide, as expected close to a continuous instability, while the reduced ones deviate already there, since
they impose $a=c=0$ (and $A_1=C_1=0$ in the $1$RSB case of Ref.~\cite{DeChirico26}). Further down the branches separate
(Fig.~\ref{fig:frsb-cmp}): at equal $f$ the $1$RSB complexity is larger, and between $f_0^{\rm 1RSB}$ and $f_{\rm eq}$ the
one--step Ansatz counts states that the full RSB excludes. The $1$RSB branch ends with a finite jump $\Delta q_0$ and
$\gamma_0\simeq1.50$, while the FRSB one closes the jump and reaches $\gamma_0=\pi/2$ (Table~\ref{tab:zeroT02}). Close to
$f_{\rm eq}$, where $f(m)$ is extremely flat, the FRSB order parameters fall almost vertically as functions of $f$, and
$\Sigma\simeq\beta m_0\,(f-f_{\rm eq})$.}

\begin{figure}[t!]
\centering
\includegraphics[width=0.85\linewidth]{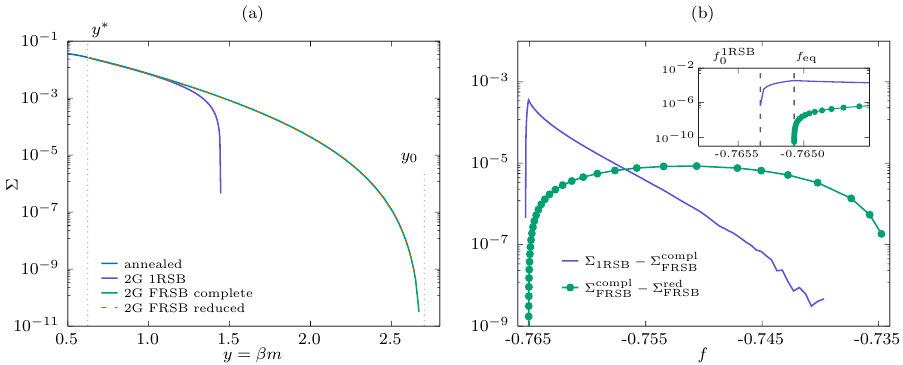}
\caption{Annealed, $1$RSB and FRSB two--group complexities at $T=0.2$. (a) $\Sigma$ versus $y=\beta m$; {the vertical dotted lines mark the annealed instability $y^*=\beta m^*$ and
the merging point $y_0=x(q_{\rm EA})/T$.}  Reduced and complete FRSB on the $q$ grid,
extrapolated in $n_q$. 
(b) Differences at equal $f$: $\Sigma_{\rm 1RSB}-\Sigma_{\rm FRSB}^{\rm compl}$ and
$\Sigma_{\rm FRSB}^{\rm compl}-\Sigma_{\rm FRSB}^{\rm red}$ {(for $m\le0.49$)}; 
 {the inset zooms on $-0.7658<f<-0.7645$, where} the dotted lines mark $f_0^{\rm 1RSB}$ (left) and $f_{\rm eq}$ (right).}
\label{fig:frsb-cmp}
\end{figure}

\paragraph*{Local fields at finite temperature.}
\label{sec:2G-Ph-T}
Fig.~\ref{fig:ph_allT} compares the distribution $P(h)$ at the zero-complexity point of the annealed and quenched 1RSB approximations, and of the  complete FRSB one,
which at that point coincides with the Parisi equilibrium solution. At finite temperature the
differences are small, and all distributions are finite at $h=0$. At $T=0$ the annealed and 1RSB
distributions remain finite at $h=0$, while along the FRSB branch $P(0)$ decreases and vanishes
only for $y\to\infty$: the states above $e_{\rm GS}$ have a finite density of spins with
vanishing local field, and the linear pseudogap opens only at the ground state.

\begin{figure}[t!]
    \centering
    \includegraphics[width=\linewidth]{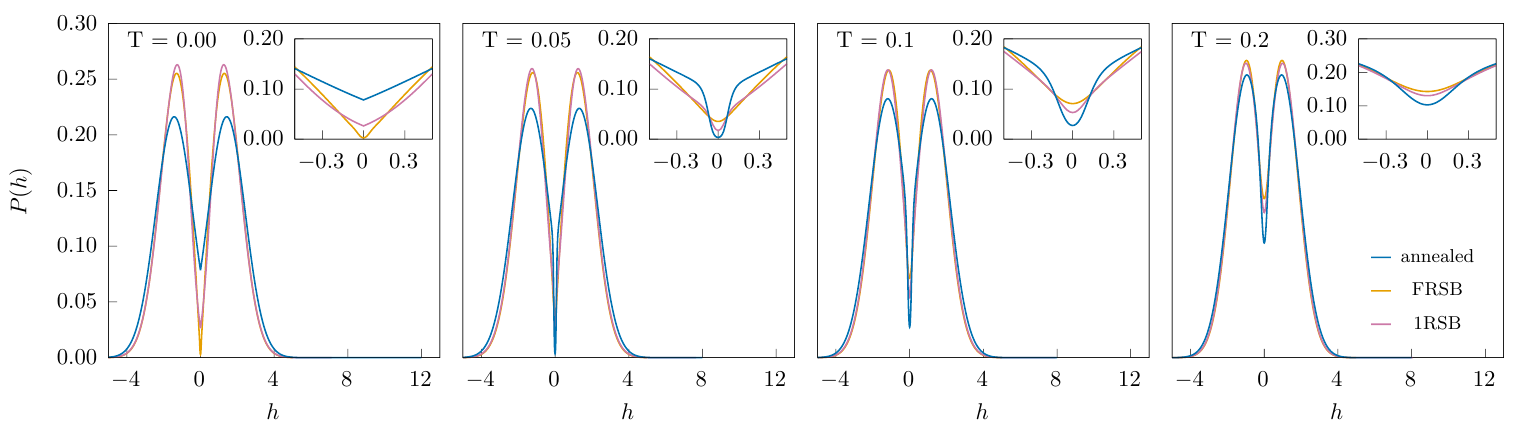}
    \caption{Distribution of local fields $P(h)$ in the annealed (blue), quenched 1RSB (pink) and full-RSB {(ochre)} ansatz, evaluated respectively for their zero-complexity point, and for different values of temperature. The distributions are all normalized to unity.}
    \label{fig:ph_allT}
\end{figure}

\section{{Zero--temperature scaling: the ground state (Pankov) and above it}}
\label{app:pankov}
This appendix details the zero--temperature scaling solution of the (one--group) Parisi equations recalled in
Sec.~\ref{sec:2G-Pankov}, and the computation of the constants of Table~\ref{tab:pankov}.

\subsection{Pankov{'s} scaling variables and flows}
\label{app:pankov-flows}
For $\beta\to\infty$ we use the variables of Ref.~\cite{pankov}, with $\lambda=\beta x$ and
\begin{equation}
{{\eta}\equiv\lambda\,{y_1},\qquad \hat m(x,{\eta})\equiv \tilde m(x,{y_1}),\qquad \hat p(x,{\eta})\equiv\lambda\,P(x,{y_1}),\qquad
\kappa(x)\equiv\frac{\beta^2x^3}{2}\,\dot q(x),}
\label{eq:pk-vars}
\end{equation}
where $\tilde m=\partial_{y_1}\phi$ is the local magnetization and $P(x,{y_1})$ the distribution of the frozen field at scale $x$.
A word of notation, the function $\hat p$ is not a normalized probability density in ${\eta}$. The probability is $P\,d{y_1}=\lambda^{-2}\,\hat p\,d{\eta}$,
{therefore the density is $\hat p/\lambda^{2}$.} 
Because of the
linear pseudogap, the fraction of fields with $|{\eta}|<Z$ scales as $Z^2/\lambda^2$, and the factor $\lambda^2$ makes $\hat p$
independent of $x$ in the scaling regime, matches $\hat p\simeq\gamma_{\rm P}|{\eta}|$ to $P\simeq\gamma_{\rm P}|{y_1}|$ with the same slope,
and removes $\lambda$ from the stationarity condition below.

{Since $\partial_x|_{y_1}=x^{-1}\big(x\,\partial_x|_{\eta}+{\eta}\,\partial_{\eta}\big)$ and $\partial_{y_1}=\lambda\,\partial_{\eta}$,} the
one--group cases of Eqs.~\eqref{eq:flow-m-main} and \eqref{eq:flow-P-main} become
\begin{align}
{x\,\partial_x\hat m}&=-\kappa(x)\,\big(\hat m''+2\,\hat m\,\hat m'\big)-{\eta}\,\hat m' ,
\label{eq:pk-flow-m}\\
{x\,\partial_x\hat p}&=\kappa(x)\,\big[\hat p''-2\,(\hat p\,\hat m)'\big]-{\eta}\,\hat p'+\hat p ,
\label{eq:pk-flow-p}
\end{align}
primes denoting derivatives with respect to ${\eta}$  and $x\,\partial_x=\partial/\partial\ln x$ at fixed ${\eta}$. The magnetization is integrated {from $x=1$ towards $x\to0$, starting from its value at
$x=1$,} where $\lambda=\beta$ and ${\eta}=\beta {y_1}$,
\begin{equation}
\hat m(1,{\eta})=\tanh {\eta} ,
\label{eq:pk-bc}
\end{equation}
and $\hat p$ {from small $x$ up to $x=1$}. The function $\kappa(x)$ is fixed by the stationarity of the Parisi functional with
respect to $q(x)${: in the one--group case ($m_1=m_2=\tilde m$, $a=c=0$) the first of Eqs.~\eqref{eq:stat2G} reads
$q(x)=\langle \tilde m^2\rangle_x$, and its derivative in $x$, by Eq.~\eqref{num:dq} with $u=v=\tilde m$, is $\dot q=\dot q\,\langle(\partial_{y_1}\tilde m)^2\rangle_x$,
i.e.\ wherever $\dot q\neq0$}, 
$$\langle(\partial_{y_1}\tilde m)^2\rangle_x=1$$
 (at $x=1$, where $\partial_{y_1}\tilde m=\beta(1-\tilde m^2)$, this is the marginality
condition $\beta^2\langle(1-\tilde m^2)^2\rangle=1$).  Since $\partial_{y_1}\tilde m=\lambda\,\hat m'$, in the scaling variables  it reads
\begin{equation}
\int d{\eta}\;\hat p(x,{\eta})\,\hat m'(x,{\eta})^2=1 .
\label{eq:pk-stat}
\end{equation}
{Eqs.~\eqref{eq:pk-flow-m}--\eqref{eq:pk-stat} are exact at any $T$ and do not contain $\beta$. 
The temperature enters
only through the window $x=O(T)$ (where $\lambda=O(1)$, $q(x)$ rises from $q(0)$ and $P(0,{y_1})=\delta({y_1})$) 
and through the fields ${y_1}=O(1)$, i.e.\ $|{\eta}|=O(\beta)$. 

For $T\to0$ at fixed $x>0$ and ${\eta}$, $\lambda=\beta x\to\infty$. Equivalently, the window where $\lambda\le\Lambda$, i.e.\
$x\le\Lambda T$ for any fixed $\Lambda$, collapses onto $x=0$, where the flows reach the fixed point of Sec.~\ref{app:pankov-scaling}, and the fields ${y_1}=O(1)$ move to $|{\eta}|\to\infty$, where
$\hat m=\pm1$ and $\hat p\simeq\gamma_{\rm P}|{\eta}|$. The computation therefore describes the fields ${y_1}=O(T)$ at every $x$, but not the
bulk ${y_1}=O(1)$ that fixes the ground--state energy, which is not an output (as in Ref.~\cite{pankov}).}

\subsection{The scaling problem at the ground state}
\label{app:pankov-scaling}
For $x\to0$ the flows reach a fixed point, {$x\,\partial_x\hat m=x\,\partial_x\hat p=0$}, with constant $\kappa$: this is the
scale--invariant solution of Sec.~\ref{sec:2G-Pankov}. It solves the pair of ordinary differential equations
\begin{align}
&\kappa\,\hat m_0''+\big(2\kappa\,\hat m_0+{\eta}\big)\,\hat m_0'=0,
&&\hat m_0(0)=0,\quad \hat m_0({\eta}\to\infty)=1 ,
\label{eq:pk-ode-m}\\
&{\kappa\big[\hat p_0''-2\,(\hat p_0\,\hat m_0)'\big]-{\eta}\,\hat p_0'+\hat p_0=0},
&&{\hat p_0(-{\eta})=\hat p_0({\eta})},
\label{eq:pk-ode-p}
\end{align}
with $\hat m_0$ odd. {Eq.~\eqref{eq:pk-ode-m} is linear and of first order in $\hat m_0'$, so that
$\hat m_0'({\eta})=\hat m_0'(0)\,e^{-{\eta}^2/2\kappa-2M({\eta})}$, with $M({\eta})\equiv\int_0^{\eta}\hat m_0(s)\,ds$, and, imposing $\hat m_0(\infty)=1$,
\begin{equation}
\hat m_0({\eta})=\frac{\int_0^{\eta} ds\;e^{-s^2/2\kappa-2M(s)}}{\int_0^\infty ds\;e^{-s^2/2\kappa-2M(s)}}  = \hat m_0'(0) \int_0^{\eta} ds\;e^{-s^2/2\kappa-2M(s)}.
\label{eq:pk-quad}
\end{equation}
Indeed, the slope $\hat m_0'(0)$ is the inverse of the denominator. At given $\kappa$, Eq.~\eqref{eq:pk-quad} is solved 
by adjusting a trial slope $\hat m_0'(0)$ until $\hat m_0(Z) = 1$ at large Z (shooting), 
or equivalently by iterating it on $M$. For ${\eta}\to\infty$, $M({\eta})\simeq {\eta}-c$, with $c=\int_0^\infty(1-\hat m_0)\,d{\eta}$, and
\begin{equation*}
1-\hat m_0({\eta})=  \hat m_0'(0) \int_{\eta}^{\infty} ds\;e^{-s^2/2\kappa-2M(s)} \simeq A \int_{\eta}^{\infty} ds\;e^{-s^2/2\kappa-2s} \simeq\frac{A\kappa}{{\eta}}\,e^{-{\eta}^2/2\kappa-2{\eta}},\qquad A=\hat m_0'(0)\,e^{2c}.
\end{equation*}
For large ${\eta}$ $\hat m_0({\eta})$ reaches $1$ faster than any exponential. Without the {rescaling} term $-{\eta}\,\hat m_0'$, Eq.~\eqref{eq:pk-ode-m} would
give $\hat m_0'+\hat m_0^2=1$, i.e.\ $\hat m_0=\tanh {\eta}$, which approaches $1$ only exponentially.} In
Eq.~\eqref{eq:pk-ode-p}, where we can set $\hat m_0=1$ up to these Gaussian corrections, an exact solution is the linear function {$\hat p_0={\eta}+2\kappa$}, the linear
pseudogap. Another independent solution grows as $e^{{\eta}^2/2\kappa}$. To avoid explosions, the solution is, therefore, integrated inward from a
large ${\eta}=Z$, starting on the linear one {($\hat p_0=Z+2\kappa$, $\hat p_0'=1$)}, which is the stable direction. The parameter $\kappa$
is the eigenvalue fixed by the parity condition
\begin{equation}
{\hat p_0'(0)=0} .
\label{eq:pk-eigen}
\end{equation}

{Eq.~\eqref{eq:pk-ode-p} is linear and homogeneous, so it fixes only the shape of the solution: $\hat p_0$ is the one
normalized to unit asymptotic slope, $\hat p_0\simeq|{\eta}|+2\kappa$. The physical fixed point is $\hat p(x\to0,{\eta})=\gamma_{\rm P}\,\hat p_0({\eta})$,} and its amplitude follows from the stationarity in the scaling region. On the one hand, integrating
$\dot q=2\kappa/\beta^2x^3$ up to the plateau gives, as in Eq.~\eqref{eq:pankov-1mq}, $1-q(x)\simeq\kappa/\lambda^2$. On the other
hand, by the one--group stationarity $q(x)=\langle\tilde m^2\rangle_x$ (Eq.~\eqref{eq:stat2G}) and $\int d{y_1}\,P(x,{y_1})=1$,
\begin{equation*}
1-q(x)=\int d{y_1}\,P(x,{y_1})\,[1-\tilde m^2(x,{y_1})]
=\lambda^{-2}\int d{\eta}\,\hat p(x,{\eta})\,[1-\hat m^2(x,{\eta})]\ \xrightarrow{x\to0}\ 
\frac{\gamma_{\rm P}}{\lambda^{2}}\int d{\eta}\,\hat p_0({\eta})\,[1-\hat m_0^2({\eta})],
\end{equation*}
where we used $d{y_1}=d{\eta}/\lambda$ and $P=\lambda^{-1}\hat p$. The integral converges, since $1-\hat m_0^2$ decays as $e^{-{\eta}^2/2\kappa}$,
and only the small fields contribute, where the scaling form holds. Equating it to $\kappa/\lambda^2$
\begin{equation}
\gamma_{\rm P}=\frac{\kappa}{\int d{\eta}\;{\hat p_0({\eta})}\,\big(1-\hat m_0({\eta})^2\big)} .
\label{eq:pk-gamma}
\end{equation}
For $|{\eta}|\to\infty$, {$\hat p=\gamma_{\rm P}\hat p_0\simeq\gamma_{\rm P}(|{\eta}|+2\kappa)$, i.e.\ $P(x,{y_1})\simeq\gamma_{\rm P}(|{y_1}|+2\kappa/\lambda)$:
the field distribution is linear, $P\simeq\gamma_{\rm P}|{y_1}|$, for $1/\lambda\ll|{y_1}|\ll1$, and is filled in below
$|{y_1}|\sim1/\lambda=T/x$, where $P(x,0)=\gamma_{\rm P}\, \hat p_0(0)/\lambda>0$. At finite $T$ this is not a true pseudogap: $P(x,0)=O(T/x)$
vanishes, and the linear law extends down to ${y_1}=0$, only for $T\to0$.

 The slope does not change along the flow. At every
$x$, $\hat m\to\pm1$ for $|{\eta}|\gg1$, where Eq.~\eqref{eq:pk-flow-p} becomes 
$$x\,\partial_x\hat p=\kappa(x)(\hat p''\mp2\hat p')-{\eta}\,\hat p'+\hat p.$$
For $\hat p=\gamma|{\eta}|+\chi(x)$ the terms in ${\eta}$ cancel, and $x\,\chi'(x)=\chi(x)-2\kappa(x)\gamma$: a linear profile keeps its slope,
and only its intercept $\chi$ evolves (a linear law has no scale, and {the rescaling of ${\eta}$} leaves it unchanged). 
Hence $\gamma_{\rm P}$, fixed
at $x\to0$, is the slope of the linear law at every $x$. At $x=1$ it gives the field distribution behavior 
$P(h)\simeq\gamma_{\rm P}|h|$ for $T\ll|h|\ll1$.

For $T\to0$ a true pseudogap is thus present at every fixed $x>0$: the crossover from the Gaussian $P(x,{y_1})$ of small $x$ to the
pseudogapped one takes place within the window $x=O(T)$, i.e.\ $\lambda=O(1)$, where also $q(x)$ rises to $1-q=O(T^2/x^2)$. The approach is slow: in the Parisi solution at $T=0.2$, $0.1$, $0.05$,
$P(x,{y_1})$ depends on $x$ and $T$ only through $\lambda$, but the slope of the linear law approaches $\gamma_{\rm P}$ only for
$\lambda\gtrsim10$ (Fig.~\ref{fig:pxy-scaling}); at $T=0.2$, where $\lambda\le\beta\,x(q_{\rm EA})\simeq2.7$ (Tables~\ref{tab:f0} and \ref{tab:zeroT02}), the linear law never develops.} 

\begin{figure}[t!]
\centering
\includegraphics[width=\linewidth]{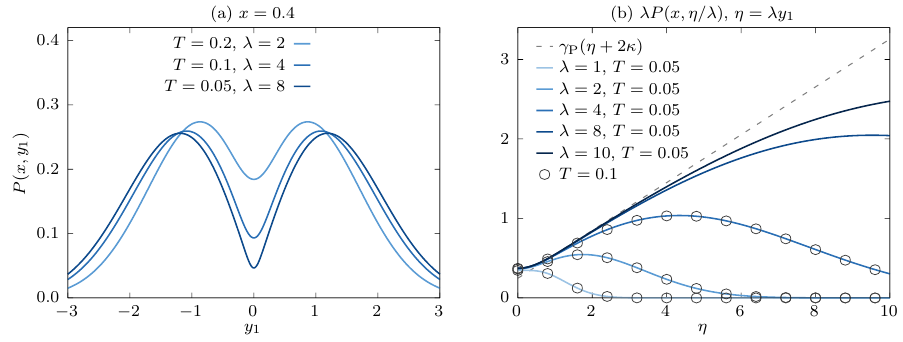}
\caption{{Distribution $P(x,{y_1})$ of the frozen field in the Parisi solution, rebuilt from $q(x)$ at $T=0.2$, $0.1$,
$0.05$; the colour gives $\lambda=\beta x$. (a) At fixed $x=0.4$ the dip at ${y_1}=0$ deepens as $T$ decreases. (b) $\lambda P(x,{\eta}/\lambda)$
against ${\eta}=\lambda {y_1}$ at $T=0.05$ (lines) and $T=0.1$ (circles): at equal $\lambda$ the two temperatures coincide; with growing
$\lambda$ the curves approach the scaling form $\gamma_{\rm P}\hat p_0({\eta})$, whose asymptote $\gamma_{\rm P}({\eta}+2\kappa)$ is dashed.}}
\label{fig:pxy-scaling}
\end{figure}

The scaling problem gives the first three constants of Table~\ref{tab:pankov}: $\kappa$, $\gamma_{\rm P}$ and
$\hat m_0'(0)$.

\subsection{The full {$x$--dependent ground--state} solution}
\label{app:pankov-full}
The remaining constants require the solution of Eqs.~\eqref{eq:pk-flow-m}--\eqref{eq:pk-flow-p} at all $x\in[x_0,1]$,
with the scaling solution as initial condition for $\hat p$ at a small $x_0$ ($\hat p(x_0,{\eta})=\gamma_{\rm P}\,{\hat p_0({\eta})}$) and
Eq.~\eqref{eq:pk-bc} for $\hat m$ at $x=1$. Both are integrated {on a grid uniform in $\ln x$} with a Crank--Nicolson scheme{~\cite{CrankNicolson47}} (predictor--corrector
for the term $\hat m\hat m'$; $\hat m(\pm Z)=\pm1$, and linear extrapolation of $\hat p$ at $\pm Z$, where the linear
asymptote is exact), and $\kappa(x)$ is updated until Eq.~\eqref{eq:pk-stat} holds at every $x$, by
$\kappa(x)\leftarrow\kappa(x)\big[\int d{\eta}\,\hat p\,\hat m'^2\big]^{\mu}${, with a damping exponent $0<\mu\le1$} \cite{pankov}. 

{The solution at $x=1$, where $\lambda=\beta$, gives the physical quantities through the change of
variables $$P(1,{y_1})\,d{y_1}=T^2\,\hat p(1,{\eta})\,d{\eta} \qquad, \qquad {\eta}=\beta {y_1}.$$ 
The self--overlap of a state, $q(1)=q_{\rm EA}$
 and the weight of zero fields  $P(1,0)$
 }
 satisfy the equations
\begin{align}
\beta^2\big(1-q(1)\big)&=\int d{\eta}\;\hat p(1,{\eta})\,\big(1-\tanh^2{\eta}\big),
\label{eq:pk-q1}\\
\frac{P(1,0)}{T}&=\hat p(1,0).
\label{eq:pk-P10}
\end{align}
{The entropy per spin, $S=-\partial f/\partial T$, vanishes as $T^2$ for $T\to0$. Inside an equilibrium state it is
the entropy of the TAP free energy, Eq.~\eqref{eq:FTAP}: differentiating
$$\beta F_{\rm TAP}=-\beta\sum_{i<j}J_{ij}\tilde m_i\tilde m_j-\frac{\beta^2N}{4}(1-q)^2
+\sum_{i}\left[\frac{1+\tilde m_i}{2}\ln\frac{1+\tilde m_i}{2}+\frac{1-\tilde m_i}{2}\ln\frac{1-\tilde m_i}{2}\right]$$
with respect to $T$, $S$ is the
binary entropy of the local magnetizations $\tilde m=\tanh\beta h$, which equals $\ln2\cosh\beta h-\beta h\tanh\beta h$, minus the
Onsager correction:
\begin{equation*}
S=\int d{y_1}\,P(1,{y_1})\,\big[\ln2\cosh\beta {y_1}-\beta {y_1}\tanh\beta {y_1}\big]-\frac{\beta^2}{4}\big(1-q(1)\big)^2 .
\end{equation*}
In the scaling variables both terms are of order $T^2$, and}
\begin{equation}
\beta^2S=-\frac14\Big[\beta^2\big(1-q(1)\big)\Big]^2+\int d{\eta}\;\hat p(1,{\eta})\,\big[\ln2\cosh {\eta}-{\eta}\tanh {\eta}\big].
\label{eq:pk-S}
\end{equation}
{Finally,} the breakpoint $x_{\max}$ is obtained from Eq.~\eqref{eq:xmax-formula} with $P(1,{y_1})=T\,\hat p(1,\beta {y_1})$. These are the last four constants of Table~\ref{tab:pankov}.

\subsection{The two--group scaling {problem} above the ground state}
\label{app:FRSB_scaling}
{The scaling functions $\vartheta$, $\Theta$ of the excited marginal states at $T=0$ were introduced in
Sec.~\ref{sec:scaling-fn} through the distribution $P(h)$ of the local field inside a state and its cumulative distribution
$\Pi(h_0)$, the fraction of spins with $|h|<h_0$:
$$P(h)=y^{-1}\vartheta(y\,h),\qquad \Pi(h_0)=y^{-2}\,\Theta(y\,h_0),\qquad \Theta({\nu})=2\int_0^{\nu}\vartheta({\nu}')\,d{\nu}',\qquad {\nu}\equiv y\,|h| .$$
They are $y^2$ times the density and the cumulative distribution of ${\nu}$, and they become independent of $y$ for $y\to\infty$.}
Here we show that {they} are the
solution of a closed problem that does not contain $y$. It is the analogue of Pankov's zero--temperature problem of
Secs.~\ref{app:pankov-flows}--\ref{app:pankov-full}, with the two--group boundary condition in place of $\hat m(1,{\eta})=\tanh {\eta}$.

\paragraph*{Scaled equations.} In the reduced Ansatz {the ratio $m_1(x,y_1,0)/m$ obeys the Parisi flow at inverse
temperature $y=\beta m$: with $\hat m\equiv m_1/m\,$, the first of Eqs.~\eqref{red:flow} 
\begin{equation}
    \frac{\partial m_1}{\partial x}=-\frac{\dot q(x)}{2}\,\frac{\partial^2 m_1}{\partial y_1^2}-\frac{\beta x}{2}\,\dot q(x)\,\frac{\partial \left(m_1^2\right)}{\partial y_1}\quad  \Longrightarrow \quad   \frac{\partial \hat m}{\partial x}=-\frac{\dot q(x)}{2}\,\frac{\partial^2 \hat m}{\partial y_1^2}-\frac{\beta m x}{2}\,\dot q(x)\,\frac{\partial \left(\hat m^2\right)}{\partial y_1}
\end{equation}
that is, Parisi's equation with $\beta\to y$
(Sec.~\ref{app:FRSB_red}). 

At $T\to0$ with $y$ fixed both {the gradient $m_1=m\avh{t}+\avh{\delta m}$, Eq.~\eqref{gradients_boundary},} and the Monasson parameter $m=yT$ vanish, but their ratio stays finite, and equals
$\partial_{y_1}\phi_0/y$ (Sec.~\ref{app:FRSB_T0}).} We introduce the variables of Eq.~\eqref{eq:pk-vars} with $\beta\to y$ {(the frozen field is again $y_1$)}, ${\eta}=y\,x\,y_1=\lambda y_1$, and
\begin{equation}
{\hat m(x,{\eta})\equiv\frac{m_1(x,y_1,0)}{m},}\qquad \hat p(x,{\eta})\equiv \lambda \, P(x,y_1), \qquad \kappa(x)\equiv \frac{\dot q(x)\ y^2 x^3}{2}.
\label{sc:vars}
\end{equation}
The flow equations become
\begin{equation}
{x\,\partial_x\hat m}=-\kappa(x)\big(\hat m''+2\hat m\hat m'\big)-{\eta}\,\hat m',\qquad
{x\,\partial_x\hat p}=\kappa(x)\big(\hat p''-2(\hat p\hat m)'\big)-{\eta}\,\hat p'+\hat p,
\label{sc:flow}
\end{equation}
with $'\equiv\partial_{\eta}$, identical to Eqs.~\eqref{eq:pk-flow-m}--\eqref{eq:pk-flow-p}, and the stationarity condition
{$q=\avyx{m_1^2}/m^2$, Eq.~\eqref{red:q},} becomes Eq.~\eqref{eq:pk-stat}, $\int d{\eta}\,\hat p\,\hat m'^2=1$, wherever $\kappa(x)>0$. These are Pankov's
equations and $y$ has disappeared from them. It survives only in two places. 

(i) In the region
$\lambda=y\,x=O(1)$, which for $y\to\infty$ shrinks to $x\to0$, where the solution tends to Pankov's $x$--independent scaling
solution of Sec.~\ref{app:pankov-scaling}: $\kappa(x)\to\kappa$, {$\hat m\to\hat m_0({\eta})$}, $\hat p\to{\gamma_{\rm P}\,\hat p_0({\eta})}$ (Table~\ref{tab:pankov}). 

(ii) In the boundary
condition at $x=1$. 

Measuring the fields in units of $1/y$, ${\nu}\equiv y\,h$, and introducing
\begin{equation}
{\bar D}=y^2\Delta q,\qquad {\bar K}=y\,k_A ,
\label{sc:DK}
\end{equation}
the local weight~\eqref{T0:W}, in the \textit{reduced} Ansatz with $v_2=0$ and $\Delta k= k_A$, can be rewritten as 
$$\bar W({\nu};{\eta}, \bar D, \bar K)=\mathcal N({\nu};{\eta},{\bar D})\exp\left\{|{\nu}|+\frac{\bar K}{\bar D}({\nu}-{\eta})\sign\,  {\nu}\right\}$$
 and the boundary condition reads
\begin{equation}
\hat m(1,{\eta})=\partial_{\eta}\ln\zeta({\eta}),\qquad
\zeta({\eta})={e^{(\bar D+\bar K)^2/2\bar D}}\big[e^{{\eta}}{H(-u_+)}+e^{-{\eta}}{H(-u_-)}\big],\qquad u_\pm={\frac{\pm {\eta}+\bar D+\bar K}{\sqrt{\bar D}}},
\label{sc:bc}
\end{equation}
{with $H$ the Gaussian tail of Eq.~\eqref{Herf}}. 

\paragraph*{Self-consistency equations.} The two constants $\bar D, \bar K$ are fixed self--consistently by the stationarity conditions at $x=1$. Since $Q=1$ at
$T=0$, $\Delta q=1-q(1)={\avy{1-\hat m^2}}$, and since $k_A=2P(0)$, Eq.~\eqref{T0:kA-P0},
\begin{equation}
{\bar D}=\int d{\eta}\,\hat p(1,{\eta})\big[1-\hat m(1,{\eta})^2\big],\qquad {\bar K}=2\,\vartheta(0),
\label{sc:closure}
\end{equation}
where
\begin{equation}
\vartheta({\nu})=\int d{\eta}\,\hat p(1,{\eta})\,p_{\eta}({\nu}),\qquad p_{\eta}({\nu})=\frac{\bar W({\nu};{\eta}, \bar D, \bar K)}{\zeta({\eta})},
\label{sc:theta}
\end{equation}
is the scaled distribution of the local field inside a state, $P(h)=y^{-1}\vartheta(y\,h)$ (at ${\nu}=0$, the mean of the two
one--sided limits). 

The Parisi function has a breakpoint $x_b<1$. On the interval $[x_b,1]$ it holds $\kappa\propto \dot q = 0$ and Eqs.~\eqref{sc:flow} reduce
to a rescaling  of the variable ${\eta}$, 
$$\hat m(x,{\eta})=\hat m(1,{\eta}/x) \qquad , \qquad \hat p(x,{\eta})=x\,\hat p(1,{\eta}/x).$$ 
The stationarity condition and its
derivative with respect to $q$ (cf.\ Eq.~\eqref{num:dq})  in $x,{\eta}$ are
\begin{eqnarray}
\int d{\eta}\,\hat p(x,{\eta})\,\hat m'(x,{\eta})^2&=&1,
\label{eq:rescaled_closure}
\\
 \int d{\eta}\,\hat p(x,{\eta})\,\hat m''(x,{\eta})^2&=&2\int d{\eta}\,\hat p(x,{\eta})\,\hat m'(x,{\eta})^3,
 \label{eq:rescaled_23}
\end{eqnarray}
 and they hold up to
$x_b$.  Notice that the first equation is \eqref{eq:pk-stat}. {At $x=x_b$, by continuity, $\hat m(x_b,{\eta})=\hat m(1,{\eta}/x_b)$ and $\hat p(x_b,{\eta})=x_b\,\hat p(1,{\eta}/x_b)$. With
$u={\eta}/x_b$, $d{\eta}=x_b\,du$, and  $\hat m'(x_b,{\eta})=x_b^{-1}\hat m'(1,u)$,
$\hat m''(x_b,{\eta})=x_b^{-2}\hat m''(1,u)$, so that
\begin{align*}
\int d{\eta}\,\hat p(x_b,{\eta})\,\hat m'(x_b,{\eta})^2&=\int du\,\hat p(1,u)\,\hat m'(1,u)^2,\\
\int d{\eta}\,\hat p(x_b,{\eta})\,\hat m''(x_b,{\eta})^2&=x_b^{-2}\int du\,\hat p(1,u)\,\hat m''(1,u)^2,\\
\int d{\eta}\,\hat p(x_b,{\eta})\,\hat m'(x_b,{\eta})^3&=x_b^{-1}\int du\,\hat p(1,u)\,\hat m'(1,u)^3 .
\end{align*}
The first condition is therefore unchanged, while the second fixes the one power of $x_b$ left over. Transported to $x=1$
the two conditions read}
\begin{equation}
\int d{\eta}\,\hat p(1,{\eta})\,\hat m'(1,{\eta})^2=1,\qquad
x_b=\frac{\int d{\eta}\,\hat p(1,{\eta})\,\hat m''(1,{\eta})^2}{2\int d{\eta}\,\hat p(1,{\eta})\,\hat m'(1,{\eta})^3} ,
\label{sc:xb}
\end{equation}
that is the equivalent of Eq.~\eqref{eq:xmax-formula}.
Eqs.~\eqref{sc:flow}--\eqref{sc:xb} form a closed problem for $\kappa(x)$ on $(0,x_b)$, ${\bar D}$ and ${\bar K}$, independent of $y$: the
two--group analogue of Pankov's problem, from which it differs only by the boundary condition~\eqref{sc:bc}.
 
\paragraph*{Scaling results above the ground state.} The consequences are the following.
\begin{enumerate}
\item {$\vartheta(0)=\bar K/2=y\,P(0)$: the amplitude of the density of marginally stable spins is fixed by
$k_A=2P(0)$, Eq.~\eqref{T0:kA-P0}, the $T=0$ remnant of $A$. We also mention that in the approach counting the dynamics fixed points in Sec. \ref{part:FP}, this is the diagonal reaction,
$k_A=r_d-y/2$ (Eq.~\eqref{eq:2G-dict}).} 

\item Where $\hat m=\pm1$, i.e.\ for $|{\eta}|\gg1$, Eqs.~\eqref{sc:flow} admit the solution $\hat p(x,{\eta})=\gamma\,|{\eta}|+{\chi(x)}$
with constant $\gamma$: the flow conserves the slope of $\hat p$ at large $|{\eta}|$, which is $\gamma_{\rm P}$ in the scaling region.
Hence $\hat p(1,{\eta})\simeq\gamma_{\rm P}|{\eta}|+{\chi_1}$. 
For ${\eta}\gg1$, $p_{\eta}({\nu})$ is a Gaussian in ${\nu}-{\eta}$ centred at ${\bar D}+{\bar K}$, so that
$\vartheta({\nu})\simeq\gamma_{\rm P}({\nu}-{\bar D}-{\bar K})+{\chi_1}$ and the rescaled cumulative is 
\begin{equation}
\Theta({\nu})=\gamma_{\rm P}\,{\nu}^2+O({\nu})\qquad({\nu}\gg1):
\label{sc:asym}
\end{equation}
the pseudogap slope of the excited marginal states outside the boundary layer, $|h|\gg 1/y$, is exactly Pankov's $\gamma_{\rm P}$.

\item The amplitude of the complexity. In the expression~\eqref{T0:Sigmay} of $\Sigma(y)$, with $k(x)=w(x)=0$, the terms of order one
cancel identically, and
\begin{equation}
\sigma_0\equiv\lim_{y\to\infty}y^2\Sigma=\int d{\eta}\,\hat p(1,{\eta})\left[\ln\zeta({\eta})-\langle|{\nu}|\rangle_{\eta}-\frac{{\bar K}^2}{2{\bar D}}+\frac {\bar D}2\right]-\frac{{\bar K}^2}2-\frac{{\bar D}^2}4,
\label{sc:A}
\end{equation}
where $\langle|{\nu}|\rangle_{\eta}=\int d{\nu}\,|{\nu}|\,p_{\eta}({\nu})$. For $|{\eta}|\to\infty$ the terms in the square bracket cancel. 
 Eq.~\eqref{sc:A} is the two--group
analogue of Pankov's entropy $\beta^2S$, cf. Eq.~\eqref{eq:pk-S}, the local term
$\ln2\cosh {\eta}-{\eta}\tanh {\eta}$ being replaced by $\ln\zeta-\langle{|{\nu}|}\rangle_{\eta}$. 

The Legendre relation {at $T=0$, Eq.~\eqref{eq:slope}, is{ }$y=\partial\Sigma/\partial e$, i.e.\ $de=d\Sigma/y$. With the scaling
$\Sigma\simeq\sigma_0/y^2${, it} gives $de\simeq-2\sigma_0\,dy/y^4$, and 
$$\int_{e_{\rm GS}}^e de' \simeq 2\sigma_0\int^{\infty}_y dy'\frac{1}{(y')^4} = \frac{2\sigma_0}{3}\frac{1}{y^3} $$

integrating from $y$ to $\infty$, where $e\to e_{\rm GS}$,}
$e-e_{\rm GS}\simeq {\epsilon_0}/y^3$. Therefore
 ${\epsilon_0}=2\sigma_0/3$ (Sec.~\ref{sec:2G-Pankov}).
\end{enumerate}

\subsection{{Direct numerical solution and finite--$y$ checks of the two-group scaling}}
\label{app:FRSB_scaling_num}
To make a first numerical check we solved the 2G differential equations {in the} reduced FRSB Ansatz  (Appendix~\ref{app:FRSB_num})  up to $y=64$. At large $y$
the solution approaches the Parisi one at $T=0$, with $\Delta q\propto1/y^2$, and we find numerically that 
$\Sigma\propto1/y^2$ and $e-e_{\rm GS}\propto1/y^3$. The limit of $e$, left free in the fit,
coincides with $e_{\rm GS}$. The two scaling laws for $\Sigma$ and $e$ are related by the Legendre relation $d\Sigma/de=y$,
which fixes the ratio of their coefficients to $3/2$, as  numerically confirmed. Eliminating $y$, we have the behavior (see Fig. \ref{fig:Sigma-e-GS})
\begin{equation}
\Sigma\propto(e-e_{\rm GS})^{2/3}{.}
\label{red:twothirds}
\end{equation}
{The} slope $y=d\Sigma/de$ diverges at $e_{\rm GS}$, so that the complexity vanishes only for
$y\to\infty$. This is the $T=0$ limit of the merging at finite temperature, where
$m_0=x(q_{\rm EA})={0.54055}$, ${0.54568}$, ${0.54663}$ at $T=0.2$, $0.1$, $0.05$ tends to Pankov's $x_{\max}=0.5469$
(Table~\ref{tab:pankov}), and $y_0=m_0/T$ diverges as $T\to0$.

\begin{figure}[b!]
\centering
\includegraphics[width=\linewidth]{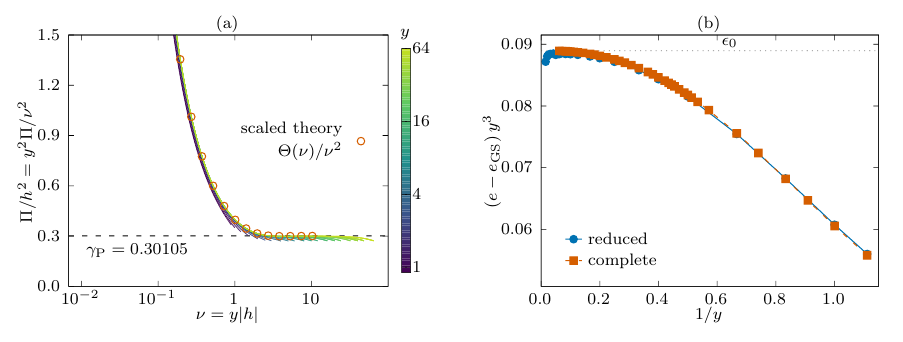}
\caption{{(a) Crossover of the cumulative distribution $\Pi(e,|h|)$, Eq.~\eqref{eq:Ch}, of the local field inside the excited
marginal states at $T=0$: $\Pi/h^2=y^2\Pi/{\nu}^2$ against ${\nu}=y|h|$ for the finite--$y$ solutions of the reduced two--group Ansatz,
$0.9\le y\le64$ (colour: $y$, as in Fig.~\ref{fig:Ch-T0}), and $\Theta({\nu})/{\nu}^2$ from the $y$--independent scaled problem,
Eqs.~\eqref{sc:flow}--\eqref{sc:xb} (orange circles), on which the data collapse, Eq.~\eqref{eq:C-scaling}. It interpolates between
the linear regime $\Theta\simeq\bar K\,{\nu}$ at small ${\nu}$ (finite density of marginally stable spins, $P(0)=\bar K/2y$,
Eqs.~\eqref{T0:kA-P0} and \eqref{sc:DK}) and Pankov's $\gamma_{\rm P}$ (dashed, Table~\ref{tab:pankov}, Eq.~\eqref{sc:asym}).
(b) Approach of the energy to the ground state, $(e-e_{\rm GS})\,y^3$ against $1/y$, reduced (circles) and complete (squares)
Ansatz; dotted: $\epsilon_0$ of the complete Ansatz, Eq.~\eqref{eq:sigma0Delta0}.}}
\label{fig:theta-scaled}
\end{figure}

We have also numerically solved Eqs.~\eqref{sc:flow}--\eqref{sc:closure}, with the same scheme of computation used to solve {Pankov's} original equations in  Sec.~\ref{app:pankov-full}, with the boundary condition~\eqref{sc:bc} in place of Eq.~\eqref{eq:pk-bc},
and updating ${\bar D}$ and ${\bar K}$ at every sweep. The results,
\begin{equation}
{\bar D}=1.14413,\qquad {\bar K}=0.236738,\qquad x_b=0.616,\qquad \sigma_0=0.13283,\qquad {\epsilon_0}=2\sigma_0/3=0.08855,
\label{sc:numbers}
\end{equation}
agree with the extrapolations of the finite--$y$ {reduced 2G-FRSB Ansatz} solutions, $y^2\Delta q\to1.14$, $y\,k_A\to0.2367$, $y^2\Sigma\to0.1329$,
$(e-e_{\rm GS})y^3\to0.0886$. {This is the expected consistency: the scaled equations were derived from the reduced Ansatz,
and they are its $y\to\infty$ limit.}

{The agreement extends to the whole scaling function and to the exact consequences $1-3$ in the section above.} 
The scaling function $\Theta({\nu})$ of Eq.~\eqref{sc:theta} coincides with the collapse of the
finite--$y$ data (Fig.~\ref{fig:theta-scaled}).
 The closure  \eqref{eq:rescaled_closure}
$\int\hat p\,\hat m'^2=1$ is satisfied to $O(10^{-4})$ at $x=1$, and the large--${\nu}$ slope of $\vartheta$, $0.30116$,
reproduces $\gamma_{\rm P}=0.30105$ (Eq.~\eqref{sc:asym}).

We recall that the scaled problem has not been derived for the complete Ansatz, whose flow couples $y_1$ and
$v_2$  (Sec.~\ref{app:FRSB_T0}). However, its finite--$y$ solutions (Fig.~\ref{fig:Sigma-e-GS})
give the same scaling laws, $\Sigma\simeq\sigma_0/y^2$ and $e-e_{\rm GS}\simeq\epsilon_0/y^3$ with $\epsilon_0=2\sigma_0/3$. Just with slightly larger
amplitudes, $\sigma_0=0.13343(5)$ and $\epsilon_0=0.08894(6)$, reported {in} Eq.~\eqref{eq:sigma0Delta0}, that is only about $0.4\%$ above the  values
of Eq.~\eqref{sc:numbers}. {Likewise, the density of spins with vanishing field, $y\,P(0)=y\,k_A/2$, tends to $0.11869(1)$
(Fig.~\ref{fig:Ch-summary}(a)), that is $0.3\%$ above the reduced value $\bar K/2=0.11837$.}

\section{Counting the fixed points of the zero--temperature dynamics}
\label{app:FP-group}
{This appendix gives the annealed count of the fixed points (Sec.~\ref{app:E-annealed}), the replica computation of the quenched count (Sec.~\ref{app:D-replica}), the proof that it coincides with the two--group count at $T=0$ for any Ansatz (Sec.~\ref{app:H-dict}), the $1$RSB solution with its explicit dictionary (Sec.~\ref{sec:E-1RSB}), and the translation to $T>0$ (Sec.~\ref{sec:2G-T}).}

\subsection{Annealed count of the fixed points}
\label{app:E-annealed}
We derive here the reaction field of Eq.~\eqref{eq:common-mode-main} and the annealed entropy \eqref{eq:Sann-e}.

\paragraph*{From $J$ to $u$.} For each
configuration $\bm s$ the count \eqref{eq:Ne} depends on $J$ only through the $N$
stability fields $u_i=s_ih_i$. Introducing them as integration variables,
\begin{equation}
\mathbb E_J\big[\mathcal N_{\rm fp}(e)\big]
=\sum_{\bm s}\int\prod_{i=1}^N\dd u_i\;\theta(u_i)\;
\delta\Big(Ne+\frac12\sum_iu_i\Big)\;P_{\bm s}(\bm u),
\qquad
P_{\bm s}(\bm u)\equiv\mathbb E_J\Big[\prod_{i=1}^N\delta\big(u_i-s_ih_i\big)\Big],
\label{eq:step1}
\end{equation}
where $P_{\bm s}$ is the joint probability density of the stability fields of the
configuration $\bm s$ over the disorder.

\paragraph*{The distribution $P(\bm u)$.} Each $u_i=\sum_{k\neq i}s_iJ_{ik}s_k$ is a linear combination of the
$N(N-1)/2$ independent Gaussian couplings $J_{i<k}$, so that $\bm u$ is
\emph{exactly} a centered multivariate Gaussian. Its covariance follows from
$\mathbb E_J[J_{ik}J_{jl}]=\frac1N\big(\delta_{ij}\delta_{kl}+\delta_{il}\delta_{kj}\big)$
($k\neq i$, $l\neq j$), which expresses the symmetry $J_{ik}=J_{ki}$:
\begin{equation}
C_{ij}\equiv\mathbb E_J[u_iu_j]
=\sum_{k\neq i}\sum_{l\neq j}s_is_ks_js_l\,\mathbb E_J[J_{ik}J_{jl}]
=\begin{cases}
\dfrac{N-1}{N}, & i=j,\\[8pt]
\dfrac1N\,s_is_js_js_i=\dfrac1N, & i\neq j,
\end{cases}
\end{equation}
where for $i\neq j$ only the term $k=j$, $l=i$ survives: the coupling $J_{ij}$
enters both $u_i$ and $u_j$. Hence,
\begin{equation}
\mathbb C=a\,\mathbb I+b\,\boldone_N,
\qquad a=1-\frac2N,\qquad b=\frac1N,
\label{eq:Cab}
\end{equation}
with $\boldone_N$ the $N\times N$ matrix of ones. It is useful to list two remarks: (i) $\mathbb C$ does
not depend on $\bm s$: the gauge transformation $J_{ik}\to s_iJ_{ik}s_k$ leaves the
Gaussian measure of $J$ invariant, so every configuration has the same
$P_{\bm s}=P$ and the sum over $\bm s$ simply gives $2^N$; and (ii) the
off--diagonal covariance is small, $\mathcal O(1/N)$, but it multiplies
$N(N-1)$ pairs and therefore contributes at order $N$ to the exponent, therefore it cannot be
neglected. It is absent for asymmetric couplings, where $J_{ij}$ and $J_{ji}$ are
independent, and it is the origin of the reaction field below.

The inverse covariance and the determinant are
\begin{equation}
\mathbb C^{-1}=\frac1a\Big[\mathbb I-\frac{b}{a+Nb}\,\boldone_N\Big],
\qquad
\det\mathbb C=a^{N-1}(a+Nb)\underset{N\gg1}{\simeq}\frac{2}{e^{2}},
\end{equation}
so that
\begin{equation}
P(\bm u)=\frac{1}{\sqrt{(2\pi)^N\det\mathbb C}}
\exp\Big\{-\frac{1}{2a}\sum_iu_i^2+\frac{b}{2a(a+Nb)}\Big(\sum_iu_i\Big)^2\Big\},
\end{equation}
in which the determinant is a finite factor and does not contribute to the entropy.

\paragraph*{Hubbard--Stratonovich decoupling.} The
square of $B\equiv\sum_iu_i$ is linearised with
\begin{equation}
e^{\frac{B^2}{2A}}=\sqrt{\frac{A}{2\pi}}\int_{-\infty}^{\infty}\dd r\;
e^{-\frac A2r^2+Br},
\qquad A=\frac{a(a+Nb)}{b}.
\end{equation}
The sites are now decoupled at fixed $r$, and completing the square in each $u_i$,
$-\frac{u_i^2}{2a}+ru_i=-\frac{(u_i-ar)^2}{2a}+\frac{a}{2}r^2$, the Gaussian weight of
$r$ becomes $e^{-\frac{r^2}{2}(A-Na)}=e^{-\frac{a^2}{2b}r^2}$. Since both sides are
normalized densities of $\bm u$, the prefactors combine into
\begin{equation}
P(\bm u)=\int\dd r\,\sqrt{\frac{a^2}{2\pi b}}\;e^{-\frac{a^2}{2b}r^2}
\prod_{i=1}^N\frac{e^{-\frac{(u_i-ar)^2}{2a}}}{\sqrt{2\pi a}} ,
\end{equation}
i.e.\ $u_i=a\,r+\sqrt a\,\eta_i$ with $r\sim\mathcal N(0,b/a^2)$ and independent
$\eta_i\sim\mathcal N(0,1)$. For $N\to\infty$, $a=1+\mathcal O(1/N)$ and we are left with
$$
u_i=r+\eta_i,\qquad r\sim\mathcal N\Big(0,\frac1N\Big)\ \text{common to all
sites},\qquad \eta_i\sim\mathcal N(0,1)\ \text{independent},
$$
{which is Eq.~\eqref{eq:common-mode-main}: the reaction field $r$ is the common mode of the stability fields induced by the
symmetry of the couplings, with prior weight $e^{-Nr^2/2}$.}

\paragraph*{Energy constraint and factorization over sites.}
Inserting the Fourier representation \eqref{eq:delta-rep} of the delta and
\eqref{eq:common-mode-main} in \eqref{eq:step1}, the sum over $\bm s$ gives $2^N$ and,
at fixed $(r,y)$, the $N$ stability integrals factorize, each site carrying
the tilt $e^{y u_i/2}$:
\begin{equation}
\mathbb E_J\big[\mathcal N_{\rm fp}(e)\big]
=\frac{1}{2\pi i}\sqrt{\frac{N}{2\pi}}\int_{-i\infty}^{+i\infty}\!\dd y\int\dd r\;
\exp\Big\{N\Big[y e+\ln2-\frac{r^2}{2}+\ln I(r,y)\Big]\Big\},
\label{eq:step5}
\end{equation}
with the single--site integral
\begin{equation}
I(r,y)\equiv\int_0^\infty\frac{\dd u}{\sqrt{2\pi}}\,e^{-\frac{(u-r)^2}{2}+\frac{y}{2}u}.
\end{equation}
Completing the square in $u$,
\begin{equation}
-\frac{(u-r)^2}{2}+\frac{y}{2}u
=-\frac12\Big(u-r-\frac{y}{2}\Big)^2+\frac{y r}{2}+\frac{y^2}{8},
\end{equation}
and shifting $t=u-r-y/2$, the lower limit $u=0$ becomes $t=-r-y/2$.
With $H$ of \eqref{Herf}, we obtain
\begin{equation}
I(r,y)
=e^{\frac{y r}{2}+\frac{y^2}{8}}\int_{-r-y/2}^{\infty}\frac{\dd t}{\sqrt{2\pi}}e^{-t^2/2}
=e^{\frac{y r}{2}+\frac{y^2}{8}}\;H\Big(-r-\frac{y}{2}\Big).
\label{eq:single-site-ann}
\end{equation}
The energy constraint is therefore an exponential tilt $e^{y u/2}$ of the
truncated Gaussian of each stability variable, which moves its centre from $r$ to
$r+y/2$. Evaluating the two remaining integrals in \eqref{eq:step5} by
steepest descent, we have
Eq.~\eqref{eq:Sann-e}.

\subsubsection{Dictionary with the annealed two--group computation at $T=0$}
\label{sec:E-twogroup-ann}
The annealed energy--resolved entropy~\eqref{eq:Sann-closed} coincides identically with the $T\to0$ limit of the
annealed two--group (BRST--broken) complexity of Ref.~\cite{DeChirico26}. The correspondence is the $q=0$ case of the
dictionary~\eqref{eq:2G-dict}, 
$$k_A=r-y/2.$$ 
{In the notation of Ref.~\cite{DeChirico26} the annealed variable is $y+k_A$, which is $w=r+\frac y2$
of Eq.~\eqref{eq:BM}; the function
$$M(w)=\sqrt{\frac{2}{\pi}}\,\frac{e^{-w^2/2}}{{\rm Erfc}\left(-w/\sqrt2\right)}=\frac{G(w)}{H(-w)}$$
and, with ${\rm Erfc}(-w/\sqrt2)=2H(-w)$ and $e=y/2-w$, the complexity
$$\Sigma(y)=\ln{\rm Erfc}\big(-w/\sqrt2\big)-\frac{w^2}{2}+\frac{y^2}{4}
=\ln2-\frac{e^2}{2}+\frac{ye}{2}+\frac{y^2}{8}+\ln H\Big(e-\frac y2\Big),$$
which is Eq.~\eqref{eq:Sann-closed}.}

\subsection{Replica computation of the fixed--point count}
\label{sec:quenched}\label{app:D-replica}
We use the replica method,
\begin{align}
S_{\rm fp}^{q}=\lim_{N\to\infty}\lim_{n\to 0}\frac{\mathbb E_{J}\left[{\cal N}^n_\mathrm{fp}[J]\right]-1}{N n},
\end{align}
computing the $n$--th moment for integer $n$ and continuing it to $n\to0$. Let
$\bm s_a=\{s_{1,a},\ldots,s_{N,a}\}$ be the configuration of replica $a$ and $\vec{\bm s}=\{\bm s_1,\ldots,\bm s_n\}$,
with replicated local and stability fields
\begin{align}
h_{i,a}  &= \sum_{k\neq i}J_{ik} s_{k,a} ,
\label{def:field_rep}\\
u_{i,a}&\equiv s_{i,a}h_{i,a} .
\label{eq:u_rep}
\end{align}
Then
\begin{eqnarray}
\mathbb E_{J}\left[\mathcal N^n_{\mathrm{fp}}[J] \right]
=\sum_{\vec{\bm s}}\mathbb E_{J}\Big[\prod_{a=1}^n\chi_J[\bm s_a]\Big]
=\sum_{\vec {\bm s}}\int\prod_{a=1}^n\prod_{i=1}^N \dd u_{i,a}\,\theta\left(u_{i,a} \right)\,P(\vec {\bm u})
\label{eq:n-N}
\end{eqnarray}
holds, with $P(\vec{\bm u})=\mathbb E_{J}\big[\prod_{i,a} \delta( u_{i,a}  -  s_{i,a}  h_{i,a})\big]$, {computed} by averaging directly over the couplings. Here we write it at $y=0$ and we will show afterwards that  the energy constraint only replaces $\theta(v)$ by $\theta(v)e^{y v/2}$
(Sec.~\ref{sec:E-quenched}).

\subsubsection{Average over the couplings}
\label{sec:J-average}
It is possible to represent each step function by a stability variable $v _{i,a}$ and its conjugate $\hat v _{i,a}$,
\begin{equation}
\theta\big(u _{i,a}\big)
=\int_0^\infty\!\dd v _{i,a}\,\delta\left(v _{i,a}-u _{i,a}\right)
=\int_0^\infty\!\dd v _{i,a}\int_{-\infty}^{\infty}\!\frac{\dd\hat v _{i,a}}{2\pi}\,
\exp\!\Big[\,i\hat v _{i,a}\big(v _{i,a}-u _{i,a}\big)\Big],
\label{eq:rep}
\end{equation}
so that
\begin{equation}
\mathbb E_{J}\left[\mathcal N^n_{\mathrm{fp}}[J] \right]
=\sum_{\vec{\bm s}}\int \prod_{a,i}\frac{\dd v _{i,a}\,\dd\hat v _{i,a}}{2\pi}\,
e^{\imath \sum_{i,a }\hat v _{i,a} v _{i,a}}\;
\mathbb E_{J}\Big[e^{-\imath \sum_{i,a }\hat  v _{i,a} u _{i,a}}\Big] .
\end{equation}
Here, all the $J$--dependence sits in $h _{i,a}$; and collecting the $(i,j)$ and $(j,i)$ terms exploiting the symmetry property $J_{ij}=J_{ji}$, we obtain
\begin{eqnarray}
&&-\,i\sum_{i,a}\hat v _{i,a}\,s _{i,a}h _{i,a}
=-\,i\sum_{a}\sum_{i<j}\left( J _{ij} \hat v _{i,a} + J _{ji} \hat v _{j,a}\right) s _{i,a} s _{j,a}
\nonumber\\
&&\hspace*{1cm}=-\,i\sum_{a}\sum_{i<j}J _{ij}\left(\hat v _{i,a} + \hat v _{j,a} \right)s _{i,a} s _{j,a}
=-\,i\sum_{i<j}J _{ij}\,W _{ij},
\nonumber\\
&&W _{ij}\equiv\sum_a s _{i,a}s _{j,a}\big(\hat v _{i,a}+\hat v _{j,a}\big).
\label{eq:W}
\end{eqnarray}
The $J _{ij}$ ($i<j$) are independent Gaussians of variance $1/N$, so that
\begin{equation}
\prod_{i<j}\mathbb E_J\Big[e^{-\imath J _{ij}W _{ij}}\Big]
=\exp\!\Big\{-\tfrac{1}{2N}\sum_{i<j}W _{ij}^2\Big\}
=\exp\!\Big\{-\tfrac{1}{4N}\sum_{i\neq j}W _{ij}^2\Big\}.
\end{equation}
Moreover, in $W_{ij}^2=\sum_{ab}s_{i,a}s_{j,a}s_{i,b}s_{j,b}\big(\hat v_{i,a}+\hat v_{j,a}\big)\big(\hat v_{i,b}+\hat v_{j,b}\big)$, the weight
$s_{i,a}s_{j,a}s_{i,b}s_{j,b}$ is symmetric under $i\leftrightarrow j$, so after summing over $i\neq j$ the four products
of the bracket reduce to two,
\begin{equation}
\tfrac{1}{4N}\sum_{i\neq j}W _{ij}^2
=\underbrace{\tfrac{1}{2N}\sum_{ab}\sum_{i\neq j}s_{i,a}s_{j,a}s_{i,b}s_{j,b}\,\hat v_{i,a}\hat v_{i,b}}_{\textstyle\text{(I) overlap}}
+\underbrace{\tfrac{1}{2N}\sum_{ab}\sum_{i\neq j}s_{i,a}s_{j,a}s_{i,b}s_{j,b}\,\hat v_{i,a}\hat v_{j,b}}_{\textstyle\text{(II) reaction}} .
\label{eq:split}
\end{equation}

The two distinct terms can be analyzed singularly. The term (I),
using $\sum_{j\neq i}s _{j,a}s _{j,b}=N q _{ab}-s _{i,a}s _{i,b}$, becomes
\begin{eqnarray}
\text{(I)}&=&\frac{1}{2}\sum_{ab}\Big[\frac{1}{N} \sum_j s_{j,a}s_{j,b}\Big] \sum_{i} s_{i,a}s_{i,b}\,\hat v_{i,a}\hat v_{i,b}
-\frac{1}{2N} \sum_{ab} \sum_i\hat v_{i,a}\hat v_{i,b}
\nonumber\\
&\simeq&\tfrac12\sum_{ab}q _{ab}\sum_i s _{i,a}s _{i,b}\,\hat v _{i,a}\hat v _{i,b},
\qquad
q _{ab}=\tfrac1N\sum_k s _{k,a}s _{k,b}.
\label{eq:I}
\end{eqnarray}

The term (II), for which the site sums factorise {once the $i=j$ diagonal is added (it is $O(N)$, negligible against the $O(N^2)$ sum over $i\neq j$)} becomes
\begin{equation}
\text{(II)}\;\simeq\;\frac{N}{2}\sum_{ab}\mathsf P _{ab}\mathsf P _{ba}
=\frac{N}{2}\,\Tr\!\big(\mathsf P^2 \big),
\qquad
\mathsf P _{ab}\equiv\frac1N\sum_i s _{i,a}s _{i,b}\,\hat v _{i,a},
\label{eq:II}
\end{equation}
where $\mathsf P$ is not symmetric.

The overlaps in \eqref{eq:I} enter as independent variables with conjugate multipliers,
\begin{equation}
1=\int\!\prod_{a< b}\dd q _{ab}\,
\delta\!\Big(Nq _{ab}-\sum_k s _{k,a}s _{k,b}\Big)
=
\int \prod_{a<b} \frac{\dd q_{ab}\, \dd\hat q_{ab}}{2\pi}\,
\exp\!\left\{\sum_{a<  b}\hat q _{ab}\big(-Nq _{ab}+\sum_k s _{k,a}s _{k,b}\big)\right\},
\label{eq:qhat}
\end{equation}
and the reaction \eqref{eq:II} is linearised by a conjugate \emph{matrix} $r _{ab}$,
\begin{equation}
\exp\!\Big\{-\tfrac N2\Tr\big(\mathsf P^2 \big)\Big\}
=\left(\frac{N}{2\pi}\right)^{n^2/2}\int\!\prod_{a,b}^{1,n}  \dd r _{ab}\,
\exp\!\Bigl\{-\tfrac N2\Tr\big(r^2 \big)-iN\,\Tr\!\big(r \mathsf P \big)\Bigr\},
\label{eq:xHS}
\end{equation}
where we integrate over all the $n^2$ entries $r_{ab}$ because $\mathsf P_{ab} \neq \mathsf P_{ba}$.

{Since $\mathsf P$ is not symmetric, $\Tr \mathsf P^2=\sum_a\mathsf P_{aa}^2+2\sum_{a<b}\mathsf P_{ab}\mathsf P_{ba}$ pairs each entry with its transpose: each
diagonal square and each pair $(\mathsf P_{ab},\mathsf P_{ba})$ is linearised separately, the pair by two auxiliary variables $r_{ab}$, $r_{ba}$,
whose indefinite cost $Nr_{ab}r_{ba}$ requires the usual rotation of the antisymmetric direction $r_{ab}-r_{ba}$ to the imaginary
axis. Up to a constant phase, the result is Eq.~\eqref{eq:xHS}.}

\medskip
By \eqref{eq:II}, the coupling to the reaction is a shift of each stability threshold,
\begin{equation}
-\imath N\,\Tr\!\big(r \mathsf P \big)
=-\imath \sum_{i,a}\hat v _{i,a}\,
\underbrace{\sum_b r _{ba}s _{i,a}s _{i,b}}_{\displaystyle \Gamma _{i,a}} ,
\label{eq:Delta}
\end{equation}
i.e.\ comparing with the $-i\hat v\,u$ term in \eqref{eq:rep}, $u _{i,a}\to u _{i,a}+\Gamma _{i,a}$ (the reaction matrix
is symmetric at the saddle point, $r_{ab}=r_{ba}$, see Sec.~\ref{sec:x_symm}). Collecting all terms, the disorder average of the replicated {number of fixed points} can be carried out as
\begin{eqnarray}
\mathbb E_{J}\left[\mathcal N^n_{\mathrm{fp}}[J] \right]
&\propto&\sum_{\vec{\bm s}}\int \prod_{a<b}\!\dd q _{ab}\,\dd\hat q _{ab} \prod_{a,b}\!\dd r _{ab}
\prod_{a,i}\frac{\dd v _{i,a}\,\dd\hat v _{i,a}}{2\pi}
\nonumber\\
&&\times\exp\Biggl\{\imath \sum_{i,a }\hat v _{i,a} \big[v _{i,a}-\Gamma_{i,a}\big]
- \tfrac12\sum_{ab}q _{ab}\sum_i s _{i,a}s _{i,b}\,\hat v _{i,a}\hat v _{i,b}
\nonumber\\
&&\hspace*{1.2cm}-N\sum_{a<b} \hat q_{ab} \, q_{ab}  + \sum_{a< b}   \hat q_{ab} \sum_{i} s_{i,a}  s_{i,b}
-\frac{N}{2}\sum_{a,b} r _{ab}r _{ba}\Biggr\} .
\end{eqnarray}
Every term in the exponent is now local in the site index, and the moment factorizes over sites{, with
$\vec s=\{s_1,\ldots,s_n\}$ the replicated spin of a single site}. The conjugate variables $\hat v$ are integrated as Gaussian variables: with $\tilde v_a\equiv s_a\hat v_a$, which
preserves the measure on $\mathbb R$, and $\xi_a\equiv v_a-\Gamma_a$, we have
\begin{equation}
\int\!\prod_{a=1}^n\frac{\dd\tilde v_a}{2\pi}\,
e^{-\frac12\tilde{\bm v}^Tq\,\tilde{\bm v}+i\sum_a\tilde v_a s_a \xi_a}
=\frac{1}{(2\pi)^{n/2}\sqrt{\det q}}\,
\exp\!\Big\{-\tfrac12\sum_{ab}\big(q^{-1}\big)_{ab}\,s_a\, s_b\, \xi_a\xi_b\Big\}.
\end{equation}
This is the statement that the local fields $h_a=s_a\xi_a$, i.e.\ $v_a=s_a h_a+\Gamma_a$, are Gaussian with
covariance $\big\langle h _{i,a}h _{i,b}\big\rangle=q _{ab}$, while the stability requirement $v_a>0$ reads
$s _{a}h _{a}+\sum_b r _{ba}\,s _{a}s _{b}>0$. Together with the spin coupling $\sum_{a<b}\hat q _{ab}s _{a}s _{b}$
and the Gaussian cost $\tfrac N2\Tr r^2$, we obtain the single--site, decoupled problem: a field with the
site--independent overlap covariance $q _{ab}$ and a threshold shifted by the reaction $\Gamma _{a}$. The factorization
in sites is counterbalanced by the replica interaction:
\begin{eqnarray}
\label{eq:single}
\mathbb E_{J}\left[\mathcal N^n_{\mathrm{fp}}[J] \right]
&=&\int  \mathcal D q\,  \mathcal D  \hat q\,  \mathcal D r\,
\exp\Biggl\{-N\sum_{a<b} \hat q_{ab} \, q_{ab}-\frac{N}{2}\sum_{a,b} r _{ab}r _{ba}\Biggr\}
\\
&&\times\Biggl[\sum_{\vec{s}}e^{\sum_{a< b}\hat q_{ab}  s_{a}  s_{b}}
\frac{1}{\sqrt{\det q }}\int_0^\infty\prod_{a}\frac{\dd v _{a}}{\sqrt{2\pi}}\,
e^{-\tfrac12\sum_{ab}\left(q^{-1}\right)_{ab}\,s _a\, s _b\, \left(v _{a}-  \Gamma_{a} \right)\left(v _{b}-  \Gamma_{b} \right)}
\Biggr]^N . \nonumber
\end{eqnarray}

\subsubsection{The single--site kernel}
\label{sec:vab-integral}
Eq.~\eqref{eq:single}, which is the starting point of both the RS and the $1$RSB reductions, has the following form
$$\mathbb E_J[\mathcal N^n_{\rm fp}]=\int\mathcal Dq\,\mathcal D\qh\,\mathcal Dr\,e^{-N\sum_{a<b}\qh_{ab}q_{ab}-\frac N2\sum_{a,b}r_{ab}r_{ba}}\,\mathcal K^N,$$
with the single--site kernel $\mathcal K$ given by the square bracket: the trace over one replicated spin column of the
Gaussian integral over the $n$ stability variables $v_a\in(0,\infty)$. Because $s_a=\pm1$, the change of variable
\begin{equation}
v_a  = s_a  h_a  + \Gamma _a
\quad\Longleftrightarrow\quad
h_a  = s_a  v_a  - \sum_b r_{ba}  s_b ,
\qquad \dd v_a=\dd h_a ,
\label{eq:v-to-h}
\end{equation}
turns the quadratic form into $\bm h^Tq^{-1}\bm h$, an ordinary multivariate Gaussian of covariance $q _{ab}$, the covariance of the replicated
local fields, while the positivity constraint $v_a>0$ becomes
\begin{equation}
s_a h_a + \Gamma _a>0
\quad\Longleftrightarrow\quad
s_a  h_a  > -\Big(r _{aa}+s_a \sum_{b\neq a} r _{ba} s_b  \Big).
\label{eq:pos-h}
\end{equation}
That is, the threshold is rigidly shifted by the reaction. Thus
\begin{eqnarray}
\mathcal K
=\sum_{\{s_a\}}
e^{\sum_{a<b}\qh _{ab}s _as _b}\frac{1}{\sqrt{\det q }}\int\!\prod_a\frac{\dd h _a}{\sqrt{2\pi}}\;
e^{-\frac12\bm h^{T}q^{-1}\bm h }\,
\prod_{a}\theta\big(s_a h _a+\Gamma _a\big)
\equiv  \sum_{\{s_a\}} e^{\mathcal L_{\mathcal K}[s|\qh,q,r]} .
\label{eq:kernel-h}
\end{eqnarray}

\subsubsection{Saddle--point equations at finite $n$}
\label{sec:finite-n-SP}
The replicated action is
\begin{equation}
\mathbb E_J\!\left[\mathcal N^n\right]
=\int\! \mathcal Dq\, \mathcal D\qh\, \mathcal Dr \;
e^{N\mathcal A_n},\qquad
\mathcal A_n=-\!\sum_{a<b}\qh _{ab}q _{ab}
-\tfrac12\!\sum_{a,b}r _{ab}r _{ba}+\ln\mathcal K,
\label{eq:An}
\end{equation}
with $\mathcal K$ of \eqref{eq:kernel-h}. For $N\to\infty$ the integral is dominated by the
saddle point of $\mathcal A_n$, imposed \emph{at finite $n$}, treating every entry
$q_{ab},\qh_{ab},r_{ab}$ as independent. We define the average over the kernel measure and the stability edge,
\begin{equation}
\avgK{\cdot}\equiv  \frac{ \sum_{\{s\}} (\cdot)\, e^{\mathcal L_{\mathcal K}[s|\qh,q,r]}}{\mathcal K},
\qquad
{\nu} _c\;\equiv\;\frac{\delta\!\big(s_ch_c+\Gamma _c\big)}{\theta\big(s_ch_c+\Gamma _c\big)} .
\label{eq:beta}
\end{equation}

Stationarity of $\mathcal{A}_n$ with respect to the three sets of order parameters,
$\hat q_{ab}$, $q_{ab}$ and $r_{ab}$, gives the following conditions.
\paragraph*{(i) Conjugate overlap $\qh _{ab}$.}
It enters $\mathcal K$ only through $e^{\sum_{c<d}\qh_{cd}s_cs_d}$, so
\begin{equation}
\frac{\partial\mathcal A_n}{\partial\qh _{ab}}
=-q _{ab}+\avgK{s_a s_b }=0
\;\;\Longrightarrow\;\;
q _{ab}=\avgK{s_a s_b }.
\label{eq:gen-q}
\end{equation}

\paragraph*{(ii) Overlap $q _{ab}$.}
It enters through $\det q$ and $q^{-1}$ in the Gaussian. With the matrix identities (for an
off--diagonal entry, $a\neq b$)
\begin{equation}
\frac{\partial\ln\det q}{\partial q_{ab}}=2\,(q^{-1})_{ab},
\qquad
\frac{\partial(q^{-1})_{cd}}{\partial q_{ab}}
=-(q^{-1})_{ca}(q^{-1})_{bd}-(q^{-1})_{cb}(q^{-1})_{ad},
\end{equation}
and  $\omega_a\equiv(q^{-1}\bm h)_a$, one gets
$\partial_{q_{ab}}\ln\mathcal K=\avgK{-(q^{-1})_{ab}+\omega_a\omega_b}$. Two Gaussian
integrations by parts,
\begin{equation}
\avgK{\omega_a F}=\avgK{\partial_{h_a}F}+\avgK{F\,s_a{\nu}_a},
\qquad
\partial_{h_a}\omega_b=(q^{-1})_{ab},\qquad \partial_{h_b}{\nu}_a=0\ (a\neq b),
\end{equation}
give $\avgK{\omega_a \omega_b}=(q^{-1})_{ab}+\avgK{s_as_b{\nu}_a{\nu}_b}$; the $-(q^{-1})_{ab}$ cancels and
\begin{equation}
\frac{\partial\mathcal A_n}{\partial q _{ab}}=0
\;\;\Longrightarrow\;\;
\qh _{ab}=\avgK{s_a s_b \,
{\nu} _a{\nu} _b}\quad(a\neq b).
\label{eq:gen-qhat}
\end{equation}

\paragraph*{(iii) Reaction $r _{ab}$.}
In principle $r_{ab}$ is not symmetric, since it linearises the trace of the square of the non--symmetric matrix $\mathsf P$,
\eqref{eq:II}. It enters $\mathcal A_n$ through the cost $-\tfrac12\sum_{c,d}r_{cd}r_{dc}$, whose derivative is
$-r_{ba}$ ($-r_d$ for the diagonal entry $r_{aa}\equiv r_d$), and through the thresholds
$\Gamma_c=s_c\sum_d r_{dc}s_d$ in \eqref{eq:kernel-h}, with $\partial\Gamma_c/\partial r_{ab}=s_cs_a\delta_{bc}$ ($=1$ for
$a=b=c$). Differentiating the step function gives a Dirac delta at the threshold of replica $b$,
\begin{equation}
\frac{\partial \mathcal K}{\partial r_{ab}}
=\sum_{\{s\}}e^{\sum \qh ss}\,\frac{1}{\sqrt{\det q}}\!\int\!\frac{\dd\bm h}{(2\pi)^{n/2}}\,
e^{-\frac12\bm h^{T}q^{-1}\bm h}\,s_as_b\,
{\nu}_b \,\prod_{c}\!\theta\big(s_ch_c+\Gamma_c\big),
\end{equation}
i.e.\ $\partial_{r_{ab}}\ln\mathcal K=\avgK{s_as_b{\nu}_b}$, and
\begin{equation}
r _{ba}=\avgK{s_a s_b \,{\nu} _b}\quad(a\neq b),
\qquad
r _{d}=\avgK{{\nu} _a}\;\;(a=b).
\label{eq:gen-x}
\end{equation}

\subsubsection{The reaction matrix is symmetric}
\label{sec:x_symm}
The insertion in \eqref{eq:gen-x} sits on one specific replica, so at finite $n$ the two ordered
entries of a pair are a priori distinct: the stability edge sits on the \emph{first} index of $r$. An Ansatz that
keeps the two triangles independent, {$r_{ab}=r_{ab}^{S}+r_{ab}^{A}$ for $a<b$ and $r_{ab}=r_{ab}^{S}-r_{ab}^{A}$ for $a>b$}, carries the cost
\begin{equation}
\Tr r^2=\sum_a\,r_{aa}^2+\sum_{a\neq b} \left(r_{ab}^{S}\right)^2 - \sum_{a\neq b} \left(r_{ab}^{A}\right)^2
= \Tr \left(r^S\right)^2 -\Tr \left(r^A\right)^2,
\end{equation}
the antisymmetric mode entering with the opposite (indefinite) sign -- the order--parameter image
of the transpose metric of the {Hubbard--Stratonovich} step. Its stationarity conditions, $r_{ab}=\avgK{s_as_b{\nu}_a}$ and
$r_{ba}=\avgK{s_as_b{\nu}_b}$ ($a<b$), give
\begin{equation}
r_{ab}^{A}=\tfrac12\avgK{s_as_b({\nu}_a-{\nu}_b)} , \qquad r_{ab}^{S}=\tfrac12\avgK{s_as_b({\nu}_a+{\nu}_b)} ,
\end{equation}
while $q_{ab}=\avgK{s_as_b}$ and $\qh_{ab}=\avgK{s_as_b{\nu}_a{\nu}_b}$ are symmetric by construction.
Setting $r^{A}=0$ makes $q,\qh,r$ all symmetric, hence the single--site measure invariant under
every replica transposition $(ab)$, whence $\avgK{s_as_b{\nu}_a}=\avgK{s_as_b{\nu}_b}$ and
$r^{A}=0$ self--consistently.

This is the solution we adopt. The replicated action $\mathcal A_n${, Eq.~\eqref{eq:An},} is invariant under the full
relabelling group $S_n$, including the replica reversal $\mathcal R:a\mapsto n{+}1{-}a$, which
exchanges the two triangles, $r^{A}\mapsto-r^{A}$ (while $q,\qh,r^{S}$ are even).
{Any Ansatz with the residual permutation symmetry of the Parisi block structure contains the reversal (which swaps
the blocks and reverses each), so that $r^{A}=0$ also under replica--symmetry breaking, at every level.} Hence only the symmetric
reaction survives, $\Tr r^2=\Tr(r^S)^2$, and below we parametrise $r^{S}$ by $(r_d,r_0)$ in RS and
$(r_d,r_1,r_0=0)$ in $1$RSB.

What remains is to decouple the replica correlations according to the chosen Ansatz. The off--diagonal reaction
couples the replicas inside the error function; at $1$RSB (and RS, its $m_1\to0$ limit) it is removed exactly by a shift of
the frozen field (Sec.~\ref{sec:E-1RSB-exact}).

\subsubsection{\texorpdfstring{{Energy--resolved replicated action}}{Energy-resolved replicated action}}
\label{sec:E-quenched}
{The $n$--th moment of the energy--resolved count requires one delta per replica, all at the same energy density, each written with Eq.~\eqref{eq:delta-rep} (conjugate variable $y_a$). Since the energy is linear in the stabilities, $Ne=-\frac12\sum_iu_{i,a}$, the indicator $\theta(v_{i,a})$ of Eq.~\eqref{eq:rep} is simply replaced by}
\begin{equation}
f_a(v)\equiv\theta(v)\,e^{\frac{y_a}{2}v}.
\label{eq:f}
\end{equation}
{Since $f_a$ does not contain $J$, all the steps of Secs.~\ref{sec:J-average}--\ref{sec:vab-integral} go through unchanged, the reaction matrix $r_{ab}$ remaining symmetric at the saddle point (Sec.~\ref{sec:x_symm}).} The result is the analogue of Eqs.~\eqref{eq:An}, \eqref{eq:kernel-h},
\begin{eqnarray}
\mathbb E_J\big[\mathcal N_{\rm fp}(e)^n\big]
&=&\int\Dz q\,\Dz\qh\,\Dz r\,\prod_a\dd y_a\;e^{N\mathcal A_n},
\nonumber\\
\mathcal A_n&=&e\sum_ay_a-\sum_{a<b}\qh_{ab}q_{ab}
-\frac12\sum_{a,b}r_{ab}r_{ba}+\ln\mathcal K_e,
\label{eq:An-e}
\\
\mathcal K_e&=&\sum_{\{s_a\}}\frac{e^{\sum_{a<b}\qh_{ab}s_as_b}}{\sqrt{\det q}}
\int\prod_a\frac{\dd h_a}{\sqrt{2\pi}}\,e^{-\frac12\bm h^Tq^{-1}\bm h}
\prod_{a=1}^n f_a\big(s_ah_a+\Gamma_a\big),
\label{eq:Ke}
\\
\Gamma_a&=&\sum_br_{ba}s_as_b .
\end{eqnarray}
The energy enters only through the tilt of the single--replica factor: the
stability of replica $a$ is $v_a=s_ah_a+\Gamma_a$, the reaction shift included,
and its contribution to the energy is $-v_a/2$.

The saddle--point equations at finite $n$ follow as in Sec.~\ref{sec:finite-n-SP}, whose
derivation only used the fact that the kernel contains a product of
single--replica factors of $v_a$, through the logarithmic derivative of the indicator, the stability--edge insertion ${\nu}_c=\delta(v_c)/\theta(v_c)$, Eq.~\eqref{eq:beta}. With
$f_a$ in place of $\theta$ the insertion becomes
\begin{equation}
\Bc_c\equiv\frac{f_c'(v_c)}{f_c(v_c)}
=\frac{\delta(v_c)}{\theta(v_c)}+\frac{y_c}{2},
\label{eq:Bc}
\end{equation}
i.e.\ the stability edge plus the energy tilt. With $\avgK{\cdot}$ the average over
the kernel measure of \eqref{eq:Ke}, Eqs.~\eqref{eq:gen-q}, \eqref{eq:gen-qhat}, \eqref{eq:gen-x}
become
\begin{equation}
q_{ab}=\avgK{s_as_b},
\qquad
\qh_{ab}=\avgK{s_as_b\,\Bc_a\Bc_b},
\qquad
r_{ba}=\avgK{s_as_b\,\Bc_b}\ (a\neq b),
\qquad
r_d=\avgK{\Bc_a},
\label{eq:gen-e}
\end{equation}
and the new stationarity with respect to $y_a$ is the energy constraint
\begin{equation}
e=-\frac12\avgK{v_a}
\label{eq:gen-energy}
\end{equation}
for every replica, i.e.\ \eqref{eq:e-u} replica by replica.
In zero field  these equations always admit the replica-symmetric solution $q=\qh=r_0=0$,  with $\qh=r_0=0$ the replicas decouple in $\mathcal K_e$, so that
$q_{ab}=\avgK{s_as_b}=\avgK{s_a}\avgK{s_b}=0$ by the spin--flip symmetry of each single
replica, and $r_{ba}=\avgK{s_as_b\Bc_b}=0$ likewise. On it the
off--diagonal reaction $r_0$ drops out and \eqref{eq:An-e} reduces exactly to the
annealed result \eqref{eq:Sann-e} with $r=r_d$, $y=y_a$. The first non--trivial
quenched correction comes from $1$RSB.

\subsection{The fixed--point count is the two--group count}
\label{app:H-dict}
\subsubsection{Gaussian--field representation of the replicated kernel}
\label{sec:2G-CM}
In the following, we will show that the replicated kernel of the {fixed-point} count in Eq. (\ref{eq:Ke}) has the same form as the trace term of the {two-group} free energy, Eq.~\eqref{eq:2G-g}: a Gaussian coupling between replicas in the covariance of the fields.
Consider the kernel \eqref{eq:Ke} at finite $n$ with generic symmetric matrices $q_{ab}$ ($q_{aa}=1$), $\qh_{ab}$
($a\neq b$), $r_{ab}$ ($r_{aa}=r_d$), and $y_a=y$. Complete $\qh$ with an arbitrary diagonal $\qh_{aa}=\hat Q_d$,
large enough that the $2n\times2n$ matrix
\begin{equation}
\mathbb M=\begin{pmatrix} q & r\\ r & \qh\end{pmatrix}
\label{eq:2G-M}
\end{equation}
is positive definite, and let $(\bm h,\bm\zeta)$ be a centered Gaussian vector of covariance $\mathbb M$:
$\mathbb E[h_ah_b]=q_{ab}$, $\mathbb E[h_a\zeta_b]=r_{ab}$, $\mathbb E[\zeta_a\zeta_b]=\qh_{ab}$. For fixed spins
$\{s_a\}$ the exponential tilt $e^{\sum_as_a\zeta_a}$ multiplies the Gaussian measure by
$e^{\frac12\bm s^T\qh\,\bm s}$ and shifts the mean of $\bm h$ by $r\,\bm s$ (Cameron--Martin), so that for any $F$
\begin{equation}
\mathbb E\Big[e^{\sum_as_a\zeta_a}F(\bm h)\Big]
=e^{\frac n2\hat Q_d+\sum_{a<b}\qh_{ab}s_as_b}\;
\mathbb E_{\bm h}\Big[F\big(\bm h+r\,\bm s\big)\Big] .
\end{equation}
With $F=\prod_af_a(s_ah_a)$, since $s_a(h_a+\sum_br_{ab}s_b)=s_ah_a+\Gamma_a$, the right--hand side is the summand of
\eqref{eq:Ke}. On the left--hand side the integrand is a product over the
replicas, so that the sum over the spins can be taken inside the average,
replica by replica:
\begin{equation}
\mathcal K_e=e^{-\frac n2\hat Q_d}\;\mathbb E_{(\bm h,\bm\zeta)\sim\mathcal N(0,\mathbb M)}
\prod_{a=1}^n g_{\rm fp}\big(h_a,\zeta_a\big),
\qquad
g_{\rm fp}(h,\zeta)=\sum_{s=\pm1}e^{s\zeta}\,\theta(sh)\,e^{\frac y2 sh}
=e^{\zeta\,\sign \, h+\frac y2|h|} .
\label{eq:2G-Kfp}
\end{equation}
The reaction and the conjugate overlap are absorbed in the covariance of an auxiliary field $\zeta$, conjugate to the
spin, and every replica carries the same single--configuration weight $g_{\rm fp}$: the indicator selects
$s=\sign \, h$ and $\zeta$ couples to it. The diagonal $\hat Q_d$ is arbitrary and cancels. The exact reduction of
Sec.~\ref{sec:E-1RSB-exact} (and its RS limit) is this identity specialized to the RS and
$1$RSB Ans\"atze: there $\sqrt{q_1}z$ and $\sqrt{\hat\Delta}\,t+\frac{r_1}{\sqrt{q_1}}z${, with $z$, $t$ independent standard Gaussian
variables and $\hat\Delta\equiv\qh_1-r_1^2/q_1$ as in Eq.~\eqref{eq:zeta-exact},} are the common parts of $h$ and
$\zeta$ within a block, with covariance $\big(\begin{smallmatrix}q_1&r_1\\r_1&\qh_1\end{smallmatrix}\big)$, and
${\hat\Delta}\ge0$ is the positivity of $\mathbb M$.

\subsubsection{Full RSB at $T=0$}
\label{sec:2G-FRSB-T0}
In the Parisi Ansatz the off--diagonal matrices are described by {continuous} functions of $x\in[0,1]$,
\begin{equation}
q_{ab}\to q(x),\qquad r_{ab}\to r(x),\qquad \qh_{ab}\to\qh(x),\qquad q(0)=r(0)=\qh(0)=0,
\end{equation}
with diagonals $q_{aa}=1$, $r_{aa}=r_d$. By \eqref{eq:2G-Kfp} the field $(h,\zeta)$ of a configuration is the sum of
a part $\bm Y=(Y_1,Y_2)$ common to the configurations of the same block and of a configuration--specific part
$\bm\xi$ of covariance
\begin{equation}
\Delta_{\rm fp}=\begin{pmatrix}1-q(1)& r_d-r(1)\\ r_d-r(1)&\hat Q_d-\qh(1)\end{pmatrix} .
\end{equation}
Integrating $\xi_2$ at fixed $\xi_1$ and then $\xi_1$, as in Eq.~\eqref{eq:zeta-exact}, gives the boundary condition
\begin{equation}
\varphi_{\rm fp}(1,\bm Y)=\frac{\hat Q_d-\qh(1)}{2}+\ln\sum_{s=\pm1}
e^{sY_2+\frac y2\left(sY_1+r_d-r(1)\right)+\frac{y^2}{8}(1-q(1))}\,
H\!\left(-\frac{sY_1+r_d-r(1)+\frac y2\big(1-q(1)\big)}{\sqrt{1-q(1)}}\right),
\label{eq:2G-bcfp}
\end{equation}
i.e.\ $\ln\zeta (z,t)$ of \eqref{eq:zeta-exact} with $\sqrt{q_1}z\to Y_1$, $\sqrt{\hat\Delta}\,t+\frac{r_1}{\sqrt{q_1}}z\to Y_2$, up to the
constant. 

{The common fields $(Y_1,Y_2)$ are the images of the common fields $(y_1,v_2)$, $v_2=\beta y_2$, of the
$T=0$ two--group count under the linear change of the second field $\zeta=v+\frac y2h$, Eq.~\eqref{eq:2G-linear}, i.e.\ under the
constant matrix $L=\big(\begin{smallmatrix}1&0\\ y/2&1\end{smallmatrix}\big)$ of Eq.~\eqref{eq:2G-L}: $Y_1=y_1$,
$Y_2=v_2+\frac y2\,y_1$.} 

The weight of a block of $x$ configurations is $e^{x\varphi}$ (there is no $\beta$: $\varphi$ is the
logarithm of a number of configurations), so that the recursion from blocks of $x$ to blocks of $x-\dd x$ gives the
Parisi equation
\begin{equation}
\partial_x\varphi_{\rm fp}=-\frac12\Tr\big(D\,\nabla\nabla\varphi_{\rm fp}\big)-\frac x2\,\nabla\varphi_{\rm fp}\cdot D\,\nabla\varphi_{\rm fp},
\qquad
D=\begin{pmatrix}\dot q(x)&\dot r(x)\\ \dot r(x)&\dot{\qh}(x)\end{pmatrix},
\qquad
\nabla=(\partial_{Y_1},\partial_{Y_2}),
\label{eq:2G-Parisifp}
\end{equation}
integrated from $x=1$ to $x=0$. In the FRSB formalism
 $$\frac1n\sum_{a<b}\qh_{ab}q_{ab}\to-\frac12\int_0^1q(x)\qh(x)\,\dd x\qquad ,\qquad
\frac1n\Tr r^2\to r_d^2-\int_0^1r^2(x)\,\dd x$$
 the entropy of the fixed points at energy $e$ is
\begin{equation}
S^q_{\rm fp}(e)=y e+\Phi_{\rm FRSB}(y),
\qquad
\Phi_{\rm FRSB}=-\frac{r_d^2}{2}-\frac{\hat Q_d}{2}+\frac12\int_0^1\big[q(x)\qh(x)+r(x)^2\big]\dd x+\varphi_{\rm fp}(0,\bm0),
\label{eq:2G-PhiFRSB}
\end{equation}
which for step functions ($q,r,\qh$ equal to $q_1,r_1,\qh_1$ for $x>m_1$) is \eqref{eq:zeta-exact}, since then
$\varphi_{\rm fp}(0,\bm0)=\frac{\hat Q_d-\qh_1}{2}+\frac1{m_1}\ln\int DzDt\,\zeta^{m_1}$. {With $\avgs{\cdot}$ the average over the two terms $s=\pm1$ of the sum in Eq.~\eqref{eq:2G-bcfp},} the gradients of $\varphi_{\rm fp}$ at $x=1$ are the
local magnetization and the stability--edge insertion,
\begin{equation}
\partial_{Y_2}\varphi_{\rm fp}=\avgs{s},\qquad \partial_{Y_1}\varphi_{\rm fp}=\avgs{sB},
\end{equation}
with {$B_s=\frac y2-R(\rho_s)/\sqrt{1-q(1)}$, $R(\rho)=\partial_\rho\ln H(\rho)$, $\rho_s$ the argument of $H$
in Eq.~\eqref{eq:2G-bcfp}}, and stationarity with respect to $q(x)$, $\qh(x)$, $r(x)$ gives
\begin{equation}
q(x)=\big\langle(\partial_{Y_2}\varphi_{\rm fp})^2\big\rangle_x,
\qquad
r(x)=\big\langle\partial_{Y_1}\varphi_{\rm fp}\,\partial_{Y_2}\varphi_{\rm fp}\big\rangle_x,
\qquad
\qh(x)=\big\langle(\partial_{Y_1}\varphi_{\rm fp})^2\big\rangle_x,
\label{eq:2G-statfp}
\end{equation}
where $\langle\cdot\rangle_x$ is the average over the distribution $P(x,\bm Y)$ of the common field, which spreads with
covariance $D$ and drifts with velocity $x\,D\nabla\varphi_{\rm fp}$ from $P(0,\bm Y)=\delta(\bm Y)$. Together with
$r_d=\langle\avgs{B}\rangle_1$ and $e=-\frac12\langle\avgs{\bar v}\rangle_1${, with
$\bar v_s=\sqrt{1-q(1)}\,\big[G(\rho_s)/H(\rho_s)-\rho_s\big]$ the mean stability of a configuration with spin $s$,} these are the images under
\eqref{eq:2G-dict} of the $T=0$ 2G FRSB equations of Appendix~\ref{app:FRSB_T0} (``$T\to0$ limit of the quenched
FRSB theory''): the Parisi equation \eqref{eq:2G-Parisifp} is covariant under the constant linear map $L$ {defined above}, which
sends $\varphi_{\rm fp}(x,Y_1,Y_2)$ into $\varphi(x,y_1,v_2)$ of that Appendix with $D\to D_0=L^{-1}DL^{-T}$.

{The 2G FRSB results of Sec.~\ref{part:2G} therefore apply to the fixed points of the zero--temperature dynamics (Sec.~\ref{sec:2G-general}). Their end point, the merging with the Parisi solution ($k=w=k_A=0$), reads
$r(x)=\frac y2\,q(x)$, $\qh(x)=\frac{y^2}{4}\,q(x)$, $r_d=\frac y2$.} {There} $\mathbb M$ is degenerate and $\zeta=\frac y2 h$ exactly. Then $g_{\rm fp}=e^{y|h|}$, the
$T=0$ single--configuration weight of the Parisi solution at the same $y$. The field conjugate to the spin is fixed by the
local field, and the stability constraint no longer selects anything: the lowest fixed points are the
equilibrium ground states.

\subsection{One step of replica symmetry breaking}
\label{sec:E-1RSB}
We split the replica index as $a=(a_0,a_1)$, with block index $a_0=1,\ldots,n/m_1$ and in--block index $a_1=1,\ldots,m_1$,
and take the $1$RSB Ansatz with zero outer overlap ($q_0=0$, unbroken spin--flip symmetry in zero field):
\begin{equation}
q_{ab}=\begin{cases}1&a=b\\ q_1&\text{same block}\\ 0&\text{otherwise}\end{cases},
\qquad
\qh_{ab}=\begin{cases}0&a=b\\ \qh_1&\text{same block}\\ 0&\text{otherwise}\end{cases},
\qquad
r_{ab}=\begin{cases}r_d&a=b\\ r_1&\text{same block}\\ 0&\text{otherwise}\end{cases},
\label{eq:1RSB-ansatz}
\end{equation}
and the same energy in every replica, $y_a=y$. The reaction shift is
$\Gamma_{a_0,a_1}=r_d+r_1\,s_{a_0,a_1}\sum_{b_1\neq a_1}s_{a_0,b_1}$, the field is split as
$h_{a_0,a_1}=\sqrt{q_1}\,z_{a_0}+\sqrt{1-q_1}\,\eta_{a_0,a_1}$ and the conjugate
overlap is linearised by a block source $t_{a_0}$.

\subsubsection{Exact $1$RSB reduction of the intra--block reaction}
\label{sec:E-1RSB-exact}
The intra--block reaction can be removed exactly: within one block ($q_0=0$, so blocks are independent; we drop the
block index) let $\mathcal M\equiv\sum_{b=1}^{m_1}s_b$ be the block magnetization. Then, exactly,
\begin{equation}
\sum_{a<b}\qh_1s_as_b=\frac{\qh_1}{2}\big(\mathcal M^2-m_1\big),
\qquad
\Gamma_a=r_d+r_1s_a\sum_{b\neq a}s_b=r_d-r_1+r_1\,s_a\mathcal M ,
\end{equation}
and with $h_a=\sqrt{q_1}\,z+\sqrt{1-q_1}\,\eta_a$ the stability of replica $a$ is
\begin{equation}
v_a=s_ah_a+\Gamma_a
=s_a\big(\sqrt{q_1}\,z+r_1\mathcal M\big)+r_d-r_1+\sqrt{1-q_1}\,s_a\eta_a .
\end{equation}
The reaction is a shift of the frozen field $\sqrt{q_1}z$ by $r_1\mathcal M$, common to all
the replicas of the block. The shift $z\to z-r_1\mathcal M/\sqrt{q_1}$ moves it out of the
stabilities and into the Gaussian measure,
\begin{equation}
\int Dz\,F\big(\sqrt{q_1}\,z+r_1\mathcal M\big)=\int Dz\,F\big(\sqrt{q_1}\,z\big)\,
\exp\left\{\frac{r_1}{\sqrt{q_1}}\,z\mathcal M-\frac{r_1^2}{2q_1}\mathcal M^2\right\},
\end{equation}
for any function $F$ of the block. Combining $-\frac{r_1^2}{2q_1}\mathcal M^2$ with
$\frac{\qh_1}{2}\mathcal M^2$ and linearizing with a Gaussian field $t$,
$e^{{\hat\Delta} \mathcal M^2/2}=\int Dt\,e^{\sqrt{\hat\Delta}\,t\mathcal M}$, with {$\hat\Delta=\qh_1-r_1^2/q_1$ of Eq.~\eqref{eq:zeta-exact},}
every factor depends on a single replica and the block factorizes exactly. The
$\eta_a$ integral of the tilted indicator is done by completing the square: with $c$ the mean of the
stability and the symmetry of $D\eta$,
\begin{equation}
\int D\eta\,\theta\big(c+\sqrt{1-q_1}\,\eta\big)e^{\frac y2(c+\sqrt{1-q_1}\eta)}
=e^{\frac y2c+\frac{y^2}{8}(1-q_1)}\,H\left(-\frac{c+\frac y2(1-q_1)}{\sqrt{1-q_1}}\right).
\end{equation}
The result is the functional $\Phi_{\rm 1RSB}$ of Eq.~\eqref{eq:zeta-exact}, Sec.~\ref{sec:FP-results},
with $S^q_{\rm fp}(e,m_1)=y e+\Phi_{\rm 1RSB}(y,m_1)$. The replica--symmetric functional is the $m_1\to0$ limit,
with $q_1\to q$, $\qh_1\to\qh$, $r_1\to r_0$, and $y=0$ gives the total count.
{The function} $\zeta$ does not depend on $m_1$. All the steps are exact for
integer $m_1$, and the result is continued in $m_1$ as usual.

\subsubsection{1RSB saddle--point equations}
\label{sec:E-1RSB-SP}
With the averages 
$$\avgs{\cdot}=\sum_s(\cdot)\frac{e^{\mathcal L_s}}{\zeta}\qquad , \qquad 
\avgd{\cdot}=\frac{\int DzDt\,\zeta^{m_1}(\cdot)}{\int DzDt\,\zeta^{m_1}}$$
 and {$B_s$, $\bar v_s$ as in Sec.~\ref{sec:2G-FRSB-T0}, with $q(1)\to q_1$ and $\rho_s$
the argument of $H$ in Eq.~\eqref{eq:zeta-exact}} (at $y=0$, $B_s$ is the image $-R/\sqrt{1-q_1}$ of the stability edge ${\nu}$), stationarity gives
\begin{equation}
q_1=\avgd{\avgs{s}^2},
\qquad
\qh_1=\avgd{\avgs{sB}^2},
\qquad
r_d=\avgd{\avgs{B}},
\qquad
r_1=\avgd{\avgs{sB}\avgs{s}},
\qquad
e=-\frac12\avgd{\avgs{\bar v}} ,
\label{eq:SP-exact}
\end{equation}
whose full derivation will be in Sec.~{\ref{sec:E-1RSB-SP-app}}.
Since $\zeta$ does not depend on $m_1$, the
$m_1$--dependence sits only in $S_0$ and in $\frac1{m_1}\ln\int\zeta^{m_1}$, which gives Eq.~\eqref{eq:dPhidm-exact} of
Sec.~\ref{sec:FP-results}.

\subsubsection{{Choice of the block size: clustered and condensed regimes}}
\label{sec:E-prescription}
The count of fixed points is a uniform measure on them,
so the natural block size is $m_1=1$, as for the entropy of solutions of a
constraint satisfaction problem. At each energy $e$, if \eqref{eq:SP-exact} at $m_1=1$ only has the solution $q_1=0$, or
has a $q_1>0$ solution with $\partial_{m_1}\Phi_{\rm 1RSB}\big|_{m_1=1}\le0$, then
\begin{equation}
S^q_{\rm fp}(e)=y e+\Phi_{\rm 1RSB}(y,1)=S^a_{\rm fp}(e);
\end{equation}
the second case is the clustered regime: the annealed entropy is exact, but the
fixed points are organized in clusters. If instead $\partial_{m_1}\Phi_{\rm 1RSB}\big|_{m_1=1}>0$ the measure is condensed, and
\begin{equation}
S^q_{\rm fp}(e)=y e+\Phi_{\rm 1RSB}(y,m_1^*),
\qquad
\frac{\partial\Phi_{\rm 1RSB}}{\partial m_1}\Big|_{m_1^*}=0,\quad m_1^*(e)<1.
\label{eq:Sq-condensed}
\end{equation}
In Sec.~\ref{sec:FP-results} we consider
the interpretation of these conditions in terms of the complexity of the clusters, $s_{\rm cluster}(e,m_1)=-m_1^2\,\partial_{m_1}\Phi_{\rm 1RSB}$, Eq.~\eqref{eq:scluster-main}, and we introduce the definitions of the clustering and condensation energies $e_{\rm dyn}$ and $e_K$.

{The onset of clustering is at the Bray--Moore point $y^*$: above it the $q_1>0$ branch at $m_1=1$ has
$\partial_{m_1}\Phi_{\rm 1RSB}|_{m_1=1}>0$ throughout (Table~\ref{tab:SI-onset}), so that the measure condenses as soon as the
clusters appear.}

\begin{table}[b!]
\centering

{\small
\setlength{\tabcolsep}{4pt}
\begin{tabular}{cccccc}
\toprule
$y$ & $q_1$ & $\qh_1$ & $r_1$ & $e$ & $\partial_{m_1}\Phi_{\rm 1RSB}|_{m_1=1}$\\
\midrule
$0.8400$ & $0.025612$ & $0.002864$ & $0.008564$ & $-0.674072$ & $+4.12\times10^{-7}$\\
$0.8600$ & $0.086423$ & $0.010586$ & $0.030236$ & $-0.678993$ & $+1.75\times10^{-5}$\\
$0.9000$ & $0.195287$ & $0.028017$ & $0.073880$ & $-0.688985$ & $+2.38\times10^{-4}$\\
$1.0000$ & $0.414102$ & $0.081349$ & $0.183008$ & $-0.714845$ & $+3.21\times10^{-3}$\\
\bottomrule
\end{tabular}
}

\caption{The $q_1>0$ branch of the $1$RSB fixed--point count at $m_1=1$ above the Bray--Moore point $y^*=0.8320668$; on it
$r_d=-e$, and $\partial_{m_1}\Phi_{\rm 1RSB}|_{m_1=1}>0$ throughout (Sec.~\ref{sec:FP-results}).}
\label{tab:SI-onset}
\end{table}

{\paragraph*{The $m_1=1$ solution below $e^*$.} The $q_1>0$ branch at $m_1=1$ reproduces the annealed entropy at every energy
where it exists, down to the lower edge $e_{\min}$ of the annealed band. {Since $\partial_{m_1}\Phi_{\rm 1RSB}|_{m_1=1}>0$ on the whole branch (Table~\ref{tab:SI-onset}), the measure is condensed there}, and $S^q_{\rm fp}$ is
the lower value at $m_1^*<1$, Eq.~\eqref{eq:Sq-condensed}.

\paragraph*{The condensed branch.} Below $e^*$, with $m_1=m_1^*(y)$ fixed by $\partial_{m_1}\Phi_{\rm 1RSB}=0$, the block size
grows from zero at $y^*$ to $m_1^*\simeq0.23$ at $y\simeq1.5$--$2$ and then decreases ($m_1^*=0.157$ at $y=4$), while $q_1$ grows
towards $1$ ($q_1=0.87$ at $y=4$). The quenched entropy lies below the annealed one, e.g.\ $S^q_{\rm fp}=0.0292$ against
$S^a_{\rm fp}=0.0441$ at $y=2$, and the Legendre relation holds along the branch ($\Delta S^q/\Delta e=3.949$ between $y=3.9$
and $4.0$).}

\subsubsection{Derivation of the saddle--point equations}
\label{sec:E-1RSB-SP-app}
The equations \eqref{eq:SP-exact} follow from the functional \eqref{eq:zeta-exact}. It is convenient to differentiate in the variables
$(q_1,{\hat\Delta},a,r_d,y)$, $a\equiv r_1/\sqrt{q_1}$, $\qh_1={\hat\Delta}+a^2$, related to
the original ones by an invertible change of variables. One integration by parts in $t$ (in $z$),
using $\partial_t\mathcal L_s=s\sqrt{\hat\Delta}$ and $\partial_z\mathcal L_s=s\,(a+\sqrt{q_1}B_s)$, gives
\begin{eqnarray}
\frac{\partial\Phi_{\rm 1RSB}}{\partial{\hat\Delta}}&=&\frac{1-m_1}{2}\Big(q_1-\avgd{\avgs{s}^2}\Big),
\nonumber\\
\frac{\partial\Phi_{\rm 1RSB}}{\partial a}&=&(1-m_1)\Big[a\Big(2q_1-\avgd{\avgs{s}^2}\Big)
-\sqrt{q_1}\,\avgd{\avgs{sB}\avgs{s}}\Big],
\nonumber\\
\frac{\partial\Phi_{\rm 1RSB}}{\partial q_1}\Big|_{{\hat\Delta},a}&=&(1-m_1)\Big[\frac{{\hat\Delta}}{2}+a^2
-\frac12\avgd{\avgs{sB}^2}-\frac{a}{2\sqrt{q_1}}\avgd{\avgs{sB}\avgs{s}}\Big] .
\label{eq:E-1RSB-derivatives}
\end{eqnarray}
In the $q_1$ derivative the energy terms cancel exactly. For $m_1\neq1$ the three conditions give
$$q_1=\avgd{\avgs{s}^2}\quad, \quad
r_1=a\sqrt{q_1}=\avgd{\avgs{sB}\avgs{s}}\quad , \quad {\hat\Delta}+a^2=\qh_1=\avgd{\avgs{sB}^2}$$
 i.e.\
\eqref{eq:SP-exact}. The $r_d$ equation follows from $\partial_{r_d}\Phi_{\rm 1RSB}=0$, and the energy equation
from $\partial_y\big[y e+\Phi_{\rm 1RSB}\big]=0$, since
$\partial_y\mathcal L_s=\frac12\bar v_s$. On a solution with real fields, Cauchy--Schwarz gives
$r_1^2=\avgd{\avgs{sB}\avgs{s}}^2\le\qh_1q_1$, i.e.\ ${\hat\Delta}\ge0$.

{At $m_1=1$ the functional reduces to the annealed one for any values of the order parameters:} $\int Dt\,e^{s\sqrt{\hat\Delta} t}=e^{{\hat\Delta}/2}$, and the
shift 
\begin{equation}
\label{eq:shift}
z\to z+s\left(\frac{r_1}{\sqrt{q_1}}+\frac y2\sqrt{q_1}\right)
\end{equation} 
restores the threshold
$r_d+\frac y2$ in $H$, giving $\Phi_{\rm 1RSB}|_{m_1=1}=\Phi_a(r_d,y)${, Eq.~\eqref{eq:Sann-e},} for every
$q_1,\qh_1,r_1$.

Linearizing \eqref{eq:SP-exact} around the
annealed solution with $q_1=p^2$, ${\hat\Delta}={c_\Delta}p^2$, $r_1={c_r}p^2$, and $p\to0$, the first nonzero
solution appears at $y^*=0.8320668$, $e^*=-0.6721330$, with ${c_\Delta}=0$ there{, i.e.\ ${\hat\Delta}$ vanishes faster than $q_1$ at the onset}. 
This is the
point where the exact two--replica Hessian of the replicated action at the annealed
saddle point first has a zero eigenvalue, in the sector mixing $q_{ab}$, $\qh_{ab}$ and
$\frac12(r_{ab}+r_{ba})$, and it coincides with the $T=0$ instability of the annealed
two--group complexity (Sec.~\ref{sec:2G-recap} and Ref.~\cite{DeChirico26}).

\subsection{Translation at $T>0$}
\label{sec:2G-T}
At $T>0$ the 2G computation counts the (marginal) solutions of the TAP equations, i.e.\ the fixed points of the
mean--field map $\tilde m_i\leftarrow\tanh\beta\big(h_i-\beta(1-Q)\tilde m_i\big)$, rather than those of the sign dynamics
\eqref{eq:dyn}. In the count of the fixed points of a continuous map the indicator $\theta(u_i)$ is replaced by
$\delta\big(\tilde m_i-\tanh\beta\tilde h_i\big)$ times the modulus of the Jacobian determinant. 

This is the Kac--Rice
integral \eqref{eq:NKR_inter} written for the vector field {$\mathcal G_i$}$=\tilde m_i-\tanh\beta\tilde h_i$ of the map, cf. Eq.~\eqref{eq:TAPeq}, rather than for
$\beta\,\partial F_{\rm TAP}/\partial\tilde m_i$: the two vanish together and, on the zeros, their Jacobians differ by the
diagonal factor $\prod_i{(1-\tilde m_i^2)}$, which cancels against the same factor in the $\delta$ functions. 

At $T=0$ the map becomes the discrete
dynamics \eqref{eq:dyn}, the Jacobian reduces to
one on all the frozen spins and only the half--line indicator survives. This is why the
fixed--point count of the previous sections needs no Grassmann variables and no second group, and why it
reproduces the BRST--broken complexity at $T=0$.

The Gaussian--field skeleton is nevertheless the same at every temperature. Define the fixed--point variables of the
2G computation by the same linear change of the second field, $\zeta=\beta z+\frac{y}{2}h$, now with $y\equiv\beta m$:
\begin{equation}
y=\beta m,\qquad
q(x)=q_{\rm 2G}(x),\qquad
r(x)=\beta\,a(x)+\frac{y}{2}\,q(x),\qquad
\qh(x)=\beta^2c(x)+y\beta\,a(x)+\frac{y^2}{4}\,q(x),
\label{eq:2G-dictT}
\end{equation}
and on the diagonal $r_d=\beta A+\frac y2Q$, $\hat Q_d=\beta^2C+y\beta A+\frac{y^2}{4}Q$. Then, entry by entry,
\begin{equation}
\beta^2\psi\big(q,a,c,m\big)=\frac12\big(q\,\qh+r^2\big),
\end{equation}
the 2G Parisi equation \eqref{eq:Parisi2G} for $\beta\phi$ in the variables $(y_1,\beta y_2)$ is mapped into
\eqref{eq:2G-Parisifp} with $D=\frac{\dd}{\dd x}\big(\begin{smallmatrix}q&r\\r&\qh\end{smallmatrix}\big)$, and the
{stationarity conditions~\eqref{eq:stat2G}} become \eqref{eq:2G-statfp}. The only differences between the finite--$T$ 2G complexity and
the fixed--point count are:
\begin{enumerate}
\item the single--state weight at the bottom of the hierarchy,
\begin{equation}
g_T(h,\zeta)=(2\cosh\beta h)^m\,e^{\left(\zeta-\frac y2h\right)\tanh\beta h}
\;\xrightarrow[T\to0,\ y\ \rm fixed]{}\;
e^{\zeta\,\sign \, h+\frac y2|h|}=g_{\rm fp}(h,\zeta):
\end{equation}
the spin $s=\sign \, h$ is softened into the magnetization $\tanh\beta h$, and the energy tilt
$\frac y2|h|=\frac y2u$ into 
$$m\ln2\cosh\beta h-\frac y2 h\tanh\beta h=y\big[\beta^{-1}\ln2\cosh\beta h-\frac12h\tanh\beta h\big],$$
which reduces to $|h|/2$ at $T=0$;
\item the diagonal terms, since $Q=\langle\tanh^2\beta h\rangle<1$: the self--overlap of the state enters the covariance
of $h$ ($Q-q(1)$ in place of $1-q(1)$) and the Onsager terms $\frac{\beta^2}{4}m(1-Q)^2-\beta^2A(1-Q)$ of the
2G functional \eqref{eq:Phi2G} appear. These do not survive at $T=0$: the first vanishes, while the second, of
   order $k_A\,\beta(1-Q)=O(1)$, cancels together with the other
   contributions of the thermal layer $|h|\lesssim T$, which do not enter the
   $T=0$ functional in Eq. (\ref{T0:Phi}).
\end{enumerate}
Correspondingly, $f\leftrightarrow e$, $\beta m\leftrightarrow y$, $\Sigma(f)\leftrightarrow S^q_{\rm fp}(e)$, and the
Parisi variable $x$ (or {the block size} $m_1$ {at $1$RSB}) is in both cases the block size of the states (configurations) in the replicated
count. The annealed, RS and $1$RSB cases are the special forms of \eqref{eq:2G-dictT} with $q\equiv0$, $q(x)$
constant, and $q(x)$ a step at $m_1$, respectively.

\section{Finite temperature: configurations with unstable spins}
\label{sec:FP-T}
The correspondence of Sec.~\ref{sec:2G-general} holds at $T=0$. At $T>0$ the count of the fixed points has two natural
continuations, which answer different questions and coincide only at $T=0$ (Sec.~\ref{sec:T-vs-TAP}). The first, the
count of the TAP solutions, is the two--group computation of Sec.~\ref{part:2G}, translated into the fixed--point
language in App.~\ref{sec:2G-T}. Here we treat the second one, the count of spin configurations with a tolerance on
the number of unstable spins, and then compare the two.

\subsection{Configurations with unstable spins at temperature $T$}
\label{sec:T}
\label{sec:T-summary}
A different finite--temperature generalization keeps the zero--temperature dynamics \eqref{eq:dyn} and the hard
spins, and puts the temperature on the \emph{counting}, following the treatment of Gibbs learning at non--zero
temperature in Ref.~\cite{Engel01} (Sec.~4.2). There, the version space of the perceptron (all couplings with zero
training error) is replaced by a Gibbs measure on the number of misclassified patterns. Here the role of the patterns
is played by the $N$ stability fields $u_i=s_ih_i$, \eqref{eq:stab1}, and the role of the training errors by the
\emph{unstable spins}, $u_i<0$. 

\subsubsection{Number of unstable spins, partition function and free entropy}
\label{sec:T-def}
For a configuration $\bm s$ define the number of unstable spins
\begin{equation}
E_J[\bm s]\equiv\sum_{i=1}^N\theta\big(-u_i\big)=N\,\epsilon_J[\bm s],
\label{eq:T-E}
\end{equation}
where $\epsilon_J[\bm s]$ is the fraction of spins that the zero--temperature dynamics \eqref{eq:dyn} would flip.
Fixed points are the configurations with $E_J=0$. The canonical generalization of $\mathcal N_{\rm fp}[J]$, cf.\ Eq.~{\eqref{def:Sfp}}, is the
partition function
\begin{equation}
Z(\beta,J)=\sum_{\bm s}e^{-\beta E_J[\bm s]}
=\sum_{\bm s}\prod_{i=1}^N{f_\beta(u_i)},
\qquad
\lim_{\beta\to\infty}Z(\beta,J)=\mathcal N_{\rm fp}[J],
\label{eq:T-Z}
\end{equation}
{with the weight of a spin of stability $v$
\begin{equation}
f_\beta(v)\equiv e^{-\beta}+\big(1-e^{-\beta}\big)\theta(v),
\label{eq:fbeta}
\end{equation}
equal to $1$ for a stable spin and to $e^{-\beta}$ for an unstable one~\cite{Engel01}. 
The temperature $T=1/\beta$ admits configurations
with a finite fraction of unstable spins, i.e.\ \emph{quasi--fixed points}, with a weight that decreases
exponentially with their number. Following Ref.~\cite{Engel01} the central quantity is the free energy
\begin{equation}
f(\beta)=-\frac1\beta\lim_{N\to\infty}\frac1N\,\mathbb E_J\big[\ln Z(\beta,J)\big],
\qquad
\Phi(\beta)\equiv-\beta f(\beta),
\label{eq:T-f}
\end{equation}
and $\Phi(\beta)$ is the free entropy of the quasi--fixed points: $\Phi(\infty)=S^q_{\rm fp}$ and $\Phi(0)=\ln 2$, and the usual thermodynamic relations hold. The typical fraction of unstable spins and the entropy of the configurations
with that fraction are
\begin{equation}
\epsilon(\beta)=\frac{\partial(\beta f)}{\partial\beta}=-\frac{\partial\Phi}{\partial\beta},
\qquad
s(\epsilon)=\Phi(\beta)+\beta\,\epsilon(\beta),
\qquad
\frac{\dd s}{\dd\epsilon}=\beta ,
\label{eq:T-thermo}
\end{equation}
so that $s(\epsilon)$, the entropy of configurations having a fraction $\epsilon$ of unstable spins, is the
Legendre transform of $\Phi$ and $s(0)=S^q_{\rm fp}$. 

We stress that $e^{-\beta E_J}$ is \emph{not} the stationary measure of a Glauber dynamics at temperature $T$, which
would be $e^{-H[\bm s]/T}$, with the SK energy
\begin{equation}
H[\bm s]=-\sum_{i<j}J_{ij}s_is_j=-\frac12\sum_{i=1}^Nu_i ,
\label{eq:T-H}
\end{equation}
cf.\ Eq.~\eqref{eq:e-u}. The measure $e^{-H/T}$ weights the stability fields linearly, $e^{\sum_iu_i/(2T)}$, i.e.\ it is
the energy tilt with $y=1/T$, whereas $e^{-\beta E_J}=\prod_if_\beta(u_i)$ only penalizes their sign. It is a canonical measure on the number of violated stability conditions, which counts the fixed
points of \eqref{eq:dyn} together with their neighbourhoods in configuration space.

The computation at $T=0$ enters the stability condition only through
$\prod_i\theta(v_i)$ (respectively $\prod_{i,a}\theta(v_{i,a})$ in the replicated computation), integrated against a
Gaussian weight. Equation \eqref{eq:T-Z} amounts to the replacement 
\begin{equation}
\theta(v)\;\longrightarrow\;f_\beta(v)=e^{-\beta}+\big(1-e^{-\beta}\big)\,\theta(v),
\label{eq:T-replace}
\end{equation}
which is linear and leaves all the Gaussian integrations untouched. In all the computations the stability of a site
is split, as in Eq.~\eqref{eq:h-split-main}, into a part frozen inside a block of replicas and a fluctuating part,
$u=\sqrt{1-q}\,(\eta-\rho)$: $\eta\sim\mathcal N(0,1)$ is the fluctuating component of the local field and $\rho$ is
minus the frozen part in units of $\sqrt{1-q}$, i.e.\ the threshold, the site being stable iff $\eta>\rho$. At $y=0$,
$\rho=-r$ in the annealed computation ($q=0$) and $\rho=\rho_s$ of Eq.~\eqref{eq:zeta-exact} at $1$RSB. Each
one--dimensional Gaussian integral over $\eta$ then becomes
\begin{equation}
\int D\eta\;f_\beta\big(\sqrt{1-q}\,\eta-\sqrt{1-q}\,\rho\big)
=H_\beta(\rho)\equiv H(\rho)+e^{-\beta}H(-\rho)
=\big(1-e^{-\beta}\big)\left[\frac{1}{e^{\beta}-1}+H(\rho)\right],
\label{eq:T-Hbeta}
\end{equation}
the last form being the one appearing in Eqs.~(4.24)--(4.26) of Ref.~\cite{Engel01}. $H_\beta$ is positive for every real
$\beta$, $H_\infty=H$, $H_0=1$, and it satisfies the same differential identity as $H$,
\begin{equation}
H_\beta'(\rho)=-\big(1-e^{-\beta}\big)\frac{e^{-\rho^2/2}}{\sqrt{2\pi}},
\qquad
H_\beta''(\rho)=-\rho\,H_\beta'(\rho),
\label{eq:T-Hprime}
\end{equation}
which is the only property of $H$ used in the integrations by parts of Appendix~\ref{sec:E-1RSB-SP-app}. We also need the probability that a spin is unstable at given threshold argument,
\begin{equation}
E_\beta(\rho)\equiv-\frac{\partial\ln H_\beta(\rho)}{\partial\beta}=\frac{e^{-\beta}H(-\rho)}{H_\beta(\rho)} ,
\label{eq:T-Ebeta}
\end{equation}
the ratio between the weight of the unstable side, $u<0$, and the total weight.

\subsubsection{Annealed free entropy at temperature $T$}
\label{sec:T-annealed}
In the annealed computation at $y=0$ (Sec.~\ref{sec:E-annealed} and Appendix~\ref{app:E-annealed}), after the
Hubbard--Stratonovich transformation of the common mode {of the stability fields, the reaction field $r$ of Eq.~\eqref{eq:common-mode-main},} each $u_i$ is an independent Gaussian of unit variance and mean $r$, and 
$$\int Du\,e^{ru}\theta(u)=e^{r^2/2}H(-r)$$
becomes $e^{r^2/2}H_\beta(-r)$. Therefore
\begin{equation}
\mathbb E_J\big[Z(\beta,J)\big]\simeq\int\frac{\sqrt N\,\dd r}{\sqrt{2\pi}}\,e^{N\mathcal S_\beta(r)},
\qquad
\mathcal S_\beta(r)=-\frac{r^2}{2}+\ln2+\ln H_\beta(-r),
\label{eq:T-Sann}
\end{equation}
with $\Phi_a(\beta)=\mathcal S_\beta(r_\star(\beta))$ and the saddle point
\begin{equation}
r_\star=\big(1-e^{-\beta}\big)\frac{e^{-r_\star^2/2}}{\sqrt{2\pi}\,H_\beta(-r_\star)} .
\label{eq:T-xstar}
\end{equation}

From Eq. \eqref{eq:T-thermo}, at the saddle point,
\begin{equation}
\epsilon_a(\beta)=-\frac{\partial \Phi_a(\beta)}{\partial \beta}= -\frac{\partial \mathcal S_\beta(r_\star(\beta))}{\partial \beta}= E_\beta(-r_\star)
=\frac{e^{-\beta}H(r_\star)}{H_\beta(-r_\star)},
\qquad
s_a(\epsilon)=\mathcal S_\beta(r_\star(\beta))+\beta\,\epsilon_a .
\label{eq:T-eps-ann}
\end{equation}
The interpretation is transparent: $r_\star$ is the (self--consistent) mean of the stability fields induced by the
symmetry of the couplings $J$, the $H(\mp r_\star)$ are the probabilities of a stable/unstable spin, and the unstable side is
penalized by $e^{-\beta}$. 
The annealed entropy $s_a(\epsilon)$
of the configurations with a fraction $\epsilon$ of unstable spins is shown in
Fig.~\ref{fig:T-s-eps}, and the free entropy $\Phi_a=-\beta f_a$ and the
typical fraction $\epsilon_a$ of unstable spins as functions of $T$ in
Fig.~\ref{fig:T-Phi-eps}.

\begin{figure}[b!]
\centering
\includegraphics[width=0.5\textwidth]{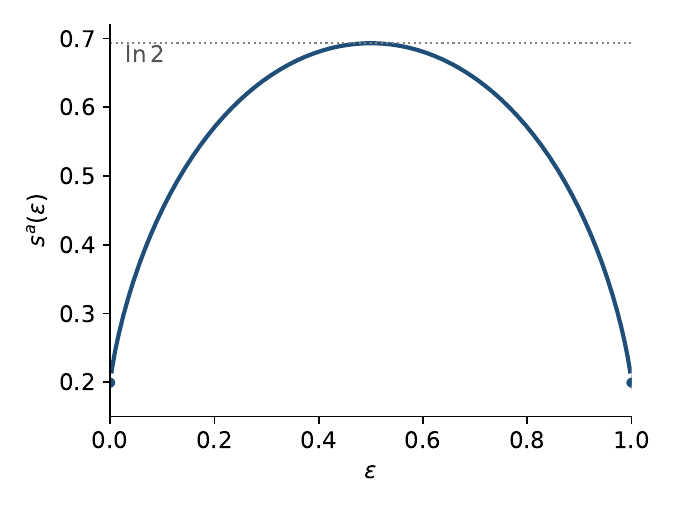}
\caption{Annealed entropy $s_a(\epsilon)$ of the configurations with a fraction $\epsilon$ of unstable spins,
obtained parametrically from \eqref{eq:T-eps-ann} for $\beta\in(-\infty,\infty)$. It is symmetric under
$\epsilon\to1-\epsilon$ ($J\to-J$ exchanges stable and unstable spins), it reaches $\ln2$ at $\epsilon=\frac12$ ($\beta=0$), and its end points are
the Bray--Moore value $0.199228491$ (dots).}
\label{fig:T-s-eps}
\end{figure}

\begin{figure}[t!]
\centering
\includegraphics[width=0.95\textwidth]{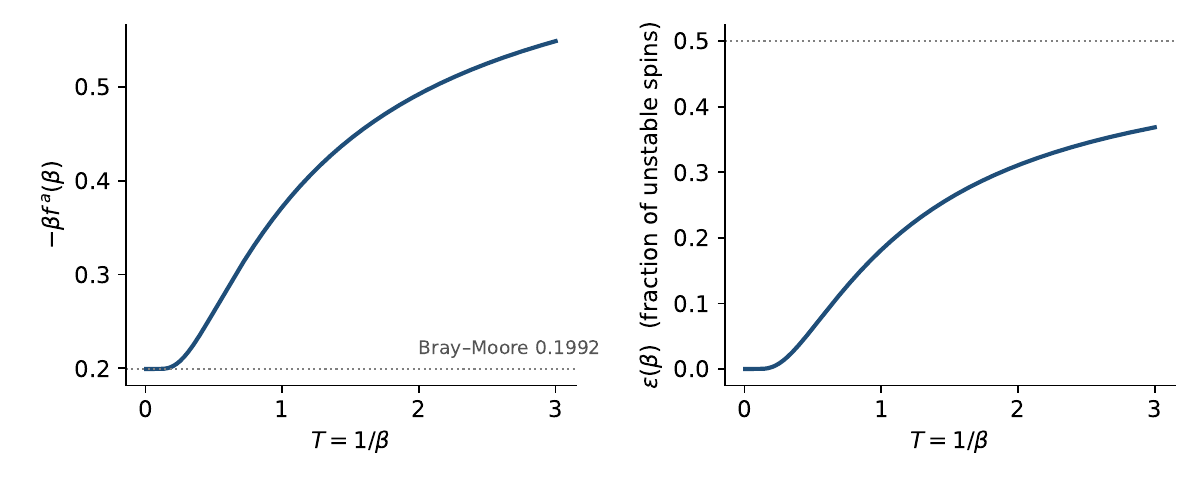}
\caption{Annealed free entropy of the quasi--fixed points at $T$, $\Phi_a=-\beta f^a$ (left), and typical fraction of unstable spins
$\epsilon_a$ (right), Eqs.~\eqref{eq:T-Sann}--\eqref{eq:T-eps-ann}. For $T\to0$, $\Phi_a\to0.199228$ (BM)
and $\epsilon_a\to0$ as $c\,e^{-1/T}$; for $T\to\infty$, $\Phi_a\to\ln2$ and $\epsilon_a\to\frac12$.}
\label{fig:T-Phi-eps}
\end{figure}

Let us now consider the two limits: (i) at $\beta=0$, $r_\star=0$ and $\Phi_a=\ln 2$; (ii)
at $\beta=\infty$ these reduce to \eqref{eq:Sann-e} at $y=0$ with $r_\star=0.506054$. 
For $\beta\to\infty$ the shift of $r_\star$ is $O(e^{-\beta})$ and does not contribute to
$\Phi_a$ at first order, so that, with $c\equiv H(r_\star)/H(-r_\star)=0.441772$ at $r_\star=0.506054$,
\begin{equation}
\Phi_a(\beta)\simeq S^a_{\rm fp}+c\,e^{-\beta},
\qquad
\epsilon_a\simeq c\,e^{-\beta},
\qquad
s_a(\epsilon)\simeq S^a_{\rm fp}-\epsilon\ln\epsilon+\epsilon\,(1+\ln c) .
\label{eq:T-lowT}
\end{equation}
The $-\epsilon\ln\epsilon$ term is the entropy of choosing which $\epsilon N$ spins of a fixed point are unstable; in
this regime quasi--fixed points are fixed points with a few independent defects, each costing the
probability ratio $c$. The infinite slope $\dd s_a/\dd\epsilon=\beta\to\infty$ at $\epsilon\to0$ follows.

Tolerance $\beta$ and energy resolution $y$ are independent{,} and therefore one can add an energy resolution in the entropy of the pseudo-fixed-points. Since $e=-\frac1{2N}\sum_iu_i$ holds
for every configuration, stable or not, to identify the $e$ dependence of the entropy the tilt $e^{\frac y2\sum_iu_i}$ can be added to \eqref{eq:T-Z}, and the
Gaussian integral of the annealed computation at $(r,y)$, Eq.~\eqref{eq:Sann-e}, becomes
$$\int Du\,e^{(r+\frac y2)u}f_\beta(u)\propto H_\beta\left(-r-\frac y2\right).$$
 Hence
\begin{equation}
s_a(e,\epsilon)=\mathop{\rm ext}_{r,y,\beta}\Big\{y\,e+\beta\,\epsilon+\ln2-\frac{r^2}{2}+\frac{yr}{2}+\frac{y^2}{8}
+\ln H_\beta\Big(-r-\frac y2\Big)\Big\},
\label{eq:T-s-e-eps}
\end{equation}
whose $\epsilon=0$ ($\beta=\infty$) section is $S^a_{\rm fp}(e)$ of \eqref{eq:Sann-e} and whose $y=0$ section is
\eqref{eq:T-Sann}. 
Defining
$$w=r+\frac y2 \quad , \quad M_\beta(w)=(1-e^{-\beta})\,\frac{G(w)}{H_\beta(-w)}$$ 
{with $G(w)=e^{-w^2/2}/\sqrt{2\pi}$ the Gaussian density of Eq.~\eqref{Herf}, so that $M_\beta(w)=\partial_w\ln H_\beta(-w)$,}
the saddle point gives
$$r=\frac y2+M_\beta(w)\quad , \quad e=-\frac12\big[w+M_\beta(w)\big]$$
 i.e.\ minus half the mean stability, and
$$\epsilon=\frac{e^{-\beta}H(w)}{H_\beta(-w)}.$$ 
The relation $r=-e$ of \eqref{eq:x-e} therefore holds at every tolerance.

\subsubsection{Quenched free entropy at temperature $T$: replicated formalism}
\label{sec:T-quenched}
The derivation of Sec.~\ref{sec:quenched} goes through unchanged up to the single--site kernel, since the stability
variables $v_{i,a}$ enter only through the integration domain $\prod_{a}\theta(v_{i,a})$, now $\prod_a f_\beta(v_{i,a})$:
\begin{equation}
\mathbb E_J\big[Z^n(\beta,J)\big]=\int\mathcal Dq\,\mathcal D\qh\,\mathcal Dr\;e^{N\mathcal A_n},
\qquad
\mathcal K_\beta=\sum_{\{s_a\}}e^{\sum_{a<b}\qh_{ab}s_as_b}\Big\langle\prod_af_\beta\big(s_ah_a+\Gamma_a\big)\Big\rangle_{\bm h},
\label{eq:T-kernel}
\end{equation}
with $\mathcal A_n$ as in \eqref{eq:An}, $\mathcal K\to\mathcal K_\beta$, and $\langle\cdot\rangle_{\bm h}$ the Gaussian average
of covariance $q_{ab}$. The saddle--point equations \eqref{eq:gen-q}, \eqref{eq:gen-qhat}, \eqref{eq:gen-x}
keep their form, with the average $\avgK{\cdot}$ now taken with the measure of $\mathcal K_\beta$ and the
stability edge \eqref{eq:beta} replaced by
\begin{equation}
{\nu}_c\;\to\;\frac{\big(1-e^{-\beta}\big)\,\delta\big(s_ch_c+\Gamma_c\big)}{f_\beta\big(s_ch_c+\Gamma_c\big)} ,
\label{eq:T-edge}
\end{equation}
the derivative of $\ln f_\beta$. The edge weight is reduced by the factor $1-e^{-\beta}$ and the configurations on the
unstable side are no longer excluded. The typical fraction of unstable spins is, from \eqref{eq:T-thermo},
\begin{equation}
\epsilon=\frac1n\sum_a\avgK{\frac{e^{-\beta}\,\theta\big(-s_ah_a-\Gamma_a\big)}{f_\beta\big(s_ah_a+\Gamma_a\big)}} .
\label{eq:T-eps-gen}
\end{equation}
The symmetry argument of Sec.~\ref{sec:x_symm} does not involve the form of the step function, so $r^A=0$ also at
$T>0$.

\subsubsection{RS and $1$RSB free entropy at temperature $T$}
\label{sec:T-RS-1RSB}
In the exact reduction of Sec.~\ref{sec:E-1RSB-exact}, at $y=0$, the step function appears only in
the $\eta$ integral of each replica, which now gives \eqref{eq:T-Hbeta}. The shift of the frozen field that removes the
off--diagonal reaction and the Hubbard--Stratonovich linearization of ${\hat\Delta} M^2$ are unaffected. Therefore {the $1$RSB free entropy at temperature $T$, $\Phi_{\rm 1RSB}(\beta)$, is Eq.~\eqref{eq:zeta-exact} at $y=0$ with $\zeta\to\zeta_\beta$, i.e.\ with $\ln H(\rho_s)$ replaced by $\ln H_\beta(\rho_s)$ in $\mathcal L_s$,}
with $H_\beta$ of \eqref{eq:T-Hbeta}, and the RS free entropy $\Phi_{\rm RS}(\beta)$ is its $m_1\to0$ limit,
with $q_1\to q$, $\qh_1\to\qh$, $r_1\to r_0$. 

Since the formulas in Eq.~\eqref{eq:T-Hprime} are all that
the integrations by parts use, the derivatives \eqref{eq:E-1RSB-derivatives}, the
saddle--point equations \eqref{eq:SP-exact} and the block--size
equation \eqref{eq:dPhidm-exact}, at $y=0$, hold verbatim, with $\zeta\to\zeta_\beta$ and
\begin{equation}
R_s\;\to\;R^\beta_s\equiv\partial_\rho\ln H_\beta(\rho)\big|_{\rho=\rho_s}
=-\frac{e^{-\rho_s^2/2}}{\sqrt{2\pi}\,\big[\frac{1}{e^\beta-1}+H(\rho_s)\big]} .
\label{eq:T-Rs}
\end{equation}
In addition,
\begin{equation}
\frac{\partial\Phi_{\rm 1RSB}}{\partial\beta}=-\avgd{\avgs{E_\beta(\rho_s)}}
\quad\Longrightarrow\quad
\epsilon_{\rm 1RSB}=\avgd{\avgs{E_\beta(\rho_s)}},
\qquad
s_{\rm 1RSB}=\Phi_{\rm 1RSB}+\beta\,\epsilon_{\rm 1RSB},
\label{eq:T-eps-1RSB}
\end{equation}
with $E_\beta$ of \eqref{eq:T-Ebeta} and the averages of Sec.~\ref{sec:E-1RSB-SP} (with $m_1\to0$ for RS).

 At $m_1=1$ the shift argument \eqref{eq:shift} of Sec.~\ref{sec:E-1RSB-SP-app} uses only the linearity of $H$ in the Gaussian
average
$$\int Dz\,H\left(-\frac{r_d+s\sqrt{q_1}z}{\sqrt{1-q_1}}\right)=H(-r_d)$$
which holds for $H_\beta$ as well. Hence,
\begin{equation}
\Phi_{\rm 1RSB}(\beta)\big|_{m_1=1}=-\frac{r_d^2}{2}+\ln2+\ln H_\beta(-r_d)=\mathcal S_\beta(r_d)
\qquad\forall\,q_1,\qh_1,r_1 ,
\end{equation}
the annealed function \eqref{eq:T-Sann}.

At $q=\qh=r_0=0$, the paramagnetic solution, the weight is invariant under $s\to-s$,
$\avgs{s}=\avgs{sR^\beta}=0$, and the RS equations reduce to \eqref{eq:T-xstar} with $r_d=r_\star(\beta)$.
Therefore, $\Phi_{\rm RS}=\Phi_a$ at every temperature.
To decide whether it is stable or a branch with $q>0$ bifurcates from it, we linearize
the RS form of \eqref{eq:SP-exact} in $(q,r_0,\qh)$, all of the same order 
at fixed $r_d=r_\star$. The variation of $r_d$ is of second order. {At 1RSB breaking parameter $m_1\to0$ the averages $\avgd{\cdot}$ are Gaussian in $z,t$ and, at $y=0$ and to leading order, $B_s\simeq-R^\beta(\rho_s)$, so that Eqs.~\eqref{eq:SP-exact} read
$$q=\mathbb E\big[\avgs{s}^2\big],\qquad r_0=-\mathbb E\big[\avgs{sR^\beta}\avgs{s}\big],\qquad \qh=\mathbb E\big[\avgs{sR^\beta}^2\big].$$}
For small $q$ the threshold
$\rho_s$ depends on the spin only through $s\sqrt q\,z$, and
expanding $\ln H_\beta(\rho_s)$ and $R^\beta(\rho_s)$ to first order around
$\rho=-r_\star$ gives
$$\avgs{s}\simeq\sqrt{\hat\Delta}\,t+\big(r_0/\sqrt q-R_0\sqrt q\big)z \qquad, \qquad
\avgs{sR^\beta}\simeq R_0\avgs{s}-R_0'\sqrt q\,z$$
 where, from \eqref{eq:T-Hprime} and \eqref{eq:T-xstar},
\begin{equation}
R_0\equiv R^\beta(-r_\star)=-r_\star,
\qquad
R_0'\equiv\partial_\rho R^\beta\big|_{\rho=-r_\star}=-\rho R_0-R_0^2\big|_{\rho=-r_\star}=-2r_\star^2 .
\end{equation}
{Hence $\avgs{s}\simeq h\equiv\sqrt{\hat\Delta}\,t+\big(r_0/\sqrt q+r_\star\sqrt q\big)z$ and $\avgs{sR^\beta}\simeq-r_\star h+2r_\star^2\sqrt q\,z$, with Gaussian moments
$$\mathbb E[h^2]=\qh+2r_\star r_0+r_\star^2q,\qquad \mathbb E[zh]=\frac{r_0}{\sqrt q}+r_\star\sqrt q,\qquad \mathbb E[z^2]=1,$$
which give $q'=\mathbb E[h^2]$, $r_0'=r_\star\mathbb E[h^2]-2r_\star^2\sqrt q\,\mathbb E[zh]$ and $\qh'=r_\star^2\mathbb E[h^2]-4r_\star^3\sqrt q\,\mathbb E[zh]+4r_\star^4q$.}
The linearized map $(q,r_0,\qh)\to(q',r_0',\qh')$ is then
\begin{equation}
\begin{pmatrix}q'\\{r_0'}\\\qh'\end{pmatrix}
=
\begin{pmatrix}
r_\star^2 & 2r_\star & 1\\
{-r_\star^3} & {0} & {r_\star}\\
{r_\star^4} & {-2r_\star^3} & {r_\star^2}
\end{pmatrix}
\begin{pmatrix}q\\{r_0}\\\qh\end{pmatrix},
\end{equation}
with characteristic polynomial
\begin{equation}
{\lambda^3-2r_\star^2\lambda^2+4r_\star^4\lambda-8r_\star^6=\big(\lambda-2r_\star^2\big)\big(\lambda^2+4r_\star^4\big)=0 .}
\end{equation}
It depends on the temperature only through $r_\star(\beta)$. A branch with $q>0$ bifurcates when $\lambda=1$, i.e.\ when
\begin{equation}
1-2r_\star^2+4r_\star^4-8r_\star^6=\big(1-2r_\star^2\big)\big(1+4r_\star^4\big)=0
\quad\Longleftrightarrow\quad r_\star^2=\tfrac12 .
\end{equation}
Since $r_\star(\beta)$ grows monotonically from $0$ ($\beta=0$) to $0.506054$ ($\beta=\infty$), $r_\star^2<\frac12$ at every
temperature and the paramagnetic (annealed) solution never becomes unstable towards $q>0$. At $\beta=\infty$ the
eigenvalues are {$\lambda=2r_\star^2=0.51218$ and $\pm2ir_\star^2$, and the real one, $2r_\star^2(\beta)$,} decreases as the temperature
increases: the annealed solution is least stable at $T=0$. There the result can be compared with the energy--resolved
count. The partition function \eqref{eq:T-Z} carries no energy tilt, so its $\beta=\infty$ limit is the point $y=0$ of
the family \eqref{eq:Sann-e}, i.e.\ the fixed points at the typical energy $e=-r_\star$. In that family the annealed
solution is stable for $y<y^*=0.832067$ and loses stability only at $y^*$, where $e=e^*$ (Sec.~\ref{sec:E-1RSB-SP-app});
$y=0$ lies inside the stable range, consistently with {$\lambda_{\max}=0.51218<1$}. The instability of the annealed count
is thus produced by the energy tilt, which selects fixed points of energy lower than the typical one, and not by the
tolerance: a finite $T$ at $y=0$ moves the solution further away from it.

\subsection{Two complementary counts}
\label{sec:T-vs-TAP-app}
\label{sec:TAP}
Side by side, the two finite--temperature counts are
\begin{eqnarray}
\mathcal N_{\rm TAP}[J]&=&\int\prod_i\dd\tilde m_i\;\prod_i\delta\big(\tilde m_i-\tanh\beta\tilde h_i\big)\,
\Big|\det\Big(\delta_{ij}-\frac{\partial\tanh\beta\tilde h_i}{\partial \tilde m_j}\Big)\Big| ,
\nonumber\\
Z(\beta,J)&=&\sum_{\bm s}\prod_i\Big[e^{-\beta}+\big(1-e^{-\beta}\big)\theta(u_i)\Big]
=\sum_{\bm s}e^{-\beta E_J[\bm s]}.
\label{eq:T-vs-TAP}
\end{eqnarray}
The first one is Eq.~\eqref{eq:Ntilde} without the constraints $\theta(\lambda_i)\theta(x_P)$ and without the free--energy resolution $\delta\big(F_{\rm TAP}-Nf\big)$, in the form of Sec.~\ref{sec:2G-T}, and the second one is
Eq.~\eqref{eq:T-Z}. The first counts the fixed points of the deterministic map \eqref{eq:TAPeq} obeyed by the
magnetizations of a stochastic dynamics; the modulus of the Jacobian is what turns the $\delta$
functions into a number of points, and $\Sigma(T)$ is a complexity. The second keeps the noiseless dynamics
\eqref{eq:dyn} and accepts configurations with a fraction $\epsilon$ of unstable spins, with no Jacobian since the
spins are discrete and the constraint is an inequality; $\Phi(\beta)$ and $s(\epsilon)$ are entropies, logarithms of
volumes in configuration space.

 The two coincide only at $T=0$:
\begin{equation}
\lim_{T\to0}\mathcal N_{\rm TAP}[J]=\mathcal N_{\rm fp}[J]=\lim_{T\to0}Z(\beta,J)
=\sum_{\bm s}\prod_i\theta(u_i) .
\end{equation}

On the TAP side this is the noiseless limit of the dynamics: $\tanh\beta\tilde h_i\to\sign \, h_i$, the reaction term
vanishes and $\delta(\cdot)\,|\det(\cdot)|$ localizes on $\tilde m_i=\sign\,h_i$ with unit weight, i.e.\ it becomes
$\theta(s_ih_i)$, so that $\lim_{T\to0}\Sigma(f)=S_{\rm fp}(e)$. 

On the fixed-points side there is no Jacobian from the start,
and the limit is the zero--tolerance one, $f_\beta(v)\to\theta(v)$. 

For $T>0$ the first keeps the stability exact and
softens the spins, the second keeps the spins hard and softens the stability: in the Gaussian--field form of
Sec.~\ref{sec:2G-CM}, the single--state weights $g_T(h,\zeta)$ and $\sum_se^{s\zeta}f_\beta(sh)$, both reducing to
$g_{\rm fp}(h,\zeta)$ at $T=0$ (Sec.~\ref{sec:2G-T}).

As $T$ grows the gain of the map decreases, minimum--saddle pairs merge
and disappear (Sec.~\ref{sec:2G-isolated}, Fig.~\ref{fig:TAP-merging}, \cite{Mueller06,DeChirico26}), and
$\Sigma(T)$ decreases from $S_{\rm fp}$ to zero at $T_c=1$ \cite{Bray80}, where only $\tilde{\bm m}=0$ is left. The
threshold is fixed by the reaction term: for the naive map $\tilde m_i\leftarrow\tanh\beta\sum_jJ_{ij}\tilde m_j$ the
paramagnetic fixed point would lose stability at $T=\lambda_{\max}=2$, the edge of the semicircle \cite{Mulet01}, instead of $T_c=1$. The same instability, at $g=1$ (edge of the circular law), occurs in the random
neural network $\dot h_i=-h_i+\sum_jJ_{ij}\tanh(gh_j)$ with asymmetric couplings, where it is a transition to chaos
\cite{Sompolinsky88} and the number of equilibria becomes exponential in $N$ \cite{Wainrib13}.

 The entropy $\Phi(\beta)$ instead grows to $\ln2$ with no critical
temperature (Sec.~\ref{sec:T-RS-1RSB}); at low $T$, Eq.~\eqref{eq:T-lowT}, each fixed point acquires a cloud of
independent single--spin defects, which is precisely what the TAP count does not see.

The complexity $\Sigma$ measures how many \emph{distinct} attractors survive a given level of noise in
the dynamics: it is the quantity relevant for the long--time stochastic dynamics, e.g.\ for the number of metastable
states in which it can be trapped. The entropy $s(\epsilon)$ measures how \emph{wide} the set of nearly stable configurations is
around the fixed points of the noiseless dynamics: it is the quantity relevant for the zero--temperature dynamics
started from a configuration with a fraction $\epsilon$ of unstable spins and, in the machine--learning reading, the
Gibbs--learning entropy of the version space at training error $\epsilon$.  Therefore, the complexity counts points and requires the Jacobian, the entropy measures volumes and does not.

\bibliography{Lucabib26}

\end{document}